\documentclass[a4paper,preprint,11pt,numbers,nopreprintline]{elsarticle}
\usepackage[utf8]{inputenc}
\usepackage{lmodern}
\usepackage[left=23mm,right=23mm,top=23mm,bottom=25mm,footskip=30pt]{geometry}
\usepackage{amsmath,amssymb,bm,mathrsfs,booktabs,array}
\usepackage[unicode,hidelinks,bookmarksnumbered=true,bookmarksopen=true,bookmarksopenlevel=1]{hyperref}
\hypersetup{pdftitle={From the rest-frame spin of the electron to the intrinsic polarization of the photon},pdfauthor={Chun-Fang Li},pdfstartview=FitH}
\DeclareFontFamily{U}{rsfs}{\skewchar\font127}
\DeclareFontShape{U}{rsfs}{m}{n}{<-6.5>rsfs5 <6.5-7.5>rsfs7 <7.5->rsfs10}{}
\journal{Annals of Physics}
\newcommand{\topic}[1]{\par\addvspace{.6\baselineskip}\noindent{\bfseries #1}\par\nobreak\smallskip\nobreak\noindent\ignorespaces}
\newcounter{result}
\newcounter{definition}
\newcommand{\resulttopic}[2]{\par\refstepcounter{result}\label{thm:#1}\topic{Theorem \theresult. #2}}
\newcommand{\deftopic}[2]{\par\refstepcounter{definition}\label{def:#1}\topic{Definition \thedefinition. #2}}
\begin{document}
\pdfbookmark[1]{Title and abstract}{titlepage}
\begin{frontmatter}
\title{From the rest-frame spin of the electron\\to the intrinsic polarization of the photon}
\author{Chun-Fang Li\corref{cor}}
\ead{cfli@shu.edu.cn}
\cortext[cor]{Corresponding author.}
\affiliation{organization={Department of Physics, Shanghai University},
  addressline={99 Shangda Road}, city={Shanghai}, postcode={200444}, country={China}}

\begin{abstract}
We establish a common relativistic principle for specifying electron rest-frame spin and photon intrinsic polarization across momenta. We postulate the independence of intrinsic and canonical spatial degrees of freedom and use standard rotationless Lorentz boosts for the electron and a transverse basis fixed by a given real unit vector (the Stratton vector) for the photon. The corresponding Berry connections relate canonical and laboratory positions.

Using the positive-energy constraint for electrons and transversality for photons, we prove that each specification admits a unique fixed two-dimensional reference subspace of local field values with the following property. For a pure intrinsic state (assuming finite mean energy for photon wave packets), both components of the orthogonal projection depend on the unknown canonical spatial wave function through a common complex factor. On each fixed equal-time hypersurface, their normalized coherence matrix identifies the intrinsic state at almost every point where the projection is nonzero. The components are the upper two components of the standard Dirac spinor for the electron and the electric and magnetic field components along the Stratton vector for the photon.

For pure one-particle states, under the same energy condition for photons, the coherence matrix integrated over a complete equal-time hypersurface and the reduced intrinsic density matrix have the same null space. Thus the intrinsic state is pure exactly when the integrated matrix has rank one. Spatial rotations preserve rest-frame spin purity. For a fixed Stratton vector, they can reduce intrinsic polarization purity through a direction-dependent change in the relative helicity phase.
\end{abstract}

\end{frontmatter}

\section{Introduction}\label{sec:1}

\subsection{The rest-frame spin of the electron}\label{sec:1.1}

As is known, the plane-wave components of a free electron wave packet may have different momenta and yet possess the same spin state in their respective rest frames. In fact, though there is no inertial frame in which all the plane-wave components are at rest, each of them can be brought to rest by the inverse of the corresponding standard rotationless Lorentz boost. Their spin states can thus be specified with respect to one and the same set of spatial axes. The spin so defined is usually called the canonical spin and will be referred to here as the rest-frame spin of the electron. Its operator representation in the positive-energy subspace of the Dirac equation is closely related to the Foldy–Wouthuysen representation \cite{FoldyWouthuysen1950,Bauke2014}.

Let us consider, for instance, a free electron whose rest-frame spin is up along the \(z\) axis. According to the positive-energy constraint on the Dirac spinor, its two lower components are related to its two upper components through a momentum-dependent matrix. In the case under consideration, one of the two lower components contains the factor \(p_x+ip_y\). As a result, the wave function of the electron in the laboratory reference frame may exhibit an azimuthal phase dependence that contributes to its orbital angular momentum \cite{Bliokh2011,Bliokh2017}, even when all its plane-wave components possess the same rest-frame spin state.

In his paper entitled \emph{What is spin?}, Ohanian \cite{Ohanian1986} made use of the symmetric energy–momentum tensor to relate the spin angular momentum of the electron to a circulating flow of energy in the wave field. Here we are concerned with the following question. When plane waves of different momenta possessing the same rest-frame spin state are coherently superposed, is it possible to determine their common spin state from the coherence properties of two components of the Dirac wave function at one and the same spacetime point without knowing the amplitudes and phases of the individual plane waves?

A corresponding question arises for the polarization of a photon wave packet.

\subsection{The intrinsic polarization of the photon}\label{sec:1.2}

In the relativistic quantum theory of free particles, the intrinsic angular momentum of the photon is usually characterized by its helicity. For a photon of a given momentum, an arbitrary pure polarization state can be expressed as a coherent superposition of the two helicity eigenstates \cite{ArvindMukunda1996,Birula2017}. In quantum optics, the polarization of the photon and its spatial mode or path are frequently treated as different degrees of freedom \cite{Barreiro2005,Banaszek2013}. The question is how far such a treatment can be extended to the spatial degrees of freedom of a free photon as a whole, which are described by its canonical position and momentum.

The photon has no rest frame. Furthermore, as a consequence of the transversality condition, the two-dimensional complex vector space to which the electric field amplitude of a plane wave belongs depends on its direction of propagation.

To see the physical significance of this dependence, let us consider two linearly polarized plane waves propagating along the positive \(x\) and \(y\) axes with their electric fields oscillating in the directions of \(\mathbf e_y\) and \(-\mathbf e_x\), respectively. The directions of oscillation of the two electric fields are perpendicular to each other. However, if the \(z\) axis is taken as a common reference, the electric field of either plane wave oscillates perpendicularly to the plane determined by its direction of propagation and the \(z\) axis. Moreover, the magnetic fields of both plane waves oscillate in the direction of \(\mathbf e_z\). With respect to this common reference, the two waves thus represent the same linear polarization. How can this comparison be extended to arbitrary polarization states at different momenta?

The invariance of the helicity of the photon under proper orthochronous Lorentz transformations enables us to identify the helicity quantum number at different momenta. To compare arbitrary polarization states at different momenta, one has also to compare the relative phases of the two helicity amplitudes. Even for a photon of definite helicity, the phase of each helicity basis vector has to be taken into account in the coherent superposition of plane waves of different momenta.

The quantum Stokes operators can be constructed in terms of the creation and annihilation operators of two orthogonal polarization modes \cite{Goldberg2021}. In discussing the polarization of multimode radiation, Karassiov \cite{Karassiov2009} distinguished between independent polarization transformations of the individual modes and a common \(SU(2)\) transformation of all the modes. Białynicki-Birula \cite{Birula2019} constructed quantum Stokes operators by integration over the whole momentum space. As was pointed out by Arvind and Mukunda \cite{ArvindMukunda1996}, there is no natural way of identifying the polarization \(SU(2)\) groups at different momenta with one another.

In view of the transversality condition, Peres and Terno \cite{PeresTerno2003,PeresTernoQI2003} questioned the usual procedure of tracing over the momentum of the photon. They introduced an effective three-dimensional density matrix for a particular class of polarization measurements and concluded that, within this description, there are no pure photon qubits for normalizable photon wave packets. We distinguish this effective polarization from the intrinsic polarization defined below relative to the photon's canonical spatial degrees of freedom. Its specification requires a common reference for the transverse bases at different momenta.

In his treatment of the vector wave equation, Stratton cited Hansen's earlier studies of radiation \cite{Hansen1935,Hansen1936,Hansen1937} and used an arbitrary constant unit vector to construct two solenoidal vector wave functions \cite[Sec.~7.1, p.~393]{Stratton1941}. We call this fixed real unit vector \(\mathbf I\) the \emph{Stratton vector}. For a plane wave propagating in any direction other than \(\pm\mathbf I\), the two vector wave functions give the directions of the transverse polarization basis. A basis of this form was used in Ref. \cite{Li2008} to represent vector light beams whose plane-wave components have one and the same Jones spinor.

In their investigations of the position of the photon, Hawton and Baylis \cite{HawtonBaylis2001,HawtonBaylis2005} discussed the geometrical gauge freedom in the choice of the transverse polarization basis. Białynicki-Birula and Białynicka-Birula \cite{Birula2012} made use of an arbitrary constant real unit vector to construct the circular polarization basis and related the corresponding connection in momentum space to the first moment of the electromagnetic energy density. The relation between the choice of the transverse polarization basis and the position operator of the photon with commuting components was also investigated by Babaei and Mostafazadeh \cite{BabaeiMostafazadeh2017} and by Dobrski et al. \cite{Dobrski2021,Dobrski2023}.

It was shown \cite{Li2016angular} that in a given Berry gauge the polarization operators of the photon commute with its canonical spatial variables and that the three components of the momentum and any one of the three Pauli operators possess a complete orthonormal set of simultaneous generalized eigenstates. Li and Zhang \cite{LiZhang2018} further showed that the Stokes parameters of a Jones spinor that is independent of the momentum with respect to the prescribed transverse bases characterize the intrinsic degree of freedom of the photon.

By the \emph{intrinsic polarization} of the photon we mean the polarization degree of freedom that is independent of its canonical spatial degrees of freedom. It is represented by three Pauli operators, all of which commute with the canonical position and momentum of the photon. The relation of these operators to the position operator of Dobrski et al. \cite{Dobrski2023} and to the quantum Stokes operators of Białynicki-Birula \cite{Birula2019} will be discussed in Section~\ref{sec:3.2.2}.

For a given Stratton vector, which two fixed local field components, if any, have a normalized coherence matrix that determines the common pure intrinsic polarization at a single spacetime point without knowledge of the canonical spatial wave function?

\subsection{A common relativistic principle}\label{sec:1.3}

It is postulated in the present paper that the intrinsic degree of freedom of a free electron or photon is independent of its canonical spatial degrees of freedom. In particular, any pure intrinsic state can be combined with an arbitrary admissible canonical spatial wave function. A translation in momentum space generated by the canonical position leaves the intrinsic state unchanged.

A pure intrinsic state means a pure rest-frame spin state for the electron or a pure intrinsic polarization state for the photon with respect to a given Stratton vector. Section~\ref{sec:2.3.1} describes such states in momentum space by the product of a scalar canonical spatial wave function and a momentum-independent spinor. Section~\ref{sec:5} gives definitions in terms of local field coherence and proves their equivalence to this momentum-space characterization. Intrinsic purity refers to the reduced state of spin or polarization. A pure one-particle state can have a mixed intrinsic state when its canonical spatial and intrinsic degrees of freedom are correlated.

The canonical position of either particle differs from its position with respect to the laboratory reference frame, hereafter referred to as its laboratory position, by a Berry connection. For the electron, the Berry connection in question follows from the positive-energy constraint on the Dirac spinor when the standard rotationless Lorentz boosts are employed \cite{Bliokh2017}. For the photon, the transversality condition as a relativistic quantum constraint allows one to specify a transverse polarization basis with the help of an arbitrary Stratton vector. The corresponding Berry connection and hence the canonical position of the photon depend on the choice of the Stratton vector \cite{Birula2012,Li2016angular}. It is with respect to the canonical position so specified and the momentum of either particle that the independence of its intrinsic degree of freedom is understood.

Starting from the Dirac and Maxwell equations, Palmer et al. \cite{PalmerTakahashiWestman2012} investigated in the WKB approximation the transport of the spin state of a localized massive fermion and the polarization state of a localized photon in curved spacetime. Here we are concerned with the coherent superposition of plane waves of different momenta in free space. The positive-energy Dirac spinors \cite{Bliokh2011}, quantized Bessel modes \cite{JaureguiHacyan2005}, and helicity expansions of light beams \cite{Birula2017} suggest which local components are relevant. For monochromatic fields with a common Jones spinor, the expansion of You et al. \cite{YouShenLi2026} yields a common complex factor for the electric and magnetic field components along the Stratton vector, as shown in Section~\ref{sec:4}.

Theorem~\ref{thm:2} proves the existence and uniqueness of a fixed two-dimensional local reference subspace for each of the specified electron and photon bases. For an arbitrary pure intrinsic state and any admissible canonical spatial wave function, the normalized coherence matrix of a nonzero reference projection identifies that state from the field values at a single spacetime point. No field derivatives are required.

The reference subspace is spanned by the two positive-energy Dirac spinors at rest for the electron and consists of the field amplitudes invariant under boosts along the Stratton vector for the photon. In the standard Dirac representation the reference components are the upper two spinor components. For the photon they are the electric and magnetic field components along the Stratton vector. In either case the canonical spatial wave function enters both components through a common complex factor. Conversely, projecting an orthonormal reference pair onto the physical subspace at each momentum and normalizing the nonzero projections reproduces the original basis with a consistent choice of phases and reference vectors.

For a particle in a pure state, the spatially integrated coherence matrix of the two reference components and the reduced intrinsic density matrix have the same null space despite their different momentum weights. The intrinsic state is therefore pure if and only if the integrated coherence matrix has rank one. We assume finite mean energy for one-photon wave packets when discussing local fields. For general square-integrable wave functions, local statements hold almost everywhere on a given equal-time hypersurface.

Spatial rotations preserve the purity of the electron's rest-frame spin. For the photon, rotating the Stratton vector with the wave packet leaves the intrinsic polarization unchanged. With the vector held fixed, a direction-dependent change in the relative phase of the helicity amplitudes can reduce the intrinsic purity.

Sections~\ref{sec:2} and~\ref{sec:3} present the postulates, operator algebras and plane-wave expansions. Sections~\ref{sec:4} and~\ref{sec:5} establish the common principle and the purity criterion. We examine rotations and angular momentum in Section~\ref{sec:6} and test the results against magnetic response, electric dipole emission and wave-packet rotations in Section~\ref{sec:7}. Section~\ref{sec:8} gives the discussion and conclusions.


\section{Basic physical postulates and theoretical preliminaries}\label{sec:2}

We state the physical postulates and specify the canonical spatial degrees of freedom relative to which the intrinsic state is independent. We then formulate the problem of local determination of this state.

\subsection{Relativistic constraints on the free electron and photon}\label{sec:2.1}

In a fixed inertial laboratory frame we describe a free positive-energy electron by a four-component spinor and a free photon by a six-component spinor. We write \(p=|\mathbf p|\) for the momentum magnitude and use a tilde for the spatial Fourier transform.

\topic{The positive-energy constraint on the electron}
In the standard Dirac representation, the free Dirac Hamiltonian is given by
\begin{equation}
H_D(\mathbf p)
=c\boldsymbol\alpha\cdot\mathbf p+\beta mc^2,
\label{eq:1}
\end{equation}
where \(\boldsymbol\alpha\) and \(\beta\) are the Dirac matrices and \(m\) is the rest mass of the electron.

Denoting by \(E_e=(m^2c^4+c^2p^2)^{1/2}\) the energy of the electron and writing its four-component spinor in the momentum representation as
\[
\widetilde\Psi_e(\mathbf p)
=\begin{pmatrix}
\widetilde\varphi(\mathbf p)\\
\widetilde\zeta(\mathbf p)
\end{pmatrix},
\]
one obtains from the positive-energy constraint \(H_D\widetilde\Psi_e=E_e\widetilde\Psi_e\)
\begin{equation}
\widetilde\zeta(\mathbf p)
=\frac{c\boldsymbol\sigma\cdot\mathbf p}
{E_e+mc^2}\widetilde\varphi(\mathbf p),
\label{eq:2}
\end{equation}
where \(\boldsymbol\sigma\) are the Pauli matrices. For an electron at rest, the two lower components vanish and the two upper components are arbitrary.

The projection operator onto the positive-energy subspace is given by
\begin{equation}
\Pi_e(\mathbf p)
=\frac12\left(1_4+\frac{H_D(\mathbf p)}{E_e}\right),
\label{eq:3}
\end{equation}
where \(1_d\) denotes the \(d\times d\) unit matrix.

\topic{The transversality condition as a relativistic quantum constraint on the photon}
For the free photon we make use of the positive-frequency transverse solutions of the source-free Maxwell equations in vacuum and express them in terms of six-component spinors. For the six-component spinor equation of the photon and its Lorentz covariance, see You and Li \cite{YouLi2021}.

Denote by \(E_\gamma=cp\) the energy of the photon and by \(\mathbf n=\mathbf p/p\) its direction of propagation, where \(p>0\). The positive-frequency Maxwell equations impose the following constraints on the electric and magnetic field amplitudes \(\boldsymbol{\mathcal E}\) and \(\boldsymbol{\mathcal B}\), expressed in units such that they have the same physical dimensions,
\begin{equation}
\begin{aligned}
\mathbf n\cdot\widetilde{\boldsymbol{\mathcal E}}&=0,\\
\mathbf n\cdot\widetilde{\boldsymbol{\mathcal B}}&=0,\\
\widetilde{\boldsymbol{\mathcal B}}
&=\mathbf n\times\widetilde{\boldsymbol{\mathcal E}}.
\end{aligned}
\label{eq:4}
\end{equation}
Introducing the two matrices \(P_\perp\) and \(C_{\mathbf n}\) defined by
\[
P_\perp=1_3-\mathbf n\mathbf n^{\mathrm T},
\qquad
C_{\mathbf n}\mathbf a=\mathbf n\times\mathbf a,
\]
where \(\mathbf a\) is an arbitrary three-component vector, one obtains the projection operator onto the physical subspace of the photon,
\begin{equation}
\Pi_\gamma(\mathbf p)
=\frac12
\begin{pmatrix}
P_\perp&-C_{\mathbf n}\\
C_{\mathbf n}&P_\perp
\end{pmatrix}.
\label{eq:5}
\end{equation}
Mohr \cite{Mohr2010} gave the orthonormality and completeness relations for the transverse plane-wave solutions of the six-component Maxwell equation. Equation \eqref{eq:5} follows from the positive-frequency part of his Eq. (228) upon transformation from the spherical to the Cartesian basis and adoption of the phase convention for the magnetic field components in Eq. \eqref{eq:4}.

It is readily verified that the projection operators for the electron and photon both satisfy
\begin{equation}
\Pi^\dagger=\Pi,\qquad
\Pi^2=\Pi,\qquad
\operatorname{rank}\Pi=2,
\label{eq:6}
\end{equation}
where \(\Pi\) stands for either \(\Pi_e\) or \(\Pi_\gamma\). This means that for any given admissible momentum the physical subspace of either particle is two-dimensional over the complex numbers.

There is, however, an important difference between the two projection operators in their dependence on the momentum. The positive-energy projection operator of the electron depends on both the magnitude and the direction of the momentum and has a well-defined limit as the momentum tends to zero. The projection operator of the photon satisfies
\begin{equation}
\Pi_\gamma(\lambda\mathbf p)
=\Pi_\gamma(\mathbf p),\qquad \lambda>0.
\label{eq:7}
\end{equation}
That is to say, it depends only on the direction of the momentum and has no direction-independent limit as the momentum tends to zero.

Thus, for photons propagating in one and the same direction, a change in frequency leaves the physical polarization subspace unchanged. The problem of relating different physical polarization subspaces arises only when the direction of propagation changes.

\subsection{Superposition of states, probability interpretation, and projective measurement}\label{sec:2.2}

We adopt the flat measure \(d^3p\) in momentum space. For the photon, let \(\mathbf a_\gamma(\mathbf p)\) denote the transverse vector probability amplitude in this measure. The six-component momentum wave function is defined by
\[
\widetilde\Psi_\gamma(\mathbf p)
=\frac{1}{\sqrt{2}}
\begin{pmatrix}
\mathbf a_\gamma(\mathbf p)\\
\mathbf n\times\mathbf a_\gamma(\mathbf p)
\end{pmatrix},
\qquad \mathbf n\cdot\mathbf a_\gamma(\mathbf p)=0,\quad p>0.
\]
The plane-wave expansion of the electromagnetic field amplitude given below in Eq. \eqref{eq:13} uses \(i\sqrt{cp}\,\widetilde\Psi_\gamma(\mathbf p)\) as its momentum coefficient. The normalized one-particle wave functions \(\widetilde\Psi_e\) and \(\widetilde\Psi_\gamma\) both satisfy
\begin{equation}
\Pi(\mathbf p)\widetilde\Psi(\mathbf p)
=\widetilde\Psi(\mathbf p),
\qquad
\int\widetilde\Psi^\dagger(\mathbf p)
\widetilde\Psi(\mathbf p)\,d^3p=1.
\label{eq:8}
\end{equation}
In discussing square-integrable local electromagnetic field amplitudes and their coherence properties over the whole wave packet, we require the mean energy of the photon to be finite, as will be seen from Eq. \eqref{eq:15}.

Calculations involving local field values and differentiation with respect to the momentum are first performed for test wave packets having smooth momentum-space wave functions of compact support. For the photon, the support is taken to exclude the origin of momentum space and, when a particular polarization basis is employed, the singular directions of that basis as well. For general admissible wave packets, equal-time relations between local field amplitudes are understood to hold almost everywhere. Relations involving unbounded operators are understood to hold on their respective common domains.

Under free evolution the wave function of either particle is given by
\begin{equation}
\Psi(\mathbf x,t)=
\int\frac{d^3p}{(2\pi\hbar)^{3/2}}\,
\widetilde\Psi(\mathbf p)
\exp\left[\frac{i}{\hbar}
(\mathbf p\cdot\mathbf x-Et)\right],
\label{eq:9}
\end{equation}
where \(E\) stands for \(E_e\) or \(E_\gamma\) as the case may be.

Superposition preserves the linear constraints. For an orthogonal projection \(\mathcal P\) on the physical Hilbert space, the Born rule gives
\begin{equation}
\operatorname{Prob}_\Psi(\mathcal P)
=\langle\Psi|\mathcal P|\Psi\rangle.
\label{eq:10}
\end{equation}
For the electron, the local probability density is
\begin{equation}
j^0(\mathbf x,t)=
\Psi_e^\dagger(\mathbf x,t)\Psi_e(\mathbf x,t).
\label{eq:11}
\end{equation}
For the photon, denote by \(|\gamma\rangle\) a normalized one-photon state and by \(|0\rangle\) the vacuum state. The electric and magnetic field amplitudes introduced in Eq. \eqref{eq:4} are defined as
\begin{equation}
\begin{aligned}
\boldsymbol{\mathcal E}(\mathbf x,t)
&=\sqrt{\epsilon_0}\,
\langle0|\widehat{\mathbf E}^{(+)}(\mathbf x,t)
|\gamma\rangle,\\
\boldsymbol{\mathcal B}(\mathbf x,t)
&=c\sqrt{\epsilon_0}\,
\langle0|\widehat{\mathbf B}^{(+)}(\mathbf x,t)
|\gamma\rangle,
\end{aligned}
\label{eq:12}
\end{equation}
where the superscript \((+)\) denotes the positive-frequency part of the corresponding field operator.

With the usual plane-wave expansion of the electromagnetic field operators and the phase convention adopted here, one has
\begin{equation}
\begin{aligned}
Z_\gamma(\mathbf x,t)
&\equiv
\begin{pmatrix}
\boldsymbol{\mathcal E}(\mathbf x,t)\\
\boldsymbol{\mathcal B}(\mathbf x,t)
\end{pmatrix}\\
&=
\int\frac{d^3p}{(2\pi\hbar)^{3/2}}\,
i\sqrt{cp}\,\widetilde\Psi_\gamma(\mathbf p)
\exp\bigl[i(\mathbf p\cdot\mathbf x-cpt)/\hbar\bigr].
\end{aligned}
\label{eq:13}
\end{equation}
The local energy density of the photon is accordingly given by
\begin{equation}
T^{00}_\gamma(\mathbf x,t)
=|\boldsymbol{\mathcal E}(\mathbf x,t)|^2
+|\boldsymbol{\mathcal B}(\mathbf x,t)|^2,
\label{eq:14}
\end{equation}
which is the expectation value of the normally ordered energy density operator in the one-photon state. Consequently,
\begin{equation}
\begin{aligned}
\int T^{00}_\gamma(\mathbf x,t)\,d^3x
&=\int cp\,\widetilde\Psi_\gamma^\dagger(\mathbf p)
\widetilde\Psi_\gamma(\mathbf p)\,d^3p\\
&=\langle H_\gamma\rangle.
\end{aligned}
\label{eq:15}
\end{equation}
For the relation between the one-photon wave function and the positive-frequency electromagnetic field amplitudes, see Ref. \cite{Birula2017}.

The weight \(\sqrt{cp}\) in Eq. \eqref{eq:13} changes the relative amplitudes of plane waves of different energies and can thus affect the local coherence of \(Z_\gamma\). In a local product of one field amplitude with the complex conjugate of another, each interference term is weighted by the geometric mean of the two energies relative to the corresponding term for the wave function \(\Psi_\gamma\) in Eq. \eqref{eq:9}. The common factor \(i\) reflects the phase convention and cancels in these products. For local bilinear quantities we write
\begin{equation}
Z_e=\Psi_e,\qquad
Z_\gamma=
\begin{pmatrix}
\boldsymbol{\mathcal E}\\
\boldsymbol{\mathcal B}
\end{pmatrix}.
\label{eq:16}
\end{equation}
\subsection{Independence of the intrinsic degree of freedom from the canonical spatial degrees of freedom}\label{sec:2.3}

We first state what independence means for a given canonical position. Section~\ref{sec:2.4} specifies the physical references for the two particles.

\subsubsection{Independent specification of the states of the two kinds of degrees of freedom}\label{sec:2.3.1}

The canonical position and momentum of a particle satisfy the commutation relations
\begin{equation}
[q_i,P_j]=i\hbar\delta_{ij},\qquad
[q_i,q_j]=[P_i,P_j]=0.
\label{eq:17}
\end{equation}
In the momentum representation we have
\begin{equation}
\mathbf P=\mathbf p,\qquad
\mathbf q=i\hbar\nabla_{\mathbf p},
\label{eq:18}
\end{equation}
where \(\nabla_{\mathbf p}\) stands for the gradient operator with respect to the momentum.

A pure state of the canonical spatial degrees of freedom is described by a normalized scalar wave function \(f(\mathbf p)\). The corresponding wave function in the canonical position representation is given by
\begin{equation}
\psi(\mathbf q)=
\int\frac{d^3p}{(2\pi\hbar)^{3/2}}\,
f(\mathbf p)\exp(i\mathbf p\cdot\mathbf q/\hbar).
\label{eq:19}
\end{equation}
Let \(\chi\) be an arbitrary momentum-independent two-component spinor,
\[
\chi=
\begin{pmatrix}
\chi_1\\
\chi_2
\end{pmatrix},
\qquad
\chi^\dagger\chi=1.
\]
By the independence of the two kinds of degrees of freedom it is meant, in the first place, that any such spinor can be combined with an arbitrary normalized scalar wave function \(f(\mathbf p)\) to give a state of the particle described by
\begin{equation}
F(\mathbf p)=f(\mathbf p)\chi.
\label{eq:21}
\end{equation}
Equation~\eqref{eq:21} describes the product state obtained from any independently specified pair \(f\) and \(\chi\). Coherent superpositions of such product states can give nonseparable pure one-particle states, as discussed in Section~\ref{sec:2.3.2}.
The function \(f\) describes coherence between momenta and \(\chi\) coherence between the two intrinsic basis states. The interpretation of \(\chi\) as a common rest-frame spin or intrinsic polarization state relies on the physical references of Section~\ref{sec:2.4}.

\subsubsection{Independent manipulation of the two kinds of degrees of freedom}\label{sec:2.3.2}

Independent manipulation means that a unitary transformation acting only on the intrinsic degree of freedom leaves the reduced canonical spatial state unchanged, and a unitary transformation acting only on the canonical spatial degrees of freedom leaves the reduced intrinsic state unchanged.

To leave the canonical spatial state unchanged is to leave the probability distributions of all the canonical spatial observables unchanged. The invariance of the momentum probability density alone is insufficient for this purpose. For instance, the transformation
\begin{equation}
f(\mathbf p)\longrightarrow
f'(\mathbf p)
=\exp(-i\mathbf p\cdot\mathbf a/\hbar)f(\mathbf p),
\label{eq:23}
\end{equation}
where \(\mathbf a\) is a constant vector, leaves \(|f(\mathbf p)|^2\) unchanged but changes the wave function in Eq. \eqref{eq:19} into \(\psi(\mathbf q-\mathbf a)\).

For an arbitrary normalized two-component wave function \(F(\mathbf p)\) of the particle, the reduced density operator of the canonical spatial degrees of freedom has the following kernel in the momentum representation,
\begin{equation}
\rho_{\mathrm{can}}(\mathbf p,\mathbf p')
=F^\dagger(\mathbf p')F(\mathbf p).
\label{eq:24}
\end{equation}
In the case of Eq. \eqref{eq:21}, this kernel reduces to \(f(\mathbf p)f^*(\mathbf p')\) and is independent of \(\chi\). Likewise, the reduced density matrix of the intrinsic degree of freedom is \(\chi\chi^\dagger\) and is independent of \(f\).

More generally, let us subject the intrinsic degree of freedom to a unitary transformation represented by a momentum-independent matrix \(U_{\mathrm{int}}\), so that
\[
F'(\mathbf p)=U_{\mathrm{int}}F(\mathbf p).
\]
It follows from Eq. \eqref{eq:24} that
\begin{equation}
\begin{aligned}
\rho'_{\mathrm{can}}(\mathbf p,\mathbf p')
&=F^\dagger(\mathbf p')
U_{\mathrm{int}}^\dagger U_{\mathrm{int}}
F(\mathbf p)\\
&=F^\dagger(\mathbf p')F(\mathbf p)\\
&=\rho_{\mathrm{can}}(\mathbf p,\mathbf p').
\end{aligned}
\label{eq:24a}
\end{equation}
That is to say, the canonical spatial state remains unchanged irrespective of whether or not \(F(\mathbf p)\) is of the form \eqref{eq:21}. Likewise, a unitary transformation acting on the canonical spatial degrees of freedom alone leaves the reduced density matrix of the intrinsic degree of freedom unchanged.

Conversely, it will be shown in Section~\ref{sec:3} that a unitary transformation which leaves all the canonical spatial observables invariant is represented in the two-component momentum representation by a momentum-independent unitary matrix.

The unitary transformations \(\mathcal U_{\mathrm{can}}\otimes1_2\) and \(1\otimes U_{\mathrm{int}}\), acting on the canonical spatial and intrinsic degrees of freedom, respectively, commute with each other. In particular, a translation in momentum space generated by the canonical position effects the transformation
\begin{equation}
f(\mathbf p)\chi
\longrightarrow
f(\mathbf p-\Delta\mathbf p)\chi.
\label{eq:28}
\end{equation}
In the four- and six-component representations, such a translation has to preserve the intrinsic spinor and at the same time satisfy the physical constraint at the new momentum. How this is accomplished will be shown in Section~\ref{sec:3}.

An observable \(A_{\mathrm{int}}\) of the intrinsic degree of freedom satisfies
\begin{equation}
[q_i,A_{\mathrm{int}}]=0,\qquad
[P_i,A_{\mathrm{int}}]=0.
\label{eq:29}
\end{equation}
Here and in what follows, a bounded operator is said to commute with a self-adjoint operator if it commutes with all its spectral projections.

Coherent superpositions of states of the form \eqref{eq:21} give
\begin{equation}
F(\mathbf p)=
\sum_a c_a f_a(\mathbf p)\chi_a.
\label{eq:30}
\end{equation}
Independent preparation and manipulation of the two degrees of freedom do not imply separability of Eq. \eqref{eq:30}. A pure state of the particle can have a mixed intrinsic state.

\subsection{Physical references for specifying the canonical position}\label{sec:2.4}

We now relate the canonical position in Eq. \eqref{eq:17} to the laboratory position of each particle.

\subsubsection{The laboratory position and the Berry connection}\label{sec:2.4.1}

In a given inertial reference frame, let \(H\) and \(\mathbf N\) be the energy operator and the operator for the first moment of the energy density of the particle, respectively. At \(t=0\) they are given by
\begin{equation}
\begin{aligned}
H&=\int\widehat T^{00}(\mathbf x,0)\,d^3x,\\
\mathbf N&=\int\mathbf x\,\widehat T^{00}(\mathbf x,0)\,d^3x,
\end{aligned}
\label{eq:31}
\end{equation}
where \(\widehat T^{00}\) is the normally ordered energy density operator of the symmetric energy–momentum tensor. The matrix elements of the operators in Eq. \eqref{eq:31} are taken in the corresponding physical one-particle subspace. In particular, \(T^{00}_\gamma\) in Eq. \eqref{eq:14} is the expectation value of this energy density operator in the state of the photon under consideration.

We take the normalized first moment of the energy density as the position operator of the particle with respect to the laboratory reference frame,
\begin{equation}
\mathbf X=H^{-1/2}\mathbf N H^{-1/2},
\label{eq:32}
\end{equation}
which will be referred to as the laboratory position operator.

The relativistic properties of this position operator were discussed in Ref. \cite{Birula2012}. Whenever the indicated expectation values exist, the center of the mean energy density in a normalized one-particle state \(\Psi\) is
\[
\begin{aligned}
\mathbf x_E[\Psi]
&=\frac{\langle\Psi|\mathbf N|\Psi\rangle}{\langle H\rangle_\Psi}
=\langle\Psi_E|\mathbf X|\Psi_E\rangle,\\
|\Psi_E\rangle
&=\frac{H^{1/2}|\Psi\rangle}{\sqrt{\langle H\rangle_\Psi}},
\qquad
\langle H\rangle_\Psi=\langle\Psi|H|\Psi\rangle .
\end{aligned}
\]
The equality follows from Eq.~\eqref{eq:32}. The operator \(H^{1/2}\) weights each momentum amplitude by \(\sqrt{E(\mathbf p)}\) before the state is normalized. The expectation of \(\mathbf X\) in this energy-weighted state generally differs from the expectation \(\langle\Psi|\mathbf X|\Psi\rangle\) in the original state.

According to Eq. \eqref{eq:6}, one can choose a pair of orthonormal basis vectors in the two-dimensional physical subspace at each momentum. Arranging them as the two columns of a matrix \(W(\mathbf p)\), one has
\begin{equation}
W^\dagger W=1_2,\qquad
WW^\dagger=\Pi.
\label{eq:33}
\end{equation}
The matrix \(W(\mathbf p)\) thus specifies an orthonormal frame in the physical subspace. With the help of this matrix, an arbitrary physical wave function can be expressed in terms of a two-component wave function \(F(\mathbf p)\) as follows,
\begin{equation}
\widetilde\Psi(\mathbf p)
=W(\mathbf p)F(\mathbf p),
\qquad
F(\mathbf p)=W^\dagger(\mathbf p)
\widetilde\Psi(\mathbf p).
\label{eq:34}
\end{equation}
By virtue of the first of Eqs. \eqref{eq:33}, the transformation from \(F\) to \(\widetilde\Psi\) preserves the inner product.

Equation~\eqref{eq:32} provides a state-independent operator for comparison with the canonical position on the same one-particle Hilbert space. As shown in Appendix~\ref{sec:A.3}, the Fourier transform of the normalized energy density operator equals the identity at zero momentum transfer. The canonical momentum translation also reduces to the identity there. Comparing their first derivatives at zero momentum transfer in Appendix~\ref{sec:A.4}, we obtain in the two-component momentum representation
\begin{equation}
\boxed{\mathbf X=\mathbf q+\mathbf R_W,}
\qquad
\boxed{\mathbf R_W
=i\hbar W^\dagger\nabla_{\mathbf p}W.}
\label{eq:35}
\end{equation}
The second term on the right-hand side of the first of Eqs. \eqref{eq:35} is the Berry connection in momentum space and has the dimension of length.

The same differential expression \eqref{eq:18} can specify different physical canonical positions when the bases in Eq. \eqref{eq:34} differ by a momentum-dependent transformation.

\subsubsection{The canonical position of the electron}\label{sec:2.4.2}

The standard rotationless boost applied to a pair of orthonormal rest spinors gives the basis \(W_e\). With the positive-energy constraint \eqref{eq:2} and normalization \eqref{eq:8}, we obtain
\begin{equation}
W_e(\mathbf p)
=\sqrt{\frac{E_e+mc^2}{2E_e}}
\begin{pmatrix}
1_2\\[2mm]
\displaystyle
\frac{c\boldsymbol\sigma\cdot\mathbf p}
{E_e+mc^2}
\end{pmatrix}.
\label{eq:36}
\end{equation}
Denoting by
\[
\mathbf s=\frac{\hbar}{2}\boldsymbol\sigma
\]
the rest-frame spin operator of the electron and substituting Eq. \eqref{eq:36} into Eq. \eqref{eq:35}, one obtains
\begin{equation}
\mathbf R_e
=\frac{c^2\mathbf p\times\mathbf s}
{E_e(E_e+mc^2)}.
\label{eq:37}
\end{equation}
The canonical position of the electron is thus related to its laboratory position by
\begin{equation}
\boxed{
\mathbf q_e=\mathbf X_e-
\frac{c^2\mathbf p\times\mathbf s}
{E_e(E_e+mc^2)}.
}
\label{eq:38}
\end{equation}
In the two-component momentum representation defined by \(W_e\), the canonical position acts by componentwise differentiation as in Eq.~\eqref{eq:18}, and the rest-frame spin matrices are momentum independent. This representation thus realizes the commutation condition in Eq.~\eqref{eq:29} for the electron.

For a derivation of this position relation by projection onto the positive-energy subspace, see Eq. (13) of Ref. \cite{Bliokh2017}.

Zero momentum provides the common reference. With the same rotationless boosts, changing the rest-frame spin quantization axis gives a momentum-independent unitary transformation and leaves the canonical position unchanged.

\subsubsection{The canonical position of the photon}\label{sec:2.4.3}

For the photon, choose a Stratton vector \(\mathbf I\) as in Section~\ref{sec:1.2} and put
\[
\mu=\mathbf I\cdot\mathbf n,\qquad
D=|\mathbf I\times\mathbf n|
=\sqrt{1-\mu^2}.
\]
With the help of this vector, one can define, for \(D\ne0\), two mutually perpendicular transverse unit vectors
\begin{equation}
\mathbf v
=\frac{\mathbf I\times\mathbf n}{D},
\qquad
\mathbf u=\mathbf v\times\mathbf n,
\label{eq:39}
\end{equation}
such that \(\mathbf u\), \(\mathbf v\), and \(\mathbf n\) form a right-handed orthonormal triad.

For a scalar plane wave, the solenoidal solutions \(\mathbf M\) and \(\mathbf N\) defined in Eqs. (5) and (6) of Stratton's treatment \cite[p.~393]{Stratton1941} are proportional to \(\mathbf n\times\mathbf I\) and \(\mathbf n\times(\mathbf n\times\mathbf I)\), respectively. These are the directions of the two basis vectors in Eq. \eqref{eq:39}, up to sign. Green and Wolf \cite{GreenWolf1953} gave an equivalent transverse construction in their Eq. (2.4). For related expansions of vector electromagnetic fields and their ranges of applicability, see Refs. \cite{Li2008,PattanayakAgrawal1980,DavisPatsakos1982}.

According to Eq. \eqref{eq:4}, the two orthogonal states of linear polarization whose electric field amplitudes are in the directions of \(\mathbf u\) and \(\mathbf v\) have their magnetic field amplitudes in the directions of \(\mathbf v\) and \(-\mathbf u\), respectively. The matrix \(W_{\gamma\mathbf I}\) in the six-component spinor representation is therefore given by
\begin{equation}
W_{\gamma\mathbf I}(\mathbf p)
=\frac1{\sqrt2}
\begin{pmatrix}
\mathbf u&\mathbf v\\
\mathbf v&-\mathbf u
\end{pmatrix}.
\label{eq:40}
\end{equation}
In this linear polarization basis, the Pauli matrices representing the three components of the intrinsic polarization of the photon are arranged in the following order,
\begin{equation}
\tau_1=\sigma_z,\qquad
\tau_2=\sigma_x,\qquad
\tau_3=\sigma_y,
\label{eq:41}
\end{equation}
where \(\tau_3=\hat\lambda\) is the dimensionless helicity operator.

Substituting Eq. \eqref{eq:40} into Eq. \eqref{eq:35}, one obtains
\begin{equation}
\mathbf R_{\gamma\mathbf I}
=\hbar\hat\lambda
\frac{\mu(\mathbf I\times\mathbf n)}
{p(1-\mu^2)}.
\label{eq:42}
\end{equation}
This result agrees with the connection obtained by Białynicki-Birula and Białynicka-Birula in their investigation of the uncertainty relations for photons, as can be seen from Eqs. (26)–(33) of Ref. \cite{Birula2012}.

For a given Stratton vector, the canonical position of the photon is thus related to its laboratory position by
\begin{equation}
\boxed{
\mathbf q_{\gamma\mathbf I}
=\mathbf X_\gamma-
\hbar\hat\lambda
\frac{\mu(\mathbf I\times\mathbf n)}
{p(1-\mu^2)}.
}
\label{eq:43}
\end{equation}
Equation \eqref{eq:43} is understood to hold on the common domain of the operators involved.

The rays \(\mathbf n=\pm\mathbf I\) have zero measure, yet multiplication by the singular connection can destroy square integrability near the axis. The self-adjoint canonical position components are obtained by conjugating \(i\hbar\partial_{p_j}\) with the unitary map \(F\mapsto W_{\gamma\mathbf I}F\) of Eq. \eqref{eq:34}. Their domains are given in Section~\ref{sec:3.1}, following Eq. \eqref{eq:49}.

In the two-component momentum representation defined by the same fixed Stratton vector \(\mathbf I\), the canonical position acts by componentwise differentiation as in Eq.~\eqref{eq:18}, and the three Pauli matrices in Eq.~\eqref{eq:41} are momentum independent. All three therefore commute with the canonical position and momentum specified in this representation, realizing the commutation condition in Eq.~\eqref{eq:29} for the photon.

Changing the Stratton vector generally rotates the transverse basis through a direction-dependent angle. Adopting it as the new reference changes the Berry connection and the physical canonical position. Babaei and Mostafazadeh \cite{BabaeiMostafazadeh2017} likewise obtained a family of positions from the momentum-dependent helicity phases induced by changing the reference axis. We also seek the full polarization algebra compatible with each position.

\subsubsection{Physical meaning of the independence of the two kinds of degrees of freedom}\label{sec:2.4.4}

In Eq. \eqref{eq:21}, the same spinor \(\chi\) at different momenta now has a definite meaning. Standard rotationless boosts refer the electron spin to a single rest-frame basis. A fixed Stratton vector provides the common reference for the photon polarization. The respective intrinsic states are independent of the canonical pairs \((\mathbf q_e,\mathbf P)\) and \((\mathbf q_{\gamma\mathbf I},\mathbf P)\) specified in Eqs. \eqref{eq:38} and \eqref{eq:43}.

On the other hand, it follows from Eqs. \eqref{eq:29} and \eqref{eq:35} that
\begin{equation}
[X_i,A_{\mathrm{int}}]
=[R_{W,i},A_{\mathrm{int}}].
\label{eq:44}
\end{equation}
Since the Berry connection involves intrinsic operators, the right-hand side of Eq. \eqref{eq:44} does not in general vanish. A change in the intrinsic state of either particle may therefore affect the probability distributions of its laboratory position components even when its canonical spatial state is left unchanged. For the photon, the laboratory position components commute with helicity because the Berry connection in Eq.~\eqref{eq:42} is proportional to \(\hat\lambda\). A unitary generated by helicity therefore leaves their probability distributions unchanged.

\subsection{Determination of the intrinsic state from the coherence properties of local field components}\label{sec:2.5}

Let us now consider a particle whose intrinsic state is pure. Substituting Eqs. \eqref{eq:21} and \eqref{eq:34} into the corresponding plane-wave expansions, one obtains the local field amplitude at a given spacetime point,
\begin{equation}
\begin{aligned}
Z_{f,\chi}(\mathbf x,t)
={}&\int\frac{d^3p}{(2\pi\hbar)^{3/2}}\,
s(\mathbf p)f(\mathbf p)W(\mathbf p)\chi\\
&\quad\times
\exp\bigl[i(\mathbf p\cdot\mathbf x-Et)/\hbar\bigr],
\end{aligned}
\label{eq:45}
\end{equation}
where
\[
s_e(\mathbf p)=1,\qquad
s_\gamma(\mathbf p)=i\sqrt{cp}.
\]
Owing to the momentum dependence of \(W(\mathbf p)\), the different components of the local field amplitude in Eq. \eqref{eq:45} have in general different spatial distributions. Even for a given intrinsic state \(\chi\), the amplitude ratios and relative phases of these components may vary from one spacetime point to another and depend on the scalar wave function \(f(\mathbf p)\).

Let \(J_1\) and \(J_2\) be two fixed orthonormal reference vectors in the space of local field values and put
\[
J=(J_1,J_2),\qquad J^\dagger J=1_2.
\]
The reference vectors belong to \(\mathbb C^4\) in the case of the electron and to \(\mathbb C^6\) in the case of the photon. They need not themselves represent physical one-particle states.

The two projection amplitudes of the local field onto the reference vectors are given by
\begin{equation}
Y_{f,\chi}(\mathbf x,t)
=J^\dagger Z_{f,\chi}(\mathbf x,t)
=\begin{pmatrix}
Y_1\\
Y_2
\end{pmatrix}.
\label{eq:46}
\end{equation}
For \(Y^\dagger Y\ne0\), the normalized coherence matrix of the two components is
\begin{equation}
\begin{aligned}
\mathcal C_Y
&=\frac{YY^\dagger}{Y^\dagger Y}\\[1mm]
&=\frac1{|Y_1|^2+|Y_2|^2}
\begin{pmatrix}
|Y_1|^2&Y_1Y_2^*\\
Y_2Y_1^*&|Y_2|^2
\end{pmatrix}.
\end{aligned}
\label{eq:47}
\end{equation}
It is readily seen that the normalized coherence matrix of a nonvanishing \(Y\) determines uniquely the complex ray \([Y]\) to which it belongs. This is true also when either of its two components vanishes.

The question now arises as to whether one can find a pair of orthonormal reference vectors, independent of both the spacetime point and the wave packet, such that the normalized coherence matrix \eqref{eq:47} determines uniquely the pure intrinsic state even when the canonical spatial wave function is unknown.

For this to be possible, it is necessary and sufficient that
\begin{equation}
\boxed{
\begin{aligned}\relax
[Y_{f,\chi}(\mathbf x,t)]
&=[Y_{g,\eta}(\mathbf x,t)]\\
&\quad\Longrightarrow\quad
[\chi]=[\eta],
\end{aligned}
}
\label{eq:48}
\end{equation}
where \(\chi\) and \(\eta\) are arbitrary normalized two-component spinors. Both two-component vectors \(Y_{f,\chi}\) and \(Y_{g,\eta}\) are required to be nonzero.

Since the canonical spatial wave function is unknown, \(f\) and \(g\) in Eq. \eqref{eq:48} must vary independently. A given normalized coherence matrix must identify the same intrinsic ray for every admissible choice of the spatial wave function.

None of the four physical postulates stated above presupposes the existence of such a pair of reference vectors or a common dependence of the two reference components on the canonical spatial wave function. The existence and uniqueness of the corresponding reference subspace will be investigated in Section~\ref{sec:4}. Section~\ref{sec:5} addresses the separate question of how to test intrinsic purity from the reference components over a complete equal-time hypersurface.


\section{Complete operator algebras and plane-wave expansions}\label{sec:3}

Which operators act exclusively on the intrinsic state for a given canonical position and momentum? For the photon, we also ask whether three momentum quantum numbers and one polarization quantum number suffice for every Stratton vector.

\subsection{Complete operator algebras of the canonical spatial and intrinsic degrees of freedom}\label{sec:3.1}

Denote by
\[
\mathscr H_0=L^2(\mathbb R^3,d^3p)
\]
the Hilbert space of the scalar wave functions describing the canonical spatial degrees of freedom.

According to Eqs. \eqref{eq:33} and \eqref{eq:34}, for a given momentum-dependent basis specified by \(W(\mathbf p)\), one can introduce the mapping
\begin{equation}
\begin{aligned}
\mathcal U_W:\quad
\mathscr H_0\otimes\mathbb C^2
&\longrightarrow\mathscr H_{\mathrm{phys}},\\
F(\mathbf p)&\longmapsto
\widetilde\Psi(\mathbf p)=W(\mathbf p)F(\mathbf p),
\end{aligned}
\label{eq:49}
\end{equation}
where \(\mathscr H_{\mathrm{phys}}\) is the one-particle Hilbert space of the wave functions satisfying the corresponding physical constraint. Since \(W^\dagger W=1_2\) and \(WW^\dagger=\Pi\) acts as the identity on the physical subspace, \(\mathcal U_W\) is unitary.

It follows from Eq. \eqref{eq:18} that the self-adjoint realization of the \(j\)th component of the canonical position in the physical spinor representation and its domain are given by
\[
\begin{aligned}
q_{W,j}
&=\mathcal U_W(i\hbar\partial_{p_j})
\mathcal U_W^\dagger,\\
\operatorname{Dom}(q_{W,j})
&=\mathcal U_W
\left\{F\in\mathscr H_0\otimes\mathbb C^2:
\partial_{p_j}F\in\mathscr H_0\otimes\mathbb C^2
\right\},
\end{aligned}
\]
where \(\partial_{p_j}F\) denotes the weak derivative of \(F\).

For a general discussion of the tensor product structure of a Hilbert space in terms of the algebras of observables, see Zanardi et al. \cite{Zanardi2004}. The following theorem brings together the kinematical properties of the electron and photon and establishes the completeness of the two operator algebras as well as the correspondence between intrinsic states at different momenta.

\resulttopic{1}{Complete operator algebras and plane-wave bases.}
For a free positive-energy electron described in the basis obtained by standard rotationless Lorentz boosts and a free photon described in the transverse basis specified by any given real unit Stratton vector, the complete algebras of bounded operators pertaining to the canonical spatial and intrinsic degrees of freedom are represented in the respective two-component momentum representations by
\begin{equation}
\boxed{
\begin{aligned}
\mathscr A_{\mathrm{can}}
&=\mathcal B(\mathscr H_0)\otimes1_2,\\
\mathscr A_{\mathrm{int}}
&=1_{\mathscr H_0}\otimes M_2(\mathbb C).
\end{aligned}}
\label{eq:50}
\end{equation}
The two algebras are the commutants of each other. The three momentum quantum numbers and the eigenvalue \(r=\pm1\) of any one of the intrinsic Pauli operators together label a complete orthonormal set of generalized plane-wave states.

Let \(\chi_r\) be a pair of orthonormal eigenspinors of the chosen Pauli operator, the same pair being employed at all momenta at which \(W\) is defined, and put \(w_r(\mathbf p)=W(\mathbf p)\chi_r\). A translation in momentum space generated by the canonical position establishes an isometric mapping from the physical subspace at \(\mathbf p'\) onto that at \(\mathbf p\),
\[
\begin{aligned}
K_W(\mathbf p,\mathbf p')
&=W(\mathbf p)W^\dagger(\mathbf p')\\
&=\sum_{r=\pm1}w_r(\mathbf p)w_r^\dagger(\mathbf p').
\end{aligned}
\]
It takes \(W(\mathbf p')\chi\) into \(W(\mathbf p)\chi\), leaving an arbitrary intrinsic spinor \(\chi\) unchanged, and satisfies the composition law for any three admissible momenta.

For the photon, the foregoing statements hold on the whole one-photon Hilbert space without any restriction on its mean energy.

Here \(\mathcal B(\mathscr H_0)\) denotes the algebra of all bounded linear operators on \(\mathscr H_0\) and \(M_2(\mathbb C)\) the algebra of all \(2\times2\) complex matrices.

Let us first determine the two operator algebras and examine the action of the canonical position as the generator of translations in momentum space. The completeness of the plane-wave basis and its relation to the correspondence between intrinsic states at different momenta will be established in Section~\ref{sec:3.2}.

\subsubsection{The two operator algebras as mutual commutants}\label{sec:3.1.1}

According to Eq. \eqref{eq:29}, any bounded operator \(A\) pertaining exclusively to the intrinsic degree of freedom commutes with all the components of the canonical position and momentum.

By the spectral theorem, a bounded operator commuting with all the components of the momentum acts in the two-component momentum representation as multiplication by an essentially bounded matrix-valued function \(A(\mathbf p)\).

On the other hand, commutation with the components of the canonical position requires that \(A\) commute with all the translations in momentum space generated by the canonical position. From Eq. \eqref{eq:18} one has
\begin{equation}
\begin{aligned}\relax
[\mathcal T(\Delta\mathbf p)F](\mathbf p)
&=F(\mathbf p-\Delta\mathbf p),\\
\mathcal T(\Delta\mathbf p)
&=\exp(i\Delta\mathbf p\cdot\mathbf q/\hbar).
\end{aligned}
\label{eq:52}
\end{equation}
Consequently, for any given \(\Delta\mathbf p\),
\[
A(\mathbf p)=A(\mathbf p-\Delta\mathbf p)
\]
holds for almost every \(\mathbf p\).

Applying Tonelli's theorem to the characteristic function of the set of pairs \((\mathbf p,\Delta\mathbf p)\) for which the foregoing equality fails and making the change of variables \(\mathbf p'=\mathbf p-\Delta\mathbf p\), one finds that
\[
A(\mathbf p)=A(\mathbf p')
\]
for almost every pair \((\mathbf p,\mathbf p')\). It follows that \(A(\mathbf p)\) is constant almost everywhere.

Conversely, every constant Hermitian matrix acts exclusively on the two-dimensional intrinsic degree of freedom. The unitary transformations generated by such a matrix leave the canonical spatial state unchanged, as was shown in Eq. \eqref{eq:24a}. Since the complex linear combinations of all the \(2\times2\) Hermitian matrices constitute \(M_2(\mathbb C)\), we have
\begin{equation}
\mathscr A_{\mathrm{int}}
=\{\mathbf q,\mathbf P\}'
=1_{\mathscr H_0}\otimes M_2(\mathbb C),
\label{eq:54}
\end{equation}
where the prime denotes the commutant. For the self-adjoint operators \(\mathbf q\) and \(\mathbf P\), the commutant is taken in the sense specified after Eq. \eqref{eq:29}.

In particular, a unitary transformation which leaves all the canonical spatial observables invariant is represented by a momentum-independent unitary matrix. This proves the converse of the statement made in connection with Eq. \eqref{eq:24a}.

Let us next consider a bounded operator \(B\) commuting with all the constant \(2\times2\) matrices and write it as
\[
B=
\begin{pmatrix}
B_{11}&B_{12}\\
B_{21}&B_{22}
\end{pmatrix},
\qquad B_{ij}\in\mathcal B(\mathscr H_0).
\]
Commutation with \(\sigma_z\) requires \(B_{12}=B_{21}=0\) and commutation with \(\sigma_x\) further requires \(B_{11}=B_{22}\). Consequently, \(B=B_{11}\otimes1_2\). The converse is obvious.

By virtue of the double commutant theorem, we obtain
\begin{equation}
\boxed{
\mathscr A_{\mathrm{can}}'
=\mathscr A_{\mathrm{int}},
\qquad
\mathscr A_{\mathrm{int}}'
=\mathscr A_{\mathrm{can}}.
}
\label{eq:56}
\end{equation}
It is thus seen that the operators pertaining to either kind of degrees of freedom constitute the complete algebra of bounded operators commuting with all the operators pertaining to the other.

\subsubsection{Translations in momentum space consistent with the physical constraints}\label{sec:3.1.2}

The foregoing proof was carried out in the two-component momentum representation. To ascertain the relativistic significance of the translation \eqref{eq:52}, let us examine how it acts on the four- and six-component spinors of the electron and photon, respectively.

For a given \(W\), put
\begin{equation}
K_W(\mathbf p,\mathbf p')
=W(\mathbf p)W^\dagger(\mathbf p').
\label{eq:57}
\end{equation}
It is readily verified from Eq. \eqref{eq:33} that
\begin{equation}
\begin{aligned}
K_W^\dagger(\mathbf p,\mathbf p')
&=K_W(\mathbf p',\mathbf p),\\
K_W(\mathbf p,\mathbf p)&=\Pi(\mathbf p),\\
K_W(\mathbf p,\mathbf p')
K_W(\mathbf p',\mathbf p'')
&=K_W(\mathbf p,\mathbf p'').
\end{aligned}
\label{eq:58}
\end{equation}
In particular,
\begin{equation}
\begin{aligned}
K_W^\dagger(\mathbf p,\mathbf p')
K_W(\mathbf p,\mathbf p')
&=\Pi(\mathbf p'),\\
K_W(\mathbf p,\mathbf p')
K_W^\dagger(\mathbf p,\mathbf p')
&=\Pi(\mathbf p).
\end{aligned}
\label{eq:59}
\end{equation}
That is to say, \(K_W(\mathbf p,\mathbf p')\) effects an isometric mapping from the physical subspace at \(\mathbf p'\) onto the physical subspace at \(\mathbf p\).

Transforming Eq. \eqref{eq:52} by means of Eq. \eqref{eq:49} into the physical spinor representation, one obtains
\begin{equation}
\begin{aligned}
&[\mathcal T_W(\Delta\mathbf p)
\widetilde\Psi](\mathbf p)\\
&\quad=
K_W(\mathbf p,\mathbf p-\Delta\mathbf p)
\widetilde\Psi(\mathbf p-\Delta\mathbf p),
\end{aligned}
\label{eq:60}
\end{equation}
where
\[
\mathcal T_W(\Delta\mathbf p)
=\mathcal U_W\mathcal T(\Delta\mathbf p)
\mathcal U_W^\dagger.
\]
The wave function so translated satisfies the physical constraint at the new momentum. Furthermore, for an arbitrary two-component spinor \(\chi\), one has
\begin{equation}
\boxed{
K_W(\mathbf p,\mathbf p')
W(\mathbf p')\chi
=W(\mathbf p)\chi.
}
\label{eq:62}
\end{equation}
Equation \eqref{eq:62} tells us how the physical spinors representing one and the same intrinsic state at different momenta are related to one another. The last of Eqs. \eqref{eq:58} guarantees that the correspondence so established is independent of any intermediate momentum through which the two momenta are related.

It is in this sense that a translation in momentum space generated by the canonical position changes the momentum of the particle while leaving its intrinsic state unchanged.

\subsection{The three Pauli operators and complete orthonormal sets of plane-wave states}\label{sec:3.2}

\subsubsection{The intrinsic quantum number and completeness}\label{sec:3.2.1}

According to Eq. \eqref{eq:54}, any intrinsic observable can be expressed as a real linear combination of the unit matrix and the three Pauli matrices. The rest-frame spin of the electron is represented by \(\mathbf s=\hbar\boldsymbol\sigma/2\) and the intrinsic polarization of the photon by \(\boldsymbol\tau=(\sigma_z,\sigma_x,\sigma_y)\) as given in Eq. \eqref{eq:41}.

Denoting by \(\boldsymbol\Sigma\) either \(\boldsymbol\sigma\) or \(\boldsymbol\tau\), one has
\begin{equation}
[\Sigma_i,\Sigma_j]
=2i\epsilon_{ijk}\Sigma_k,
\qquad
\{\Sigma_i,\Sigma_j\}
=2\delta_{ij}1_2.
\label{eq:63}
\end{equation}
For an arbitrary real three-component unit vector \(\mathbf b\), the operator \(\Sigma_{\mathbf b}=\mathbf b\cdot\boldsymbol\Sigma\) satisfies \(\Sigma_{\mathbf b}^2=1_2\) and \(\operatorname{tr}\Sigma_{\mathbf b}=0\). Its two eigenvalues are therefore \(r=\pm1\). The corresponding orthonormal eigenspinors \(\chi_r\) satisfy
\begin{equation}
\begin{aligned}
\Sigma_{\mathbf b}\chi_r&=r\chi_r,\\
\chi_r^\dagger\chi_{r'}&=\delta_{rr'},\\
\sum_{r=\pm1}\chi_r\chi_r^\dagger&=1_2.
\end{aligned}
\label{eq:64}
\end{equation}
For the electron, \(\mathbf b\) specifies the direction in ordinary space along which the rest-frame spin is quantized. For the photon, it specifies a direction on the sphere of intrinsic polarization states.

In the linear polarization basis of the photon, the eigenspinors of \(\tau_3\) are given by
\[
\chi_h=\frac1{\sqrt2}
\begin{pmatrix}
1\\
ih
\end{pmatrix},
\qquad h=\pm1.
\]
The complex electric polarization vectors corresponding to the two eigenstates of each of the three Pauli operators \(\tau_1,\tau_2\), and \(\tau_3\) are, respectively,
\begin{equation}
(\mathbf u,\mathbf v),\qquad
\frac{\mathbf u\pm\mathbf v}{\sqrt2},\qquad
\frac{\mathbf u\pm i\mathbf v}{\sqrt2}.
\label{eq:66}
\end{equation}
The eigenvalue of any one of the three Pauli operators can be chosen as the intrinsic polarization quantum number.

Putting
\[
w_r(\mathbf p)=W(\mathbf p)\chi_r,
\]
one has \(w_r^\dagger(\mathbf p)w_{r'}(\mathbf p)=\delta_{rr'}\). It follows from Eqs. \eqref{eq:33} and \eqref{eq:64} that
\begin{equation}
\begin{aligned}
\sum_{r=\pm1}w_r(\mathbf p)w_r^\dagger(\mathbf p)
&=W(\mathbf p)
\left(\sum_{r=\pm1}\chi_r\chi_r^\dagger\right)
W^\dagger(\mathbf p)\\
&=\Pi(\mathbf p).
\end{aligned}
\label{eq:69}
\end{equation}
The generalized plane-wave states defined by
\[
\langle\mathbf p'|\mathbf p,r;W\rangle
=\delta^3(\mathbf p'-\mathbf p)w_r(\mathbf p)
\]
therefore satisfy the orthonormality and completeness relations
\begin{equation}
\boxed{
\langle\mathbf p,r;W|\mathbf p',r';W\rangle
=\delta_{rr'}\delta^3(\mathbf p-\mathbf p')
}
\label{eq:72}
\end{equation}
and
\begin{equation}
\boxed{
\sum_{r=\pm1}\int d^3p\,
|\mathbf p,r;W\rangle
\langle\mathbf p,r;W|
=1_{\mathrm{phys}},
}
\label{eq:73}
\end{equation}
where \(1_{\mathrm{phys}}\) is the identity operator on the physical Hilbert space. In obtaining Eq. \eqref{eq:73}, use has been made of the fact that the projection operator on the right-hand side of Eq. \eqref{eq:69} acts as the identity on the physical subspace at each momentum.

Furthermore, replacing the momentum in the second factor of each term on the left-hand side of Eq. \eqref{eq:69} by \(\mathbf p'\), one obtains
\[
\sum_{r=\pm1}w_r(\mathbf p)w_r^\dagger(\mathbf p')
=W(\mathbf p)W^\dagger(\mathbf p')
=K_W(\mathbf p,\mathbf p').
\]
Together with Eq. \eqref{eq:62}, this establishes the correspondence between intrinsic states at different momenta stated in Theorem~\ref{thm:1} and completes its proof.

According to Eqs. \eqref{eq:72} and \eqref{eq:73}, an arbitrary physical state has a unique plane-wave expansion
\begin{equation}
|\Psi\rangle
=\sum_{r=\pm1}\int d^3p\,
a_r(\mathbf p)|\mathbf p,r;W\rangle,
\label{eq:74}
\end{equation}
where
\[
\begin{aligned}
a_r(\mathbf p)
&=\langle\mathbf p,r;W|\Psi\rangle\\
&=\chi_r^\dagger W^\dagger(\mathbf p)
\widetilde\Psi(\mathbf p).
\end{aligned}
\]
The normalization condition reads
\begin{equation}
\sum_{r=\pm1}\int |a_r(\mathbf p)|^2\,d^3p=1.
\label{eq:76}
\end{equation}
According to the probability interpretation of quantum mechanics, \(|a_r(\mathbf p)|^2d^3p\) is the joint probability of finding the momentum of the particle in a volume element \(d^3p\) about \(\mathbf p\) and its intrinsic quantum number equal to \(r\).

\topic{Physical significance of a given Stratton vector}
For the electron, the two rest-frame spin eigenstates along any fixed axis give an orthonormal positive-energy basis at each momentum under the normalized boosts in Eq. \eqref{eq:36}.

The photon has no rest frame. Let us see what part the Stratton vector plays in the plane-wave expansion of the photon.

For any given real unit vector \(\mathbf I\), the two unit vectors \(\mathbf u\) and \(\mathbf v\) defined by Eq. \eqref{eq:39} constitute an orthonormal basis of the plane perpendicular to \(\mathbf n\) as long as \(\mathbf n\ne\pm\mathbf I\). Consequently,
\begin{equation}
\mathbf u\mathbf u^{\mathrm T}
+\mathbf v\mathbf v^{\mathrm T}
=1_3-\mathbf n\mathbf n^{\mathrm T}
=P_\perp.
\label{eq:77}
\end{equation}
Since \(\mathbf u,\mathbf v\), and \(\mathbf n\) form a right-handed orthonormal triad, one also has
\begin{equation}
\mathbf v\mathbf u^{\mathrm T}
-\mathbf u\mathbf v^{\mathrm T}
=C_{\mathbf n}.
\label{eq:78}
\end{equation}
Making use of Eqs. \eqref{eq:77} and \eqref{eq:78} in Eq. \eqref{eq:40}, one obtains
\begin{equation}
\begin{aligned}
&W_{\gamma\mathbf I}(\mathbf p)
W_{\gamma\mathbf I}^\dagger(\mathbf p)\\
&\quad=\frac12
\begin{pmatrix}
P_\perp&-C_{\mathbf n}\\
C_{\mathbf n}&P_\perp
\end{pmatrix}
=\Pi_\gamma(\mathbf p).
\end{aligned}
\label{eq:79}
\end{equation}
The physical polarization subspace of the photon at each momentum is two-dimensional as a consequence of the relativistic quantum constraint \eqref{eq:4}. Equation \eqref{eq:79} shows that though the directions of the basis vectors depend on the choice of the Stratton vector, the physical subspace spanned by them is independent of that choice.

The two singular directions of the transverse basis \eqref{eq:39} constitute a set of measure zero in three-dimensional momentum space and hence do not affect the completeness relation \eqref{eq:73}. For an ideal plane wave propagating exactly along either of these directions, a pair of transverse basis vectors has to be specified separately.

It follows from Eq. \eqref{eq:62} that, whenever both the initial and final directions of propagation are nonsingular,
\begin{equation}
\boxed{
\mathcal T_{\gamma\mathbf I}(\Delta\mathbf p)
|\mathbf p,r;\mathbf I\rangle
=|\mathbf p+\Delta\mathbf p,r;\mathbf I\rangle,
}
\label{eq:81}
\end{equation}
where \(|\mathbf p,r;\mathbf I\rangle\) stands for \(|\mathbf p,r;W_{\gamma\mathbf I}\rangle\).

Such a translation preserves the transversality constraint as well as the intrinsic polarization quantum number. Furthermore, when applied to an arbitrary coherent superposition of the two eigenstates of the chosen Pauli operator at a given momentum, it leaves the intrinsic polarization spinor unchanged.

For the photon, the relation obtained immediately after Eq. \eqref{eq:73} reads
\begin{equation}
\boxed{
\sum_{r=\pm1}w_r(\mathbf p)w_r^\dagger(\mathbf p')
=W_{\gamma\mathbf I}(\mathbf p)
W_{\gamma\mathbf I}^\dagger(\mathbf p').
}
\label{eq:82}
\end{equation}
When \(\mathbf p=\mathbf p'\), Eq. \eqref{eq:82} reduces to the projection operator \eqref{eq:79}, which is independent of the Stratton vector and ensures the completeness of the plane-wave basis. When \(\mathbf p\ne\mathbf p'\), it gives the correspondence between the two physical polarization subspaces, which in general depends on the Stratton vector.

To see the physical significance of this correspondence, let \(M\) be an arbitrary operator of the intrinsic polarization in the two-component representation. Its representation in the physical polarization subspace at \(\mathbf p\) is given by
\[
A_M(\mathbf p)
=W_{\gamma\mathbf I}(\mathbf p)
M W_{\gamma\mathbf I}^\dagger(\mathbf p).
\]
It follows immediately from Eqs. \eqref{eq:33} and \eqref{eq:57} that
\begin{equation}
\boxed{
\begin{aligned}
&A_M(\mathbf p)
K_{\gamma\mathbf I}(\mathbf p,\mathbf p')\\
&\quad=K_{\gamma\mathbf I}(\mathbf p,\mathbf p')
A_M(\mathbf p').
\end{aligned}
}
\label{eq:82a}
\end{equation}
For unitary \(M\), either order of the polarization change and the canonical momentum translation gives the same state.

Orthonormality and completeness alone leave Eq. \eqref{eq:82} undetermined. For example, a momentum-dependent rephasing,
\[
|\mathbf p,r;\mathbf I\rangle'
=\exp\bigl[i\alpha_r(\mathbf p)\bigr]
|\mathbf p,r;\mathbf I\rangle,
\]
leaves both relations unchanged. Under the same translation as in Eq. \eqref{eq:81}, however, the new basis vector transforms according to
\[
\begin{aligned}
&\mathcal T_{\gamma\mathbf I}(\Delta\mathbf p)
|\mathbf p,r;\mathbf I\rangle'\\
&\quad=\exp\bigl(i[\alpha_r(\mathbf p)
-\alpha_r(\mathbf p+\Delta\mathbf p)]\bigr)
|\mathbf p+\Delta\mathbf p,r;\mathbf I\rangle'.
\end{aligned}
\]
Even when the two basis vectors acquire one and the same momentum-dependent phase factor, so that the relative phase of the two intrinsic components remains unchanged, the additional phase factor in the above equation is in general different from unity.

Consequently, if Eq. \eqref{eq:81} is to retain its original form for all translations generated by the given canonical position, the phase factors multiplying the basis vectors must be independent of the momentum, apart from a set of measure zero.

From Eqs. \eqref{eq:73} and \eqref{eq:81} one obtains immediately
\begin{equation}
\boxed{
\begin{aligned}
&\mathcal T_{\gamma\mathbf I}(\Delta\mathbf p)\\
&\quad=\sum_{r=\pm1}\int d^3p\,
|\mathbf p+\Delta\mathbf p,r;\mathbf I\rangle
\langle\mathbf p,r;\mathbf I|.
\end{aligned}
}
\label{eq:83}
\end{equation}
For \(\Delta\mathbf p=0\), Eq. \eqref{eq:83} reduces to the completeness relation \eqref{eq:73}. For a nonvanishing translation, application of Eq. \eqref{eq:82} to the momenta \(\mathbf p\) and \(\mathbf p-\Delta\mathbf p\) reproduces Eq. \eqref{eq:60}.

Theorem~\ref{thm:1} applies equally to linear polarization and helicity. The helicity expansion of Białynicki-Birula and Białynicka-Birula \cite{Birula2012} uses an arbitrary real unit vector in precisely this way. A complete set of simultaneous eigenstates labelled by three canonical spatial quantum numbers and an eigenvalue of any intrinsic Pauli operator was also discussed in Eqs. (44)–(48) of Ref. \cite{Li2016angular}. The Stratton vector supplies the common directional reference for the modes and requires no fifth quantum number.

\subsubsection{Relation to the photon position operator and the momentum-integrated quantum Stokes operators}\label{sec:3.2.2}

It is instructive to examine the relation of the foregoing results to the position operator of the photon constructed by Dobrski et al. \cite{Dobrski2021,Dobrski2023} and to the quantum Stokes operators introduced by Białynicki-Birula \cite{Birula2019}.

Let \(\mathbf p=\hbar\mathbf k\) and \(k=|\mathbf k|\). In the two-component representation of Dobrski et al. \cite{Dobrski2023}, the scalar product is defined with the measure \(d^3k/[(2\pi)^3k]\). In the linear polarization basis, the position, momentum, and dimensionless helicity operators are given, respectively, by
\begin{equation}
\begin{aligned}
X^{\mathrm D}_j
&=i\left(\partial_{k_j}-\frac{k_j}{2k^2}\right)1_2,\\
P_j&=\hbar k_j1_2,\qquad
\hat\Sigma=\sigma_y.
\end{aligned}
\label{eq:83a}
\end{equation}
Transforming their two-component wave function \(\psi\) to the flat measure adopted here, one has
\begin{equation}
\begin{aligned}
(U_{\mathrm D}\psi)(\mathbf p)
&=\frac{\psi(\mathbf k)}
{(2\pi\hbar)^{3/2}\sqrt{k}},\\
U_{\mathrm D}X^{\mathrm D}_jU_{\mathrm D}^\dagger
&=i\hbar\partial_{p_j}1_2.
\end{aligned}
\label{eq:83b}
\end{equation}
The term arising from differentiation of \(\sqrt{k}\) cancels the second term in the parentheses in Eq. \eqref{eq:83a}.

Choosing the real transverse basis of Dobrski et al. \cite{Dobrski2021,Dobrski2023} to be the pair \((\mathbf u,\mathbf v)\) given by Eq. \eqref{eq:39} and making use of the six-component representation \eqref{eq:40} with the domains specified immediately after Eq. \eqref{eq:49}, one obtains
\begin{equation}
\begin{aligned}
&\mathcal U_{W_{\gamma\mathbf I}}U_{\mathrm D}
\mathbf X^{\mathrm D}U_{\mathrm D}^\dagger
\mathcal U_{W_{\gamma\mathbf I}}^\dagger\\
&\qquad=\mathbf q_{\gamma\mathbf I}.
\end{aligned}
\label{eq:83c}
\end{equation}
With this basis, the position of Dobrski et al. is unitarily equivalent to our canonical position. The laboratory position contains the additional connection \eqref{eq:42}. The domain qualification in Section~\ref{sec:2.4.3} applies at the singular axis.

Let us next consider the quantum Stokes operators. Making use of the circular polarization vector \((\mathbf e_\theta+i\mathbf e_\varphi)/\sqrt2\) and its complex conjugate, Białynicki-Birula \cite{Birula2019} introduced four quantum Stokes operators integrated over the whole momentum space. Denoting by \(a=(a_+,a_-)^{\mathrm T}\) the column of annihilation operators for the two helicity states and putting
\[
\sigma_0=1_2,\qquad
(\sigma_1,\sigma_2,\sigma_3)
=(\sigma_x,\sigma_y,\sigma_z),
\]
one can write his four operators in the form
\begin{equation}
\widehat{\mathsf S}_\mu
=\int\frac{d^3k}{k}\,
a^\dagger(\mathbf k)\sigma_\mu a(\mathbf k),
\qquad \mu=0,1,2,3.
\label{eq:83d}
\end{equation}
Here \(\widehat{\mathsf S}_0\) is the photon number operator. The normalization adopted in Eq. (38) of Ref. \cite{Goldberg2021} for a pair of polarization modes differs by a factor of \(1/2\).

For a one-photon state \(|1_h\rangle\) characterized by the two-component helicity amplitude \(h(\mathbf k)\) normalized according to
\[
\int h^\dagger(\mathbf k)h(\mathbf k)
\frac{d^3k}{k}=1,
\]
one has
\[
a_r(\mathbf k)|1_h\rangle
=h_r(\mathbf k)|0\rangle.
\]
The restrictions of the three operators \(\widehat{\mathsf S}_j\), \(j=1,2,3\), to the one-photon Hilbert space therefore act as the Pauli matrices \(\sigma_j\) in the circular polarization basis.

Putting \(L=(\chi_+,\chi_-)\), where \(\chi_\pm\) are the helicity eigenspinors given in Section~\ref{sec:3.2.1}, one obtains in the linear polarization basis
\[
F(\mathbf p)
=\frac{Lh(\mathbf k)}{\hbar^{3/2}\sqrt{k}},
\qquad
L\sigma_jL^\dagger=\tau_j.
\]
Consequently,
\begin{equation}
\boxed{
\left.\widehat{\mathsf S}_j\right|_{N=1}
\ \longleftrightarrow\
1_{\mathscr H_0}\otimes\tau_j,
\qquad j=1,2,3.
}
\label{eq:83e}
\end{equation}
The Pauli multiplication relations so obtained apply to the one-photon subspace.

Consider first the case in which \(\mathbf I=\mathbf e_z\), and denote the above restrictions by \(\mathsf S_j^{(1)}\). Since the three Pauli matrices generate the algebra of all \(2\times2\) complex matrices, it follows from Eq. \eqref{eq:54} that
\begin{equation}
\boxed{
\begin{aligned}
&\operatorname{alg}_{\mathbb C}
\{\mathsf S_1^{(1)},\mathsf S_2^{(1)},
\mathsf S_3^{(1)}\}\\
&\qquad=\{\mathbf q,\mathbf P\}'
=\mathscr A_{\mathrm{int}},
\end{aligned}
}
\label{eq:83f}
\end{equation}
where \(\operatorname{alg}_{\mathbb C}\) denotes the complex operator algebra generated by the indicated operators.

For an arbitrary given real Stratton vector \(\mathbf I\), let the two helicity modes at each momentum be paired by means of the circular polarization basis in Eq. \eqref{eq:66} and let the canonical position be specified by the same choice of \(\mathbf I\). Transforming the operators in Eq. \eqref{eq:83e} into the physical one-photon Hilbert space by means of Eq. \eqref{eq:49}, we have
\[
\mathsf S_{j,\mathbf I}^{(1)}
=\mathcal U_{W_{\gamma\mathbf I}}
(1_{\mathscr H_0}\otimes\tau_j)
\mathcal U_{W_{\gamma\mathbf I}}^\dagger.
\]
Equation \eqref{eq:83f} then takes the form
\begin{equation}
\boxed{
\begin{aligned}
&\operatorname{alg}_{\mathbb C}
\{\mathsf S_{1,\mathbf I}^{(1)},
\mathsf S_{2,\mathbf I}^{(1)},
\mathsf S_{3,\mathbf I}^{(1)}\}\\
&\qquad=\{\mathbf q_{\gamma\mathbf I},\mathbf P\}'
=\mathfrak A_{\gamma\mathbf I}.
\end{aligned}
}
\label{eq:83g}
\end{equation}
Thus the position representation of Dobrski et al. and the one-photon restrictions of Białynicki-Birula's integrated Stokes operators realize the two independent degrees of freedom for a common transverse basis. A change to a nonparallel reference generally changes the first two polarization operators while preserving helicity. Section~\ref{sec:6.3.3} shows that the original canonical position generally fails to commute with the first two polarization operators defined by the new reference. We suppress \(\mathbf I\) when the reference is understood.

\subsection{Effect of a change of the physical reference on the plane-wave expansion}\label{sec:3.3}

Though the electron and photon have in common the structure of the plane-wave expansion described in Theorem~\ref{thm:1}, a change of the physical reference employed in specifying the intrinsic state has different consequences for the two particles.

For the electron, a change in the axis of quantization of the rest-frame spin amounts to a change of the basis \eqref{eq:36} according to
\[
W'_e(\mathbf p)=W_e(\mathbf p)U_0,
\]
where \(U_0\) is a constant unitary matrix. The Berry connection is accordingly transformed into \(U_0^\dagger\mathbf R_eU_0\). The canonical position and the algebra of intrinsic operators on the physical Hilbert space remain unchanged. Furthermore,
\begin{equation}
\boxed{
W'_e(\mathbf p)W_e^{\prime\dagger}(\mathbf p')
=W_e(\mathbf p)W_e^\dagger(\mathbf p').
}
\label{eq:85}
\end{equation}
That is to say, a change in the spin quantization axis leaves unchanged the correspondence between the positive-energy subspaces at different momenta.

For the photon, consider two real Stratton vectors \(\mathbf I\) and \(\mathbf I'\). At any momentum at which both transverse bases are defined, the two right-handed orthonormal frames are related by a rotation about the direction of propagation,
\begin{equation}
\begin{aligned}
\mathbf u'&=\mathbf u\cos\vartheta
+\mathbf v\sin\vartheta,\\
\mathbf v'&=-\mathbf u\sin\vartheta
+\mathbf v\cos\vartheta,
\end{aligned}
\label{eq:87}
\end{equation}
where the angle of rotation \(\vartheta\) is in general a function of the direction \(\mathbf n\).

It follows from Eqs. \eqref{eq:40} and \eqref{eq:87} that
\begin{equation}
W_{\gamma\mathbf I'}(\mathbf p)
=W_{\gamma\mathbf I}(\mathbf p)
G(\mathbf p),
\label{eq:88}
\end{equation}
where
\begin{equation}
G(\mathbf p)=
\begin{pmatrix}
\cos\vartheta&-\sin\vartheta\\
\sin\vartheta&\cos\vartheta
\end{pmatrix}
=\exp\bigl[-i\hat\lambda\vartheta(\mathbf p)\bigr].
\label{eq:89}
\end{equation}
The geometrical gauge freedom associated with such rotations of the transverse basis was discussed by Hawton and Baylis \cite{HawtonBaylis2005} in their investigation of the position operator of the photon.

According to Eq. \eqref{eq:35}, the Berry connections corresponding to the two Stratton vectors are related by
\begin{equation}
\begin{aligned}
\mathbf R_{\gamma\mathbf I'}
&=G^\dagger\mathbf R_{\gamma\mathbf I}G
+i\hbar G^\dagger\nabla_{\mathbf p}G\\
&=\mathbf R_{\gamma\mathbf I}
+\hbar\hat\lambda\nabla_{\mathbf p}\vartheta.
\end{aligned}
\label{eq:90}
\end{equation}
Here a smooth branch of \(\vartheta\) can be chosen locally in a region where both transverse bases are nonsingular. Its differential is determined by \(G^\dagger dG\) and is independent of the choice of the branch. It is thus seen that a change of the Stratton vector amounts in general to a change of the Berry gauge.

For the correspondence between the physical polarization subspaces at two different momenta, we now have, in place of Eq. \eqref{eq:85},
\begin{equation}
\begin{aligned}
&K_{\gamma\mathbf I'}(\mathbf p,\mathbf p')\\
&\quad=W_{\gamma\mathbf I}(\mathbf p)
\exp\bigl(-i\hat\lambda[\vartheta(\mathbf p)
-\vartheta(\mathbf p')]\bigr)
W_{\gamma\mathbf I}^\dagger(\mathbf p').
\end{aligned}
\label{eq:91}
\end{equation}
When \(\mathbf p=\mathbf p'\), Eq. \eqref{eq:91} gives the same projection operator \(\Pi_\gamma(\mathbf p)\) as before. When the two momenta are in different directions, a change of the Stratton vector generally changes the correspondence between the two physical polarization subspaces.

Let us examine the physical significance of this result from the point of view of the plane-wave expansion.

In the first place, one and the same photon state can be expanded in either of the two complete orthonormal sets of plane-wave states specified by \(\mathbf I\) and \(\mathbf I'\). Since
\[
W_{\gamma\mathbf I}(\mathbf p)F_{\mathbf I}(\mathbf p)
=W_{\gamma\mathbf I'}(\mathbf p)F_{\mathbf I'}(\mathbf p),
\]
it follows from Eq. \eqref{eq:88} that
\begin{equation}
F_{\mathbf I'}(\mathbf p)
=G^\dagger(\mathbf p)F_{\mathbf I}(\mathbf p).
\label{eq:92}
\end{equation}
When the operator representations are transformed accordingly, the probability distributions of all the observables remain unchanged.

In the second place, let us keep both the scalar wave function \(f(\mathbf p)\) and the intrinsic polarization spinor \(\chi\) unchanged and make use of the two Stratton vectors to construct the following two photon wave packets,
\begin{equation}
\begin{aligned}
\widetilde\Psi_{\mathbf I}(\mathbf p)
&=W_{\gamma\mathbf I}(\mathbf p)f(\mathbf p)\chi,\\
\widetilde\Psi_{\mathbf I'}(\mathbf p)
&=W_{\gamma\mathbf I'}(\mathbf p)f(\mathbf p)\chi.
\end{aligned}
\label{eq:93}
\end{equation}
The two wave packets so obtained are in general physically different.

Even when \(\chi\) is an eigenspinor \(\chi_h\) of the helicity operator, it follows from Eq. \eqref{eq:89} that
\begin{equation}
\boxed{
\widetilde\Psi_{\mathbf I'}(\mathbf p)
=\exp\bigl[-ih\vartheta(\mathbf p)\bigr]
\widetilde\Psi_{\mathbf I}(\mathbf p).
}
\label{eq:95}
\end{equation}
For a single plane wave, the phase factor in Eq. \eqref{eq:95} leaves the ray of the polarization state unchanged. For a coherent superposition of plane waves of different momenta, however, the change of the Stratton vector with \(f(\mathbf p)\) kept unchanged gives rise to an additional relative phase between the momentum components at \(\mathbf p\) and \(\mathbf p'\),
\begin{equation}
\boxed{
\Delta\phi_h
=-h[\vartheta(\mathbf p)-\vartheta(\mathbf p')].
}
\label{eq:96}
\end{equation}
This relative phase enters into the interference of the plane waves.

In the particular case in which \(\mathbf I'=-\mathbf I\), both transverse unit vectors in Eq. \eqref{eq:39} are reversed, so that
\begin{equation}
W_{\gamma,-\mathbf I}=-W_{\gamma\mathbf I}.
\label{eq:97}
\end{equation}
The common minus sign leaves the ray of the photon state unchanged. If only one of the amplitudes in a coherent superposition is reversed in sign, the resulting relative phase of \(\pi\) has to be taken into account.

Changing the electron spin quantization axis leaves the canonical position unchanged. Changing the photon's directional reference generally changes both the canonical position and the intrinsic polarization operators. Equal scalar functions in Eq. \eqref{eq:93} therefore need not describe the same canonical spatial state.

The independent manipulations of the two kinds of degrees of freedom discussed in Section~\ref{sec:2.3} presuppose one and the same physical specification of the canonical position.


\section{Existence and uniqueness of the local reference subspace}\label{sec:4}

Even for a common \(\chi\), the physical spinors \(W(\mathbf p)\chi\) depend on momentum through the positive-energy or transversality constraint. Can two fixed components of their coherent superposition identify \([\chi]\)?

Some indications can be found in existing plane-wave expansions of electromagnetic fields. In the quantized Bessel modes of Jáuregui and Hacyan \cite{JaureguiHacyan2005}, the axial electric field component of the transverse magnetic mode and the axial magnetic field component of the transverse electric mode have the same spatial dependence. The two complex conjugate circular polarization vectors in Eqs. (16)–(18) of Ref. \cite{Birula2017} have the same axial component.

A more direct indication is provided by Eqs. (10), (13), (14), (19), and (20) of You et al. \cite{YouShenLi2026} for monochromatic electromagnetic fields. Denoting by \(Z_0=\sqrt{\mu_0/\epsilon_0}\) the wave impedance of free space and using the notation of Ref. \cite{YouShenLi2026}, one has
\[
\mathbf E=\alpha_1\mathbf U+\alpha_2\mathbf V,
\qquad
Z_0\mathbf H=\alpha_1\mathbf V-\alpha_2\mathbf U.
\]
Since \(\mathbf I\cdot\mathbf V=0\), it follows that
\[
\begin{pmatrix}
-E_{\mathbf I}\\
Z_0H_{\mathbf I}
\end{pmatrix}
=-U_{\mathbf I}
\begin{pmatrix}
\alpha_1\\
\alpha_2
\end{pmatrix},
\]
where the subscript \(\mathbf I\) denotes the component of a vector along \(\mathbf I\). Wherever \(U_{\mathbf I}\ne0\), the coherence properties of the two axial field components thus retain the polarization state specified by the common Jones spinor.

To ascertain whether such a determination of the intrinsic state is possible for an arbitrary unknown canonical spatial wave function and whether the corresponding reference subspace is unique, let us first examine the local field values attainable by coherent superposition of plane waves.

\subsection{Local field values attainable by coherent superposition of plane waves}\label{sec:4.1}

According to the postulate of independence of the two kinds of degrees of freedom stated in Section~\ref{sec:2.3}, an arbitrary admissible scalar wave function \(f\) can be combined with an arbitrary normalized intrinsic spinor \(\chi\).

For a test wave packet having a smooth momentum-space wave function of compact support, Eq. \eqref{eq:45} can be written at a given spacetime point \(x=(t,\mathbf x)\) in the form
\begin{equation}
\boxed{
Z_{f,\chi}(x)=M_f(x)\chi,
}
\label{eq:98}
\end{equation}
where
\begin{equation}
M_f(x)=
\int\frac{d^3p}{(2\pi\hbar)^{3/2}}\,
s(\mathbf p)f(\mathbf p)W(\mathbf p)
\exp\bigl[i(\mathbf p\cdot\mathbf x-Et)/\hbar\bigr].
\label{eq:99}
\end{equation}
For the electron, \(s_e=1\) and \(W=W_e\). For the photon, \(s_\gamma=i\sqrt{cp}\) and \(W=W_{\gamma\mathbf I}\). Accordingly, \(M_f(x)\) is a \(4\times2\) complex matrix for the electron and a \(6\times2\) complex matrix for the photon.

The columns of \(M_f(x)\) are the local amplitudes for two orthogonal intrinsic basis states. Each \(W(\mathbf p)\) has rank two, but interference can lower the rank of \(M_f(x)\).

Fix \(x\) and write \(M_f=M_f(x)\). Let \(\Omega_{\mathrm{reg}}\) be the nonsingular momentum region of the basis. For the photon we exclude the origin and the two rays along \(\pm\mathbf I\), a set of measure zero.

For the moment, we dispense with the normalization requirement on an auxiliary test function \(g\). By virtue of the linearity of Eq. \eqref{eq:99} in \(g\), one has
\begin{equation}
\boxed{
\begin{aligned}
\mathscr M
&\equiv
\{M_g:g\in C_c^\infty(\Omega_{\mathrm{reg}};\mathbb C)\}\\
&=\operatorname{span}_{\mathbb C}
\{W(\mathbf p):\mathbf p\in\Omega_{\mathrm{reg}}\}.
\end{aligned}
}
\label{eq:100}
\end{equation}
At any \(\mathbf p\in\Omega_{\mathrm{reg}}\), test functions concentrated near \(\mathbf p\) can compensate the nonzero scalar and phase factors in Eq. \eqref{eq:99} and approach \(W(\mathbf p)\) under the integral. The range of the integral map is a finite-dimensional linear space, hence closed, so it contains each \(W(\mathbf p)\). The converse inclusion follows by integration in their span. Thus \(\mathscr M\) is independent of \(x\) [Appendix~\ref{sec:B.1}].

Normalizing \(g\ne0\) gives \(M_f=M_g/\|g\|_2\). Every nonzero matrix in \(\mathscr M\) is therefore attainable up to a nonzero scalar, which preserves its rank, kernel, range and every nonzero projected ray.

\subsection{Existence and uniqueness of the two-dimensional reference subspace}\label{sec:4.2}

Let \(J=(J_1,J_2)\) be any fixed reference pair with \(J^\dagger J=1_2\). Its subspace has projector \(JJ^\dagger\) and projection amplitude
\begin{equation}
Y_{f,\chi}=J^\dagger M_f\chi.
\label{eq:101}
\end{equation}
According to Eq. \eqref{eq:48}, the requirement that the normalized coherence matrix of a nonvanishing reference projection determine the pure intrinsic state without any knowledge of the canonical spatial wave function can be expressed as
\begin{equation}
\boxed{
[J^\dagger M_f\chi]
=[J^\dagger M_g\eta]
\quad\Longrightarrow\quad
[\chi]=[\eta],
}
\label{eq:102}
\end{equation}
where \(f\) and \(g\) are arbitrary admissible canonical spatial wave functions and both two-component vectors on the left-hand side are required to be nonzero.

\resulttopic{2}{Existence and uniqueness of the local reference subspace.}
For a free positive-energy electron described in the basis obtained by standard rotationless Lorentz boosts and a free photon described in the transverse basis specified by a given real unit Stratton vector, there exists in either case a unique fixed two-dimensional subspace of the space of local field values such that the orthogonal projection onto it satisfies Eq. \eqref{eq:102} for all admissible canonical spatial wave functions and arbitrary pure intrinsic states. Only the field values at one and the same spacetime point are involved. No derivatives of the field are required.

For test wave packets with smooth momentum-space wave functions of compact support in the nonsingular region, Eq. \eqref{eq:102} is required to hold at every spacetime point at which both reference projections are nonvanishing. For square-integrable positive-energy electron wave packets and one-photon wave packets of finite mean energy, the implication holds on each fixed equal-time hypersurface for \(d^3x\)-almost every point at which both reference projections are nonzero.

The reference subspace of the electron is spanned by the two positive-energy Dirac spinors of the electron at rest. The reference subspace of the photon consists of the local electromagnetic field amplitudes that remain unchanged under all Lorentz boosts along the given Stratton vector.

We shall first determine the only possible reference subspace for either particle and then show that the two subspaces so obtained do satisfy Eq. \eqref{eq:102}.

\subsubsection{Loss of information about the intrinsic state through coherent superposition}\label{sec:4.2.1}

Let us consider a canonical spatial wave function \(f\) for which the local matrix \(M_f\) satisfies
\begin{equation}
\operatorname{rank}M_f<2.
\label{eq:103}
\end{equation}
If \(M_f=0\), the local field amplitude vanishes for any intrinsic state. If \(M_f\) is of rank one, let \(\eta\) be a normalized spinor belonging to the null space of \(M_f\) and \(\xi\) a normalized spinor orthogonal to \(\eta\). With the help of these two spinors one can construct two orthogonal pure intrinsic states
\begin{equation}
\chi_+=\frac{\xi+\eta}{\sqrt2},
\qquad
\chi_-=\frac{\xi-\eta}{\sqrt2}.
\label{eq:104}
\end{equation}
The independence of the two kinds of degrees of freedom allows us to combine either \(\chi_+\) or \(\chi_-\) with one and the same canonical spatial wave function \(f\). Since \(M_f\eta=0\), the two states so obtained give rise to exactly the same nonvanishing local field amplitude,
\begin{equation}
M_f\chi_+
=M_f\chi_-
=\frac1{\sqrt2}M_f\xi.
\label{eq:105}
\end{equation}
A nonvanishing reference projection of this common field amplitude would contradict Eq. \eqref{eq:102}. Consequently, \(J^\dagger M_f\xi=0\). Taking into account that \(M_f\eta=0\), we arrive at
\begin{equation}
\boxed{
\operatorname{rank}M_f<2
\quad\Longrightarrow\quad
J^\dagger M_f=0.
}
\label{eq:106}
\end{equation}
It follows that any reference subspace satisfying Eq. \eqref{eq:102} has to be orthogonal to the ranges of all the attainable local matrices of rank less than two.

Putting
\begin{equation}
\mathcal D=
\operatorname{span}_{\mathbb C}
\bigcup_{\operatorname{rank}M_f<2}
\operatorname{Ran}M_f,
\label{eq:107}
\end{equation}
where \(\operatorname{Ran}M_f\) is the range of \(M_f\). Equation \eqref{eq:106} gives \(\mathcal D\subseteq\ker J^\dagger\), or equivalently,
\begin{equation}
\boxed{
\operatorname{Ran}J\subseteq\mathcal D^\perp.
}
\label{eq:108}
\end{equation}
It is to be noted that the sum of two matrices of rank one may be of rank two. Equation \eqref{eq:108} follows from the linearity of one and the same \(J^\dagger\), which annihilates the range of every attainable matrix of rank less than two and hence the linear span of all these ranges. See also Eq. \eqref{eq:B7}.

Since \(\dim\operatorname{Ran}J=2\), the only possible reference subspace is uniquely determined if it can be shown that \(\dim\mathcal D^\perp=2\).

\subsubsection{The positive-energy constraint and the reference subspace of the electron}\label{sec:4.2.2}

For the electron, put
\begin{equation}
\mathbf t(\mathbf p)
=\frac{c\mathbf p}{E_e+mc^2}.
\label{eq:109}
\end{equation}
Apart from a common nonvanishing normalization factor, the upper and lower blocks of the positive-energy spinor basis \eqref{eq:36} are \(1_2\) and \(\boldsymbol\sigma\cdot\mathbf t\), respectively.

Since the four functions \(1,t_x,t_y,t_z\) are linearly independent, it follows from Eq. \eqref{eq:100}, as is shown explicitly in Eq. \eqref{eq:B8}, that the attainable local matrices are of the form
\begin{equation}
\boxed{
M_f=
\begin{pmatrix}
a_01_2\\
T
\end{pmatrix},
\qquad
a_0\in\mathbb C,\quad
\operatorname{tr}T=0,
}
\label{eq:110}
\end{equation}
where \(T=a_x\sigma_x+a_y\sigma_y+a_z\sigma_z\). In the auxiliary space \eqref{eq:100}, \(a_0,a_x,a_y,a_z\) are independent complex numbers, so \(T\) is an arbitrary complex traceless matrix.

It is seen that as a consequence of the positive-energy constraint, the two upper components have a common scalar coefficient, whereas the two lower components retain the matrix structure arising from the scalar product of the momentum with the Pauli matrices.

Since \(M_f\) is of rank two whenever \(a_0\ne0\), one has
\begin{equation}
\operatorname{rank}M_f<2
\quad\Longrightarrow\quad a_0=0.
\label{eq:111}
\end{equation}
The ranges of all the matrices of rank less than two are therefore contained in the subspace of the two lower components.

Conversely, let \(a_0=0\) and take for \(T\), successively, the two matrices
\begin{equation}
T_1=
\begin{pmatrix}
0&1\\
0&0
\end{pmatrix},
\qquad
T_2=
\begin{pmatrix}
0&0\\
1&0
\end{pmatrix}.
\label{eq:112}
\end{equation}
Both are attainable traceless matrices of rank one. Their ranges together span the whole lower two-component subspace.

It follows that
\begin{equation}
\boxed{
\mathcal D_e
=\{0\}\oplus\mathbb C^2.
}
\label{eq:113}
\end{equation}
By virtue of Eq. \eqref{eq:108} and the fact that the reference subspace is two-dimensional, we obtain
\begin{equation}
\boxed{
\operatorname{Ran}J_e
=\mathbb C^2\oplus\{0\}.
}
\label{eq:114}
\end{equation}
We have thus shown that for the electron a pair of reference vectors satisfying Eq. \eqref{eq:102}, if it exists, can only span the subspace of the two upper components of the Dirac spinor.

\subsubsection{The transversality constraint and the reference subspace of the photon}\label{sec:4.2.3}

For the photon, let \(\mathbf I\) be an arbitrary fixed real unit Stratton vector and denote by \(\mathcal L_{\mathbf I}\) the two-dimensional complex plane perpendicular to \(\mathbf I\),
\begin{equation}
\mathcal L_{\mathbf I}
=\{\mathbf a\in\mathbb C^3:
\mathbf I\cdot\mathbf a=0\}.
\label{eq:115}
\end{equation}
From Eq. \eqref{eq:39} one has
\begin{equation}
\mathbf u
=\frac{\mu\mathbf n-\mathbf I}{D},
\qquad
\mathbf v
=\frac{\mathbf I\times\mathbf n}{D},
\label{eq:116}
\end{equation}
where \(\mu=\mathbf I\cdot\mathbf n\) and \(D=\sqrt{1-\mu^2}\).

Consequently, upon reversal of the momentum,
\begin{equation}
\begin{aligned}
\mathbf u(-\mathbf p)&=\mathbf u(\mathbf p),\\
\mathbf v(-\mathbf p)&=-\mathbf v(\mathbf p).
\end{aligned}
\label{eq:117}
\end{equation}
As the propagation direction varies, Appendix~\ref{sec:B.2.2} gives
\begin{equation}
\begin{aligned}
\operatorname{span}_{\mathbb C}
\{\mathbf u(\mathbf p)\}
&=\mathbb C^3,\\
\operatorname{span}_{\mathbb C}
\{\mathbf v(\mathbf p)\}
&=\mathcal L_{\mathbf I}.
\end{aligned}
\label{eq:118}
\end{equation}
Substituting Eq. \eqref{eq:40} into Eq. \eqref{eq:99}, one obtains
\begin{equation}
M_f=
\begin{pmatrix}
\mathbf U&\mathbf V\\
\mathbf V&-\mathbf U
\end{pmatrix},
\label{eq:119}
\end{equation}
where
\begin{equation}
\begin{aligned}
\mathbf U
&=\int d^3p\,h_f(\mathbf p)\mathbf u(\mathbf p),\\
\mathbf V
&=\int d^3p\,h_f(\mathbf p)\mathbf v(\mathbf p),
\end{aligned}
\label{eq:120}
\end{equation}
and
\[
h_f(\mathbf p)=
\frac{i\sqrt{cp}}{\sqrt2(2\pi\hbar)^{3/2}}\,
f(\mathbf p)\exp\bigl[i(\mathbf p\cdot\mathbf x-cpt)/\hbar\bigr].
\]
According to Eq. \eqref{eq:117}, only the even part of \(h_f\) contributes to \(\mathbf U\) and only its odd part contributes to \(\mathbf V\). Since the factor multiplying \(f\) in \(h_f\) is smooth and nonvanishing in \(\Omega_{\mathrm{reg}}\), the even and odd parts of \(h_f\) can be varied independently in the auxiliary matrix space \eqref{eq:100}. Taking into account Eq. \eqref{eq:118}, we thus have
\begin{equation}
\boxed{
\mathbf U\in\mathbb C^3,\qquad
\mathbf V\in \mathcal L_{\mathbf I}.
}
\label{eq:121}
\end{equation}
That is to say, \(\mathbf U\) and \(\mathbf V\) can assume independently any values in the respective spaces given in Eq. \eqref{eq:121}. The explicit calculation of the linear span is given in Eqs. \eqref{eq:B10}–\eqref{eq:B13}.

To ascertain under what conditions the rank of the matrix \eqref{eq:119} is less than two, let us choose the two helicity eigenspinors as the basis of the intrinsic polarization space and express the local electromagnetic field amplitude in terms of its two chiral components,
\begin{equation}
Z_\pm
=\frac{\boldsymbol{\mathcal E}
\pm i\boldsymbol{\mathcal B}}{\sqrt2}.
\label{eq:122}
\end{equation}
The corresponding constant unitary transformation matrices are, respectively,
\[
L=\frac1{\sqrt2}
\begin{pmatrix}
1&1\\
i&-i
\end{pmatrix},
\qquad
S=\frac1{\sqrt2}
\begin{pmatrix}
1_3&i1_3\\
1_3&-i1_3
\end{pmatrix},
\]
where \(L\) is the transformation matrix employed in Section~\ref{sec:3.2.2}.

A straightforward calculation gives
\begin{equation}
\begin{aligned}
SM_fL
&=
\begin{pmatrix}
\mathbf U+i\mathbf V&0\\
0&\mathbf U-i\mathbf V
\end{pmatrix}\\
&\equiv
\begin{pmatrix}
\mathbf X_+&0\\
0&\mathbf X_-
\end{pmatrix}.
\end{aligned}
\label{eq:123}
\end{equation}
Since \(\mathbf V\in \mathcal L_{\mathbf I}\), the two chiral response vectors \(\mathbf X_\pm\) satisfy
\begin{equation}
\mathbf I\cdot\mathbf X_+
=\mathbf I\cdot\mathbf X_-.
\label{eq:124}
\end{equation}
Conversely, for any two complex three-component vectors \(\mathbf X_+\) and \(\mathbf X_-\) satisfying Eq. \eqref{eq:124}, one obtains, on putting
\[
\mathbf U=\frac{\mathbf X_++\mathbf X_-}{2},
\qquad
\mathbf V=\frac{\mathbf X_+-\mathbf X_-}{2i},
\]
a vector \(\mathbf U\) in \(\mathbb C^3\) and a vector \(\mathbf V\) in \(\mathcal L_{\mathbf I}\). Equation \eqref{eq:124} is therefore the only constraint on the two response vectors in the auxiliary matrix space.

The two local chiral field amplitudes are obtained by multiplying the corresponding response vectors by the helicity amplitudes \(c_+\) and \(c_-\), respectively, as is shown in Eq. \eqref{eq:B16}.

The two columns of the matrix on the right-hand side of Eq. \eqref{eq:123} belong to two mutually orthogonal three-dimensional chiral subspaces. Consequently,
\begin{equation}
\operatorname{rank}M_f<2
\quad\Longleftrightarrow\quad
\mathbf X_+=0\quad\text{or}\quad\mathbf X_-=0.
\label{eq:125}
\end{equation}
When \(\mathbf X_-=0\), it follows from Eq. \eqref{eq:124} and its converse that \(\mathbf X_+\) can assume any value in \(\mathcal L_{\mathbf I}\). Likewise, when \(\mathbf X_+=0\), \(\mathbf X_-\) can assume any value in \(\mathcal L_{\mathbf I}\). The ranges of all the matrices of rank less than two thus span \(\mathcal L_{\mathbf I}\oplus \mathcal L_{\mathbf I}\) in the chiral representation.

Since this subspace is left invariant by \(S^\dagger\), transformation back to the electric and magnetic field components gives
\begin{equation}
\boxed{
\mathcal D_\gamma
=\mathcal L_{\mathbf I}\oplus \mathcal L_{\mathbf I}.
}
\label{eq:126}
\end{equation}
By virtue of Eq. \eqref{eq:108} and the fact that \(\dim \mathcal L_{\mathbf I}=2\), we arrive at
\begin{equation}
\boxed{
\operatorname{Ran}J_{\gamma\mathbf I}
=\mathbb C\mathbf I\oplus\mathbb C\mathbf I.
}
\label{eq:127}
\end{equation}
We have thus shown that for any given Stratton vector a pair of reference vectors satisfying Eq. \eqref{eq:102}, if it exists, can only span the two-dimensional subspace corresponding to the components of the electric and magnetic fields along that vector.

The choice of the two helicity eigenspinors in obtaining Eq. \eqref{eq:123} enables us to take advantage of the orthogonality of the two chiral subspaces in calculating the rank of \(M_f\). For any constant unitary matrix \(V\), one has
\[
\operatorname{rank}(M_fV)=\operatorname{rank}M_f,
\qquad
\operatorname{Ran}(M_fV)=\operatorname{Ran}M_f.
\]
The conclusion \eqref{eq:127} therefore holds equally well for the eigenbasis of any one of the three intrinsic Pauli operators.

\subsubsection{Existence of the local reference subspaces}\label{sec:4.2.4}

Having determined the only possible reference subspace for either particle, we are now in a position to show that the two subspaces so obtained do satisfy Eq. \eqref{eq:102}.

For the electron, let us choose in the subspace \eqref{eq:114} the two orthonormal reference vectors specified by
\begin{equation}
\boxed{
J_e=
\begin{pmatrix}
1_2\\
0
\end{pmatrix}.
}
\label{eq:128}
\end{equation}
It follows immediately from Eq. \eqref{eq:36} that
\begin{equation}
\boxed{
J_e^\dagger W_e(\mathbf p)
=\sqrt{\frac{E_e+mc^2}{2E_e}}\,1_2.
}
\label{eq:129}
\end{equation}
For the photon, let us choose in the subspace \eqref{eq:127} the two orthonormal reference vectors specified by
\begin{equation}
\boxed{
J_{\gamma\mathbf I}
=
\begin{pmatrix}
-\mathbf I&0\\
0&\mathbf I
\end{pmatrix}.
}
\label{eq:130}
\end{equation}
Since \(\mathbf I\cdot\mathbf u=-D\) and \(\mathbf I\cdot\mathbf v=0\) by Eq. \eqref{eq:116}, Eq. \eqref{eq:40} gives
\begin{equation}
\boxed{
J_{\gamma\mathbf I}^\dagger
W_{\gamma\mathbf I}(\mathbf p)
=\sqrt{\frac{1-\mu^2}{2}}\,1_2.
}
\label{eq:131}
\end{equation}
The minus sign in the first reference vector in Eq. \eqref{eq:130} is due to the choice of the orientation of the transverse basis in Eq. \eqref{eq:39}. It ensures that the responses of the two reference components to the corresponding components of the intrinsic spinor have the same phase.

Equations \eqref{eq:129} and \eqref{eq:131} can be written in one and the same form,
\begin{equation}
\boxed{
J^\dagger W(\mathbf p)
=\sqrt{a(\mathbf p)}\,1_2,
}
\label{eq:132}
\end{equation}
where
\begin{equation}
\boxed{
a_e(\mathbf p)=\frac{E_e+mc^2}{2E_e},
\qquad
a_{\gamma\mathbf I}(\mathbf p)=\frac{1-\mu^2}{2}.
}
\label{eq:133}
\end{equation}
Consider first an arbitrary normalized test function \(f\) having a smooth momentum spectrum of compact support in \(\Omega_{\mathrm{reg}}\) and an arbitrary normalized intrinsic spinor \(\chi\). Substituting Eq. \eqref{eq:132} into Eqs. \eqref{eq:99} and \eqref{eq:101}, one obtains
\begin{equation}
\boxed{
Y_{f,\chi}(x)=\Phi_f(x)\chi,
}
\label{eq:134}
\end{equation}
where
\begin{equation}
\Phi_f(x)=
\int\frac{d^3p}{(2\pi\hbar)^{3/2}}\,
s(\mathbf p)\sqrt{a(\mathbf p)}f(\mathbf p)
\exp\bigl[i(\mathbf p\cdot\mathbf x-Et)/\hbar\bigr].
\label{eq:135}
\end{equation}
The point is that the scalar amplitude \(\Phi_f(x)\) is entirely independent of the choice of the intrinsic spinor \(\chi\).

Wherever \(\Phi_f(x)\ne0\), the normalized coherence matrix of the two local reference components is therefore given by
\begin{equation}
\boxed{
\mathcal C_Y(x)
=\frac{Y_{f,\chi}(x)Y_{f,\chi}^\dagger(x)}
{Y_{f,\chi}^\dagger(x)Y_{f,\chi}(x)}
=\chi\chi^\dagger.
}
\label{eq:136}
\end{equation}
Equality of the two normalized coherence matrices gives \(\chi\chi^\dagger=\eta\eta^\dagger\), hence \([\chi]=[\eta]\), even for different \(f\) and \(g\). This proves Eq. \eqref{eq:102}.

For a nonzero local field and an unknown canonical spatial wave function, Appendix~\ref{sec:B.3} proves a stronger statement. The normalized coherence matrix of \emph{all} field components at \(x\) determines the pure intrinsic ray if and only if \(J^\dagger Z(x)\ne0\). Thus, when destructive interference makes \(\Phi_f(x)=0\), access to the remaining components cannot restore this information.

For general wave packets, fix a time \(t_0\). For the electron, \(|s_e|^2a_e\leq1\) implies \(s_e\sqrt{a_e}f\in L^2(d^3p)\) whenever \(f\in L^2(d^3p)\). For the photon, Eq. \eqref{eq:15} gives \(\|Z_\gamma(\cdot,t_0)\|_2^2=\langle H_\gamma\rangle\). Finite mean energy therefore ensures that the full field amplitude is square integrable. More explicitly, Eqs. \eqref{eq:133} and \eqref{eq:135} give for the scalar response of a pure intrinsic polarization state
\[
\begin{aligned}
\|\Phi_f(\cdot,t_0)\|_2^2
&=\int \frac{cp}{2}(1-\mu^2)|f(\mathbf p)|^2\,d^3p\\
&\leq\frac12\langle H_\gamma\rangle .
\end{aligned}
\]
Multiplying Eq. \eqref{eq:132} by \(sfe^{-iEt_0/\hbar}\chi\) and taking the inverse Fourier transform in the Plancherel sense gives Eq. \eqref{eq:134} as an identity in \(L^2(d^3x;\mathbb C^2)\). Equation \eqref{eq:136} then holds for almost every \(\mathbf x\) in the set where \(Y_{f,\chi}(\mathbf x,t_0)\ne0\). In comparing two wave packets, we discard the union of their respective spatial null sets and apply Eq. \eqref{eq:102} where both projections are nonzero.

The scalar multiplier \(s\sqrt a\) is nonzero almost everywhere in momentum space. Hence the set of nonzero reference amplitudes on an equal-time hypersurface has positive spatial measure for any nonzero wave packet. At a spatial zero of the reference projection the normalized coherence matrix is undefined.

Equations \eqref{eq:114} and \eqref{eq:127} establish uniqueness using the pointwise requirement on the test class. Equation \eqref{eq:136} establishes local determination for different \(f\) and \(g\) on the stated domains. It presumes intrinsic purity, which we test in Section~\ref{sec:5}. This completes the proof of Theorem~\ref{thm:2}.

\subsection{Relativistic significance of the two reference subspaces}\label{sec:4.3}

The two reference subspaces have so far been determined by the requirement \eqref{eq:102} and the coherent superpositions of plane waves allowed by the physical constraints. Let us now examine their respective relativistic significance.

\subsubsection{The two positive-energy Dirac spinors of the electron at rest}\label{sec:4.3.1}

According to Eq. \eqref{eq:1}, the Dirac Hamiltonian of the electron at rest is \(H_D(\mathbf0)=mc^2\beta\). It follows from Eqs. \eqref{eq:3} and \eqref{eq:128} that
\begin{equation}
\boxed{
J_eJ_e^\dagger
=\Pi_e(\mathbf0)
=\frac12(1_4+\beta).
}
\label{eq:137}
\end{equation}
That is to say, the reference subspace of the electron determined by Theorem~\ref{thm:2} is precisely the positive-energy eigenspace of the Dirac Hamiltonian at zero momentum.

For an arbitrary positive-energy wave packet of a moving electron, let us write its local Dirac spinor as
\[
\Psi_e(x)=
\begin{pmatrix}
\varphi(x)\\
\zeta(x)
\end{pmatrix}.
\]
The two reference projection amplitudes are then given by
\begin{equation}
\boxed{
Y_e(x)=J_e^\dagger\Psi_e(x)=\varphi(x).
}
\label{eq:138}
\end{equation}
It follows from Eq. \eqref{eq:134} that for an electron in a pure rest-frame spin state,
\begin{equation}
\varphi(x)=\Phi_{e,f}(x)\chi.
\label{eq:139}
\end{equation}
We thus see that even when the momenta of the individual plane waves differ in both magnitude and direction, their coherent superposition retains in the two upper components of the Dirac wave function the rest-frame spin state common to all of them.

It is important to point out that the projection in Eq. \eqref{eq:138} acts on the local Dirac spinor. The foregoing conclusion holds even when the momentum spectrum of the electron wave packet contains no zero-momentum component.

\subsubsection{The two local reference vectors left invariant by Lorentz boosts along the Stratton vector}\label{sec:4.3.2}

For the photon, it follows from Eq. \eqref{eq:130} that
\begin{equation}
\boxed{
J_{\gamma\mathbf I}J_{\gamma\mathbf I}^\dagger
=
\begin{pmatrix}
\mathbf I\mathbf I^{\mathrm T}&0\\
0&\mathbf I\mathbf I^{\mathrm T}
\end{pmatrix}.
}
\label{eq:140}
\end{equation}
Under a Lorentz boost along \(\mathbf I\), the components of the electric and magnetic fields in the direction of the boost remain unchanged,
\begin{equation}
\begin{aligned}
\mathbf I\cdot\boldsymbol{\mathcal E}'
&=\mathbf I\cdot\boldsymbol{\mathcal E},\\
\mathbf I\cdot\boldsymbol{\mathcal B}'
&=\mathbf I\cdot\boldsymbol{\mathcal B}.
\end{aligned}
\label{eq:141}
\end{equation}
Put \(C_{\mathbf I}\mathbf a=\mathbf I\times\mathbf a\). In the passive convention, an infinitesimal boost of rapidity \(\delta\xi\) along \(\mathbf I\) changes the field at the same event by
\begin{equation}
\delta
\begin{pmatrix}
\boldsymbol{\mathcal E}\\
\boldsymbol{\mathcal B}
\end{pmatrix}
=
\delta\xi
\begin{pmatrix}
0&C_{\mathbf I}\\
-C_{\mathbf I}&0
\end{pmatrix}
\begin{pmatrix}
\boldsymbol{\mathcal E}\\
\boldsymbol{\mathcal B}
\end{pmatrix}.
\label{eq:142}
\end{equation}
Since \(\ker C_{\mathbf I}=\mathbb C\mathbf I\), one has
\begin{equation}
\boxed{
\begin{aligned}
\ker
\begin{pmatrix}
0&C_{\mathbf I}\\
-C_{\mathbf I}&0
\end{pmatrix}
&=\mathbb C\mathbf I\oplus\mathbb C\mathbf I\\
&=\operatorname{Ran}J_{\gamma\mathbf I}.
\end{aligned}
}
\label{eq:143}
\end{equation}
It is thus seen that the two local reference vectors of the photon determined by Theorem~\ref{thm:2} span precisely the subspace of electromagnetic field amplitudes left pointwise invariant by all Lorentz boosts along the given Stratton vector. We shall refer to them as the two boost-invariant reference vectors associated with \(\mathbf I\).

Denoting by
\[
\mathcal E_{\mathbf I}
=\mathbf I\cdot\boldsymbol{\mathcal E},
\qquad
\mathcal B_{\mathbf I}
=\mathbf I\cdot\boldsymbol{\mathcal B}
\]
the electric and magnetic field components along \(\mathbf I\), respectively, we have for the two local reference projection amplitudes
\begin{equation}
\boxed{
Y_{\gamma\mathbf I}(x)
=
\begin{pmatrix}
-\mathcal E_{\mathbf I}(x)\\
\mathcal B_{\mathbf I}(x)
\end{pmatrix}.
}
\label{eq:144}
\end{equation}
According to Eq. \eqref{eq:134}, for a photon in a pure intrinsic polarization state specified with the help of the Stratton vector \(\mathbf I\),
\begin{equation}
\boxed{
\begin{pmatrix}
-\mathcal E_{\mathbf I}(x)\\
\mathcal B_{\mathbf I}(x)
\end{pmatrix}
=\Phi_{\gamma\mathbf I,f}(x)\chi.
}
\label{eq:145}
\end{equation}
The coherence properties of the two axial field components thus retain the intrinsic polarization state common to the individual plane waves.

The invariance under Lorentz boosts along \(\mathbf I\) pertains to the two local reference vectors in the space of electromagnetic field values. The spacetime dependence of the wave packet, its momentum spectrum, and the other field components are subject to their respective Lorentz transformation laws.

\subsection{Corollary to \texorpdfstring{Theorem~\ref{thm:2}}{Theorem 2}. Orthogonality and equality of the norms of the projected reference vectors}\label{sec:4.4}

We test the reference subspaces of Theorem~\ref{thm:2} for consistency with the physical bases \eqref{eq:36} and \eqref{eq:40} and hence with the canonical positions of Section~\ref{sec:2}.

\textbf{Corollary.} At every momentum at which the projections are nonvanishing, the orthogonal projections of the two orthonormal reference vectors of either particle onto the corresponding physical subspace are mutually orthogonal and have equal norms. With a consistent choice of the reference basis and its phases, normalization of the two projected vectors reproduces the momentum-dependent basis employed in Section~\ref{sec:2}.

\textbf{Proof.} It follows from Eqs. \eqref{eq:33} and \eqref{eq:132} that
\begin{equation}
\boxed{
\begin{aligned}
J^\dagger\Pi(\mathbf p)J
&=J^\dagger W(\mathbf p)W^\dagger(\mathbf p)J\\
&=a(\mathbf p)1_2.
\end{aligned}
}
\label{eq:146}
\end{equation}
Since \(\Pi^\dagger\Pi=\Pi\), Eq. \eqref{eq:146} can also be written as
\begin{equation}
[\Pi(\mathbf p)J_r]^\dagger
[\Pi(\mathbf p)J_s]
=a(\mathbf p)\delta_{rs}.
\label{eq:147}
\end{equation}
The two projected vectors are therefore mutually orthogonal and the square of the norm of either is equal to \(a(\mathbf p)\) given by Eq. \eqref{eq:133}.

Furthermore, according to Eq. \eqref{eq:132},
\[
\Pi J=W(W^\dagger J)=\sqrt a\,W.
\]
Consequently, wherever \(a(\mathbf p)>0\), one has
\begin{equation}
\boxed{
W_{\mathrm{loc}}(\mathbf p)
\equiv\frac{\Pi(\mathbf p)J}{\sqrt{a(\mathbf p)}}
=W(\mathbf p).
}
\label{eq:148}
\end{equation}
It follows that, in the region of momentum space where both bases are smooth,
\begin{equation}
\boxed{
i\hbar W_{\mathrm{loc}}^\dagger
\nabla_{\mathbf p}W_{\mathrm{loc}}
=\mathbf R_W.
}
\label{eq:149}
\end{equation}
This completes the proof.

Geometrically, Eq. \eqref{eq:146} expresses the condition that the two subspaces be isoclinic \cite{Kribs2021}. It is worthwhile to point out that for \(a>0\), Eq. \eqref{eq:146} alone implies that \(W^\dagger J/\sqrt a\) is a unitary matrix, which may still depend on the momentum. In obtaining Eqs. \eqref{eq:148} and \eqref{eq:149}, use has also been made of the common scalar response \eqref{eq:132} and the consistent choice of the reference basis and its phases.

\subsubsection{Correspondence between different momenta and coherent superposition}\label{sec:4.4.1}

For any two momenta at which the reference projections are nonvanishing, substitution of Eq. \eqref{eq:148} into Eq. \eqref{eq:57} gives
\begin{equation}
\boxed{
K_W(\mathbf p,\mathbf p')
=
\frac{\Pi(\mathbf p)JJ^\dagger\Pi(\mathbf p')}
{\sqrt{a(\mathbf p)a(\mathbf p')}}.
}
\label{eq:150}
\end{equation}
When \(\mathbf p=\mathbf p'\), Eq. \eqref{eq:150} gives the physical projection operator at the momentum under consideration. When \(\mathbf p\ne\mathbf p'\), it gives the correspondence between the physical spinors at different momenta, including the phase relation involved in Eq. \eqref{eq:82}.

Equation \eqref{eq:150} is independent of the basis within the fixed reference subspace, since \((JV)(JV)^\dagger=JJ^\dagger\) for every constant unitary \(V\).

This is the correspondence that preserves the intrinsic state under canonical momentum translations and intertwines polarization operations at the two momenta [Eq. \eqref{eq:82a}].

Let us further examine the interference of plane waves of different momenta. According to Eq. \eqref{eq:132}, one has
\begin{equation}
\boxed{
W^\dagger(\mathbf p)JJ^\dagger W(\mathbf p')
=\sqrt{a(\mathbf p)a(\mathbf p')}\,1_2.
}
\label{eq:152}
\end{equation}
Since the right-hand side of Eq. \eqref{eq:152} is a scalar matrix, the contribution of the interference between any two plane waves to the total intensity of the two reference components is independent of the choice of the common normalized intrinsic spinor \(\chi\).

In fact, from Eq. \eqref{eq:134} one has
\begin{equation}
\boxed{
\begin{aligned}
Y^\dagger Y&=|\Phi_f|^2,\\[1mm]
\frac{YY^\dagger}{Y^\dagger Y}
&=\chi\chi^\dagger,
\qquad Y^\dagger Y\ne0.
\end{aligned}
}
\label{eq:155}
\end{equation}
The total intensity of the two reference components is thus determined entirely by the canonical spatial wave function \(f\), whereas their normalized coherence matrix is determined entirely by the intrinsic spinor \(\chi\).

This is a local relativistic manifestation of the independence of the two kinds of degrees of freedom.

It should be borne in mind that owing to the momentum-dependent factor \(s(\mathbf p)\sqrt{a(\mathbf p)}\) in Eq. \eqref{eq:135}, the scalar amplitude \(\Phi_f\) is in general different from the scalar wave function in the canonical position representation given by Eq. \eqref{eq:19}. The complete local probability density of the electron and the complete local energy density of the photon may still depend on the intrinsic state.

\subsubsection{Independence of the two operator algebras and local determination of the intrinsic state}\label{sec:4.4.2}

In obtaining Eq. \eqref{eq:83c}, a particular transverse basis was employed. The construction of the photon position operator by Dobrski et al. \cite{Dobrski2023} also allows a rotation of the transverse basis about the direction of the momentum through an angle depending on the magnitude of the momentum.

The question now arises as to whether the local properties expressed by Eq. \eqref{eq:155} persist when use is made of such a freedom to specify anew the canonical position and the intrinsic polarization of the photon.

Let \(p_0\) be a positive constant having the dimension of momentum and consider in the same six-component physical space the following choice of the transverse basis,
\begin{equation}
W'(\mathbf p)
=W_{\gamma\mathbf I}(\mathbf p)G_p,
\qquad
G_p=\exp[i(p/p_0)\tau_3].
\label{eq:155a}
\end{equation}
In the linear polarization basis, \(G_p\) is a real orthogonal matrix and commutes with the helicity operator.

Let the canonical position and the intrinsic polarization operators be specified anew in the \(W'\) representation by \(i\hbar\nabla_{\mathbf p}\) and constant matrices \(A\), respectively. Expressed in the original two-component representation, they read
\begin{equation}
\boxed{
\begin{aligned}
\mathbf q'
&=G_p\mathbf qG_p^\dagger
=\mathbf q+\frac{\hbar}{p_0}\mathbf n\tau_3,\\
A'&=G_p A G_p^\dagger,
\qquad A\in M_2(\mathbb C).
\end{aligned}
}
\label{eq:155b}
\end{equation}
Under a change of Berry gauge alone, the original state and operators have representatives \(G_p^\dagger f\chi\), \(G_p^\dagger\mathbf qG_p\) and \(G_p^\dagger A G_p\). The identity \(W'G_p^\dagger f\chi=W_{\gamma\mathbf I}f\chi\) preserves the six-component wave function and its reference projection.

The new specification \eqref{eq:155b}, on the other hand, changes the correspondence between polarization states at different momenta. For one and the same \(f\) and \(\chi\), the wave function
\[
\widetilde\Psi'(\mathbf p)
=W'(\mathbf p)f(\mathbf p)\chi
=W_{\gamma\mathbf I}(\mathbf p)G_p f(\mathbf p)\chi
\]
represents in general a different physical wave packet. The opposite phases acquired by the two helicity basis vectors are explicitly retained in \(W'\).

Common unitary conjugation preserves the mutual commutants. But \(\mathbf q'-\mathbf q\) in Eq. \eqref{eq:155b} has a radial component. No change between fixed real Stratton vectors produces it, since their relative rotation depends only on direction [Eqs. \eqref{eq:87}–\eqref{eq:90}].

The original reference pair still satisfies Eq. \eqref{eq:146} because \(W'W'^\dagger=\Pi\). Its response, however, is
\[
\boxed{
J_{\gamma\mathbf I}^\dagger W'(\mathbf p)
=\sqrt{a_{\gamma\mathbf I}(\mathbf p)}G_p.
}
\]
The equality of the norms of the two orthogonal projected vectors at each momentum does not by itself ensure a common complex scalar response upon coherent superposition of plane waves of different momenta.

In fact, putting
\[
P_\pm=\frac12(1_2\pm\tau_3),
\qquad
\Delta t=\frac{\hbar}{cp_0},
\]
one obtains for the projection of the new wave packet onto the original reference subspace
\[
\begin{aligned}
Y'_{f,\chi}(t,\mathbf x)
={}&\Phi_f(t-\Delta t,\mathbf x)P_+\chi\\
&+\Phi_f(t+\Delta t,\mathbf x)P_-\chi.
\end{aligned}
\]
Though the two helicity components propagate with the same velocity, the opposite momentum-dependent phases give rise to different scalar responses in general.

One may wonder whether it is possible to restore the local determination of the intrinsic state by choosing another pair of fixed reference vectors. Let us show that this is impossible.

Fix a nonsingular direction \(\mathbf n\) and take \(p'=p+\pi p_0/2\). The physical subspace and original basis are identical at \(p\mathbf n\) and \(p'\mathbf n\). Equation \eqref{eq:155a} instead gives \(W'(p'\mathbf n)=iW'(p\mathbf n)\tau_3\). Applying Eq. \eqref{eq:100} to this smooth basis shows that the attainable space contains
\begin{equation}
\boxed{
\begin{aligned}
M_\pm
&=\frac12\left[
W'(p\mathbf n)\mp iW'(p'\mathbf n)
\right]\\
&=W'(p\mathbf n)\frac{1_2\pm\tau_3}{2}.
\end{aligned}
}
\label{eq:155c}
\end{equation}
As is shown in Appendix~\ref{sec:B.1}, both matrices can be realized exactly, up to nonzero scalar factors, by normalized test wave packets having smooth momentum spectra of compact support.

Both matrices are of rank one, each annihilating one of the two helicity components. For the original basis, which is the same at the two momenta, any linear combination of the two basis matrices is either zero or of rank two.

By Eq. \eqref{eq:106}, every pair satisfying Eq. \eqref{eq:102} must obey \(J^\dagger M_+=J^\dagger M_-=0\). Adding gives \(J^\dagger W'(p\mathbf n)=0\) for every nonsingular momentum.

The physical polarization subspaces for all the nonsingular directions together span \(\mathbb C^6\). To see this, consider, for an arbitrary \(\mathbf a\) perpendicular to \(\mathbf n\), the two physical spinors
\[
\begin{pmatrix}
\mathbf a\\
\mathbf n\times\mathbf a
\end{pmatrix},
\qquad
\begin{pmatrix}
\mathbf a\\
-\mathbf n\times\mathbf a
\end{pmatrix}
\]
corresponding to opposite directions of propagation. Taking their sum and difference and varying \(\mathbf n\), one can span separately the whole three-dimensional electric and magnetic field spaces. Consequently, one would have \(J=0\), in contradiction with \(J^\dagger J=1_2\).

We have thus shown that even when the operator algebras of the canonical spatial and intrinsic degrees of freedom are the commutants of each other, there may exist no pair of fixed local reference vectors satisfying Eq. \eqref{eq:48}.

\subsection{A common relativistic principle for the specification of the intrinsic states}\label{sec:4.5}

For the bases specified in Section~\ref{sec:2}, Theorem~\ref{thm:2} and its corollary yield the following common relativistic principle.

\emph{For either particle, there exists a unique fixed two-dimensional subspace of the space of local field values such that, upon projection onto this subspace, the two components of an arbitrary pure intrinsic state have a common complex scalar response to the canonical spatial wave function. With a consistent choice of the reference basis and its phases, the projection amplitude is given by}
\[
\boxed{
Y_{f,\chi}(x)=\Phi_f(x)\chi.
}
\]
\emph{The total projection intensity is independent of the intrinsic state. Wherever \(\Phi_f(x)\ne0\), the normalized coherence matrix determines the intrinsic state completely without any knowledge of the canonical spatial wave function.} For general wave packets satisfying the hypotheses of Theorem~\ref{thm:2}, these local relations hold almost everywhere on each equal-time hypersurface.

The determination of a pure intrinsic state from the local coherence matrix presupposes knowledge of its matrix elements. Experimentally, these elements would have to be inferred from suitable measurements on identically prepared particles.

The positive-energy rest subspace selects the two upper Dirac components in the standard representation. The subspace invariant pointwise under boosts along \(\mathbf I\) selects the axial electric and magnetic components with the conventions of Eqs. \eqref{eq:12} and \eqref{eq:130}. The common scalar response \(\Phi_f\) generally differs from the canonical position wave function.

At every momentum for which \(a(\mathbf p)>0\), the normalized projections of the reference vectors reproduce the physical basis specified in Section~\ref{sec:2}, with the phase convention adopted there. Equations \eqref{eq:149} and \eqref{eq:150} thus verify consistency with both the Berry connection and the prescribed correspondence between momenta.

The uniqueness established here pertains to the local reference subspace for the given specification of the canonical position and the intrinsic degree of freedom. A momentum-independent unitary change of basis within this subspace is permissible. In the case of the photon, the principle holds for any given real unit Stratton vector.


\section{Pure rest-frame spin states and pure intrinsic polarization states}\label{sec:5}

Theorem~\ref{thm:2} identifies a common pure intrinsic state wherever the reference projection is nonzero. We now examine the converse. If that projection lies on a fixed ray throughout the wave packet, must all its plane waves share a pure intrinsic state?

In Section~\ref{sec:2} a pure intrinsic state was characterized by the product form of the two-component momentum-space wave function. We shall now give an alternative physical characterization in terms of the coherence properties of particular local field components and establish the equivalence of the two characterizations.

In what follows, we consider an arbitrary pure state of a single particle, with the canonical position and the intrinsic degree of freedom specified as in Section~\ref{sec:2}. The local field amplitudes and their domains of definition are understood in the same sense as in Theorem~\ref{thm:2}.

\subsection{Local field components of the electron and a pure rest-frame spin state}\label{sec:5.1}

Let \(\varphi(x)\) and \(\zeta(x)\) be the upper and lower two-component spinors, respectively, of the Dirac wave function \(\Psi_e(x)\) in the standard Dirac representation. According to Theorem~\ref{thm:2}, the projection amplitude of the Dirac wave function onto the positive-energy subspace of the electron at rest is given by
\begin{equation}
Y_e(x)=J_e^\dagger\Psi_e(x)
=\varphi(x)
=\begin{pmatrix}
\varphi_1(x)\\
\varphi_2(x)
\end{pmatrix}.
\label{eq:156}
\end{equation}
Let us first examine the relation of the total intensity of these two components to the local relativistic physical quantities of the electron.

Adopting the metric \(g^{\mu\nu}=\operatorname{diag}(1,-1,-1,-1)\) and putting \(\overline\Psi_e=\Psi_e^\dagger\beta\), one obtains from the free Dirac equation and its adjoint,
\[
\begin{aligned}
i\hbar c\gamma^\mu\partial_\mu\Psi_e
&=mc^2\Psi_e,\\
-i\hbar c(\partial_\mu\overline\Psi_e)\gamma^\mu
&=mc^2\overline\Psi_e,
\end{aligned}
\]
the trace of the symmetric energy-momentum tensor,
\begin{equation}
\begin{aligned}
T^\mu{}_\mu
&=\frac{i\hbar c}{2}
\overline\Psi_e\gamma^\mu
\overleftrightarrow{\partial_\mu}\Psi_e\\
&=mc^2\overline\Psi_e\Psi_e\\
&=mc^2\left(
\varphi^\dagger\varphi-\zeta^\dagger\zeta
\right).
\end{aligned}
\label{eq:157}
\end{equation}
Here use has been made of the Belinfante–Rosenfeld symmetric energy-momentum tensor of the free Dirac field given in Eq. (2.22) of Ref. \cite{SperanzaWeickgenannt2021}. The Dirac Lagrangian density vanishes upon use of the free Dirac equation and its adjoint.

On the other hand, the time component of the electron number current is given, according to Eq. \eqref{eq:11}, by
\[
j^0=\varphi^\dagger\varphi+\zeta^\dagger\zeta.
\]
Combining this with Eq. \eqref{eq:157}, one obtains for the total intensity of the two reference components
\begin{equation}
\boxed{
Q_e(x)\equiv Y_e^\dagger Y_e
=\varphi^\dagger\varphi
=\frac12\left(
j^0+\frac{T^\mu{}_\mu}{mc^2}
\right).
}
\label{eq:158}
\end{equation}
It is thus seen that the local probability density and the trace of the energy-momentum tensor together determine \(Q_e\).

To describe the coherence properties of the two reference components, let us introduce
\begin{equation}
\mathbf b_e(x)
=Y_e^\dagger\boldsymbol\sigma Y_e
=\varphi^\dagger\boldsymbol\sigma\varphi.
\label{eq:159}
\end{equation}
The third component \(b_{e3}\) is the difference between the intensities of the two upper components, and the first two components \(b_{e1}\) and \(b_{e2}\) are twice the real and imaginary parts of \(\varphi_1^*\varphi_2\), respectively.

By virtue of the completeness of the Pauli matrices, the normalized coherence matrix of the two upper components is given, wherever \(Q_e(x)\ne0\), by
\begin{equation}
\mathcal C_e(x)
=\frac12\left(
1_2+\frac{\mathbf b_e(x)}{Q_e(x)}
\cdot\boldsymbol\sigma
\right).
\label{eq:162}
\end{equation}
\deftopic{1}{A pure rest-frame spin state of the electron.}
A free positive-energy electron is said to possess a pure rest-frame spin state if, on a complete equal-time hypersurface in a given inertial reference frame, the two upper components of its Dirac wave function specify one and the same complex ray almost everywhere that their total intensity is nonvanishing.

Denoting the time under consideration by \(t_0\), we have
\begin{equation}
\boxed{
[\varphi(\mathbf x,t_0)]=[\chi_e],
\qquad Q_e(\mathbf x,t_0)\ne0,
}
\label{eq:163}
\end{equation}
where \(\chi_e\) is a normalized two-component spinor independent of the spatial position.

According to Eq. \eqref{eq:162}, an equivalent statement is that there exists a real unit axial vector
\[
\mathbf a_e=\chi_e^\dagger\boldsymbol\sigma\chi_e
\]
independent of the spatial position such that
\begin{equation}
\boxed{
\mathbf b_e(\mathbf x,t_0)
=Q_e(\mathbf x,t_0)\mathbf a_e.
}
\label{eq:164}
\end{equation}
The expectation value of the rest-frame spin can then be expressed, wherever \(Q_e(x)\ne0\) on the equal-time hypersurface under consideration, as
\begin{equation}
\boxed{
\langle\mathbf s\rangle
=\frac{\hbar}{2}\mathbf a_e
=\frac{\hbar}{2}\frac{\mathbf b_e(x)}{Q_e(x)}.
}
\label{eq:165}
\end{equation}
It will be shown in Section~\ref{sec:5.3.4} that Eq. \eqref{eq:165} agrees with the quantum-mechanical expectation value of the rest-frame spin operator.

It is worthwhile to point out that owing to the positive-energy constraint, even when the upper two-component spinor specifies one and the same ray throughout the wave packet, the amplitude ratio and relative phase of the two lower components may still vary with the spatial position.

\subsection{Local field components of the photon and a pure intrinsic polarization state}\label{sec:5.2}

For the photon we use the two axial positive-frequency field components in Eq. \eqref{eq:144}. The minus sign multiplying \(\mathcal E_{\mathbf I}\) follows from the orientation of the transverse basis in Eq. \eqref{eq:39}.

\subsubsection{Local energy density and directional stress}\label{sec:5.2.1}

With the normalization convention adopted in Eqs. \eqref{eq:12}–\eqref{eq:14}, let \(T_\gamma^{\mu\nu}\) denote the expectation value of the normally ordered electromagnetic energy-momentum tensor in a one-photon state.

Using the sign convention in which the spatial components of the energy-momentum tensor represent the momentum flux, one has
\begin{equation}
T_\gamma^{00}
=|\boldsymbol{\mathcal E}|^2
+|\boldsymbol{\mathcal B}|^2
\label{eq:167}
\end{equation}
and
\begin{equation}
T_\gamma^{ij}
=\delta_{ij}T_\gamma^{00}
-2\operatorname{Re}\left(
\mathcal E_i^*\mathcal E_j+
\mathcal B_i^*\mathcal B_j
\right).
\label{eq:168}
\end{equation}
Denoting the directional stress along \(\mathbf I\) by
\[
T_\gamma^{II}=I_iI_jT_\gamma^{ij},
\]
one obtains by contracting Eq. \eqref{eq:168} with \(I_iI_j\) the total intensity of the two boost-invariant reference components,
\begin{equation}
\boxed{
\begin{aligned}
Q_{\gamma\mathbf I}(x)
&\equiv Y_{\gamma\mathbf I}^\dagger
Y_{\gamma\mathbf I}\\
&=|\mathcal E_{\mathbf I}|^2
+|\mathcal B_{\mathbf I}|^2\\
&=\frac12\left(T_\gamma^{00}-T_\gamma^{II}\right).
\end{aligned}
}
\label{eq:169}
\end{equation}
A comparison of Eqs. \eqref{eq:158} and \eqref{eq:169} shows that the total intensity of the two reference components of either particle can be determined from local relativistic physical quantities. For the electron, they are the probability density and the trace of the energy-momentum tensor. For the photon, they are the energy density and the directional stress along the Stratton vector.

\subsubsection{Coherence properties of the two axial electromagnetic field components}\label{sec:5.2.2}

Making use of the three intrinsic polarization Pauli operators specified in Eq. \eqref{eq:41}, let us introduce
\begin{equation}
\mathbf b_{\gamma\mathbf I}(x)
=Y_{\gamma\mathbf I}^\dagger
\boldsymbol\tau Y_{\gamma\mathbf I},
\label{eq:170}
\end{equation}
where
\[
\boldsymbol\tau=(\sigma_z,\sigma_x,\sigma_y).
\]
Substituting Eq. \eqref{eq:144} into Eq. \eqref{eq:170} and suppressing the subscript \(\mathbf I\) on the components of \(\mathbf b_{\gamma\mathbf I}\), one obtains
\begin{equation}
\boxed{
\begin{aligned}
b_{\gamma1}
&=|\mathcal E_{\mathbf I}|^2
-|\mathcal B_{\mathbf I}|^2,\\
b_{\gamma2}
&=-2\operatorname{Re}
(\mathcal E_{\mathbf I}^*\mathcal B_{\mathbf I}),\\
b_{\gamma3}
&=-2\operatorname{Im}
(\mathcal E_{\mathbf I}^*\mathcal B_{\mathbf I}).
\end{aligned}
}
\label{eq:171}
\end{equation}
The first component gives the difference between the intensities of the two axial field components. The other two give their complex cross term.

In the same way as Eq. \eqref{eq:162} was obtained, the normalized coherence matrix of the two axial field components is given, wherever \(Q_{\gamma\mathbf I}(x)\ne0\), by
\begin{equation}
\boxed{
\mathcal C_{\gamma\mathbf I}(x)
=\frac12\left(
1_2+
\frac{\mathbf b_{\gamma\mathbf I}(x)}
{Q_{\gamma\mathbf I}(x)}
\cdot\boldsymbol\tau
\right).
}
\label{eq:173}
\end{equation}
Equation \eqref{eq:169} gives the total intensity. To determine the polarization ray completely, one also needs the intensity difference and the complex cross term given in Eq. \eqref{eq:171}.

\deftopic{2}{A pure intrinsic polarization state of the photon.}
A free photon of finite mean energy is said to possess a pure intrinsic polarization state specified with the help of a given real unit Stratton vector \(\mathbf I\) if, on a complete equal-time hypersurface in a given inertial reference frame, the two-component amplitude \eqref{eq:144} specifies one and the same complex ray almost everywhere that its total intensity is nonvanishing.

That is to say, there exists a normalized two-component spinor \(\chi_\gamma\) independent of the spatial position such that
\begin{equation}
\boxed{
\left[
\begin{pmatrix}
-\mathcal E_{\mathbf I}(\mathbf x,t_0)\\
\mathcal B_{\mathbf I}(\mathbf x,t_0)
\end{pmatrix}
\right]=[\chi_\gamma]
}
\label{eq:174}
\end{equation}
almost everywhere that \(Q_{\gamma\mathbf I}(\mathbf x,t_0)\ne0\).

Writing
\[
\chi_\gamma=
\begin{pmatrix}
\alpha_1\\
\alpha_2
\end{pmatrix},
\qquad
|\alpha_1|^2+|\alpha_2|^2=1,
\]
one can express the above condition equivalently as
\begin{equation}
\boxed{
\alpha_1\mathcal B_{\mathbf I}(\mathbf x,t_0)
+\alpha_2\mathcal E_{\mathbf I}(\mathbf x,t_0)
=0.
}
\label{eq:175}
\end{equation}
When \(\alpha_1\alpha_2\ne0\), it follows from Eq. \eqref{eq:175} that wherever \(Q_{\gamma\mathbf I}(\mathbf x,t_0)\ne0\),
\begin{equation}
\frac{\mathcal B_{\mathbf I}(\mathbf x,t_0)}
{\mathcal E_{\mathbf I}(\mathbf x,t_0)}
=-\frac{\alpha_2}{\alpha_1}.
\label{eq:176}
\end{equation}
It is thus seen that the electric and magnetic field components along the given Stratton vector have a definite amplitude ratio and a definite relative phase throughout the wave packet.

Definition~\ref{def:2} also includes the case in which either of the two field components vanishes identically. At the nodes where both components vanish, the linear relation \eqref{eq:175} remains valid without taking their ratio.

The expectation values of the three intrinsic polarization operators can then be expressed, wherever \(Q_{\gamma\mathbf I}(x)\ne0\) on the equal-time hypersurface under consideration, as
\begin{equation}
\boxed{
\langle\boldsymbol\tau\rangle
=\chi_\gamma^\dagger\boldsymbol\tau\chi_\gamma
=\frac{\mathbf b_{\gamma\mathbf I}(x)}
{Q_{\gamma\mathbf I}(x)}.
}
\label{eq:177}
\end{equation}
It will be shown in Section~\ref{sec:5.3.4} that Eq. \eqref{eq:177} agrees with the quantum-mechanical expectation values of the three intrinsic polarization operators.

In particular, the six eigenstates of the three Pauli operators have the local electromagnetic field properties given in Table~\ref{tab:axial}.

\begin{table}[htbp]
\centering
\caption{Axial field components for the six eigenstates of the three Pauli operators.}\label{tab:axial}
\small
\renewcommand{\arraystretch}{1.25}
\begin{tabular}{@{}>{\centering\arraybackslash}m{.21\linewidth}c>{\centering\arraybackslash}m{.22\linewidth}>{\centering\arraybackslash}m{.29\linewidth}@{}}
\toprule
\textbf{Intrinsic polarization operator} & \textbf{Eigenvalue} & \textbf{Intrinsic spinor} & \textbf{Relation between the axial field components}\\ \midrule
\(\tau_1\) & \(+1\) & \((1,0)^{\mathrm T}\) & \(\mathcal B_{\mathbf I}=0\)\\
\(\tau_1\) & \(-1\) & \((0,1)^{\mathrm T}\) & \(\mathcal E_{\mathbf I}=0\)\\
\(\tau_2\) & \(+1\) & \((1,1)^{\mathrm T}/\sqrt2\) & \(\mathcal B_{\mathbf I}=-\mathcal E_{\mathbf I}\)\\
\(\tau_2\) & \(-1\) & \((1,-1)^{\mathrm T}/\sqrt2\) & \(\mathcal B_{\mathbf I}=\mathcal E_{\mathbf I}\)\\
\(\tau_3\) & \(+1\) & \((1,i)^{\mathrm T}/\sqrt2\) & \(\mathcal B_{\mathbf I}=-i\mathcal E_{\mathbf I}\)\\
\(\tau_3\) & \(-1\) & \((1,-i)^{\mathrm T}/\sqrt2\) & \(\mathcal B_{\mathbf I}=i\mathcal E_{\mathbf I}\)\\
\bottomrule
\end{tabular}
\end{table}

For a photon in an eigenstate of the dimensionless helicity operator with eigenvalue \(h=\pm1\), one obtains directly from Eqs. \eqref{eq:4} and \eqref{eq:66}
\begin{equation}
\boldsymbol{\mathcal B}
=-ih\boldsymbol{\mathcal E}.
\label{eq:178}
\end{equation}
Taking the components along \(\mathbf I\) gives \(\mathcal B_{\mathbf I}=-ih\mathcal E_{\mathbf I}\), in agreement with the two eigenstates of \(\tau_3\) listed above. The two helicity eigenstates are thus particular cases of Definition~\ref{def:2}.

It should be pointed out that by the local coherence properties we mean the relation between the two positive-frequency field amplitudes at one and the same spacetime event. For a general nonmonochromatic wave packet, determination of these amplitudes and their relative phase may require time-resolved coherent measurements.

\subsection{A common criterion for the purity of the intrinsic state in terms of local coherence properties}\label{sec:5.3}

\subsubsection{Coherence properties at a single point and over the whole wave packet}\label{sec:5.3.1}

Let \(Y\) stand for the local reference projection amplitude given by either Eq. \eqref{eq:156} or Eq. \eqref{eq:144}, and let \(\boldsymbol\Sigma\) stand for \(\boldsymbol\sigma\) for the electron and \(\boldsymbol\tau\) for the photon. Putting
\begin{equation}
\boxed{
Q(x)=Y^\dagger(x)Y(x),\qquad
\mathbf b(x)=Y^\dagger(x)
\boldsymbol\Sigma Y(x),
}
\label{eq:179}
\end{equation}
one has, by virtue of the Pauli algebra,
\begin{equation}
Y(x)Y^\dagger(x)
=\frac12\left[
Q(x)1_2+\mathbf b(x)\cdot\boldsymbol\Sigma
\right].
\label{eq:180}
\end{equation}
Since the matrix \(Y(x)Y^\dagger(x)\) is of rank one wherever \(Y(x)\ne0\) and vanishes at the nodes, it follows that
\begin{equation}
\boxed{
|\mathbf b(x)|=Q(x).
}
\label{eq:181}
\end{equation}
It is important to notice that Eq. \eqref{eq:181} holds for an arbitrary pure state of a single particle, irrespective of whether its intrinsic state is pure.

Local coherence at a nonzero projection identifies a state already known to be intrinsically pure. Testing that premise requires comparing the reference components throughout the wave packet.

For this purpose, let us introduce the spatially integrated coherence matrix of the two reference components on a complete equal-time hypersurface,
\begin{equation}
\boxed{
C(t)=\int_{\mathbb R^3}
Y(\mathbf x,t)Y^\dagger(\mathbf x,t)\,d^3x.
}
\label{eq:182}
\end{equation}
Putting
\begin{equation}
\begin{aligned}
Q_{\mathrm{tot}}(t)
&=\int Q(\mathbf x,t)\,d^3x,\\
\mathbf b_{\mathrm{tot}}(t)
&=\int\mathbf b(\mathbf x,t)\,d^3x,
\end{aligned}
\label{eq:183}
\end{equation}
one obtains from Eq. \eqref{eq:180}
\begin{equation}
C(t)=\frac12\left[
Q_{\mathrm{tot}}(t)1_2+
\mathbf b_{\mathrm{tot}}(t)\cdot\boldsymbol\Sigma
\right].
\label{eq:184}
\end{equation}
By the triangle inequality and Eq. \eqref{eq:181}, one has
\begin{equation}
\boxed{
\left|\int\mathbf b\,d^3x\right|
\leq\int Q\,d^3x.
}
\label{eq:185}
\end{equation}
The equality holds if and only if all the nonvanishing local vectors \(\mathbf b(x)\) point in one and the same direction almost everywhere.

As will be seen from Eq. \eqref{eq:192}, \(Q_{\mathrm{tot}}=\operatorname{tr}C>0\) for any normalized wave packet under consideration. We may therefore introduce a normalized measure of the coherence of the two reference components over the whole wave packet,
\[
\mathcal V
=\frac{|\mathbf b_{\mathrm{tot}}|}{Q_{\mathrm{tot}}},
\qquad 0\leq\mathcal V\leq1.
\]
Selyem et al. \cite{Selyem2019} made use of spatially integrated Stokes parameters to examine the nonseparability of the spatial and polarization degrees of freedom of vector light fields. Golat et al. \cite{Golat2025} investigated the coherence properties of the electric and magnetic vector fields. Here the spatial integration is performed on the coherence matrix of the two particular local reference components determined by Theorem~\ref{thm:2}. For the photon, these are the components of the electric and magnetic fields along the given Stratton vector.

The relation of the present criterion to the momentum-integrated quantum Stokes operators will be examined in Section~\ref{sec:5.3.4}.

\subsubsection{Theorem~\ref{thm:3} and its proof}\label{sec:5.3.2}

\resulttopic{3}{A common criterion for the purity of the intrinsic state in terms of local coherence properties.}
Consider a free positive-energy electron wave packet or a free one-photon wave packet of finite mean energy, with the canonical position and the intrinsic degree of freedom specified as in Section~\ref{sec:2}. Let \(F(\mathbf p)\) be an arbitrary normalized two-component momentum-space wave function and \(Y(x)\) the corresponding projection amplitude onto the local reference subspace determined in Section~\ref{sec:4}.

The following four conditions are equivalent.

\begin{enumerate}
\item The momentum-space wave function \(F(\mathbf p)\) is of product form with a momentum-independent intrinsic spinor.

\item The nonvanishing local reference projection amplitudes specify one and the same complex ray almost everywhere on a complete equal-time hypersurface.

\item The spatially integrated coherence matrix \(C\) on that hypersurface is of rank one.

\item The equality in Eq. \eqref{eq:185} holds, i.e., \(\mathcal V=1\).
\end{enumerate}

In the first two conditions the existence of a normalized constant spinor and a corresponding scalar amplitude is understood. Whenever these conditions are satisfied, the two spinors specify the same ray, which is also the eigenspace of \(C\) corresponding to its nonzero eigenvalue.

The above equivalence can be expressed as
\begin{equation}
\boxed{
\begin{aligned}
F(\mathbf p)=f(\mathbf p)\chi
&\quad\Longleftrightarrow\quad
Y(\mathbf x,t_0)=\Phi(\mathbf x,t_0)\chi\\
&\quad\Longleftrightarrow\quad
\det C=0\\
&\quad\Longleftrightarrow\quad
\left|\int\mathbf b\,d^3x\right|
=\int Q\,d^3x,
\end{aligned}
}
\label{eq:186}
\end{equation}
where the equalities between wave functions are understood in the almost-everywhere sense.

\textbf{Proof.} Let us start with an arbitrary physical wave function
\begin{equation}
\widetilde\Psi(\mathbf p)
=W(\mathbf p)F(\mathbf p),
\qquad
\int F^\dagger F\,d^3p=1.
\label{eq:187}
\end{equation}
So far no restriction has been imposed on the relation between the two components of \(F(\mathbf p)\).

It follows from Eqs. \eqref{eq:9}, \eqref{eq:13}, and \eqref{eq:132} that the spatial Fourier transform of the local reference projection amplitude is given by
\begin{equation}
\begin{aligned}
\widetilde Y(\mathbf p,t)
&=s(\mathbf p)J^\dagger W(\mathbf p)
F(\mathbf p)\exp(-iEt/\hbar)\\
&=k(\mathbf p)F(\mathbf p)\exp(-iEt/\hbar),
\end{aligned}
\label{eq:188}
\end{equation}
where \(k(\mathbf p)=s(\mathbf p)\sqrt{a(\mathbf p)}\). More explicitly,
\begin{equation}
\boxed{
\begin{aligned}
k_e(\mathbf p)
&=\sqrt{\frac{E_e+mc^2}{2E_e}},\\[1mm]
k_{\gamma\mathbf I}(\mathbf p)
&=i\sqrt{\frac{cp}{2}}
|\mathbf I\times\mathbf n|.
\end{aligned}
}
\label{eq:189}
\end{equation}
According to Eq. \eqref{eq:189}, one has \(1/2<|k_e|^2\leq1\) for the electron. For the photon, the scalar response vanishes only at the origin of momentum space and on the two rays along \(\pm\mathbf I\). Consequently, with respect to the three-dimensional momentum measure \(d^3p\), one has in either case
\begin{equation}
\boxed{
k(\mathbf p)\ne0\quad\text{almost everywhere}.
}
\label{eq:190}
\end{equation}
The common scalar multiplier in Eq. \eqref{eq:188} preserves the intrinsic ray at each momentum at which it is nonvanishing. Equation \eqref{eq:190} ensures that no set of momenta carrying a nonzero probability is lost in the reference projection.

Equation \eqref{eq:190} matters for an ideal discrete spectrum with finite weight on either singular ray. Even with a separately assigned transverse basis, those modes have zero axial response and their polarization escapes the test.

By the Plancherel theorem, one obtains from Eqs. \eqref{eq:182} and \eqref{eq:188}
\begin{equation}
\boxed{
C(t)=
\int |k(\mathbf p)|^2
F(\mathbf p)F^\dagger(\mathbf p)\,d^3p.
}
\label{eq:191}
\end{equation}
For the electron and the photon, respectively, one has
\begin{equation}
\begin{aligned}
&\frac12<\operatorname{tr}C_e\leq1,\\
&0<\operatorname{tr}C_{\gamma\mathbf I}
\leq\frac12\langle H_\gamma\rangle.
\end{aligned}
\label{eq:192}
\end{equation}
The matrix \(C\) is therefore a nonzero positive semidefinite Hermitian matrix of finite trace.

Let us first prove the equivalence of the first three conditions.

If \(F=f\chi\), it follows by taking the inverse Fourier transform of Eq. \eqref{eq:188} that
\[
Y(\mathbf x,t_0)=\Phi_f(\mathbf x,t_0)\chi,
\]
as was shown in Theorem~\ref{thm:2}, where
\begin{equation}
\Phi_f(\mathbf x,t_0)
=\int\frac{d^3p}{(2\pi\hbar)^{3/2}}
k(\mathbf p)f(\mathbf p)
\exp\bigl[i(\mathbf p\cdot\mathbf x-Et_0)/\hbar\bigr].
\label{eq:193}
\end{equation}
At the same instant of time, \(\Phi_f\) and the scalar wave function in the canonical position representation given by Eq. \eqref{eq:19} are the inverse Fourier transforms of \(kf_{t_0}\) and \(f_{t_0}\), respectively, where \(f_{t_0}=\exp(-iEt_0/\hbar)f\). The phase factor arising from the free evolution is to be taken into account in recovering \(f\) from \(\Phi_f\), as is shown in Eq. \eqref{eq:C4}.

For an arbitrary constant two-component spinor \(\eta\), it follows from Eqs. \eqref{eq:182} and \eqref{eq:191} that
\begin{equation}
\boxed{
\begin{aligned}
\eta^\dagger C\eta
&=\int|\eta^\dagger Y(\mathbf x,t_0)|^2d^3x\\
&=\int |k(\mathbf p)|^2
|\eta^\dagger F(\mathbf p)|^2d^3p.
\end{aligned}
}
\label{eq:194}
\end{equation}
Since both integrands are nonnegative and \(k\ne0\) almost everywhere, either integral vanishes if and only if the other vanishes.

Consequently, if \(Y(\mathbf x,t_0)=\Phi(\mathbf x,t_0)\chi\), choosing a normalized spinor \(\eta\) orthogonal to \(\chi\), one has \(\eta^\dagger Y=0\) and hence \(\eta^\dagger F=0\) almost everywhere. The orthogonal complement of \(\eta\) being one-dimensional, we necessarily have
\begin{equation}
\boxed{
F(\mathbf p)=f(\mathbf p)\chi,
\qquad
f(\mathbf p)=\chi^\dagger F(\mathbf p).
}
\label{eq:195}
\end{equation}
The normalization of \(F\) in Eq. \eqref{eq:187} gives
\[
\int|f(\mathbf p)|^2d^3p=1.
\]
Furthermore, if \(Y=\Phi\chi\), one has
\begin{equation}
C=\left(\int|\Phi|^2d^3x\right)
\chi\chi^\dagger,
\label{eq:196}
\end{equation}
which is of rank one since \(\operatorname{tr}C>0\).

Conversely, if \(C\) is of rank one, let \(\eta\) be a normalized eigenvector corresponding to its zero eigenvalue. By virtue of the positive semidefiniteness of \(C\) and Eq. \eqref{eq:194}, one has
\begin{equation}
\boxed{
\begin{aligned}
C\eta=0
&\quad\Longleftrightarrow\quad
\eta^\dagger Y(\mathbf x,t_0)=0
\quad\text{a.e.}\\
&\quad\Longleftrightarrow\quad
\eta^\dagger F(\mathbf p)=0
\quad\text{a.e.}
\end{aligned}
}
\label{eq:197}
\end{equation}
Choosing a normalized spinor \(\chi\) orthogonal to \(\eta\), one obtains
\[
Y=(\chi^\dagger Y)\chi,\qquad
F=(\chi^\dagger F)\chi.
\]
The first three conditions are thus equivalent.

It remains to prove the equivalence of the third and fourth conditions. According to Eq. \eqref{eq:184} and the algebraic properties of the Pauli matrices, one has
\begin{equation}
\boxed{
4\det C
=\left(\int Q\,d^3x\right)^2
-\left|\int\mathbf b\,d^3x\right|^2.
}
\label{eq:198}
\end{equation}
Since \(C\) is a nonzero positive semidefinite matrix, it is of rank one if and only if \(\det C=0\). By virtue of Eq. \eqref{eq:198}, this is precisely the condition for the equality in Eq. \eqref{eq:185} to hold.

This completes the proof of Theorem~\ref{thm:3}.

An independent proof of the purity criterion is given in Appendix~\ref{sec:C.1} by deriving determinant identities involving the relations between the two components at different spatial positions and at different momenta.

\subsubsection{Relativistic expressions for the common coherence criterion}\label{sec:5.3.3}

Substitution of Eqs. \eqref{eq:158} and \eqref{eq:159} for the electron and Eqs. \eqref{eq:169} and \eqref{eq:170} for the photon into Eq. \eqref{eq:185} gives two coherence inequalities expressed entirely in terms of local relativistic physical quantities.

For the electron, one has
\begin{equation}
\boxed{
\left|\int
\varphi^\dagger\boldsymbol\sigma\varphi\,d^3x
\right|
\leq
\frac12\int
\left(j^0+\frac{T^\mu{}_\mu}{mc^2}\right)d^3x.
}
\label{eq:199}
\end{equation}
The equality holds if and only if the electron possesses a pure rest-frame spin state.

For the photon, one has
\begin{equation}
\boxed{
\left|\int
Y_{\gamma\mathbf I}^\dagger
\boldsymbol\tau Y_{\gamma\mathbf I}\,d^3x
\right|
\leq
\frac12\int
\left(T_\gamma^{00}-T_\gamma^{II}\right)d^3x.
}
\label{eq:200}
\end{equation}
The equality holds if and only if the photon possesses a pure intrinsic polarization state specified with the help of the given Stratton vector \(\mathbf I\).

Use the derivative expression \eqref{eq:199} first for smooth Dirac wave packets. For general square-integrable packets use the rest-subspace projection intensity \eqref{eq:158} directly. In either system the intensity may vary freely. Equality holds in Eq. \eqref{eq:185} if and only if all nonzero local vectors \(\mathbf b(x)\) point in the same direction almost everywhere.

Furthermore, the common phase factor arising from the free evolution cancels out in Eq. \eqref{eq:191}. Consequently,
\begin{equation}
\boxed{
C(t)=C(0).
}
\label{eq:201}
\end{equation}
It therefore suffices to examine whether the equality holds on one complete equal-time hypersurface. If it holds, the corresponding pure intrinsic state remains unchanged in the course of free evolution.

\subsubsection{The spatially integrated coherence matrix and the intrinsic density matrix}\label{sec:5.3.4}

Tracing over the canonical spatial degrees of freedom gives
\begin{equation}
\boxed{
\rho_{\mathrm{int}}
=\int F(\mathbf p)F^\dagger(\mathbf p)\,d^3p.
}
\label{eq:202}
\end{equation}
For the photon, it is instructive to compare Eq. \eqref{eq:202} with the effective polarization density matrix of Peres and Terno \cite{PeresTerno2003,PeresTernoQI2003}. Let \(W_{\mathbf I}^{(E)}=(\mathbf u,\mathbf v)\) be the \(3\times2\) matrix formed from the transverse electric polarization vectors in Eq. \eqref{eq:39}. In our normalization the effective density matrix reads
\begin{equation}
\rho_{\mathrm{PT}}
=\int W_{\mathbf I}^{(E)}(\mathbf p)F(\mathbf p)F^\dagger(\mathbf p)
\bigl[W_{\mathbf I}^{(E)}(\mathbf p)\bigr]^\dagger\,d^3p.
\label{eq:PT}
\end{equation}
Equation \eqref{eq:PT} describes polarization measurements referred to fixed Cartesian directions in the laboratory. For a fixed real unit vector \(\mathbf a\), the corresponding effect in the two-component representation is
\[
\bigl[W_{\mathbf I}^{(E)}(\mathbf p)\bigr]^\dagger
\mathbf a\mathbf a^{\mathrm T}
W_{\mathbf I}^{(E)}(\mathbf p).
\]
It depends in general on the direction of the momentum. The effects describing measurements of the intrinsic polarization in the same representation are independent of the momentum. This accounts for the difference in the physical meanings of Eqs. \eqref{eq:202} and \eqref{eq:PT}.

For \(F=f\chi\) with a constant spinor \(\chi\), Eq. \eqref{eq:202} gives a pure intrinsic state. For \(\rho_{\mathrm{PT}}\) to be of rank one, all the vectors \(W_{\mathbf I}^{(E)}(\mathbf p)\chi\) would have to lie on one and the same complex ray almost everywhere with respect to the momentum probability distribution. By transversality, the allowed momenta would then lie in a plane through the origin or on a line, a set of zero three-dimensional measure. Thus a normalizable photon wave packet can have a pure intrinsic polarization even though \(\rho_{\mathrm{PT}}\) is mixed.

Let us now return to the two local reference components of either particle. By Eq. \eqref{eq:191}, the integrated coherence matrix is
\begin{equation}
C=\int w(\mathbf p)
F(\mathbf p)F^\dagger(\mathbf p)\,d^3p,
\label{eq:203}
\end{equation}
where \(w=|k|^2\). For the electron, \(w_e=(E_e+mc^2)/(2E_e)\) follows from the positive-energy constraint. For the photon, \(w_{\gamma\mathbf I}=cp[1-(\mathbf I\cdot\mathbf n)^2]/2\) combines the energy normalization in Eq. \eqref{eq:13} with the axial projection in Eq. \eqref{eq:131}. For a constant spinor \(\eta\),
\begin{equation}
\begin{aligned}
\eta^\dagger\rho_{\mathrm{int}}\eta
&=\int|\eta^\dagger F(\mathbf p)|^2d^3p,\\
\eta^\dagger C\eta
&=\int w(\mathbf p)
|\eta^\dagger F(\mathbf p)|^2d^3p.
\end{aligned}
\label{eq:204}
\end{equation}
Since \(w>0\) almost everywhere, either integral vanishes precisely when \(\eta^\dagger F=0\) almost everywhere. Positivity of both matrices then gives
\begin{equation}
\boxed{
\ker C=\ker\rho_{\mathrm{int}},
\qquad
\operatorname{rank}C
=\operatorname{rank}\rho_{\mathrm{int}}.
}
\label{eq:205}
\end{equation}
The response reweights nonnegative contributions. Thus the integrated intensity in the reference direction \(J\eta\) vanishes exactly when the intrinsic projection onto the normalized spinor \(\eta\) has zero probability.

Furthermore, according to Eq. \eqref{eq:184}, the smaller eigenvalue of \(C\) is given by
\[
\boxed{
\begin{aligned}
&\frac12\left(
\int Q\,d^3x-
\left|\int\mathbf b\,d^3x\right|
\right)\\
&\qquad=
\min_{\eta^\dagger\eta=1}
\int|\eta^\dagger Y|^2d^3x.
\end{aligned}
}
\]
When the coherence inequality \eqref{eq:185} is saturated, there exists precisely one intrinsic ray onto which the probability of projection is zero. The particle therefore possesses a pure intrinsic state orthogonal to that ray. Conversely, for a pure intrinsic state, the probability of projection onto its orthogonal ray vanishes, so that both sides of the above equation vanish.

We thus have
\begin{equation}
\boxed{
\left|\int\mathbf b\,d^3x\right|
=\int Q\,d^3x
\quad\Longleftrightarrow\quad
\operatorname{tr}\rho_{\mathrm{int}}^{\,2}=1.
}
\label{eq:206}
\end{equation}
For a pure intrinsic state, it further follows from Theorem~\ref{thm:3} and Eq. \eqref{eq:205} that almost everywhere that \(Y(x)\ne0\),
\begin{equation}
\boxed{
\frac{Y(x)Y^\dagger(x)}{Y^\dagger(x)Y(x)}
=\frac{C}{\operatorname{tr}C}
=\rho_{\mathrm{int}}
=\chi\chi^\dagger.
}
\label{eq:207}
\end{equation}
Consequently, the expectation values given by Eqs. \eqref{eq:165} and \eqref{eq:177} satisfy, respectively,
\begin{equation}
\begin{aligned}
\langle\mathbf s\rangle
&=\frac{\hbar}{2}
\operatorname{tr}(\rho_{\mathrm{int}}\boldsymbol\sigma),\\
\langle\boldsymbol\tau\rangle
&=\operatorname{tr}(\rho_{\mathrm{int}}\boldsymbol\tau).
\end{aligned}
\label{eq:208}
\end{equation}
For any normalized intrinsic spinor \(\xi\), the quantum-mechanical probability of projection onto the state specified by it is given by
\begin{equation}
\boxed{
\begin{aligned}
\operatorname{Prob}_{\chi}(\xi)
&=\xi^\dagger\rho_{\mathrm{int}}\xi\\
&=\frac{|\xi^\dagger Y(x)|^2}
{Y^\dagger(x)Y(x)}\\
&=|\xi^\dagger\chi|^2.
\end{aligned}
}
\label{eq:209}
\end{equation}
This probability is independent of the canonical spatial wave function. An independent derivation in terms of orthogonal projections onto the corresponding subspaces of physical states is given in Appendix~\ref{sec:C.2}.

Let us next examine the relation of the foregoing results to the momentum-integrated quantum Stokes operators of the photon introduced by Białynicki-Birula \cite{Birula2019}.

With the same choice of the Stratton vector and the same phase convention for the polarization basis vectors, let us denote the expectation value of \(\mathsf S_{j,\mathbf I}^{(1)}\) in Eq. \eqref{eq:83g} simply by \(\langle\widehat{\mathsf S}_j\rangle\). It follows from Eq. \eqref{eq:83e} and the identity \(\operatorname{tr}(\tau_i\tau_j)=2\delta_{ij}\) that
\begin{equation}
\begin{aligned}
\langle\widehat{\mathsf S}_j\rangle
&=\int F^\dagger(\mathbf p)\tau_j
F(\mathbf p)\,d^3p\\
&=\operatorname{tr}(\rho_{\mathrm{int}}\tau_j),\\[1mm]
\rho_{\mathrm{int}}
&=\frac12\left(1_2+\sum_{j=1}^3
\langle\widehat{\mathsf S}_j\rangle\tau_j\right).
\end{aligned}
\label{eq:202a}
\end{equation}
By virtue of the Pauli algebra, one further has
\begin{equation}
\boxed{
\operatorname{tr}\rho_{\mathrm{int}}^{\,2}
=\frac12\left(1+\sum_{j=1}^3
\langle\widehat{\mathsf S}_j\rangle^2\right).
}
\label{eq:202b}
\end{equation}
The three Stokes averages determine the intrinsic density matrix. Their squared sum is unity precisely for a pure intrinsic polarization. By Theorem~\ref{thm:3} this is equivalent to Eq. \eqref{eq:175} for a single constant spinor throughout the wave packet, the electromagnetic counterpart of Eq. \eqref{eq:163} for the upper Dirac components.

To examine the difference between the two matrices for a general intrinsic polarization state, put
\[
v_j=\frac{b_{\mathrm{tot},j}}{Q_{\mathrm{tot}}},
\qquad
\mathcal V=|\mathbf v|.
\]
It follows from Eqs. \eqref{eq:184}, \eqref{eq:203}, and \eqref{eq:83e} that
\begin{equation}
\begin{aligned}
v_j
&=\frac{\operatorname{tr}(C\tau_j)}
{\operatorname{tr}C}\\
&=\frac{
\langle w(\mathbf P)\mathsf S_{j,\mathbf I}^{(1)}\rangle}
{\langle w(\mathbf P)\rangle}.
\end{aligned}
\label{eq:203a}
\end{equation}
Since \(w(\mathbf P)\) commutes with \(\mathsf S_{j,\mathbf I}^{(1)}\), the difference between the two averages can be expressed in terms of their covariance,
\begin{equation}
\boxed{
v_j-\langle\widehat{\mathsf S}_j\rangle
=\frac{
\operatorname{Cov}\!\left(
w(\mathbf P),\mathsf S_{j,\mathbf I}^{(1)}
\right)}
{\langle w(\mathbf P)\rangle},
}
\label{eq:203b}
\end{equation}
where
\[
\operatorname{Cov}(A,B)
=\langle AB\rangle-\langle A\rangle\langle B\rangle.
\]
The expectation values involving \(w(\mathbf P)\) are understood in the sense of quadratic forms. Since \(0\leq w\leq cp/2\), their existence is guaranteed by the finiteness of the mean energy.

The covariance in Eq. \eqref{eq:203b} may be nonvanishing since the two outcomes of an intrinsic polarization measurement may be associated with different conditional momentum distributions. This is compatible with the invariance of the reduced canonical spatial state under an intrinsic unitary transformation expressed by Eq. \eqref{eq:24a}.

The three covariances vanish simultaneously if and only if \(C/\operatorname{tr}C=\rho_{\mathrm{int}}\), which by itself does not imply purity.

For either the electron or the photon, let us denote the normalized spatially integrated coherence matrix by
\[
\overline C=\frac{C}{\operatorname{tr}C}.
\]
According to Eq. \eqref{eq:184}, one has
\[
\overline C
=\frac12\left(1_2+\mathbf v\cdot\boldsymbol\Sigma\right).
\]
Consequently,
\begin{equation}
\boxed{
\operatorname{tr}\overline C^{\,2}
=\frac12\left(1+\mathcal V^2\right).
}
\label{eq:203c}
\end{equation}
By Eq. \eqref{eq:206}, \(\mathcal V=1\) detects purity exactly. For a mixed intrinsic state, the purity given by Eq. \eqref{eq:203c} can differ from \(\operatorname{tr}\rho_{\mathrm{int}}^{\,2}\). From Eqs. \eqref{eq:202} and \eqref{eq:203} the difference of the two normalized matrices is
\begin{equation}
\boxed{
\begin{aligned}
\overline C-\rho_{\mathrm{int}}
&=\frac{1}{\langle w(\mathbf P)\rangle}
\int \bigl[w(\mathbf p)-\langle w(\mathbf P)\rangle\bigr]\\
&\qquad\times F(\mathbf p)F^\dagger(\mathbf p)\,d^3p .
\end{aligned}
}
\label{eq:210}
\end{equation}
As an example, let \(f_1\) and \(f_2\) be two normalized canonical spatial wave functions with disjoint momentum supports and \(\chi_1\) and \(\chi_2\) two orthonormal intrinsic spinors. Consider the coherent superposition
\begin{equation}
F(\mathbf p)
=\frac1{\sqrt2}
\left[
f_1(\mathbf p)\chi_1+
f_2(\mathbf p)\chi_2
\right].
\label{eq:211}
\end{equation}
It follows from Eq. \eqref{eq:202} that
\[
\rho_{\mathrm{int}}=\frac12 1_2.
\]
Putting
\[
w_j=\int w(\mathbf p)|f_j(\mathbf p)|^2d^3p,
\qquad j=1,2,
\]
one obtains in the basis \((\chi_1,\chi_2)\)
\begin{equation}
\frac{C}{\operatorname{tr}C}
=\frac1{w_1+w_2}
\begin{pmatrix}
w_1&0\\
0&w_2
\end{pmatrix}.
\label{eq:212}
\end{equation}
When \(w_1=w_2\), the two normalized matrices are equal, though the intrinsic state is maximally mixed. When \(w_1\ne w_2\), the two matrices are different, and
\[
\operatorname{tr}\overline C^{\,2}
=\frac{w_1^2+w_2^2}{(w_1+w_2)^2}
>\frac12
=\operatorname{tr}\rho_{\mathrm{int}}^{\,2}.
\]
For the photon, the expectation values of the three momentum-integrated quantum Stokes operators vanish in either case, whereas
\[
\mathcal V
=\frac{|w_1-w_2|}{w_1+w_2}
\]
varies with the two mean responses.

The same integrated matrix can correspond to different intrinsic density matrices. The same value of \(\mathcal V\) can also occur at different intrinsic purities [Appendix~\ref{sec:C.3}]. Momentum-resolved data permit removal of the weight before integration [Eq. \eqref{eq:C17}].

For the electron, \(w_e\geq1/2\) ensures that \(\mathcal V\to1\) implies intrinsic purity approaching unity. For the photon, the response near the Stratton axis can be arbitrarily weak. Even a maximally mixed polarization can then give \(\mathcal V\) arbitrarily close to unity. Appendix~\ref{sec:C.3} gives the counterexamples and stability bounds.

\subsection{Coherent superposition of pure intrinsic states with a common choice of basis}\label{sec:5.4}

Let us now examine what happens to the intrinsic state when two wave packets, each possessing a pure intrinsic state, are coherently superposed.

For the two wave packets, we employ one and the same momentum-dependent basis and the same phase convention for its basis vectors. In particular, for the photon, one and the same Stratton vector is employed.

Let \(f_j\) and \(\chi_j\) be normalized canonical spatial wave functions and intrinsic spinors, respectively. For \(c_1c_2\ne0\), consider a nonvanishing coherent superposition
\begin{equation}
\boxed{
F(\mathbf p)
=\frac1{\sqrt N}
\left[
c_1f_1(\mathbf p)\chi_1
+c_2f_2(\mathbf p)\chi_2
\right],
}
\label{eq:214}
\end{equation}
where
\[
N=\|c_1f_1\chi_1+c_2f_2\chi_2\|^2.
\]
According to Eq. \eqref{eq:134} and the principle of superposition, the corresponding local reference projection amplitude is given by
\[
Y(x)=\frac1{\sqrt N}
\left[
c_1\Phi_{f_1}(x)\chi_1+
c_2\Phi_{f_2}(x)\chi_2
\right].
\]
Any change in the constant phase convention for either \(f_j\) or \(\chi_j\) is to be accompanied by a corresponding change in \(c_j\) so as to leave the amplitude of each term unchanged. The direction-dependent phases of the helicity basis vectors are explicitly retained in the physical basis.

Putting
\[
X=(\chi_1,\chi_2),
\qquad
D_c=\operatorname{diag}(c_1,c_2),
\]
one obtains from Eq. \eqref{eq:202}
\begin{equation}
\rho_{\mathrm{int}}
=\frac1N XD_c
\begin{pmatrix}
1&\langle f_2|f_1\rangle\\
\langle f_1|f_2\rangle&1
\end{pmatrix}
D_c^\dagger X^\dagger.
\label{eq:219}
\end{equation}
Making use of the identity
\[
|\det X|^2
=\det(X^\dagger X)
=1-|\chi_1^\dagger\chi_2|^2,
\]
one has
\begin{equation}
\boxed{
\begin{aligned}
\det\rho_{\mathrm{int}}
={}&\frac{|c_1c_2|^2}{N^2}\\
&\times
\left(1-|\langle f_1|f_2\rangle|^2\right)\\
&\times
\left(1-|\chi_1^\dagger\chi_2|^2\right).
\end{aligned}
}
\label{eq:220}
\end{equation}
Since \(c_1c_2\ne0\) and \(N>0\), it follows from the condition for equality in the Cauchy–Schwarz inequality that
\begin{equation}
\boxed{
\begin{aligned}
\det\rho_{\mathrm{int}}=0
\quad\Longleftrightarrow\quad
&[f_1]=[f_2]\\
&\text{or}\quad[\chi_1]=[\chi_2].
\end{aligned}
}
\label{eq:221}
\end{equation}
According to Theorem~\ref{thm:3}, we thus arrive at the following conclusion.

\emph{With a common choice of the momentum-dependent basis, a nonvanishing coherent superposition of two wave packets possessing pure intrinsic states, with both superposition coefficients nonzero, possesses a pure intrinsic state if and only if the two wave packets have either the same canonical spatial ray or the same intrinsic ray.}

It is instructive to examine Eq. \eqref{eq:220} from the point of view of a joint measurement of the two kinds of degrees of freedom.

Choose an arbitrary nondegenerate two-valued intrinsic observable \(\Sigma_{\mathbf b}\) and expand a normalized pure state \(F\) in terms of its eigenspinors given in Eq. \eqref{eq:64}. If the probabilities \(P_+\) and \(P_-\) of the two outcomes \(r=\pm1\) are both nonzero, one can write
\[
F(\mathbf p)
=\sqrt{P_+}f_+(\mathbf p)\chi_+
+\sqrt{P_-}f_-(\mathbf p)\chi_-,
\]
where
\[
f_\pm(\mathbf p)
=\frac{\chi_\pm^\dagger F(\mathbf p)}
{\sqrt{P_\pm}}.
\]
For any canonical spatial projection \(E\), the joint projection \(E\otimes|\chi_r\rangle\langle\chi_r|\) gives the conditional probability
\[
\Pr(E\mid r)=\langle f_r|E|f_r\rangle.
\]
The corresponding conditional canonical spatial states are therefore \(\rho_{\mathrm{can}|r}=|f_r\rangle\langle f_r|\), with the overlap
\[
\operatorname{tr}
\left(\rho_{\mathrm{can}|+}
\rho_{\mathrm{can}|-}\right)
=|\langle f_+|f_-\rangle|^2.
\]
Taking into account the orthogonality of \(\chi_+\) and \(\chi_-\) and making use of the identity
\[
\operatorname{tr}\rho_{\mathrm{int}}^{\,2}
=1-2\det\rho_{\mathrm{int}},
\]
one obtains from Eq. \eqref{eq:220}
\begin{equation}
\boxed{
\begin{aligned}
\operatorname{tr}\rho_{\mathrm{int}}^{\,2}
=1-2P_+P_-\Bigl[1
&-\operatorname{tr}\bigl(
\rho_{\mathrm{can}|+}
\rho_{\mathrm{can}|-}
\bigr)\Bigr].
\end{aligned}
}
\label{eq:221a}
\end{equation}
It is thus seen that when both outcomes have nonzero probabilities, the intrinsic state is pure if and only if the two conditional canonical spatial states are identical. If only one of the two outcomes has a nonzero probability, the intrinsic state is the corresponding pure eigenstate.

Equation \eqref{eq:221a} requires the two outcome probabilities and the overlap of the conditional spatial states from joint statistics. Their momentum distributions alone generally do not determine the intrinsic purity.

Furthermore, even a complete knowledge of the two conditional canonical spatial states and their respective probabilities does not in general determine the phase of the off-diagonal element of the intrinsic density matrix.

\topic{A mixed intrinsic state and the coherence of the whole state.}
Of particular interest is the case in which both the canonical spatial states and the intrinsic states of the two wave packets are mutually orthogonal. When the two wave packets are coherently superposed with equal weights, the resulting state of the particle is still pure, whereas its intrinsic state is maximally mixed,
\begin{equation}
\rho_{\mathrm{int}}=\frac12 1_2.
\label{eq:222}
\end{equation}
More generally, consider the spectral decomposition of an arbitrary mixed state of a two-dimensional intrinsic degree of freedom,
\begin{equation}
\rho_{\mathrm{int}}
=\lambda_1\chi_1\chi_1^\dagger
+\lambda_2\chi_2\chi_2^\dagger,
\label{eq:223}
\end{equation}
where
\[
\chi_i^\dagger\chi_j=\delta_{ij},
\qquad
\lambda_1+\lambda_2=1,
\qquad
\lambda_1,\lambda_2>0.
\]
Choosing any two mutually orthogonal normalized admissible canonical spatial wave functions \(f_1\) and \(f_2\), one can construct a pure state of the particle,
\begin{equation}
\boxed{
\begin{aligned}
F(\mathbf p)
={}&\sqrt{\lambda_1}f_1(\mathbf p)\chi_1\\
&+\exp(i\delta)\sqrt{\lambda_2}
f_2(\mathbf p)\chi_2,
\end{aligned}
}
\label{eq:224}
\end{equation}
where \(\delta\) is an arbitrary given constant phase. Substitution of Eq. \eqref{eq:224} into Eq. \eqref{eq:202} gives Eq. \eqref{eq:223}.

Consequently, any mixed state of a two-dimensional intrinsic degree of freedom can occur as the reduced intrinsic state of a single particle in a pure state formed by coherent superposition.

One may now ask what has become of the relative phase \(\delta\) between the two terms in Eq. \eqref{eq:224}.

Since \(\langle f_1|f_2\rangle=0\), the cross terms in the expectation value of any intrinsic observable \(1\otimes A\) vanish. Consider, however, the joint projection onto the canonical spatial state
\[
g_\alpha
=\frac1{\sqrt2}
\left(f_1+\exp(i\alpha)f_2\right)
\]
and the intrinsic state
\[
\xi_\beta
=\frac1{\sqrt2}
\left(\chi_1+\exp(i\beta)\chi_2\right).
\]
It follows from Eq. \eqref{eq:224} that the probability of such a projection is given by
\begin{equation}
\boxed{
\begin{aligned}
p_\delta(g_\alpha,\xi_\beta)
&=|\langle g_\alpha\otimes\xi_\beta|F\rangle|^2\\
&=\frac14\big[
1+2\sqrt{\lambda_1\lambda_2}\\
&\qquad\quad\times
\cos(\delta-\alpha-\beta)\big].
\end{aligned}
}
\label{eq:227}
\end{equation}
When \(\lambda_1=\lambda_2=1/2\), the intrinsic state is maximally mixed, though the visibility of the interference in the joint projection probability is still equal to unity.

The relative phase \(\delta\) is thus retained in the quantum correlations between the canonical spatial and intrinsic degrees of freedom.

We have seen that the two kinds of degrees of freedom can be manipulated independently of each other, though a particular state of the particle may become nonseparable as a result of coherent superposition.

In the following section, we shall examine how spatial rotations act differently on the rest-frame spin of the electron and the intrinsic polarization of the photon.


\section{Physical meaning of the rest-frame spin and intrinsic polarization}\label{sec:6}

It has been shown that the rest-frame spin of the electron and the intrinsic polarization of the photon are described by one and the same algebra of two-dimensional matrices. Why, then, do the three components of the former constitute an angular momentum, whereas those of the latter do not admit of the same interpretation?

The independence of the two kinds of degrees of freedom allows an arbitrary unitary transformation of the intrinsic state to be carried out independently of the canonical spatial state. Whether an actual spatial rotation can be resolved into two such independent transformations is a further physical question.

To answer this question, let us start with the local manifestations of the two intrinsic degrees of freedom and examine how a spatial rotation acts on the individual plane-wave components of a wave packet.

\subsection{A common local characterization of the two intrinsic degrees of freedom}\label{sec:6.1}

For a pure intrinsic state, Theorems~\ref{thm:2} and~\ref{thm:3} identify the same spinor in momentum space and in the local field,
\begin{equation}
F(\mathbf p)=f(\mathbf p)\chi,
\qquad \chi^\dagger\chi=1,
\label{eq:228}
\end{equation}
\begin{equation}
Y(x)=J^\dagger Z(x)=\Phi_f(x)\chi.
\label{eq:229}
\end{equation}
For the electron and the photon, respectively, the local reference projection amplitudes are given by
\begin{equation}
Y_e=
\begin{pmatrix}
\varphi_1\\
\varphi_2
\end{pmatrix},
\qquad
Y_{\gamma\mathbf I}
=
\begin{pmatrix}
-\mathbf I\cdot\boldsymbol{\mathcal E}\\
\mathbf I\cdot\boldsymbol{\mathcal B}
\end{pmatrix}.
\label{eq:230-231}
\end{equation}
Wherever \(Q=Y^\dagger Y\ne0\), one has
\begin{equation}
\boxed{
\frac{YY^\dagger}{Q}=\chi\chi^\dagger.
}
\label{eq:232}
\end{equation}
Changing \(f\) can redistribute \(Q\) while preserving the normalized coherence matrix. Changing \(\chi\) to \(U\chi\) for a unitary \(U\) conjugates that matrix by \(U\) while preserving \(Q\).

What is the relation of these two independent operations to an actual rotation of the particle wave packet in physical space?

\subsection{The positive-energy constraint and the rest-frame spin of the electron}\label{sec:6.2}

According to Eq. \eqref{eq:36}, the upper two-component spinor of a positive-energy Dirac plane wave is proportional to the rest-frame spinor \(\chi\), whereas the lower two-component spinor involves in addition the factor \(\boldsymbol\sigma\cdot\mathbf p\).

As an example, let us take \(\chi=(1,0)^{\mathrm T}\) and a spherically symmetric canonical spatial wave function \(f(p)\). The corresponding four-component momentum-space wave function is given by
\begin{equation}
\widetilde\Psi_e(\mathbf p)
=
\sqrt{\frac{E_e+mc^2}{2E_e}}\,
f(p)
\begin{pmatrix}
1\\
0\\[1mm]
\displaystyle\frac{cp_z}{E_e+mc^2}\\[2mm]
\displaystyle\frac{c(p_x+ip_y)}{E_e+mc^2}
\end{pmatrix}.
\label{eq:239}
\end{equation}
The spherical function \(f(p)\) carries no azimuthal phase. The factor \(p_x+ip_y=p\sin\theta\,\exp(i\phi)\) in the fourth component arises from the positive-energy constraint. We use it in Section~\ref{sec:7.3.1} to check the partition of axial angular momentum.

For a rotation \(\mathcal R\) through \(\alpha\) about the unit vector \(\mathbf a\), the two spin representations are
\[
D(\mathcal R)=\exp\left(-\frac i2\alpha\mathbf a\cdot\boldsymbol\sigma\right),
\qquad \mathcal D_e(\mathcal R)=\operatorname{diag}\big(D(\mathcal R),D(\mathcal R)\big).
\]
Making use of the identity
\[
D(\mathcal R)
(\boldsymbol\sigma\cdot\mathbf p)
D^\dagger(\mathcal R)
=\boldsymbol\sigma\cdot(\mathcal R\mathbf p)
\]
and the invariance of \(E_e\) under spatial rotations, one obtains from Eq. \eqref{eq:36}
\begin{equation}
\boxed{
\mathcal D_e(\mathcal R)W_e(\mathbf p)
=
W_e(\mathcal R\mathbf p)D(\mathcal R).
}
\label{eq:243}
\end{equation}
Now let \(F_e(\mathbf p)=f(\mathbf p)\chi\) with arbitrary \(f\).

Upon rotation of the whole wave packet, the four-component wave function becomes
\[
\begin{aligned}
\widetilde\Psi'_e(\mathbf p)
&=\mathcal D_e(\mathcal R)
\widetilde\Psi_e(\mathcal R^{-1}\mathbf p)\\
&=W_e(\mathbf p)
f(\mathcal R^{-1}\mathbf p)D(\mathcal R)\chi.
\end{aligned}
\]
Consequently, the transformation of the two-component wave function is given by
\begin{equation}
\boxed{
F'_e(\mathbf p)
=f(\mathcal R^{-1}\mathbf p)
D(\mathcal R)\chi.
}
\label{eq:245}
\end{equation}
It is thus seen that the rest-frame spins of all the plane-wave components undergo one and the same rotation, irrespective of their momenta.

Putting
\begin{equation}
\mathbf s=\frac{\hbar}{2}\boldsymbol\sigma,
\qquad
\overline{\mathbf s}=\chi^\dagger\mathbf s\chi,
\label{eq:246}
\end{equation}
one has
\begin{equation}
\boxed{
\overline{\mathbf s}'=\mathcal R\overline{\mathbf s}.
}
\label{eq:247}
\end{equation}
Furthermore, since
\begin{equation}
\beta W_e(\mathbf p)=W_e(-\mathbf p),
\label{eq:248}
\end{equation}
the rest-frame spin remains unchanged under spatial inversion.

Equations \eqref{eq:247} and \eqref{eq:248} show that the rest-frame spin characterized by the coherence properties of the two upper components of the local Dirac wave function transforms as an axial vector in physical space.

More generally, Eq. \eqref{eq:243} holds for an arbitrary two-component momentum-space wave function of the electron. Denoting by \(T_{\mathcal R}\) the rotation of the canonical spatial state,
\[
(T_{\mathcal R}f)(\mathbf p)
=f(\mathcal R^{-1}\mathbf p),
\]
one has for the spatial rotation operator in the two-component representation
\begin{equation}
\boxed{
\mathcal U_e^{(2)}(\mathcal R)
=T_{\mathcal R}\otimes D(\mathcal R).
}
\label{eq:248a}
\end{equation}
The reduced density matrix of the rest-frame spin therefore transforms according to
\begin{equation}
\rho'_e
=D(\mathcal R)\rho_eD^\dagger(\mathcal R),
\label{eq:248b}
\end{equation}
so that
\begin{equation}
\boxed{
\operatorname{tr}[(\rho'_e)^2]
=\operatorname{tr}(\rho_e^2).
}
\label{eq:248c}
\end{equation}
The purity of the rest-frame spin state is thus invariant under an arbitrary spatial rotation of the electron wave packet, irrespective of whether the original rest-frame spin state is pure or mixed.

In particular, for a moving electron possessing a pure rest-frame spin state, the coherence properties of the two upper components of its Dirac wave function specify a direction in physical space. When the whole electron wave packet is rotated, this direction undergoes the same spatial rotation as the wave packet.

\subsection{The transversality constraint and the intrinsic polarization of the photon}\label{sec:6.3}

\subsubsection{The axial field components, helicity, and intrinsic polarization}\label{sec:6.3.1}

With \(\mu=\mathbf I\cdot\mathbf n\) and \(D=\sqrt{1-\mu^2}\), Eq. \eqref{eq:116} gives
\begin{equation}
\mathbf I\cdot\mathbf u=-D,\qquad
\mathbf I\cdot\mathbf v=0.
\label{eq:251}
\end{equation}
As was shown in Sections~\ref{sec:4} and~\ref{sec:5}, the two axial field components \(-\mathcal E_{\mathbf I}\) and \(\mathcal B_{\mathbf I}\) have a common scalar response \(i\sqrt{cp/2}\,D\) in momentum space. This result holds also for a wave packet having a wide angular spectrum.

According to Eqs. \eqref{eq:171} and \eqref{eq:177}, the three expectation values
\[
\xi_i=\chi^\dagger\tau_i\chi,
\qquad i=1,2,3,
\]
obtained from the coherence properties of the two axial field components specify a point on the Poincaré sphere.

Expressing the intrinsic polarization spinor in terms of the two helicity eigenspinors introduced immediately before Eq. \eqref{eq:66},
\begin{equation}
\chi=c_+\chi_++c_-\chi_-,
\qquad
|c_+|^2+|c_-|^2=1,
\label{eq:259}
\end{equation}
one obtains
\begin{equation}
\boxed{
\begin{aligned}
\xi_1&=2\operatorname{Re}(c_+^*c_-),\\
\xi_2&=2\operatorname{Im}(c_+^*c_-),\\
\xi_3&=|c_+|^2-|c_-|^2.
\end{aligned}
}
\label{eq:260}
\end{equation}
The helicity plays a twofold role. It is the quantum number associated with rotations about the direction of the momentum. At the same time, the dimensionless helicity operator is the third of the three intrinsic polarization Pauli operators.

The first two components in Eq. \eqref{eq:260} describe the coherence properties of the two helicity amplitudes. A knowledge of the probabilities of the two helicities alone leaves their relative phase undetermined whenever both amplitudes are nonvanishing.

The transverse basis specified by the given Stratton vector fixes the relative phase convention for the two helicity basis vectors at different momenta. With this convention, the phase of \(c_+^*c_-\), together with the two helicity probabilities, specifies the intrinsic polarization ray completely whenever both amplitudes are nonvanishing.

\subsubsection{Effect of a spatial rotation on the intrinsic polarization}\label{sec:6.3.2}

Let us now subject the whole photon wave packet to the same spatial rotation \(\mathcal R\) as was considered in Section~\ref{sec:6.2}.

Since both the electric and magnetic fields transform as three-dimensional vectors under proper spatial rotations, the rotation matrix acting on the six-component spinor is given by
\begin{equation}
\mathcal D_\gamma(\mathcal R)
=
\begin{pmatrix}
\mathcal R&0\\
0&\mathcal R
\end{pmatrix}.
\label{eq:261}
\end{equation}
It follows from Eq. \eqref{eq:116} that
\begin{equation}
\begin{aligned}
\mathcal R\mathbf u_{\mathbf I}(\mathbf n)
&=\mathbf u_{\mathcal R\mathbf I}
(\mathcal R\mathbf n),\\
\mathcal R\mathbf v_{\mathbf I}(\mathbf n)
&=\mathbf v_{\mathcal R\mathbf I}
(\mathcal R\mathbf n).
\end{aligned}
\label{eq:262}
\end{equation}
Consequently, the momentum-dependent basis of the photon satisfies
\begin{equation}
\boxed{
\mathcal D_\gamma(\mathcal R)
W_{\gamma\mathbf I}(\mathbf p)
=
W_{\gamma,\mathcal R\mathbf I}
(\mathcal R\mathbf p).
}
\label{eq:263}
\end{equation}
A comparison of Eq. \eqref{eq:263} with Eq. \eqref{eq:243} reveals an essential difference between the transformation properties of the two intrinsic degrees of freedom.

The same momentum-independent spin rotation occurs on the right-hand side of Eq. \eqref{eq:243} for all momenta, whereas the rotation in Eq. \eqref{eq:263} acts also on the directional reference with the help of which the transverse bases at different momenta are specified.

The directional reference employed in the laboratory to specify the intrinsic polarization may either be rotated together with the photon wave packet or be kept fixed.

In fact, the six-component wave function of the rotated photon wave packet is given by
\begin{equation}
\begin{aligned}
\widetilde\Psi'_\gamma(\mathbf p)
&=\mathcal D_\gamma(\mathcal R)
\widetilde\Psi_\gamma(\mathcal R^{-1}\mathbf p)\\
&=W_{\gamma,\mathcal R\mathbf I}(\mathbf p)
f(\mathcal R^{-1}\mathbf p)\chi.
\end{aligned}
\label{eq:264}
\end{equation}
If the Stratton vector is rotated together with the photon wave packet, one has
\begin{equation}
\boxed{
F'_{\gamma,\mathcal R\mathbf I}(\mathbf p)
=f(\mathcal R^{-1}\mathbf p)\chi.
}
\label{eq:265}
\end{equation}
The original pure intrinsic polarization spinor remains unchanged. The corresponding local reference components satisfy
\begin{equation}
Y'_{\gamma,\mathcal R\mathbf I}(\mathbf x,t)
=
Y_{\gamma\mathbf I}
(\mathcal R^{-1}\mathbf x,t).
\label{eq:266}
\end{equation}
The situation is different if the intrinsic polarization of the rotated photon wave packet is still specified with the help of the original Stratton vector \(\mathbf I\) fixed in the laboratory.

According to the transformation between two complete orthonormal sets of plane-wave states discussed in Section~\ref{sec:3}, let us put
\begin{equation}
\begin{aligned}
G_{\mathcal R,\mathbf I}(\mathbf n)
&=
W_{\gamma\mathbf I}^\dagger(\mathbf p)
W_{\gamma,\mathcal R\mathbf I}(\mathbf p)\\
&=\exp[-i\hat\lambda
\vartheta_{\mathcal R,\mathbf I}(\mathbf n)],
\end{aligned}
\label{eq:267}
\end{equation}
where \(\vartheta_{\mathcal R,\mathbf I}(\mathbf n)\) is the oriented angle of rotation from the transverse basis specified by \(\mathbf I\) to that specified by \(\mathcal R\mathbf I\) at the same direction of propagation.

It follows from Eq. \eqref{eq:264} that
\begin{equation}
\boxed{
F'_{\gamma\mathbf I}(\mathbf p)
=
f(\mathcal R^{-1}\mathbf p)
\exp\bigl[-i\hat\lambda
\vartheta_{\mathcal R,\mathbf I}(\mathbf n)\bigr]
\chi.
}
\label{eq:268}
\end{equation}
This is the transformation law of the photon wave function corresponding to Eq. \eqref{eq:245} for the electron.

In general, the two-dimensional unitary matrix in Eq. \eqref{eq:268} depends on the direction of the momentum. Consequently, one and the same spatial rotation may act differently on the intrinsic polarizations of plane waves propagating in different directions.

Substituting Eq. \eqref{eq:259} into Eq. \eqref{eq:268}, one obtains
\begin{equation}
\begin{aligned}
F'_{\gamma\mathbf I}(\mathbf p)
=f(\mathcal R^{-1}\mathbf p)
\big[
&c_+\exp\bigl[-i\vartheta_{\mathcal R,\mathbf I}(\mathbf n)\bigr]
\chi_+\\
+{}&c_-\exp\bigl[i\vartheta_{\mathcal R,\mathbf I}(\mathbf n)\bigr]
\chi_-
\big].
\end{aligned}
\label{eq:269}
\end{equation}
The two helicity amplitudes acquire rotation phases equal in magnitude and opposite in sign.

It was pointed out by Lindner, Peres, and Terno \cite{Lindner2003} that the phases acquired by the helicity amplitudes under a spatial rotation are in general momentum dependent, so that the reduced helicity density matrix before the rotation is in general insufficient to determine the corresponding matrix after the rotation.

Let us examine under what conditions the intrinsic polarization of a photon wave packet remains pure when the Stratton vector is kept fixed.

For a pure intrinsic polarization state with \(c_+c_-\ne0\), the ratio of the two helicity amplitudes in Eq. \eqref{eq:269} gives the condition for the rotated wave packet to remain intrinsically pure with respect to the original Stratton vector. This occurs if and only if
\begin{equation}
\boxed{
\exp\bigl[2i\vartheta_{\mathcal R,\mathbf I}(\mathbf n)\bigr]
=\text{const.}
}
\label{eq:270}
\end{equation}
almost everywhere with respect to the momentum probability distribution of the rotated wave packet.

To see the physical significance of this condition, let us write \(\vartheta(\mathbf n)\) for \(\vartheta_{\mathcal R,\mathbf I}(\mathbf n)\) and put
\begin{equation}
\Gamma_{\mathcal R,\mathbf I}
=
\int
|f(\mathcal R^{-1}\mathbf p)|^2
\exp\bigl[-2i\vartheta(\mathbf n)\bigr]\,d^3p.
\label{eq:270a}
\end{equation}
It follows from Eqs. \eqref{eq:202} and \eqref{eq:269} that in the helicity basis the reduced intrinsic polarization density matrix of the rotated photon wave packet is given by
\begin{equation}
\boxed{
\rho'_{\mathbf I}
=
\begin{pmatrix}
|c_+|^2&
c_+c_-^*\Gamma_{\mathcal R,\mathbf I}\\
c_-c_+^*\Gamma_{\mathcal R,\mathbf I}^*&
|c_-|^2
\end{pmatrix}.
}
\label{eq:270b}
\end{equation}
For \(c_+c_-\ne0\), Eq. \eqref{eq:269} gives \(P_\pm=|c_\pm|^2\) and identical conditional momentum densities \(|f(\mathcal R^{-1}\mathbf p)|^2\). The opposite helicity phases enter the conditional overlap in Eq. \eqref{eq:221a},
\[
\begin{aligned}
&\operatorname{tr}\bigl(
\rho'_{\mathrm{can}|+}
\rho'_{\mathrm{can}|-}
\bigr)\\
&\quad=
\left|\int |f(\mathcal R^{-1}\mathbf p)|^2
\exp\bigl[-2i\vartheta(\mathbf n)\bigr]\,d^3p\right|^2\\
&\quad=|\Gamma_{\mathcal R,\mathbf I}|^2.
\end{aligned}
\]
Substitution into Eq. \eqref{eq:221a} gives
\begin{equation}
\boxed{
\operatorname{tr}[(\rho'_{\mathbf I})^2]
=
1-2|c_+c_-|^2
(1-|\Gamma_{\mathcal R,\mathbf I}|^2).
}
\label{eq:270c}
\end{equation}
Since Eq. \eqref{eq:270a} is a probability-weighted average of complex numbers of unit modulus, its modulus is equal to unity if and only if Eq. \eqref{eq:270} is satisfied.

We thus see that even when the two conditional momentum probability distributions are identical, the direction-dependent relative phase may render the two conditional canonical spatial rays different and hence reduce the purity of the intrinsic polarization with respect to a fixed Stratton vector. The state of the photon as a whole remains pure.

If only one of the two helicities is present, a spatial rotation preserves the corresponding helicity ray, and Eq. \eqref{eq:270c} also gives a purity of unity. The rotation phase acquired by the helicity amplitude nevertheless enters into the coherent superposition of plane waves of different momenta.

\topic{Condition for the preservation of a pure intrinsic polarization state}
For a square-integrable wave packet in the three-dimensional momentum space, a more definite conclusion can be drawn from Eq. \eqref{eq:270}.

Let \(\mathbf I'=\mathcal R\mathbf I\). According to Eqs. \eqref{eq:116} and \eqref{eq:267}, the angle between the two transverse bases satisfies
\begin{equation}
\boxed{
\begin{aligned}
\cos\vartheta
&=\frac{\mathbf I\cdot\mathbf I'
-(\mathbf I\cdot\mathbf n)
(\mathbf I'\cdot\mathbf n)}
{DD'},\\
\sin\vartheta
&=\frac{\mathbf n\cdot(\mathbf I\times\mathbf I')}
{DD'},
\end{aligned}
}
\label{eq:270d}
\end{equation}
where \(D'=|\mathbf I'\times\mathbf n|\).

For nonparallel references choose coordinates with \(\mathbf I=\mathbf e_z\), \(\mathbf I'=a\mathbf e_z+b\mathbf e_x\), \(b>0\), and \(\mathbf n=(\sin\theta\cos\phi,\sin\theta\sin\phi,\cos\theta)\). For any constant \(\vartheta_0\), \(\exp(2i\vartheta)=\exp(2i\vartheta_0)\) is equivalent to \(\sin(\vartheta-\vartheta_0)=0\). Away from the singular directions Eq. \eqref{eq:270d} then gives
\begin{equation}
\begin{aligned}
&b\cos\vartheta_0\sin\phi
+b\cos\theta\sin\vartheta_0\cos\phi\\
&\qquad-a\sin\theta\sin\vartheta_0=0.
\end{aligned}
\label{eq:270e}
\end{equation}
For any fixed polar angle \(\theta\) for which \(\cos\theta\ne0\), the coefficients of \(\sin\phi\) and \(\cos\phi\) in Eq. \eqref{eq:270e} cannot vanish simultaneously. Consequently, there are at most two values of \(\phi\) satisfying Eq. \eqref{eq:270e} in the interval \(0\leq\phi<2\pi\).

Since the equator \(\cos\theta=0\) itself is of zero solid angle, it follows by integration over the polar angle that
\begin{equation}
\boxed{
\int_{\{\mathbf n:\,
\exp\bigl[2i\vartheta(\mathbf n)\bigr]
=\exp(2i\vartheta_0)\}}
d\Omega=0
}
\label{eq:270f}
\end{equation}
for any given \(\vartheta_0\).

A normalized square-integrable wave function cannot concentrate its momentum probability on this null set. Thus \(|\Gamma_{\mathcal R,\mathbf I}|<1\) for \(\mathbf I'\ne\pm\mathbf I\). For \(\mathbf I'=\pm\mathbf I\) the matrix in Eq. \eqref{eq:267} is respectively \(1_2\) or \(-1_2\). The latter adds a common phase of \(\pi\) and leaves the ray unchanged.

Taking into account Eq. \eqref{eq:270c}, we thus arrive at the following necessary and sufficient condition for the preservation of a pure intrinsic polarization state under a spatial rotation with the Stratton vector kept fixed,
\begin{equation}
\boxed{
\begin{aligned}
\operatorname{tr}[(\rho'_{\mathbf I})^2]=1
\quad\Longleftrightarrow\quad
&c_+c_-=0\\
&\text{or}\quad
\mathcal R\mathbf I=\pm\mathbf I.
\end{aligned}
}
\label{eq:270g}
\end{equation}
That is to say, for a photon wave packet possessing a pure intrinsic polarization state with both helicity amplitudes nonvanishing, any spatial rotation that changes the direction of the Stratton axis necessarily reduces the purity of the intrinsic polarization with respect to the original Stratton vector.

In obtaining Eq. \eqref{eq:270g}, no assumption has been made concerning the smoothness or the angular extent of the momentum spectrum. The result holds even when the momentum spectrum is confined to an arbitrarily small solid angle, provided that the wave function is square integrable with respect to \(d^3p\).

For an ideal plane wave or a singular angular spectrum, the zero-solid-angle argument leading to Eq. \eqref{eq:270g} does not in general apply. Equation \eqref{eq:270} remains the corresponding criterion for a state with both helicities present, whenever the transverse bases are defined on the occupied directions.

Two particular rotations deserve further consideration.

\topic{(i) Rotation about the Stratton vector}
For \(\mathcal R\mathbf I=\mathbf I\) and \(\mathbf n\ne\pm\mathbf I\), Eq. \eqref{eq:267} gives
\begin{equation}
G_{\mathcal R,\mathbf I}(\mathbf n)=1_2.
\label{eq:271}
\end{equation}
Consequently,
\begin{equation}
\boxed{
F'_{\gamma\mathbf I}(\mathbf p)
=f(\mathcal R^{-1}\mathbf p)\chi.
}
\label{eq:272}
\end{equation}
A spatial rotation about the given Stratton vector thus leaves the original pure intrinsic polarization spinor unchanged.

This property can also be understood directly from Eq. \eqref{eq:230-231}. Upon rotation of the photon wave packet about \(\mathbf I\), the spatial distributions of the electric and magnetic field components along \(\mathbf I\) are rotated together, leaving their mutual coherence properties unchanged.

\topic{(ii) Rotation about the direction of the momentum of a plane wave}
For a plane wave with \(\mathbf n\ne\pm\mathbf I\), a rotation through \(\alpha\) about its momentum leaves \(\mathbf n\) fixed and rotates the transverse basis through \(\alpha\). Hence
\begin{equation}
\boxed{
\chi'=\exp(-i\alpha\hat\lambda)\chi.
}
\label{eq:273}
\end{equation}
It follows from Eq. \eqref{eq:260} that
\begin{equation}
\begin{aligned}
\xi'_1+i\xi'_2
&=\exp(2i\alpha)(\xi_1+i\xi_2),\\
\xi'_3&=\xi_3.
\end{aligned}
\label{eq:274}
\end{equation}
A rotation through an angle \(\alpha\) about the direction of the momentum thus corresponds to a rotation through an angle \(2\alpha\) about the third axis of the Poincaré sphere.

For the two helicity eigenstates, Eq. \eqref{eq:273} gives
\begin{equation}
\boxed{
\chi_\pm'=\exp(\mp i\alpha)\chi_\pm.
}
\label{eq:275}
\end{equation}
For an ideal plane wave along \(\pm\mathbf I\), Eq. \eqref{eq:39} requires a separately assigned right-handed transverse frame. Equations \eqref{eq:273}–\eqref{eq:275} still apply to rotations about the momentum, but Eq. \eqref{eq:271} does not apply on the axis.

\subsubsection{Dependence of the purity of the intrinsic polarization on the directional reference under spatial rotations}\label{sec:6.3.3}

To see more directly how a spatial rotation may affect the local coherence properties of the electromagnetic field, let us consider a photon wave packet for which
\[
\mathbf I=\mathbf e_z,
\qquad
\chi=
\begin{pmatrix}1\\0\end{pmatrix}.
\]
Rotate the whole wave packet through an angle \(\pi/2\) about the \(y\) axis so that \(\mathcal R\mathbf I=\mathbf e_x\). Suppose that the momentum spectrum of the rotated wave packet occupies two finite angular regions about the directions
\begin{equation}
\mathbf n_1=\mathbf e_y,
\qquad
\mathbf n_2=
\frac{\mathbf e_x+\mathbf e_z}{\sqrt2}.
\label{eq:276}
\end{equation}
For the first direction of propagation, one has from Eq. \eqref{eq:116}
\[
\mathbf u_{\mathbf e_x}
=\mathbf v_{\mathbf e_z}=-\mathbf e_x,
\]
so that
\begin{equation}
G_{\mathcal R,\mathbf e_z}(\mathbf n_1)\chi
=
\begin{pmatrix}0\\1\end{pmatrix}.
\label{eq:277}
\end{equation}
For the second direction of propagation, one has
\[
\mathbf u_{\mathbf e_x}=-\mathbf u_{\mathbf e_z},
\qquad
\mathbf v_{\mathbf e_x}=-\mathbf v_{\mathbf e_z},
\]
and hence
\begin{equation}
G_{\mathcal R,\mathbf e_z}(\mathbf n_2)\chi
=
-\begin{pmatrix}1\\0\end{pmatrix}.
\label{eq:278}
\end{equation}
The two spinors are orthogonal to each other. By continuity, the two angular regions can be chosen sufficiently small but finite so that the polarization rays belonging to different regions are distinct.

The intrinsic polarization of the rotated wave packet is therefore mixed with respect to the fixed Stratton vector \(\mathbf e_z\), whereas it remains in the original pure state with respect to the rotated Stratton vector \(\mathbf e_x\).

\topic{Local reference components and the purity of the intrinsic polarization}
Let \(\mathcal U_\gamma(\mathcal R)\) denote the operator for a spatial rotation acting on a physical photon state \(\Psi\) and \(Y_{\gamma\mathbf I}[\Psi]\) the two local reference components given by Eq. \eqref{eq:230-231}.

Since
\[
\begin{aligned}
\boldsymbol{\mathcal E}'(\mathbf x,t)
&=\mathcal R\boldsymbol{\mathcal E}
(\mathcal R^{-1}\mathbf x,t),\\
\boldsymbol{\mathcal B}'(\mathbf x,t)
&=\mathcal R\boldsymbol{\mathcal B}
(\mathcal R^{-1}\mathbf x,t),
\end{aligned}
\]
one obtains
\begin{equation}
\boxed{
\begin{aligned}
&Y_{\gamma\mathbf I}
[\mathcal U_\gamma(\mathcal R)\Psi](\mathbf x,t)\\
&\quad=Y_{\gamma,\mathcal R^{-1}\mathbf I}
[\Psi](\mathcal R^{-1}\mathbf x,t).
\end{aligned}
}
\label{eq:278a}
\end{equation}
Replacing \(\mathbf I\) by \(\mathcal R\mathbf I\) in Eq. \eqref{eq:278a}, one finds that
\begin{equation}
Y_{\gamma\mathbf I}[\Psi](\mathbf x,t)
=\Phi(\mathbf x,t)\chi
\label{eq:278b}
\end{equation}
implies
\begin{equation}
\begin{aligned}
&Y_{\gamma,\mathcal R\mathbf I}
[\mathcal U_\gamma(\mathcal R)\Psi](\mathbf x,t)\\
&\quad=\Phi(\mathcal R^{-1}\mathbf x,t)\chi.
\end{aligned}
\label{eq:278c}
\end{equation}
This verifies Eq. \eqref{eq:266} directly from the transformation law of the local electromagnetic field.

When the directional reference is kept fixed, Eq. \eqref{eq:278a} involves the components of the original electromagnetic field along \(\mathcal R^{-1}\mathbf I\). Equation \eqref{eq:278b} does not guarantee that these two components have a common complex scalar amplitude.

In the example considered above, the two plane waves propagating in the central directions \eqref{eq:276} have only an electric field reference component along the rotated \(x\) axis. Along the fixed \(z\) axis, the first has only a magnetic field reference component and the second only an electric field reference component. The relative phase of these two components varies with the spatial position.

For the wave packet of finite angular width, the two angular regions cannot share a common intrinsic polarization ray with respect to the fixed \(z\) axis, as is seen from Eqs. \eqref{eq:277} and \eqref{eq:278} and the continuity of the transverse bases.

\topic{Rotational covariance of the intrinsic density matrix and operator algebra}
Equation \eqref{eq:263} holds for both columns of the transverse basis. Consequently, for an arbitrary two-component momentum-space wave function, including one for which the intrinsic polarization state is mixed, one has
\[
\begin{aligned}
&F_{\gamma,\mathcal R\mathbf I}
[\mathcal U_\gamma(\mathcal R)\Psi](\mathbf p)\\
&\quad=F_{\gamma\mathbf I}
[\Psi](\mathcal R^{-1}\mathbf p).
\end{aligned}
\]
Denoting by \(\rho_{\mathbf I}[\Psi]\) the reduced intrinsic polarization density matrix specified with the help of \(\mathbf I\), one obtains by integration over momentum space
\begin{equation}
\boxed{
\begin{aligned}
\rho_{\mathcal R\mathbf I}
[\mathcal U_\gamma(\mathcal R)\Psi]
&=\rho_{\mathbf I}[\Psi],\\
\rho_{\mathbf I}
[\mathcal U_\gamma(\mathcal R)\Psi]
&=\rho_{\mathcal R^{-1}\mathbf I}[\Psi].
\end{aligned}
}
\label{eq:278d}
\end{equation}
Thus a single reduced intrinsic polarization density matrix at fixed \(\mathbf I\) does not in general obey a closed transformation law under spatial rotations. The family of matrices parametrized by \(\mathbf I\) does obey such a law.

In particular, all the Stratton vectors with respect to which a given photon wave packet possesses a pure intrinsic polarization state are rotated together with the wave packet. The existence of such a directional reference is therefore invariant under spatial rotations.

Let \(M\) be an arbitrary constant two-dimensional matrix. The corresponding operators on the physical Hilbert spaces of the electron and photon are represented in momentum space by
\[
\begin{aligned}
A_e(M)&=W_eMW_e^\dagger,\\
A_{\mathbf I}(M)&=
W_{\gamma\mathbf I}MW_{\gamma\mathbf I}^\dagger,
\end{aligned}
\]
respectively.

It follows from Eqs. \eqref{eq:243} and \eqref{eq:263} that
\begin{equation}
\boxed{
\begin{aligned}
&\mathcal U_e(\mathcal R)
A_e(M)\mathcal U_e^\dagger(\mathcal R)\\
&\quad=A_e\bigl(
D(\mathcal R)MD^\dagger(\mathcal R)
\bigr),\\[1mm]
&\mathcal U_\gamma(\mathcal R)
A_{\mathbf I}(M)\mathcal U_\gamma^\dagger(\mathcal R)\\
&\quad=A_{\mathcal R\mathbf I}(M).
\end{aligned}
}
\label{eq:278e}
\end{equation}
In the helicity basis, Eq. \eqref{eq:202} takes the form considered by Lindner et al. \cite{Lindner2003}, who questioned the physical usefulness of the reduced helicity density matrix on account of the momentum dependence of the rotation phases. Let \(M\) be a two-dimensional effect, \(0\leq M\leq 1_2\). The probability of the corresponding outcome of an intrinsic polarization measurement is
\[
\langle\Psi|A_{\mathbf I}(M)|\Psi\rangle
=\operatorname{tr}\bigl(\rho_{\mathbf I}[\Psi]M\bigr).
\]
According to Eqs. \eqref{eq:278d} and \eqref{eq:278e}, this probability remains unchanged when the wave packet and the directional reference are rotated together. For a given \(\mathbf I\), the reduced density matrix thus determines all the intrinsic polarization probabilities, though it does not in general determine their values after a rotation of the wave packet alone.

Denote the algebras of all such operators by \(\mathfrak A_e\) and \(\mathfrak A_{\gamma\mathbf I}\), respectively.

Since \(D(\mathcal R)\) is independent of the momentum, the whole algebra of the rest-frame spin operators of the electron is invariant as a set under spatial rotations,
\begin{equation}
\boxed{
\mathcal U_e(\mathcal R)
\mathfrak A_e
\mathcal U_e^\dagger(\mathcal R)
=\mathfrak A_e.
}
\label{eq:278f}
\end{equation}
For the photon, the whole algebra of the intrinsic polarization operators is rotated together with the Stratton vector specifying it.

\topic{A change of the Berry gauge and a new specification of the two kinds of degrees of freedom}
In Eq. \eqref{eq:268} the wave packet actually rotates. We use the same basis \(W_{\gamma\mathbf I}\) before and after the rotation, so the purity can change within a single Berry gauge.

Let us now keep the physical photon state unchanged and employ a new transverse basis \(W_{\gamma\mathbf I'}=W_{\gamma\mathbf I}G\), where \(G=\exp(-i\hat\lambda\vartheta)\), as in Eqs. \eqref{eq:88} and \eqref{eq:89}.

For brevity, we write \(\mathbf q_{\mathbf I}\) for the canonical position \(\mathbf q_{\gamma\mathbf I}\) given by Eq. \eqref{eq:43} and use a superscript in parentheses to indicate the basis in which an operator is represented.

According to Eq. \eqref{eq:92}, the expansion coefficients of the same photon state in the new basis are \(G^\dagger F_{\mathbf I}\). The original canonical position and intrinsic polarization operators are represented in the new basis by
\begin{equation}
\begin{aligned}
\mathbf q_{\mathbf I}^{(\mathbf I')}
&=G^\dagger\mathbf qG\\
&=\mathbf q+\hbar\hat\lambda
\nabla_{\mathbf p}\vartheta,\\
A_{\mathbf I}^{(\mathbf I')}(M)
&=G^\dagger MG,
\qquad
\mathbf q=i\hbar\nabla_{\mathbf p}.
\end{aligned}
\label{eq:278g}
\end{equation}
Consequently,
\begin{equation}
[G^\dagger q_jG,G^\dagger MG]
=G^\dagger[q_j,M]G=0.
\label{eq:278h}
\end{equation}
A Berry gauge transformation of the basis, the expansion coefficients, and the operator representations preserves the independence of the original two kinds of degrees of freedom as well as the measurement statistics of the same physical quantities.

If \(\mathbf I'\) is employed as a new physical directional reference, one is concerned with the two local electromagnetic field components along \(\mathbf I'\). According to Theorem~\ref{thm:2}, these two components have a common complex scalar response for a photon possessing a pure intrinsic polarization state with respect to \(\mathbf I'\).

In the corresponding two-component representation, one has
\begin{equation}
\boxed{
\begin{aligned}
\mathbf q_{\mathbf I'}^{(\mathbf I')}
&=i\hbar\nabla_{\mathbf p},\\
A_{\mathbf I'}^{(\mathbf I')}(M)&=M.
\end{aligned}
}
\label{eq:278i}
\end{equation}
The first of Eqs. \eqref{eq:278i} follows from the specification of the canonical position in Section~\ref{sec:2.4} and the second from Theorem~\ref{thm:1}.

Expressing both operators in the original representation, one obtains
\begin{equation}
\begin{aligned}
\mathbf q_{\mathbf I'}^{(\mathbf I)}
&=G\mathbf qG^\dagger\\
&=\mathbf q-\hbar\hat\lambda
\nabla_{\mathbf p}\vartheta,\\
A_{\mathbf I'}^{(\mathbf I)}(M)
&=GMG^\dagger,\\
{}[\mathbf q_{\mathbf I'}^{(\mathbf I)},
A_{\mathbf I'}^{(\mathbf I)}(M)]
&=0.
\end{aligned}
\label{eq:278j}
\end{equation}
At any given momentum, unitary conjugation by \(G\) maps the algebra of all two-dimensional matrices onto itself. For the two specifications to give the same intrinsic polarization operator algebra over the whole momentum space, however, \(GMG^\dagger\) would have to be momentum independent for every constant matrix \(M\).

In the helicity basis, its two off-diagonal elements contain the factors \(\exp(\mp2i\vartheta)\). According to Eq. \eqref{eq:270f}, these factors are momentum dependent for any two nonparallel Stratton vectors. Consequently, the corresponding intrinsic polarization operator algebras have different realizations on the physical Hilbert space.

If the original canonical position is retained while the three intrinsic polarization operators are specified anew with the help of \(\mathbf I'\), one obtains from Eq. \eqref{eq:278g}
\begin{equation}
\boxed{
\begin{aligned}\relax
[\mathbf q_{\mathbf I}^{(\mathbf I')},\tau_1]
&=2i\hbar\tau_2\nabla_{\mathbf p}\vartheta,\\
{}[\mathbf q_{\mathbf I}^{(\mathbf I')},\tau_2]
&=-2i\hbar\tau_1\nabla_{\mathbf p}\vartheta,\\
{}[\mathbf q_{\mathbf I}^{(\mathbf I')},\tau_3]
&=0.
\end{aligned}
}
\label{eq:278k}
\end{equation}
The first two commutators are in general nonvanishing when the two Stratton vectors are nonparallel. It is thus necessary to make a corresponding change in the specification of the canonical position when the complete intrinsic polarization is specified anew.

Commutation with constant matrices still permits a term \(\hbar(\nabla_{\mathbf p}\beta)1_2\) for a smooth real \(\beta\). The fourth postulate fixes the realization in Eq. \eqref{eq:278i}.

The canonical position and the algebra of intrinsic polarization operators are covariant with respect to one and the same directional reference. In fact, writing \(\mathcal U=\mathcal U_\gamma(\mathcal R)\), one obtains from Eq. \eqref{eq:278e}, the transformation properties of the first moment of energy, and Eq. \eqref{eq:42}, as is verified in Appendix~\ref{sec:D.1},
\begin{equation}
\boxed{
\begin{aligned}
\mathcal U^\dagger
\mathbf q_{\mathcal R\mathbf I}\mathcal U
&=\mathcal R\mathbf q_{\mathbf I},\\
\mathcal U^\dagger
\mathfrak A_{\gamma,\mathcal R\mathbf I}\mathcal U
&=\mathfrak A_{\gamma\mathbf I}.
\end{aligned}
}
\label{eq:278n}
\end{equation}
For a fixed directional reference, one consequently has
\[
\mathcal U^\dagger\mathbf q_{\mathbf I}\mathcal U
=\mathcal R\mathbf q_{\mathcal R^{-1}\mathbf I}.
\]
The usual transformation law of a vector under spatial rotations is recovered when \(\mathbf q_{\mathcal R^{-1}\mathbf I}=\mathbf q_{\mathbf I}\).

We thus arrive at an essential difference between the two intrinsic degrees of freedom.

\emph{The three components of the rest-frame spin of the electron constitute an axial vector in physical space. The expectation values of the three intrinsic polarization Pauli operators of the photon specify a point on the Poincaré sphere for a pure intrinsic polarization state. Their transformation under a rotation in physical space depends in addition on the direction of the momentum and on the Stratton vector.}

This difference will be further manifested in the decomposition of the angular momentum.

\subsection{The two positions and the decomposition of the angular momentum}\label{sec:6.4}

\subsubsection{The generator of spatial rotations}\label{sec:6.4.1}

Having examined the effects of finite spatial rotations on the two intrinsic degrees of freedom, let us now examine, from the point of view of the generator of spatial rotations, the roles played by the two positions of the electron and photon in the decomposition of their angular momenta.

In the momentum representation, the generator of spatial rotations acting on the four- or six-component wave function is given by
\begin{equation}
\mathbf J^{(d)}
=-i\hbar\,\mathbf p\times\nabla_{\mathbf p}
+\mathbf S^{(d)}.
\label{eq:279}
\end{equation}
For the electron \(d=4\) and for the photon \(d=6\). The corresponding spin matrices are, respectively,
\begin{equation}
\mathbf S^{(4)}
=\frac{\hbar}{2}
\begin{pmatrix}
\boldsymbol\sigma&0\\
0&\boldsymbol\sigma
\end{pmatrix},
\label{eq:280}
\end{equation}
and
\begin{equation}
\mathbf S^{(6)}
=
\begin{pmatrix}
\mathbf T&0\\
0&\mathbf T
\end{pmatrix},
\qquad
(T_i)_{jk}=-i\hbar\epsilon_{ijk}.
\label{eq:281}
\end{equation}
A spatial rotation preserves the physical subspace of either particle. The differential and matrix parts of Eq. \eqref{eq:279}, when acting separately, do not in general preserve the physical subspace.

Their projections onto the physical subspace preserve the matrix elements of the two parts between physical states. Since projection does not in general preserve the multiplication relations of operators, neither projected part can on this ground alone be regarded as a generator of independent spatial rotations.

Let \(W\) denote the given momentum-dependent basis and \(F\) an arbitrary two-component momentum-space wave function in the common domain of the operators under consideration. The total angular momentum operator in the two-component representation is given by
\begin{equation}
\mathbf JF=W^\dagger\mathbf J^{(d)}(WF).
\label{eq:282}
\end{equation}
According to Section~\ref{sec:2.4}, the laboratory position is related to the canonical position by
\[
\mathbf X=\mathbf q+\mathbf R_W,
\qquad
\mathbf q=i\hbar\nabla_{\mathbf p},
\qquad
\mathbf R_W=i\hbar W^\dagger\nabla_{\mathbf p}W.
\]
Making use of the rule for differentiation of a product, one obtains
\begin{equation}
\begin{aligned}
&W^\dagger
(-i\hbar\,\mathbf p\times\nabla_{\mathbf p})(WF)\\
&\quad=
(\mathbf q\times\mathbf p
+\mathbf R_W\times\mathbf p)F\\
&\quad=(\mathbf X\times\mathbf p)F.
\end{aligned}
\label{eq:283}
\end{equation}
The operator for the laboratory spin is given by
\begin{equation}
\mathbf S_{\mathrm{lab}}
=W^\dagger\mathbf S^{(d)}W.
\label{eq:284}
\end{equation}
Consequently, the total angular momentum is expressed as
\begin{equation}
\mathbf J
=\mathbf X\times\mathbf p+\mathbf S_{\mathrm{lab}}.
\label{eq:285}
\end{equation}
Let us denote the angular momentum left upon subtraction of the canonical orbital angular momentum from the total angular momentum by \(\mathbf K\),
\begin{equation}
\mathbf K=\mathbf J-\mathbf q\times\mathbf p.
\label{eq:286}
\end{equation}
We thus have two decompositions of the total angular momentum,
\begin{equation}
\boxed{
\begin{aligned}
\mathbf J
&=\mathbf X\times\mathbf p+\mathbf S_{\mathrm{lab}}\\
&=\mathbf q\times\mathbf p+\mathbf K,
\end{aligned}
}
\label{eq:287}
\end{equation}
the relation between which is given by
\begin{equation}
\boxed{
\mathbf K-\mathbf S_{\mathrm{lab}}
=\mathbf R_W\times\mathbf p.
}
\label{eq:288}
\end{equation}
Equation \eqref{eq:288} follows immediately by subtracting one decomposition from the other. Whether the residual angular momentum \(\mathbf K\) is independent of the canonical spatial degrees of freedom is to be examined separately for the electron and the photon.

The physical basis for the separate projections of the differential and matrix parts of the rotation generator, together with the calculation of the angular derivatives of the two momentum-dependent bases, is given in Appendix~\ref{sec:D.1}.

\subsubsection{The positive-energy constraint and the distribution of the angular momentum of the electron}\label{sec:6.4.2}

Substituting Eqs. \eqref{eq:36} and \eqref{eq:280} into Eq. \eqref{eq:284} gives the electron laboratory spin in terms of \(\mathbf s=\hbar\boldsymbol\sigma/2\),
\begin{equation}
\begin{aligned}
\mathbf S_e
=\frac{E_e+mc^2}{2E_e}
\left[
\mathbf s+
\frac{c^2(\boldsymbol\sigma\cdot\mathbf p)\,
\mathbf s\,
(\boldsymbol\sigma\cdot\mathbf p)}
{(E_e+mc^2)^2}
\right].
\end{aligned}
\label{eq:289}
\end{equation}
By virtue of the multiplication rule of the Pauli matrices,
\begin{equation}
\begin{aligned}
&(\boldsymbol\sigma\cdot\mathbf p)\,
\mathbf s\,
(\boldsymbol\sigma\cdot\mathbf p)\\
&\quad=2\mathbf p(\mathbf p\cdot\mathbf s)
-p^2\mathbf s.
\end{aligned}
\label{eq:290}
\end{equation}
Resolving the rest-frame spin into its longitudinal and transverse components with respect to the momentum,
\[
\mathbf s_\parallel
=\mathbf n(\mathbf n\cdot\mathbf s),
\qquad
\mathbf s_\perp=\mathbf s-\mathbf s_\parallel,
\]
where \(\mathbf n=\mathbf p/p\), one obtains
\begin{equation}
\boxed{
\mathbf S_e
=\mathbf s_\parallel
+\frac{mc^2}{E_e}\mathbf s_\perp.
}
\label{eq:291}
\end{equation}
It is thus seen that the laboratory spin of a moving electron retains the longitudinal component of its rest-frame spin, whereas the transverse component is diminished by a factor \(mc^2/E_e\). In the limit of vanishing momentum, \(\mathbf S_e\) tends continuously to \(\mathbf s\).

Using the Berry connection in Eq. \eqref{eq:37} and \(c^2p^2=(E_e-mc^2)(E_e+mc^2)\), we obtain
\begin{equation}
\mathbf R_e\times\mathbf p
=\left(1-\frac{mc^2}{E_e}\right)
\mathbf s_\perp.
\label{eq:293}
\end{equation}
Consequently,
\begin{equation}
\boxed{
\mathbf S_e+\mathbf R_e\times\mathbf p
=\mathbf s.
}
\label{eq:294}
\end{equation}
The diminution of the transverse component of the spin is thus exactly compensated for by the Berry-connection-dependent term in the laboratory orbital angular momentum.

The two decompositions of the total angular momentum of the electron are therefore given by
\begin{equation}
\boxed{
\begin{aligned}
\mathbf J_e
&=\mathbf X_e\times\mathbf p
+\mathbf s_\parallel
+\frac{mc^2}{E_e}\mathbf s_\perp\\
&=\mathbf q\times\mathbf p+\mathbf s.
\end{aligned}
}
\label{eq:295}
\end{equation}
The projected position and spin operators in the first decomposition agree with those obtained by Bliokh, Dennis, and Nori \cite{Bliokh2017} for the free relativistic electron.

Upon subtraction of the canonical orbital angular momentum from the total angular momentum, one obtains
\begin{equation}
\boxed{\mathbf K_e=\mathbf s.}
\label{eq:296}
\end{equation}
Since
\begin{equation}
\begin{aligned}\relax
[s_i,s_j]&=i\hbar\epsilon_{ijk}s_k,\\
{}[s_i,q_j]&=[s_i,p_j]=0,
\end{aligned}
\label{eq:297}
\end{equation}
the rest-frame spin of the electron is itself a generator of rotations independent of the canonical spatial degrees of freedom.

The two terms in the second line of Eq. \eqref{eq:295} commute with each other. Upon exponentiation of the total angular momentum operator, one thus recovers the decomposition \eqref{eq:248a} of a finite spatial rotation into a rotation of the canonical spatial state and a rotation of the rest-frame spin state.

\subsubsection{The transversality constraint and the distribution of the angular momentum of the photon}\label{sec:6.4.3}

For the photon, put \(U=(\mathbf u,\mathbf v)\). Since \(\mathbf u,\mathbf v,\mathbf n\) constitute a right-handed orthonormal frame, one obtains from Eq. \eqref{eq:281}
\begin{equation}
U^\dagger T_iU=\hbar n_i\hat\lambda.
\label{eq:298}
\end{equation}
The magnetic field part of the six-component basis makes the same contribution to the projection of the spin matrices as does the electric field part. Consequently, the laboratory spin of the photon is given by
\begin{equation}
\boxed{
\mathbf S_\gamma
=W_{\gamma\mathbf I}^\dagger
\mathbf S^{(6)}
W_{\gamma\mathbf I}
=\hbar\hat\lambda\mathbf n,
}
\label{eq:299}
\end{equation}
and satisfies
\begin{equation}
[S_{\gamma i},S_{\gamma j}]=0.
\label{eq:300}
\end{equation}
The laboratory spin of the photon has only a longitudinal component with respect to the momentum. Its three Cartesian components commute with each other, whereas the three Pauli operators describing the complete intrinsic polarization do not.

For \(\mu=\mathbf I\cdot\mathbf n\), the Berry connection in Eq. \eqref{eq:42} gives
\begin{equation}
\mathbf R_{\gamma\mathbf I}\times\mathbf p
=\hbar\hat\lambda
\frac{\mu(\mu\mathbf n-\mathbf I)}
{1-\mu^2}.
\label{eq:302}
\end{equation}
The relation of the photon position to the decomposition of its angular momentum has been investigated in Refs. \cite{HawtonBaylis2001,Bliokh2010}.

Substitution of Eqs. \eqref{eq:299} and \eqref{eq:302} into Eq. \eqref{eq:287} gives
\begin{equation}
\boxed{
\begin{aligned}
\mathbf J_\gamma
&=\mathbf X_\gamma\times\mathbf p
+\hbar\hat\lambda\mathbf n\\
&=\mathbf q\times\mathbf p
+\hbar\hat\lambda
\frac{\mathbf n-\mu\mathbf I}{1-\mu^2}.
\end{aligned}
}
\label{eq:303}
\end{equation}
It follows that for a given Stratton vector the residual angular momentum of the photon is given by
\begin{equation}
\boxed{
\mathbf K_{\gamma\mathbf I}
=\hbar\hat\lambda
\frac{\mathbf n-\mu\mathbf I}{1-\mu^2}.
}
\label{eq:304}
\end{equation}
In the terminology of Hawton and Baylis \cite{HawtonBaylis2001}, the residual angular momentum corresponds to their effective spin operator. The expression \eqref{eq:304} is obtained from their decomposition when the reference axis is chosen to be the \(z\) axis and the geometrical gauge angle is set equal to zero, with \(\mathbf I=\mathbf e_z\).

Its dependence on the direction of the momentum is of particular importance here, since it determines whether a spatial rotation can be resolved into independent transformations of the canonical spatial and intrinsic polarization states.

It is instructive to verify Eq. \eqref{eq:304} directly from the finite rotation of the polarization basis involved in Eq. \eqref{eq:268}.

Under an infinitesimal rotation through an angle \(\delta\alpha\) about a unit vector \(\mathbf a\), the change in the Stratton vector is
\[
\delta\mathbf I
=\delta\alpha\,\mathbf a\times\mathbf I.
\]
Comparing the two transverse bases at one and the same final direction of propagation \(\mathbf n\), one obtains from Eq. \eqref{eq:116} for their infinitesimal angle of rotation
\begin{equation}
\begin{aligned}
\delta\vartheta
&=\mathbf v\cdot\delta\mathbf u\\
&=-\frac{\mathbf v\cdot\delta\mathbf I}
{\sqrt{1-\mu^2}}\\
&=\delta\alpha\,\mathbf a\cdot
\frac{\mathbf n-\mu\mathbf I}{1-\mu^2}.
\end{aligned}
\label{eq:305}
\end{equation}
Consequently,
\begin{equation}
\boxed{
\begin{aligned}
\exp(-i\hat\lambda\delta\vartheta)
=1_2
&-\frac i\hbar\delta\alpha\,
\mathbf a\cdot\mathbf K_{\gamma\mathbf I}\\
&+O(\delta\alpha^2).
\end{aligned}
}
\label{eq:306}
\end{equation}
It is precisely the directional dependence of the coefficient of \(\hat\lambda\) in Eq. \eqref{eq:304} that gives rise to the different rotation phases of the plane-wave components in Eq. \eqref{eq:269}. The same dependence accounts for the possible reduction of the intrinsic polarization purity expressed by Eq. \eqref{eq:270c}.

Taking the components of Eq. \eqref{eq:304} along the momentum and the Stratton vector, respectively, one has
\begin{equation}
\boxed{
\begin{aligned}
\mathbf n\cdot\mathbf K_{\gamma\mathbf I}
&=\hbar\hat\lambda,\\
\mathbf I\cdot\mathbf K_{\gamma\mathbf I}
&=0.
\end{aligned}
}
\label{eq:307}
\end{equation}
It follows that
\begin{equation}
\boxed{
\mathbf I\cdot\mathbf J_\gamma
=\mathbf I\cdot(\mathbf q\times\mathbf p).
}
\label{eq:308}
\end{equation}
Equation \eqref{eq:308} holds for an arbitrary polarization state. Along the Stratton vector, the laboratory spin and the Berry-connection-dependent term in the laboratory orbital angular momentum cancel each other exactly,
\begin{equation}
\begin{aligned}
\mathbf I\cdot\mathbf S_\gamma
&=\hbar\hat\lambda\mu,\\
\mathbf I\cdot
(\mathbf R_{\gamma\mathbf I}\times\mathbf p)
&=-\hbar\hat\lambda\mu.
\end{aligned}
\label{eq:309}
\end{equation}
\subsubsection{Dependence of the residual angular momentum of the photon on the direction of the momentum}\label{sec:6.4.4}

The canonical commutators \eqref{eq:17} give the angular momentum algebra for \(\mathbf L_0=\mathbf q\times\mathbf p=-i\hbar\,\mathbf p\times\nabla_{\mathbf p}\).

For a rotation \(\mathcal R\) through an angle \(\alpha\) about a unit vector \(\mathbf a\), the unitary transformation generated by \(\mathbf L_0\) is given by
\begin{equation}
\begin{aligned}
T_{\mathcal R}
&=\exp\left(
-\frac{i\alpha}{\hbar}\mathbf a\cdot\mathbf L_0
\right),\\
(T_{\mathcal R}F)(\mathbf p)
&=F(\mathcal R^{-1}\mathbf p).
\end{aligned}
\label{eq:309d}
\end{equation}
This transformation leaves the intrinsic polarization spinor unchanged. In the physical Hilbert space, the corresponding transformation involves the mapping \(K_W(\mathbf p,\mathcal R^{-1}\mathbf p)\) of the physical spinor into the physical polarization subspace at the new momentum, so that the transversality constraint is satisfied.

An actual spatial rotation of the photon wave packet is generated by \(\mathbf J_\gamma\). Generalizing Eq. \eqref{eq:268} to an arbitrary two-component momentum-space wave function, one has in the fixed Stratton basis
\begin{equation}
\boxed{
F'_{\mathbf I}(\mathbf p)
=
\exp\bigl[-i\hat\lambda\vartheta_{\mathcal R,\mathbf I}(\mathbf n)\bigr]
F_{\mathbf I}(\mathcal R^{-1}\mathbf p).
}
\label{eq:309g}
\end{equation}
A comparison of Eqs. \eqref{eq:309d} and \eqref{eq:309g} shows that an actual spatial rotation involves in addition a rotation of the polarization basis which depends in general on the direction of the momentum.

For rotations about \(\mathbf I\), the additional matrix is equal to \(1_2\). The two transformations then coincide, in agreement with Eq. \eqref{eq:308}.

Let us examine the transformation properties of the two orbital angular momenta of the photon.

Writing \(\mathbf K=\mathbf K_{\gamma\mathbf I}\) and putting
\[
D_i=(\mathbf p\times\nabla_{\mathbf p})_i,
\]
one obtains, with the help of \([K_i,q_j]=-i\hbar\,\partial_{p_j}K_i\), the commutation relations
\begin{equation}
\boxed{
\begin{aligned}\relax
[L_{0i},L_{0j}]
&=i\hbar\epsilon_{ijk}L_{0k},\\
{}[J_{\gamma i},L_{0j}]
&=i\hbar\epsilon_{ijk}L_{0k}
+i\hbar D_jK_i.
\end{aligned}
}
\label{eq:309i}
\end{equation}
Though the canonical orbital angular momentum satisfies the commutation relations of angular momentum, its transformation under an actual spatial rotation involves an additional angular derivative of the residual angular momentum when the Stratton vector is kept fixed.

Consider next the laboratory orbital angular momentum
\[
\mathbf L_\gamma
=\mathbf X_\gamma\times\mathbf p
=\mathbf J_\gamma-\mathbf S_\gamma.
\]
According to its definition in terms of the first moment of energy, the laboratory position \(\mathbf X_\gamma\) transforms as a vector under actual spatial rotations. Since the helicity is invariant under proper spatial rotations,
\[
[J_{\gamma i},S_{\gamma j}]
=i\hbar\epsilon_{ijk}S_{\gamma k}.
\]
Making use of Eq. \eqref{eq:300}, one obtains
\begin{equation}
\boxed{
\begin{aligned}\relax
[L_{\gamma i},L_{\gamma j}]
&=i\hbar\epsilon_{ijk}
(L_{\gamma k}-S_{\gamma k}),\\
{}[J_{\gamma i},L_{\gamma j}]
&=i\hbar\epsilon_{ijk}L_{\gamma k}.
\end{aligned}
}
\label{eq:309k}
\end{equation}
The laboratory orbital angular momentum transforms as an axial vector under spatial rotations, though the commutation relations between its own components involve the laboratory spin. For the commutation relations of the spin and orbital angular momentum of the transverse radiation field, see van Enk and Nienhuis \cite{vanEnkNienhuis1994} and Leader \cite{Leader2016}.

Equations \eqref{eq:309i} and \eqref{eq:309k} show the importance of distinguishing the commutation relations between the components of an operator from its transformation law under actual spatial rotations. When the directional reference is rotated together with the photon wave packet, the canonical orbital angular momentum is also covariant, as follows from Eq. \eqref{eq:278n}.

\topic{Necessity of the directional dependence of the residual angular momentum}
An interesting question now arises. Is it possible to eliminate the directional dependence of the residual angular momentum in Eq. \eqref{eq:304} by a suitable choice of the polarization basis?

On any nonempty open angular region with a smooth basis write \(\mathbf J_\gamma=\mathbf L_0+\mathbf K\). If \(\mathbf K\) depended only on \(p\), its angular derivatives would vanish and \([L_{0i},K_j]=0\).
On the other hand, the transformation law under actual spatial rotations and the canonical commutation relations give, respectively,
\begin{equation}
\begin{aligned}\relax
[J_{\gamma i},J_{\gamma j}]
&=i\hbar\epsilon_{ijk}J_{\gamma k},\\
{}[L_{0i},L_{0j}]
&=i\hbar\epsilon_{ijk}L_{0k}.
\end{aligned}
\label{eq:312}
\end{equation}
Let us first retain all the mixed commutators. Substituting \(\mathbf J_\gamma=\mathbf L_0+\mathbf K\) into the first of Eqs. \eqref{eq:312} and subtracting the second, one obtains the general relation
\begin{equation}
\boxed{
[K_i,K_j]-i\hbar(D_iK_j-D_jK_i)
=i\hbar\epsilon_{ijk}K_k.
}
\label{eq:312a}
\end{equation}
In the Stratton basis employed in the present paper, all three components of \(\mathbf K\) in Eq. \eqref{eq:304} are proportional to \(\hat\lambda\). Consequently,
\begin{equation}
\boxed{
[K_i,K_j]=0,\qquad
D_jK_i-D_iK_j=\epsilon_{ijk}K_k.
}
\label{eq:312b}
\end{equation}
It is thus seen that in this basis it is the angular derivatives of the residual angular momentum that enable the total angular momentum to satisfy the commutation relations of angular momentum.

Let us now return to the supposition that \(\mathbf K\) is independent of the direction of the momentum. According to Eq. \eqref{eq:312a}, its three components would have to satisfy
\begin{equation}
[K_i,K_j]=i\hbar\epsilon_{ijk}K_k.
\label{eq:313}
\end{equation}
Since \(\mathbf n\cdot\mathbf L_0=0\), the helicities \(\pm1\) require
\begin{equation}
\boxed{
\operatorname{spec}(\mathbf n\cdot\mathbf K)
=\{-\hbar,+\hbar\}.
}
\label{eq:314}
\end{equation}
For any fixed \(p\), Eq. \eqref{eq:313} would require the three two-dimensional Hermitian matrices \(K_i\) to furnish a two-dimensional unitary representation of the angular momentum Lie algebra.

There are only two possibilities, the spin-\(1/2\) representation and the direct sum of two spin-zero representations. The corresponding projection eigenvalues are, respectively,
\begin{equation}
\left\{-\frac{\hbar}{2},+\frac{\hbar}{2}\right\}
\qquad\text{and}\qquad
\{0,0\}.
\label{eq:315}
\end{equation}
Both are in contradiction with Eq. \eqref{eq:314}.

Equation \eqref{eq:312} applies locally to smooth test functions compactly supported in the angular region away from zero momentum. Differentiation preserves this support even if finite rotations do not preserve the region.

The two-dimensional polarization space and the physical helicities \(\pm1\) preclude direction-independent residual angular momentum. Its particular dependence on direction reflects the choice of canonical position and transverse basis.

The geometrical gauge freedom of the transverse basis was discussed by Hawton and Baylis \cite{HawtonBaylis2005}. For more general restrictions on the decomposition of the angular momentum of massless bosons into spin and orbital parts, including the case of two opposite helicities, see the no-go theorems and Corollary 1 of Palmerduca and Qin \cite{PalmerducaQin2025}. The foregoing argument concerns specifically the residual angular momentum on an open angular region.

\subsection{Relation to existing physical interpretations of angular momentum}\label{sec:6.5}

\subsubsection{The rest-frame spin of the electron and Ohanian's interpretation in terms of energy flow}\label{sec:6.5.1}

Starting from the symmetric energy-momentum tensor, Ohanian \cite{Ohanian1986} investigated the relation of the spin of the electron to the local energy flow.

In the notation of the present paper, the momentum density of the free Dirac field given by Eq. (13) of Ref. \cite{Ohanian1986} can be written as
\begin{equation}
\begin{aligned}
\mathbf G_e
={}&\hbar\operatorname{Im}
(\Psi_e^\dagger\nabla\Psi_e)\\
&+\frac{\hbar}{4}\nabla\times
(\Psi_e^\dagger\boldsymbol\Sigma_D\Psi_e),
\end{aligned}
\label{eq:316}
\end{equation}
where \(\boldsymbol\Sigma_D=\operatorname{diag}
(\boldsymbol\sigma,\boldsymbol\sigma)\) and \(\nabla\) denotes differentiation with respect to the spatial position.

Denoting the second term on the right-hand side of Eq. \eqref{eq:316} by \(\mathbf G_{\mathrm{circ}}\), one obtains by integration by parts, for wave packets for which the surface term vanishes,
\begin{equation}
\boxed{
\int\mathbf x\times\mathbf G_{\mathrm{circ}}\,d^3x
=
\frac{\hbar}{2}
\int\Psi_e^\dagger
\boldsymbol\Sigma_D\Psi_e\,d^3x.
}
\label{eq:318}
\end{equation}
By virtue of Parseval's identity and the positive-energy projection, the right-hand side of Eq. \eqref{eq:318} is just the expectation value of the laboratory spin \(\mathbf S_e\) given by Eq. \eqref{eq:289}.

It then follows from Eq. \eqref{eq:294} that
\begin{equation}
\boxed{
\langle\mathbf s\rangle
=
\int\mathbf x\times\mathbf G_{\mathrm{circ}}\,d^3x
+\langle\mathbf R_e\times\mathbf p\rangle.
}
\label{eq:320}
\end{equation}
Equation \eqref{eq:320} relates Ohanian's interpretation of the spin in terms of a circulating energy flow to the rest-frame spin of the electron through the Berry connection.

It should be borne in mind that Eq. \eqref{eq:318} is an integral relation obtained by integration by parts under appropriate boundary conditions. It does not imply the pointwise equality of the two integrands or uniquely specify a local density of spin angular momentum.

Ohanian's interpretation concerns the contribution of a circulating energy flow to the angular momentum of the Dirac field. The normalized coherence matrix of the two upper components examined here specifies the pure rest-frame spin state of a positive-energy electron without having to specify a local density of spin angular momentum.

\subsubsection{The intrinsic polarization of the photon and Leader's gauge-invariant canonical decomposition of angular momentum}\label{sec:6.5.2}

In the gauge-invariant canonical decomposition of the photon angular momentum discussed by Leader \cite{Leader2016}, the transverse vector potential is employed in the expressions for the spin and orbital angular momenta given by Eqs. (19) and (20) of that reference.

Upon substitution of the plane-wave expansion into these expressions, the transverse polarization amplitude in the free one-photon Hilbert space is represented by
\[
(\mathbf u,\mathbf v)F(\mathbf p).
\]
The spin part involves the transverse projection of the generators of rotations of a three-dimensional vector. In the orbital part, the angular differentiation acts on both the two-component wave function \(F\) and the transverse basis \((\mathbf u,\mathbf v)\).

It follows from Eq. \eqref{eq:298} and the calculation in Appendix~\ref{sec:D.1} that
\begin{equation}
\boxed{
\begin{aligned}
\mathbf S_{\mathrm{gic}}
&\longleftrightarrow
\hbar\hat\lambda\mathbf n
=\mathbf S_\gamma,\\
\mathbf L_{\mathrm{gic}}
&\longleftrightarrow
\mathbf X_\gamma\times\mathbf p
=\mathbf L_\gamma.
\end{aligned}
}
\label{eq:325}
\end{equation}
The gauge-invariant canonical decomposition discussed by Leader thus corresponds to the first of the two decompositions in Eq. \eqref{eq:303}.

In fact, according to Eq. \eqref{eq:283}, its orbital part is represented in the two-component representation by
\begin{equation}
\boxed{
\mathbf L_{\mathrm{gic}}
\longleftrightarrow
\mathbf q\times\mathbf p
+\mathbf R_{\gamma\mathbf I}\times\mathbf p.
}
\label{eq:326}
\end{equation}
The word canonical in the gauge-invariant canonical decomposition refers to the canonical angular momentum of the electromagnetic field, whereas the canonical orbital angular momentum \(\mathbf q\times\mathbf p\) in the present paper is associated with the canonical position and momentum of the photon.

Under appropriate boundary conditions, a gauge transformation of the electromagnetic four-potential leaves the transverse vector potential unchanged. The Berry gauge transformation discussed in Section~\ref{sec:3} acts on the momentum-dependent polarization basis and the corresponding expansion coefficients according to Eqs. \eqref{eq:88} and \eqref{eq:92}. The matrix elements of the same physical quantities remain unchanged under the corresponding transformation of their operator representations, though the Berry connection depends on the choice of the transverse basis.

Leader \cite{Leader2018} also discussed the possibility of distinguishing different expressions for the angular momentum by measuring its local distribution in optical vortex beams. Equation \eqref{eq:325} gives the correspondence between the angular momentum operators integrated over all space and their representations on the free one-photon Hilbert space. The measurement of local angular momentum densities involves in addition the particular interaction of the electromagnetic field with matter.

We have thus seen that the independence of an intrinsic degree of freedom from the canonical spatial degrees of freedom does not in itself imply that its three Pauli operators, multiplied by an appropriate constant, constitute the generators of spatial rotations.

For the electron, the positive-energy basis obtained by standard rotationless Lorentz boosts enables a spatial rotation of the wave packet to be resolved into a rotation of its canonical spatial state and one and the same rotation of the rest-frame spin of all its plane-wave components. The rest-frame spin, characterized locally by the coherence properties of the two upper components of the Dirac wave function, is itself an angular momentum.

For the photon, the axial field components characterize the pure intrinsic polarization. At fixed \(\mathbf I\), transversality and helicity give a direction-dependent action of rotations, explaining both the possible loss of intrinsic purity and the directional dependence of the residual angular momentum.


\section{Tests of the common relativistic principle by means of interactions and rotations of wave packets}\label{sec:7}

Given the postulates of Section~\ref{sec:2}, we derived the common principle in Section~\ref{sec:4} from the free-particle constraints and coherent superposition, without invoking interactions. We now ask whether operators obtained from the electron's magnetic response and real electric dipole emission, together with the respective relativistic transformation laws, act on the local reference components just as the Pauli matrices act on the intrinsic spinor. We also test the angular momentum decompositions of Section~\ref{sec:6} by rotating the four- and six-component wave packets directly.

\subsection{The magnetic response and the rest-frame spin of the electron}\label{sec:7.1}

\subsubsection{Magnetic response arising from minimal electromagnetic coupling}\label{sec:7.1.1}

Consider an electron of charge \(q_e=-e\) in a static magnetic field. With the scalar potential set equal to zero, the Dirac Hamiltonian obtained by minimal electromagnetic coupling is given in SI units by
\begin{equation}
H_A
=c\boldsymbol\alpha\cdot\boldsymbol\pi
+\beta mc^2,
\label{eq:330}
\end{equation}
where \(\boldsymbol\pi=\mathbf P-q_e\mathbf A\) is the kinetic momentum and \(\mathbf B=\nabla\times\mathbf A\). Radiative corrections, including the anomalous magnetic moment, are disregarded.

The identities
\[
[\pi_i,\pi_j]=i\hbar q_e\epsilon_{ijk}B_k,\qquad
\alpha_i\alpha_j=\delta_{ij}1_4+i\epsilon_{ijk}\Sigma_{Dk}
\]
give
\begin{equation}
\boxed{
H_A^2
=m^2c^4+c^2\boldsymbol\pi^2
-q_e\hbar c^2\boldsymbol\Sigma_D\cdot\mathbf B,
}
\label{eq:334}
\end{equation}
where \(\boldsymbol\Sigma_D\) was introduced in Eq. \eqref{eq:316}. For the corresponding Foldy–Wouthuysen Hamiltonian in a static magnetic field, see Silenko, Zhang, and Zou \cite{Silenko2018}.

The term \(c^2\boldsymbol\pi^2\) in Eq. \eqref{eq:334} contains the orbital response to the magnetic field. The magnetic response considered here is defined by the explicit magnetic-field-dependent term in the squared Dirac Hamiltonian, with the kinetic contribution subtracted before projection onto the free positive-energy subspace.

For a uniform static magnetic field, let us define the corresponding dimensionless response operator by
\begin{equation}
\begin{aligned}
C_i(\mathbf p)
={}&-\frac{1}{q_e\hbar c^2}
\Pi_e(\mathbf p)\\
&\times
\left.
\frac{\partial(H_A^2-c^2\boldsymbol\pi^2)}
{\partial B_i}
\right|_{\mathbf B=0}
\Pi_e(\mathbf p).
\end{aligned}
\label{eq:335}
\end{equation}
It follows from Eq. \eqref{eq:334} that
\begin{equation}
\boxed{
C_i(\mathbf p)
=\Pi_e(\mathbf p)\Sigma_{Di}\Pi_e(\mathbf p).
}
\label{eq:336}
\end{equation}
So far we have made use only of minimal electromagnetic coupling, the Dirac algebra, and the positive-energy projection. Since the magnetic response of the electron as a whole involves also the orbital contribution, the eigenvalues of \(C_i\) cannot be identified directly with the Zeeman energy shifts.

\subsubsection{Longitudinal and transverse magnetic responses}\label{sec:7.1.2}

Let \(H_0=H_D\) denote the free Dirac Hamiltonian and \(\Pi_e\) the positive-energy projection given by Eq. \eqref{eq:3}. For a unit vector \(\mathbf a\), denote by \(\Sigma_a\) the component of \(\boldsymbol\Sigma_D\) along \(\mathbf a\).

Let \(\mathbf n=\mathbf p/p\) and \(\mathbf t\) be an arbitrary unit vector perpendicular to \(\mathbf n\). It is readily verified that
\begin{equation}
[H_0,\Sigma_n]=0,
\qquad
[H_0,\beta\Sigma_t]=0.
\label{eq:338}
\end{equation}
Projecting both sides of the anticommutation relation
\(\{H_0,\beta\}=2mc^2\,1_4\)
onto the positive-energy subspace, one has
\begin{equation}
\Pi_e\beta\Pi_e
=\frac{mc^2}{E_e}\Pi_e.
\label{eq:339}
\end{equation}
According to the first of Eqs. \eqref{eq:338}, the longitudinal magnetic response is given by
\begin{equation}
C_n
=\Pi_e\Sigma_n\Pi_e
=\Sigma_n\Pi_e.
\label{eq:340}
\end{equation}
As for the transverse magnetic response, one obtains, making use of the second of Eqs. \eqref{eq:338} and Eq. \eqref{eq:339},
\begin{equation}
\begin{aligned}
C_t
&=\Pi_e\beta(\beta\Sigma_t)\Pi_e\\
&=\Pi_e\beta\Pi_e(\beta\Sigma_t)\Pi_e\\
&=\frac{mc^2}{E_e}\beta\Sigma_t\Pi_e.
\end{aligned}
\label{eq:341}
\end{equation}
Since \(\Sigma_n^2=(\beta\Sigma_t)^2=1_4\), one has
\begin{equation}
C_n^2=\Pi_e,\qquad
C_t^2=\left(\frac{mc^2}{E_e}\right)^2\Pi_e.
\label{eq:342}
\end{equation}
Furthermore, it follows from Eq. \eqref{eq:3} that
\begin{equation}
\begin{aligned}
\operatorname{tr}_+C_i
&=\operatorname{tr}(\Pi_e\Sigma_{Di})\\
&=\frac12\operatorname{tr}\Sigma_{Di}
+\frac1{2E_e}\operatorname{tr}(H_0\Sigma_{Di})\\
&=0,
\end{aligned}
\label{eq:342a}
\end{equation}
where \(\operatorname{tr}_+\) denotes the trace over the two-dimensional positive-energy subspace at a given momentum.

The spectra of the two traceless Hermitian operators \(C_n\) and \(C_t\) are therefore given by
\begin{equation}
\boxed{
\begin{aligned}
\operatorname{spec}_+C_n&=\{-1,1\},\\
\operatorname{spec}_+C_t&=
\left\{-\frac{mc^2}{E_e},\frac{mc^2}{E_e}\right\}.
\end{aligned}}
\label{eq:343}
\end{equation}
The ratio of the spectral width of the transverse magnetic response to that of the longitudinal magnetic response is \(mc^2/E_e\). This is just the relativistic factor occurring in the transverse component of the laboratory spin in Eq. \eqref{eq:291}.

The same matrix \(\boldsymbol\Sigma_D\) thus enters the explicit magnetic coupling in the squared Dirac Hamiltonian and the generator of spinor rotations. Its projection onto the positive-energy subspace accounts for the same difference between the longitudinal and transverse components in the two considerations.

\subsubsection{Recovery of the rest-frame spin from the magnetic response}\label{sec:7.1.3}

The question now arises as to how the rest-frame spin can be recovered from the magnetic response of the electron.

Let
\[
\kappa=\frac{mc^2}{E_e},
\qquad
P_\parallel=\mathbf n\mathbf n^{\mathrm T},
\qquad
P_\perp=1_3-P_\parallel.
\]
According to Eqs. \eqref{eq:340} and \eqref{eq:341}, the longitudinal response anticommutes with any transverse response. Applying Eq. \eqref{eq:342} to arbitrary transverse directions, one obtains
\begin{equation}
\boxed{
G_{ij}
\equiv\frac12\operatorname{tr}_+(C_iC_j)
=(P_\parallel+\kappa^2P_\perp)_{ij}.
}
\label{eq:343a}
\end{equation}
If the three components of \(\mathbf C\) are to be transformed by a real matrix \(A\) into three operators satisfying the Pauli anticommutation relations, one must have
\[
AGA^{\mathrm T}=1_3.
\]
The positive-definite symmetric transformation which removes the difference between the longitudinal and transverse response factors without introducing an additional rotation is
\[
G^{-1/2}
=P_\parallel+\kappa^{-1}P_\perp.
\]
Dividing the response along each of three arbitrarily chosen orthogonal axes by its own spectral half-width would in general fail to satisfy the above matrix relation, as is shown in Appendix~\ref{sec:E.1}.

The physical origin of the transformation \(G^{-1/2}\) can be found by making use of the standard rotationless Lorentz boost specified in Section~\ref{sec:2}.

To see this, consider an arbitrary positive-energy Dirac spinor \(z\) at a given momentum, satisfying
\[
\Pi_e z=z,\qquad z^\dagger z=1.
\]
The polarization four-vector associated with this spinor can be constructed from the axial-vector bilinear,
\begin{equation}
a^\mu(z)
=\frac{\bar z\gamma^\mu\gamma^5z}{\bar z z},
\qquad
\bar z=z^\dagger\beta,
\label{eq:343b}
\end{equation}
where \(\gamma^5=i\gamma^0\gamma^1\gamma^2\gamma^3\). For the relation of the covariant polarization vector to the standard Lorentz boost, see Lorcé \cite{Lorce2018}.

According to Eq. \eqref{eq:339}, \(\bar z z=\kappa\). Furthermore, making use of the identities
\[
\beta\gamma^i\gamma^5=\Sigma_{Di},
\qquad
\{H_0,\gamma^5\}
=2c\,\mathbf p\cdot\boldsymbol\Sigma_D,
\]
one obtains
\[
\Pi_e\gamma^5\Pi_e
=\frac{c}{E_e}\mathbf p\cdot\mathbf C.
\]
Putting
\[
\gamma=\frac{E_e}{mc^2},
\qquad
\mathbf v=\frac{c^2\mathbf p}{E_e},
\qquad
\langle\mathbf C\rangle_z=z^\dagger\mathbf C z,
\]
one can therefore write Eq. \eqref{eq:343b} in the form
\begin{equation}
\boxed{
a^\mu(z)
=\gamma\left(
\frac{\mathbf v\cdot\langle\mathbf C\rangle_z}{c},
\langle\mathbf C\rangle_z
\right),
\qquad
p_\mu a^\mu=0.
}
\label{eq:343c}
\end{equation}
Let us now bring the polarization four-vector back to the rest frame of the electron by the inverse of the standard rotationless Lorentz boost.

Denoting quantities in the rest frame by an asterisk and taking account of the fact that \(a_*^0=0\), one has
\begin{equation}
\begin{aligned}
\mathbf a_{*\parallel}
&=\frac{\mathbf a_\parallel}{\gamma}
=\langle\mathbf C_\parallel\rangle_z,\\
\mathbf a_{*\perp}
&=\mathbf a_\perp
=\gamma\langle\mathbf C_\perp\rangle_z.
\end{aligned}
\label{eq:343d}
\end{equation}
In the rest frame, \(\mathbf a_*\) is just the Pauli polarization vector of the two-component rest-frame spinor.

Since Eq. \eqref{eq:343d} holds for an arbitrary positive-energy spinor \(z\), the polarization identity gives the following operator for the rest-frame spin recovered from the magnetic response,
\begin{equation}
\boxed{
\mathbf s_B
=\frac{\hbar}{2}
\left(
\mathbf C_\parallel+
\frac{E_e}{mc^2}\mathbf C_\perp
\right).
}
\label{eq:344}
\end{equation}
The transformation of \(\mathbf C\) in Eq. \eqref{eq:344} is precisely \(G^{-1/2}\). It reduces to the identity at zero momentum.

For the rest axes and standard rotationless boost of Section~\ref{sec:2}, Eq. \eqref{eq:344} uniquely recovers all rest-spin components by a real linear transformation. The Pauli relations alone permit a further momentum-dependent rotation [Appendix~\ref{sec:E.1}].

The inverse boost acts here on the electron polarization four-vector. The laboratory magnetic field transforms as part of the electromagnetic field tensor. The ratio \eqref{eq:343b} holds at fixed momentum, since \(\bar\Psi_e\Psi_e\) can vanish locally in a wave packet.

The equivalence of the Pryce and Foldy–Wouthuysen spin operators on the positive-energy subspace of the free electron has been established by Bauke et al. \cite{Bauke2014}, see their Eqs. (61), (62), and (66). Here we have arrived at the rest-frame spin through the magnetic response and the transformation law of the polarization four-vector.

Let us examine how the operator so obtained acts on the two local reference components and on the rest-frame spinor, respectively.

It follows from Eqs. \eqref{eq:340}, \eqref{eq:341}, and \eqref{eq:344} that
\begin{equation}
\mathbf s_B
=\frac{\hbar}{2}\Pi_e
\left(
\boldsymbol\Sigma_{D\parallel}
+\beta\boldsymbol\Sigma_{D\perp}
\right)\Pi_e.
\label{eq:345}
\end{equation}
In the standard Dirac representation, one has
\begin{equation}
\boldsymbol\Sigma_{D\parallel}
+\beta\boldsymbol\Sigma_{D\perp}
=
\begin{pmatrix}
\boldsymbol\sigma&0\\
0&\boldsymbol\sigma_\parallel
-\boldsymbol\sigma_\perp
\end{pmatrix}.
\label{eq:346}
\end{equation}
According to Eq. \eqref{eq:338}, this matrix leaves the positive-energy subspace invariant. Consequently, for an arbitrary positive-energy wave function \(\widetilde\Psi_e\), one obtains
\begin{equation}
\boxed{
J_e^\dagger\mathbf s_B\widetilde\Psi_e
=\frac{\hbar}{2}\boldsymbol\sigma
J_e^\dagger\widetilde\Psi_e.
}
\label{eq:347}
\end{equation}
Since the Pauli matrices on the right-hand side are independent of the momentum, the same relation holds for the two upper components of the local Dirac wave function upon coherent superposition of the plane waves.

It should be kept in mind that \(\mathbf s_B\), when acting on the four-component wave function in the position representation, is in general a nonlocal operator. Equation \eqref{eq:347} by itself does not assign a local density to the rest-frame spin.

On the other hand, putting \(\sigma_n=\boldsymbol\sigma\cdot\mathbf n\), one has, according to the Pauli multiplication relations,
\[
\begin{aligned}
\sigma_n\boldsymbol\sigma\sigma_n
&=2\mathbf n(\mathbf n\cdot\boldsymbol\sigma)
-\boldsymbol\sigma\\
&=\boldsymbol\sigma_\parallel
-\boldsymbol\sigma_\perp.
\end{aligned}
\]
It follows that
\[
(\boldsymbol\sigma_\parallel
-\boldsymbol\sigma_\perp)\sigma_n
=\sigma_n\boldsymbol\sigma.
\]
Making use of the physical basis \(W_e\) given by Eq. \eqref{eq:36} and putting \(b=cp/(E_e+mc^2)\), one therefore obtains directly from Eq. \eqref{eq:346}
\[
\begin{aligned}
&(\boldsymbol\Sigma_{D\parallel}
+\beta\boldsymbol\Sigma_{D\perp})W_e\\
&\quad=
\sqrt{\frac{E_e+mc^2}{2E_e}}
\begin{pmatrix}
\boldsymbol\sigma\\
b\sigma_n\boldsymbol\sigma
\end{pmatrix}\\
&\quad=W_e\boldsymbol\sigma.
\end{aligned}
\]
In view of \(\Pi_eW_e=W_e\), Eq. \eqref{eq:345} thus gives
\begin{equation}
\boxed{
\mathbf s_BW_e
=W_e\frac{\hbar}{2}\boldsymbol\sigma.
}
\label{eq:348}
\end{equation}
Since \(W_e^\dagger W_e=1_2\), one has
\begin{equation}
\boxed{
W_e^\dagger\mathbf s_BW_e
=\frac{\hbar}{2}\boldsymbol\sigma
=\mathbf s.
}
\label{eq:349}
\end{equation}
Solving Eq. \eqref{eq:344} for the magnetic response, one further obtains
\begin{equation}
\boxed{
\frac{\hbar}{2}W_e^\dagger\mathbf C W_e
=\mathbf s_\parallel+
\frac{mc^2}{E_e}\mathbf s_\perp
=\mathbf S_e.
}
\label{eq:350}
\end{equation}
Equations \eqref{eq:349} and \eqref{eq:350} recover the rest-frame and laboratory spins, respectively. Equations \eqref{eq:347} and \eqref{eq:348} give the same Pauli action on the upper Dirac components and on the rest-frame spinor independently of Eq. \eqref{eq:129}.

\subsection{A real electric dipole transition, helicity, and intrinsic polarization of the photon}\label{sec:7.2}

\subsubsection{Polarization selected by a real electric dipole transition}\label{sec:7.2.1}

Consider a photon emitted by a fixed source in free space. In the electric dipole approximation, let us consider a single transition from an initial state \(|e\rangle\) to a definite final state \(|g\rangle\) of the source and neglect its recoil. The emitted photon is assumed to be in a pure wave-packet state of finite mean energy.

Suppose that the nonvanishing electric dipole matrix element of the transition is of the form
\begin{equation}
\mathbf d_{ge}=d_0\mathbf I,
\qquad
\mathbf I\in\mathbb R^3,
\qquad
|\mathbf I|=1.
\label{eq:351}
\end{equation}
Here \(d_0\) may contain a common phase factor arising from the phase convention for the two states of the source. By a real electric dipole we mean an electric dipole matrix element having a definite real direction in space upon removal of this common factor.

The interaction Hamiltonian of the source with the electromagnetic field is
\begin{equation}
H_{\mathrm{int}}
=-\widehat{\mathbf d}\cdot
\widehat{\mathbf E}(\mathbf x_0),
\label{eq:352}
\end{equation}
where \(\mathbf x_0\) denotes the position of the source.

In an arbitrary orthonormal transverse polarization basis, the amplitude for the emission of a photon in the polarization state \(\mathbf e_r\) contains the factor \(\mathbf e_r^*\cdot\mathbf d_{ge}\).

Making use of the completeness relation
\[
\sum_r\mathbf e_r\mathbf e_r^\dagger
=1_3-\mathbf n\mathbf n^{\mathrm T},
\]
one finds by coherent superposition that the electric polarization vector of the emitted plane wave, apart from a scalar factor, is given by
\begin{equation}
\boxed{
\mathbf w_{\mathbf I}(\mathbf n)
=(1_3-\mathbf n\mathbf n^{\mathrm T})\mathbf I.
}
\label{eq:355}
\end{equation}
No choice of a Stratton vector has so far been made in specifying the transverse polarization basis.

For \(D=|\mathbf I\times\mathbf n|=\sqrt{1-(\mathbf I\cdot\mathbf n)^2}\ne0\), the unit vector \(\mathbf w_{\mathbf I}/D\) agrees with Eq. (14) of Fedorov et al. \cite{Fedorov2005}. Since \(\mathbf n\times\mathbf w_{\mathbf I}=\mathbf n\times\mathbf I\), the normalized six-component wave function is
\begin{equation}
\widetilde\Psi_{\mathbf x_0}(\mathbf p)
=
\frac{g(\mathbf p)}{\sqrt2}
\exp(-i\mathbf p\cdot\mathbf x_0/\hbar)
\begin{pmatrix}
\mathbf w_{\mathbf I}\\
\mathbf n\times\mathbf w_{\mathbf I}
\end{pmatrix},
\label{eq:356}
\end{equation}
where \(g(\mathbf p)\) contains the transition amplitude, the spectral dependence, and the normalization factor, satisfying
\[
\int |g(\mathbf p)|^2D^2\,d^3p=1.
\]
Let us now take the direction of the transition electric dipole as the Stratton vector.

According to Eq. \eqref{eq:39}, one has
\begin{equation}
\mathbf w_{\mathbf I}=-D\mathbf u,
\qquad
\mathbf n\times\mathbf w_{\mathbf I}=-D\mathbf v.
\label{eq:357}
\end{equation}
Equation \eqref{eq:356} thus assumes the form
\begin{equation}
\boxed{
\widetilde\Psi_{\mathbf x_0}(\mathbf p)
=W_{\gamma\mathbf I}(\mathbf p)
f_{\mathbf x_0}(\mathbf p)
\begin{pmatrix}1\\0\end{pmatrix},
}
\label{eq:358}
\end{equation}
where
\begin{equation}
f_{\mathbf x_0}(\mathbf p)
=-Dg(\mathbf p)
\exp(-i\mathbf p\cdot\mathbf x_0/\hbar).
\label{eq:359}
\end{equation}
It is seen that the photon emitted by a real electric dipole possesses a pure intrinsic polarization with respect to the Stratton vector along the electric dipole. Its intrinsic polarization spinor is the eigenspinor of \(\tau_1\) belonging to the eigenvalue \(+1\).

In this case the real direction employed as the Stratton vector is supplied by the transition electric dipole itself, independently of the local characterization of intrinsic polarization introduced in Section~\ref{sec:4}.

No paraxial approximation is involved in arriving at Eq. \eqref{eq:358}.

\subsubsection{Vanishing of the axial magnetic field and pure intrinsic polarization}\label{sec:7.2.2}

Let us examine the positive-frequency field amplitudes defined in Eqs. \eqref{eq:12} and \eqref{eq:13}. It follows directly from Eq. \eqref{eq:355} that
\begin{equation}
\begin{aligned}
\mathbf I\cdot\mathbf w_{\mathbf I}&=D^2,\\
\mathbf I\cdot(\mathbf n\times\mathbf w_{\mathbf I})
&=0.
\end{aligned}
\label{eq:360}
\end{equation}
The magnetic field of each plane-wave component of the emitted photon thus oscillates in a direction perpendicular to the transition electric dipole.

Upon multiplication of the electric and magnetic components of the wave function by the common energy-dependent factor \(i\sqrt{cp}\) and coherent superposition of the plane waves, one still has
\begin{equation}
\boxed{
\mathcal B_{\mathbf I}(\mathbf x,t)=0.
}
\label{eq:361}
\end{equation}
Accordingly, the two local reference components are given by
\begin{equation}
Y_{\gamma\mathbf I}(\mathbf x,t)
=-\mathcal E_{\mathbf I}(\mathbf x,t)
\begin{pmatrix}1\\0\end{pmatrix}.
\label{eq:362}
\end{equation}
The electric dipole interaction thus gives directly a vanishing magnetic field component along the dipole. According to Theorem~\ref{thm:3}, this local property of the emitted field leads to precisely the same intrinsic polarization as that obtained from its plane-wave expansion in Eq. \eqref{eq:358}.

\subsubsection{Electric dipole emission and the complete algebra of intrinsic polarization operators}\label{sec:7.2.3}

The projection onto a particular emitted wave packet selects at the same time a particular spatial wave function and a particular polarization.

How then can the polarization selected by the electric dipole transition be specified independently of the spatial wave function?

For this purpose, let us consider all the spatial translations of one and the same emitted photon wave packet in the six-component physical Hilbert space. Denote by \(\mathcal H_E\) the closed linear subspace spanned by these wave packets,
\begin{equation}
\mathcal H_E
=
\overline{\operatorname{span}}
\left\{
\widetilde\Psi_{\mathbf x_0}
\mid\mathbf x_0\in\mathbb R^3
\right\}.
\label{eq:364}
\end{equation}
Let
\begin{equation}
\Omega_E=\{\mathbf p:|g(\mathbf p)|D>0\}
\label{eq:365}
\end{equation}
denote the momentum region covered by the emission. It lies in \(\Omega_{\mathrm{reg}}\), but the spectrum of the transition may exclude a subset of positive measure.

For \(\mathbf p\in\Omega_E\), put
\begin{equation}
L_{\mathbf I}(\mathbf p)
=\frac1{\sqrt2D}
\begin{pmatrix}
\mathbf w_{\mathbf I}\\
\mathbf n\times\mathbf w_{\mathbf I}
\end{pmatrix},
\qquad
h_E(\mathbf p)=Dg(\mathbf p).
\label{eq:365a}
\end{equation}
Then \(L_{\mathbf I}^\dagger L_{\mathbf I}=1\) and Eq. \eqref{eq:356} can be written as
\[
\widetilde\Psi_{\mathbf x_0}(\mathbf p)
=h_E(\mathbf p)\exp(-i\mathbf p\cdot\mathbf x_0/\hbar)
L_{\mathbf I}(\mathbf p).
\]
We will show that
\begin{equation}
\boxed{
\mathcal H_E
=\left\{
b(\mathbf p)L_{\mathbf I}(\mathbf p)
\mid b\in L^2(\Omega_E,d^3p)
\right\},
}
\label{eq:366}
\end{equation}
where functions defined on \(\Omega_E\) are understood to be extended by zero outside \(\Omega_E\).

In fact, suppose that a physical wave function \(\widetilde\Phi\) is orthogonal to every translated wave packet. Putting \(b=L_{\mathbf I}^\dagger\widetilde\Phi\), one has \(b\in L^2(\Omega_E,d^3p)\) and
\begin{equation}
\int_{\Omega_E}
b^*(\mathbf p)Dg(\mathbf p)
\exp(-i\mathbf p\cdot\mathbf x_0/\hbar)\,d^3p=0
\label{eq:367}
\end{equation}
for every \(\mathbf x_0\).

By Cauchy–Schwarz, \(b^*Dg\) is integrable. Fourier uniqueness gives \(b^*Dg=0\) almost everywhere, hence \(b=0\) almost everywhere on \(\Omega_E\).

Conversely, this condition implies orthogonality to all translates. The two closed subspaces in Eq. \eqref{eq:366} therefore have the same orthogonal complement.

The projection onto the polarization channel so obtained is given by
\begin{equation}
\boxed{
P_E(\mathbf p)
=L_{\mathbf I}(\mathbf p)L_{\mathbf I}^\dagger(\mathbf p),
\qquad\mathbf p\in\Omega_E.
}
\label{eq:367a}
\end{equation}
Within their common spectral range, transitions with the same real dipole direction select the same channel, independently of source position, spectral weight and common spectral phase. The closed span in Eq. \eqref{eq:366} makes no assumption about which superpositions can be prepared experimentally.

For any given specification of intrinsic polarization, the emitted photon has pure intrinsic polarization if and only if \(P_E\) belongs to the intrinsic algebra on \(\Omega_E\). Indeed, for an amplitude \(f\chi\) with \(\|\chi\|=1\), translations preserve \(\chi\). Since \(|f|=|h_E|>0\) almost everywhere there, the proof of Eq. \eqref{eq:366} gives the closed span \(L^2(\Omega_E,d^3p)\otimes\operatorname{span}\{\chi\}\), with projection \(1_{L^2(\Omega_E)}\otimes\chi\chi^\dagger\). Conversely, by Theorem~\ref{thm:1} an intrinsic projection of rank one at each momentum selects a single fixed ray throughout \(\Omega_E\).

For a normalized photon state \(\Phi\), the probability associated with the channel projection is
\begin{equation}
\langle\Phi|P_E|\Phi\rangle
=\int_{\Omega_E}
|L_{\mathbf I}^\dagger(\mathbf p)
\widetilde\Phi(\mathbf p)|^2\,d^3p,
\label{eq:367b}
\end{equation}
where \(P_E\) is extended by zero outside \(\Omega_E\).

This probability generally differs from the overlap probability for a single mode. Even integration over source positions retains a spectral weight [Appendix~\ref{sec:E.2}].

For the algebra generated by the channel projection and helicity, we work on \(\mathcal H_\gamma(\Omega_E)\), the physical photon space restricted to the emission spectrum, with identity \(1_{\mathrm{phys}}\).

The dimensionless helicity operator \(\Lambda\) is determined independently by the transformation properties of the photon under spatial rotations. Its action on a physical six-component spinor is given by
\begin{equation}
\Lambda
\begin{pmatrix}\mathbf a\\\mathbf b\end{pmatrix}
=
\begin{pmatrix}i\mathbf b\\-i\mathbf a\end{pmatrix},
\qquad
\mathbf b=\mathbf n\times\mathbf a.
\label{eq:367d}
\end{equation}
The real vectors \(\mathbf w_{\mathbf I}\) and \(\mathbf n\times\mathbf w_{\mathbf I}\) are perpendicular, so \(L_{\mathbf I}^\dagger\Lambda L_{\mathbf I}=0\). Since \(\Lambda^\dagger=\Lambda\) and \(\Lambda^2=1_{\mathrm{phys}}\), the pair \(L_{\mathbf I},\Lambda L_{\mathbf I}\) is an orthonormal basis at every momentum in \(\Omega_E\). Hence
\begin{equation}
\boxed{
\begin{aligned}
\Lambda P_E\Lambda&=1_{\mathrm{phys}}-P_E,\\
\mathcal H_\gamma(\Omega_E)
&=\mathcal H_E\oplus\Lambda\mathcal H_E.
\end{aligned}}
\label{eq:367e}
\end{equation}
The electric dipole channel projection and its orthogonal complement specify two mutually orthogonal polarization rays. The two projections alone generate a commutative algebra. The helicity operator provides in addition a definite coherent relation between these two rays.

In the helicity basis let \(\Pi_\pm=(1_{\mathrm{phys}}\pm\Lambda)/2\). Linear polarization implies \(L_{\mathbf I}^\dagger\Pi_\pm L_{\mathbf I}=1/2\). Hence the operator \(C_{\mathbf I,+-}=2\Pi_+P_E\Pi_-\) satisfies
\[
\begin{aligned}
C_{\mathbf I,+-}^\dagger C_{\mathbf I,+-}
&=\Pi_-,\\
C_{\mathbf I,+-}C_{\mathbf I,+-}^\dagger
&=\Pi_+.
\end{aligned}
\]
Thus each normalized negative-helicity amplitude \(e_-\) is paired with \(e_+=C_{\mathbf I,+-}e_-\).
Helicity distinguishes the two eigenspaces. The linear polarization ray selected by the dipole fixes the coherent correspondence between them without a prior phase convention for either eigenvector. A common phase remains free.

To compare the above results with Theorem~\ref{thm:1}, let \(V_{\mathbf I}=\mathcal U_{W_{\gamma\mathbf I}}\) denote the unitary mapping in Eq. \eqref{eq:49} restricted to \(\Omega_E\), and \(1_{\Omega_E}\) the unit operator on \(L^2(\Omega_E,d^3p)\).

The relations to be verified are
\begin{equation}
\boxed{
\begin{aligned}
V_{\mathbf I}^\dagger P_EV_{\mathbf I}
&=1_{\Omega_E}\otimes
\begin{pmatrix}1&0\\0&0\end{pmatrix}\\
&=1_{\Omega_E}\otimes\frac12(1_2+\tau_1)
\end{aligned}}
\label{eq:368}
\end{equation}
and
\begin{equation}
V_{\mathbf I}^\dagger\Lambda V_{\mathbf I}
=1_{\Omega_E}\otimes\tau_3.
\label{eq:369}
\end{equation}
Before making use of the physical basis \(W_{\gamma\mathbf I}\), let us construct the following three observables directly from the electric dipole channel projection and the helicity operator,
\begin{equation}
\begin{aligned}
\Gamma_{\gamma,1}&=2P_E-1_{\mathrm{phys}},\\
\Gamma_{\gamma,3}&=\Lambda,\\
\Gamma_{\gamma,2}
&=\frac1{2i}[\Gamma_{\gamma,3},\Gamma_{\gamma,1}].
\end{aligned}
\label{eq:370}
\end{equation}
By Eq. \eqref{eq:367e}, \(\Gamma_{\gamma,1}\) and \(\Gamma_{\gamma,3}\) anticommute and square to \(1_{\mathrm{phys}}\). With \(\Gamma_{\gamma,2}=-i\Gamma_{\gamma,3}\Gamma_{\gamma,1}\), this gives
\begin{equation}
\boxed{
\Gamma_{\gamma,i}\Gamma_{\gamma,j}
=\delta_{ij}1_{\mathrm{phys}}
+i\epsilon_{ijk}\Gamma_{\gamma,k}.
}
\label{eq:370a}
\end{equation}
The Pauli multiplication relations have thus been obtained without recourse to the Stratton basis.

Let us now put
\[
M_{\mathbf I}=-i\Lambda L_{\mathbf I}
=\frac1{\sqrt2D}
\begin{pmatrix}
\mathbf n\times\mathbf w_{\mathbf I}\\
-\mathbf w_{\mathbf I}
\end{pmatrix}.
\]
Making use of Eq. \eqref{eq:357} and comparing the two physical amplitudes \(L_{\mathbf I}\) and \(M_{\mathbf I}\) with the physical basis introduced in Section~\ref{sec:2}, one finds
\begin{equation}
\boxed{
\begin{aligned}
(L_{\mathbf I},M_{\mathbf I})
&=-\frac1{\sqrt2}
\begin{pmatrix}
\mathbf u&\mathbf v\\
\mathbf v&-\mathbf u
\end{pmatrix}\\
&=-W_{\gamma\mathbf I}.
\end{aligned}}
\label{eq:370b}
\end{equation}
Indeed, \(P_EL_{\mathbf I}=L_{\mathbf I}\), \(P_EM_{\mathbf I}=0\) and
\[
\Lambda L_{\mathbf I}=iM_{\mathbf I},\qquad
\Lambda M_{\mathbf I}=-iL_{\mathbf I}.
\]
This verifies Eqs. \eqref{eq:368} and \eqref{eq:369}. Thus
\begin{equation}
\boxed{
V_{\mathbf I}^\dagger\Gamma_{\gamma,i}V_{\mathbf I}
=1_{\Omega_E}\otimes\tau_i,
\qquad i=1,2,3.
}
\label{eq:371}
\end{equation}
Denoting by \(\mathfrak A_{\gamma\mathbf I}\) the realization of the intrinsic polarization algebra of Theorem~\ref{thm:1} on the physical Hilbert space of the photon, one obtains
\begin{equation}
\boxed{
\operatorname{alg}_{\mathbb C}
\{1_{\mathrm{phys}},P_E,\Lambda\}
=
\left.\mathfrak A_{\gamma\mathbf I}\right|_{\Omega_E}.
}
\label{eq:372}
\end{equation}
Only constant complex coefficients enter this algebra. The spatial translations defining the channel do not enter as generators. By Theorem~\ref{thm:1}, Eq. \eqref{eq:372} gives the full commutant of the bounded canonical spatial operators on the emission spectrum. Appendix~\ref{sec:E.2} relates the channel to the vanishing axial magnetic field, and Appendix~\ref{sec:E.3} verifies the restriction and the action of momentum translations.

A common phase \(\exp\bigl[i\beta(\mathbf p)\bigr]\) of \(L_{\mathbf I}\) and \(M_{\mathbf I}\) leaves \(P_E\), \(\Lambda\) and their algebra unchanged.

The corresponding Berry connection undergoes the transformation
\[
\mathbf R_{\gamma\mathbf I}
\longrightarrow
\mathbf R_{\gamma\mathbf I}
-\hbar\nabla_{\mathbf p}\beta.
\]
Specifying the canonical position thus requires a convention for this remaining phase.

\subsubsection{Transition matrix elements and the two local reference components}\label{sec:7.2.4}

The above result can be further understood in terms of the local electromagnetic field amplitudes.

According to the action of the helicity operator on the transverse physical subspace, one has
\begin{equation}
\begin{aligned}
\boldsymbol{\mathcal E}_{\Lambda\Psi}
&=i\boldsymbol{\mathcal B}_{\Psi},\\
\boldsymbol{\mathcal B}_{\Lambda\Psi}
&=-i\boldsymbol{\mathcal E}_{\Psi}.
\end{aligned}
\label{eq:373}
\end{equation}
It follows that
\begin{equation}
Y_{\gamma\mathbf I}[\Lambda\Psi]
=\tau_3Y_{\gamma\mathbf I}[\Psi].
\label{eq:374}
\end{equation}
Equation \eqref{eq:358} gives the emitted photon state and Eq. \eqref{eq:362} its local reference components. By Eq. \eqref{eq:374}, the state and its image under helicity give orthogonal local reference rays wherever the projections are nonzero.

For a given one-photon state \(\Psi\), consider the absorption transition of the same electric dipole from \(|g\rangle\) to \(|e\rangle\).

Apart from the common time-dependent phase arising from the free evolution of the source, the two interaction matrix elements at one and the same spacetime point \(x\) are given, according to Eqs. \eqref{eq:12}, \eqref{eq:352}, and \eqref{eq:373}, by
\begin{equation}
\begin{aligned}
\mathcal M_x[\Psi]
&=\langle e;0|H_{\mathrm{int}}(x)|g;\Psi\rangle\\
&=-\frac{d_0^*}{\sqrt{\epsilon_0}}
\mathcal E_{\mathbf I}[\Psi](x),\\[1mm]
\mathcal M_x[\Lambda\Psi]
&=-i\frac{d_0^*}{\sqrt{\epsilon_0}}
\mathcal B_{\mathbf I}[\Psi](x).
\end{aligned}
\label{eq:375a}
\end{equation}
The two local reference components can therefore be expressed as
\begin{equation}
\boxed{
Y_{\gamma\mathbf I}[\Psi](x)
=\frac{\sqrt{\epsilon_0}}{d_0^*}
\begin{pmatrix}
\mathcal M_x[\Psi]\\
i\mathcal M_x[\Lambda\Psi]
\end{pmatrix}.
}
\label{eq:375b}
\end{equation}
In accordance with Eq. \eqref{eq:169}, one has
\[
\begin{aligned}
&\frac{\epsilon_0}{|d_0|^2}
\left(
|\mathcal M_x[\Psi]|^2+
|\mathcal M_x[\Lambda\Psi]|^2
\right)\\
&\qquad=\frac12
\left(T_\gamma^{00}-T_\gamma^{II}\right).
\end{aligned}
\]
Equation \eqref{eq:375a} uses the same dipole interaction on two helicity-related states. Actual probabilities also depend on the interaction time, frequency response and material state. Determining the relative phase of the two matrix elements requires coherent operations.

Let \(\Psi_E\) be an arbitrary normalized state in \(\mathcal H_E\) for which the corresponding local field amplitudes exist. For an arbitrary normalized spinor \(\chi=(\chi_1,\chi_2)^{\mathrm T}\), consider the coherent superposition
\begin{equation}
\Psi_\chi
=\chi_1\Psi_E-i\chi_2\Lambda\Psi_E.
\label{eq:375d}
\end{equation}
According to Eq. \eqref{eq:367e}, the two states entering the superposition are orthogonal and have one and the same norm. Furthermore, it follows from Eq. \eqref{eq:366} that all the plane-wave components of \(\Psi_E\) satisfy Eq. \eqref{eq:360}.

Making use of Eq. \eqref{eq:374} and the linear dependence of the field amplitudes on the photon state, one obtains
\begin{equation}
\boxed{
\begin{aligned}
Y_{\gamma\mathbf I}[\Psi_\chi](x)
&=-\mathcal E_{\mathbf I}[\Psi_E](x)\chi,\\
Q_{\gamma\mathbf I}[\Psi_\chi](x)
&=|\mathcal E_{\mathbf I}[\Psi_E](x)|^2.
\end{aligned}}
\label{eq:375e}
\end{equation}
Wherever the reference projection is nonvanishing, its normalized coherence matrix is \(\chi\chi^\dagger\). It retains the relative phase of the two terms in the coherent superposition, whereas the total reference intensity is independent of \(\chi\).

A single real electric dipole transition selects only one linear polarization ray. Preparation of the superposition in Eq. \eqref{eq:375d} requires in addition the generation and coherent control of the state \(\Lambda\Psi_E\).

\subsection{Rotations of wave packets and the distribution of the axial angular momentum}\label{sec:7.3}

Before considering particular wave packets, let us examine how the two polarization amplitudes obtained from the electric dipole transition transform under a rotation about the electric dipole.

For a rotation \(\mathcal R\) about \(\mathbf I\), Eq. \eqref{eq:355} gives
\[
\mathcal R\mathbf w_{\mathbf I}(\mathbf n)
=\mathbf w_{\mathbf I}(\mathcal R\mathbf n).
\]
It follows from the covariance of the vector product under spatial rotations and the rotational invariance of the helicity that
\begin{equation}
\boxed{
\begin{aligned}
&\mathcal D_\gamma(\mathcal R)
(L_{\mathbf I},M_{\mathbf I})(\mathbf p)\\
&\qquad=(L_{\mathbf I},M_{\mathbf I})
(\mathcal R\mathbf p).
\end{aligned}}
\label{eq:375f}
\end{equation}
This relation holds wherever \(D\ne0\) and is independent of whether the emission spectrum is invariant under the rotation.

Taking \(\mathbf I=\mathbf e_z\), one sees that an active rotation through an angle \(\alpha\) about the \(z\) axis amounts, in the two-component representation so obtained, to replacing the azimuthal angle \(\phi\) by \(\phi-\alpha\). The corresponding generator is therefore \(L_{0z}=-i\hbar\partial_\phi\).

Under the common rephasing described at the end of Section~\ref{sec:7.2.3}, the same physical generator \(J_{\gamma,z}\) is represented by \(-i\hbar\partial_\phi+\hbar\partial_\phi\beta\). An arbitrary phase \(\beta(p,\mu)\), where \(\mu=\mathbf I\cdot\mathbf n\), remains undetermined by the axial rotation.

\subsubsection{An electron wave packet with a spherically symmetric canonical spatial wave function}\label{sec:7.3.1}

Let us first return to the electron wave packet in Eq. \eqref{eq:239}. Its rest-frame spin is directed along the positive \(z\) axis and its scalar canonical spatial wave function \(f(\mathbf p)=f(p)\) is spherically symmetric, satisfying
\[
\int |f(p)|^2\,d^3p=1.
\]
In spherical polar coordinates \((p,\theta,\phi)\) in momentum space, the positive-energy constraint gives
\begin{equation}
\widetilde\Psi_e(\mathbf p)
=f(p)\sqrt{\frac{E_e+mc^2}{2E_e}}
\begin{pmatrix}
1\\
0\\
b(p)\cos\theta\\
b(p)\sin\theta\,\exp(i\phi)
\end{pmatrix},
\qquad
b(p)=\frac{cp}{E_e+mc^2}.
\label{eq:376}
\end{equation}
Under an active rotation through an angle \(\alpha\) about the \(z\) axis, the first and third components acquire the phase factor \(\exp(-i\alpha/2)\).

As for the fourth component, the replacement of \(\phi\) by \(\phi-\alpha\) gives rise to the factor \(\exp(-i\alpha)\) owing to the presence of the azimuthal phase \(\exp(i\phi)\). Upon multiplication by the spin rotation factor \(\exp(i\alpha/2)\), one obtains precisely the same phase factor \(\exp(-i\alpha/2)\).

Consequently,
\begin{equation}
\boxed{
J_{e,z}\widetilde\Psi_e
=\frac{\hbar}{2}\widetilde\Psi_e.
}
\label{eq:379}
\end{equation}
To examine the distribution of this angular momentum between the laboratory spin and orbital angular momentum, let us put
\begin{equation}
\overline\kappa
=\int |f(p)|^2\frac{mc^2}{E_e}\,d^3p.
\label{eq:380}
\end{equation}
Since the angular average of \(\sin^2\theta\) is \(2/3\), the integrated weight of the fourth component of the Dirac wave function is given by
\begin{equation}
\begin{aligned}
P_4
&=\frac12\int |f(p)|^2
\left(1-\frac{mc^2}{E_e}\right)
\sin^2\theta\,d^3p\\
&=\frac{1-\overline\kappa}{3}.
\end{aligned}
\label{eq:381}
\end{equation}
The fourth component has an azimuthal winding number of unity and belongs to the eigenvalue \(-1\) of \(\Sigma_{Dz}\).

Making use of the projection relations in Eqs. \eqref{eq:283} and \eqref{eq:284}, one obtains
\begin{equation}
\boxed{
\begin{aligned}
\langle L_{e,z}\rangle
&=\hbar P_4
=\frac{\hbar}{3}(1-\overline\kappa),\\
\langle S_{e,z}\rangle
&=\frac{\hbar}{2}(1-2P_4)
=\frac{\hbar}{6}(1+2\overline\kappa).
\end{aligned}}
\label{eq:382}
\end{equation}
The component weight \(P_4\) enables us to calculate these two expectation values. Since the matrix part of the rotation acting alone does not in general preserve the positive-energy subspace, \(P_4\) cannot be interpreted directly as the probability of measuring a downward laboratory spin.

The sum of the two expectation values is
\begin{equation}
\langle L_{e,z}\rangle+\langle S_{e,z}\rangle
=\frac{\hbar}{2}.
\label{eq:383}
\end{equation}
It is interesting to see that the electron has a nonvanishing expectation value of the axial laboratory orbital angular momentum even though its canonical spatial wave function is spherically symmetric. The azimuthal phase responsible for this orbital angular momentum arises from the positive-energy constraint.

This result is in agreement with Eqs. \eqref{eq:291}, \eqref{eq:293}, and \eqref{eq:295}. The two expectation values in Eq. \eqref{eq:382} were also obtained by Závada \cite{Zavada2007} in his consideration of the orbital motion of fermions for a state with \(j=j_z=1/2\) and vanishing orbital angular momentum quantum number of the upper components.

\subsubsection{A photon wave packet having a definite azimuthal quantum number}\label{sec:7.3.2}

Let the Stratton vector be \(\mathbf I=\mathbf e_z\) and put \(\mu=\cos\theta\).

Consider a photon having an arbitrary pure intrinsic polarization \(\chi=(\chi_1,\chi_2)^{\mathrm T}\) and a scalar canonical spatial wave function with a definite azimuthal quantum number \(\ell\),
\begin{equation}
F_{\mathbf I}(\mathbf p)
=A(p,\mu)\exp(i\ell\phi)\chi,
\qquad
\ell\in\mathbb Z,
\qquad
\chi^\dagger\chi=1.
\label{eq:384}
\end{equation}
Here \(A(p,\mu)\) is a smooth amplitude with an annular angular spectrum whose support excludes zero momentum and the singular directions of the polarization basis. It is normalized in accordance with
\[
\int |A(p,\mu)|^2\,d^3p=1.
\]
Since in this case \(\mathbf u=\mathbf e_\theta\) and \(\mathbf v=\mathbf e_\phi\), the corresponding six-component wave function is given by
\begin{equation}
\widetilde\Psi_\gamma
=\frac{A(p,\mu)\exp(i\ell\phi)}{\sqrt2}
\begin{pmatrix}
\chi_1\mathbf e_\theta+\chi_2\mathbf e_\phi\\
\chi_1\mathbf e_\phi-\chi_2\mathbf e_\theta
\end{pmatrix}.
\label{eq:385}
\end{equation}
To examine directly the rotation of this wave function, let us introduce the following fixed circular basis in the laboratory,
\begin{equation}
\mathbf e_r
=\frac{\mathbf e_x+ir\mathbf e_y}{\sqrt2},
\quad r=\pm1,
\qquad
\mathbf e_0=\mathbf e_z.
\label{eq:386}
\end{equation}
Under an active rotation about the \(z\) axis, these basis vectors transform as
\begin{equation}
\mathcal R_z(\alpha)\mathbf e_r
=\exp(-ir\alpha)\mathbf e_r,
\qquad r=+1,0,-1.
\label{eq:387}
\end{equation}
For \(r=\pm1\), one has
\[
\begin{aligned}
\mathbf e_r^\dagger\mathbf e_\theta
&=\frac{\mu}{\sqrt2}\exp(-ir\phi),\\
\mathbf e_r^\dagger\mathbf e_\phi
&=-\frac{ir}{\sqrt2}\exp(-ir\phi).
\end{aligned}
\]
Denoting by \(\psi_r\) the column formed by the electric and magnetic components of Eq. \eqref{eq:385} along \(\mathbf e_r\), one obtains
\begin{equation}
\boxed{
\psi_r
=\frac{A(p,\mu)}{2}\exp\bigl[i(\ell-r)\phi\bigr]
\begin{pmatrix}
\mu\chi_1-ir\chi_2\\
-ir\chi_1-\mu\chi_2
\end{pmatrix},
\qquad r=\pm1.
}
\label{eq:388}
\end{equation}
For \(r=0\), one has
\begin{equation}
\psi_0
=\frac{A(p,\mu)}{\sqrt2}\exp(i\ell\phi)
\sqrt{1-\mu^2}
\begin{pmatrix}
-\chi_1\\
\chi_2
\end{pmatrix}.
\label{eq:389}
\end{equation}
It is thus seen that each nonvanishing component in the fixed circular basis has the azimuthal phase factor
\begin{equation}
\boxed{
\exp\bigl[i(\ell-r)\phi\bigr],
\qquad r=+1,0,-1.
}
\label{eq:390}
\end{equation}
The additional factor \(\exp(-ir\phi)\) arises from resolving the transverse polarization basis along the fixed basis vectors in the laboratory. It is present also when the photon is in an eigenstate of helicity.

Under an active axial rotation through \(\alpha\), the change of argument and rotation of the basis vector give \(\exp\bigl[-i(\ell-r)\alpha\bigr]\exp(-ir\alpha)=\exp(-i\ell\alpha)\). Hence
\begin{equation}
\boxed{
J_{\gamma,z}\widetilde\Psi_\gamma
=\ell\hbar\widetilde\Psi_\gamma.
}
\label{eq:393}
\end{equation}
On the other hand, in the two-component representation specified by the same Stratton vector, one has
\[
L_{0z}F_{\mathbf I}
=-i\hbar\partial_\phi F_{\mathbf I}
=\ell\hbar F_{\mathbf I}.
\]
The eigenvalue of the axial total angular momentum thus remains equal to \(\ell\hbar\) upon an arbitrary change of the intrinsic polarization spinor \(\chi\), provided that the scalar canonical spatial wave function is kept unchanged.

This is in agreement with Eqs. \eqref{eq:272} and \eqref{eq:308}. Białynicki-Birula and Białynicka-Birula \cite{Birula2017} also pointed out, following their Eq. (25), that in the corresponding polarization basis the connection term cancels the explicit helicity term in \(J_z\).

In comparing the azimuthal quantum numbers occurring in different polarization bases, it is essential to take account of the azimuthal phases of the polarization basis vectors themselves. For example, for the Bessel mode of a definite helicity \(\sigma\) in Eqs. (24) and (25) of Bliokh et al. \cite{Bliokh2010}, the total angular momentum quantum number is the sum of the azimuthal quantum number of their scalar spectrum and \(\sigma\).

\subsubsection{Compensation between the laboratory spin and orbital angular momentum}\label{sec:7.3.3}

The rotation phase of the wave packet as a whole determines the eigenvalue of the total angular momentum along the axis of rotation. To find out how this angular momentum is distributed between the laboratory spin and orbital angular momentum, one has further to examine the weights of the individual azimuthal harmonics.

Denote by \(h\) the expectation value of the dimensionless helicity in the intrinsic polarization state \(\chi\),
\begin{equation}
h=\chi^\dagger\hat\lambda\chi
=2\operatorname{Im}(\chi_1^*\chi_2),
\qquad
\hat\lambda=\sigma_y,
\qquad
-1\le h\le1.
\label{eq:394}
\end{equation}
Let \(w_r(\mu)\) be defined by
\[
\psi_r^\dagger\psi_r
=|A(p,\mu)|^2w_r(\mu).
\]
Adding the weights of the electric and magnetic components along one and the same fixed basis vector, one obtains from Eqs. \eqref{eq:388} and \eqref{eq:389}
\begin{equation}
\boxed{
\begin{aligned}
w_+&=\frac14(1+\mu^2+2\mu h),\\
w_0&=\frac12(1-\mu^2),\\
w_-&=\frac14(1+\mu^2-2\mu h).
\end{aligned}}
\label{eq:395}
\end{equation}
It follows that
\begin{equation}
\sum_{r=-1}^{1}w_r=1,
\qquad
\sum_{r=-1}^{1}rw_r=h\mu.
\label{eq:396}
\end{equation}
The components corresponding to \(r=0\) are the electric and magnetic field components along the fixed \(z\) axis in the laboratory. For a plane wave propagating obliquely to this axis, these components can be nonvanishing, consistently with the transversality of both fields with respect to the direction of propagation.

\topic{Expectation values obtained from the azimuthal phases and component weights}
The laboratory position is the normalized first moment of the energy density, as in Eq. \eqref{eq:32}. For \(H=cp\), the momentum-space calculation in Appendix~\ref{sec:A.3} gives
\begin{equation}
\begin{aligned}
N_i&=\Pi_\gamma\sqrt H\,
i\hbar\partial_{p_i}\sqrt H\,\Pi_\gamma,\\
X_i&=\Pi_\gamma\,i\hbar\partial_{p_i}\Pi_\gamma,
\end{aligned}
\label{eq:396a}
\end{equation}
Projecting the differential and spin parts of the rotation generator as in Section~\ref{sec:6.4.1} gives their axial components (see Appendix~\ref{sec:D.1.1}),
\begin{equation}
\begin{aligned}
L_{\gamma,z}
&=\Pi_\gamma(-i\hbar\partial_\phi)\Pi_\gamma,\\
S_{\gamma,z}
&=\Pi_\gamma S_z^{(6)}\Pi_\gamma,
\end{aligned}
\label{eq:396b}
\end{equation}
where the differential operators act on the whole products to their right and \(S_z^{(6)}\) is given by Eq. \eqref{eq:281}.

For a physical state \(\Pi_\gamma\Psi=\Psi\) belonging to the domain of an operator \(O\), one has
\begin{equation}
\langle\Pi_\gamma O\Pi_\gamma\rangle_\Psi
=\langle O\rangle_\Psi.
\label{eq:396c}
\end{equation}
The energy weight has been removed by the normalization of the first moment of energy. Making use of the probability inner product in Eq. \eqref{eq:8} and taking account of Eqs. \eqref{eq:387} and \eqref{eq:390}, one obtains
\begin{equation}
\begin{aligned}
\langle S_{\gamma,z}\rangle
&=\hbar\int |A|^2
\sum_{r=-1}^{1}rw_r\,d^3p,\\
\langle L_{\gamma,z}\rangle
&=\hbar\int |A|^2
\sum_{r=-1}^{1}(\ell-r)w_r\,d^3p.
\end{aligned}
\label{eq:397}
\end{equation}
Putting
\[
\overline\mu=\int |A(p,\mu)|^2\mu\,d^3p
\]
and substituting Eq. \eqref{eq:396} into Eq. \eqref{eq:397}, one finds
\begin{equation}
\boxed{
\begin{aligned}
\langle S_{\gamma,z}\rangle
&=\hbar h\overline\mu,\\
\langle L_{\gamma,z}\rangle
&=\hbar(\ell-h\overline\mu).
\end{aligned}}
\label{eq:399}
\end{equation}
With the scalar canonical spatial wave function kept unchanged, a change in the expectation value of the axial laboratory spin is accompanied by an equal and opposite change in that of the axial laboratory orbital angular momentum.

In particular, even in the case of \(\ell=0\), the two expectation values can individually be different from zero.

\topic{Axial angular momentum operators for an arbitrary photon wave packet}
The above compensation can be established at the operator level.

For this purpose, consider an arbitrary smooth two-component wave function \(F(\mathbf p)\) of compact support excluding zero momentum and the singular directions of the polarization basis. It may contain different azimuthal harmonics and need not possess a pure intrinsic polarization.

Resolving the physical basis \(W_{\gamma\mathbf I}\) along the fixed circular basis vectors, one obtains
\begin{equation}
\psi_r=\exp(-ir\phi)B_r(\mu)F(\mathbf p),
\qquad r=+1,0,-1,
\label{eq:401a}
\end{equation}
where
\begin{equation}
\begin{aligned}
B_{\pm1}
&=\frac12(\mu\sigma_z\mp i\sigma_x),\\
B_0
&=-\frac{\sqrt{1-\mu^2}}{\sqrt2}\sigma_z.
\end{aligned}
\label{eq:401b}
\end{equation}
It is readily verified that
\begin{equation}
\sum_r B_r^\dagger B_r=1_2,
\qquad
\sum_r rB_r^\dagger B_r=\mu\hat\lambda.
\label{eq:401c}
\end{equation}
Let us now express the two projected operators in Eq. \eqref{eq:396b} in the two-component representation. Since \(B_r\) is independent of \(\phi\), one has
\begin{equation}
\begin{aligned}
S_{\gamma,z}F
&=\hbar\sum_r rB_r^\dagger B_rF\\
&=\hbar\mu\hat\lambda F,
\\[2mm]
L_{\gamma,z}F
&=\sum_r \exp(ir\phi)B_r^\dagger
(-i\hbar\partial_\phi)
\left(\exp(-ir\phi)B_rF\right)\\
&=-i\hbar\partial_\phi F
-\hbar\mu\hat\lambda F.
\end{aligned}
\label{eq:401d}
\end{equation}
It follows, in view of \(L_{0z}=-i\hbar\partial_\phi\), that on the common domain specified above,
\begin{equation}
\boxed{
\begin{aligned}
J_{\gamma,z}&=L_{0z},\\
S_{\gamma,z}&=\hbar\mu\hat\lambda,\\
L_{\gamma,z}-L_{0z}
&=-\hbar\mu\hat\lambda.
\end{aligned}}
\label{eq:401e}
\end{equation}
The azimuthal phases of the six-component wave function, in conjunction with the physical projections in Eq. \eqref{eq:396b}, thus reproduce the operator relations \eqref{eq:308} and \eqref{eq:309} obtained in Section~\ref{sec:6}.

It is particularly interesting to see from Eq. \eqref{eq:401d} that the additional term in the laboratory orbital angular momentum arises entirely from the differentiation of the phase factors \(\exp(-ir\phi)\).

Comparison with Eq. \eqref{eq:35} gives
\begin{equation}
\boxed{
(\mathbf R_{\gamma\mathbf I}\times\mathbf p)_z
=-\hbar\sum_r rB_r^\dagger B_r.
}
\label{eq:401f}
\end{equation}
This gives a direct relation between the azimuthal phase structure of the physical polarization amplitudes and the contribution of the Berry connection to the laboratory orbital angular momentum.

Even when \(h\overline\mu=0\), the compensation expressed by Eq. \eqref{eq:401e} still holds at the operator level.

The fixed circular weights \(w_r\) generally differ from the axial spin and orbital spectral probabilities. \ref{sec:D} derives the joint law and compares second moments. See also Eqs. (8) and (9) of Motta et al. \cite{Motta2019}.

For axial dipole emission at the origin, \(\ell=h=0\). Both means vanish, but the nonzero fluctuations cancel exactly [Eqs. \eqref{eq:401i}–\eqref{eq:401k} of \ref{sec:D}].

\subsection{Physical significance of the foregoing results}\label{sec:7.4}

We have recovered the rest-frame spin from magnetic response and the standard boost, and the intrinsic polarization algebra from the dipole channel and helicity on the emission spectrum.

To compare their actions put
\[
(\Gamma_i,t_i)=
\begin{cases}
(2s_{B,i}/\hbar,\sigma_i)&\text{for the electron},\\
(\Gamma_{\gamma,i},\tau_i)&\text{for the photon on }\Omega_E,
\end{cases}
\]
with \(\Gamma_{\gamma,i}\) as in Eq. \eqref{eq:370}.

According to Eqs. \eqref{eq:348}, \eqref{eq:370b}, and \eqref{eq:371}, the physical operators so obtained satisfy, for either particle,
\begin{equation}
\boxed{
\Gamma_iW=Wt_i,\qquad i=1,2,3.
}
\label{eq:401kprime}
\end{equation}

For the electron, Eq. \eqref{eq:347} gives the action on the local reference pair. For the photon, Appendix~\ref{sec:E.3.3} derives the corresponding action from the extinction properties of the dipole channel and the action of helicity [Eq. \eqref{eq:E27}]. Thus, for any physical spinor \(z\) at a momentum under consideration,
\begin{equation}
\boxed{
J^\dagger\Gamma_i z=t_iJ^\dagger z,
\qquad i=1,2,3,
}
\label{eq:401l}
\end{equation}
where the columns of \(J\) are the two local reference states determined in Section~\ref{sec:4}.

Thus the same Pauli matrices act on the intrinsic spinor and the local pair. Inserting \(z=W\chi\) in Eq. \eqref{eq:401l} and using Eq. \eqref{eq:401kprime} gives \(J^\dagger Wt_i\chi=t_iJ^\dagger W\chi\) for every \(\chi\). Irreducibility then yields
\[
[J^\dagger W,t_i]=0\quad(i=1,2,3)
\quad\Longrightarrow\quad
J^\dagger W(\mathbf p)=g_J(\mathbf p)1_2.
\]
Consequently,
\begin{equation}
\boxed{
\begin{aligned}
J^\dagger\Pi(\mathbf p)J
&=a(\mathbf p)1_2,\\
a(\mathbf p)&=|g_J(\mathbf p)|^2.
\end{aligned}}
\label{eq:401m}
\end{equation}
The factors \(a(\mathbf p)\) in Eq. \eqref{eq:133} are positive on the respective nonsingular regions. These checks establish the common scalar character of the response and the equality of the projection strengths found in Section~\ref{sec:4}. For the photon this check applies on \(\Omega_E\). Specifying the canonical position also requires a convention for the common phase of the two basis vectors, which these checks leave undetermined. The uniqueness of each reference subspace follows from Theorem~\ref{thm:2}.

Rotations provide a separate check. For the electron, the positive-energy constraint gives the fourth component in Eq. \eqref{eq:376} its azimuthal phase and hence a nonzero laboratory orbital contribution even for a spherically symmetric canonical wave function. For the photon the phase imposed by transversality gives an orbital contribution along the Stratton vector that cancels the laboratory spin on the common operator domain [Eq. \eqref{eq:401e}].


\section{Discussion and conclusions}\label{sec:8}

\subsection{Common characterization of the two intrinsic degrees of freedom and their different physical implications under spatial rotations}\label{sec:8.1}

The rest-frame spin of the electron and the intrinsic polarization of the photon are compared in Table~\ref{tab:comparison}.

It has been shown that for an electron possessing a pure rest-frame spin state and a photon possessing a pure intrinsic polarization state, one has, respectively,
\begin{equation}
\boxed{
\begin{aligned}
\begin{pmatrix}
\varphi_1(x)\\
\varphi_2(x)
\end{pmatrix}
&=\Phi_{e,f}(x)\chi_e,\\[3mm]
\begin{pmatrix}
-\mathcal E_{\mathbf I}(x)\\
\mathcal B_{\mathbf I}(x)
\end{pmatrix}
&=\Phi_{\gamma\mathbf I,f}(x)\chi_\gamma.
\end{aligned}}
\label{eq:402}
\end{equation}
In either case, the canonical spatial wave function enters the two local reference components through one and the same complex factor. Wherever the reference projection is nonvanishing, its normalized coherence matrix is determined entirely by the intrinsic spinor and is independent of the canonical spatial wave function.

In particular, when both components are nonvanishing, their amplitude ratio and relative phase are independent of the canonical spatial wave function.

The physical significance of the three Pauli operators becomes particularly clear when one considers the effect of a spatial rotation on the two particles.

To see this, let us take a scalar canonical spatial wave function of the form
\[
f(\mathbf p)=A(p,\cos\theta)\exp(i\ell\phi),
\qquad \ell\in\mathbb Z.
\]
For the electron, let the \(z\) axis be the spin quantization axis in its rest frame. For the photon, take the Stratton vector to be \(\mathbf I=\mathbf e_z\).

Denoting by \(\chi_{e,\pm}\) the two eigenspinors of \(\sigma_z\) belonging to the eigenvalues \(\pm1\), one obtains from Eqs. \eqref{eq:295} and \eqref{eq:308}
\begin{equation}
\boxed{
\begin{aligned}
J_{e,z}f\chi_{e,\pm}
&=\hbar\left(\ell\pm\frac12\right)
f\chi_{e,\pm},\\[2mm]
J_{\gamma,z}f\chi_\gamma
&=\hbar\ell f\chi_\gamma,
\end{aligned}}
\label{eq:403}
\end{equation}
where \(\chi_\gamma\) is an arbitrary normalized intrinsic polarization spinor.

It is seen that a reversal of the rest-frame spin of the electron along the quantization axis, with its canonical spatial state kept unchanged, changes the eigenvalue of the axial total angular momentum by one unit of \(\hbar\).

For the photon, the eigenvalue of the axial total angular momentum remains unchanged upon an arbitrary change of its intrinsic polarization. In particular, even a reversal of the helicity of the photon leaves the eigenvalue of the total angular momentum along the Stratton vector unchanged, provided that the canonical spatial state is kept unchanged in the same specification.

As is shown by Eq. \eqref{eq:401e}, the laboratory spin along the Stratton vector is compensated exactly by the contribution of the Berry connection to the laboratory orbital angular momentum along the same direction.

For the electron, the angular momentum left upon subtraction of the canonical orbital angular momentum from the total angular momentum is just the rest-frame spin. For the photon, the corresponding angular momentum depends on the direction of the momentum. As has been shown in Section~\ref{sec:6.4.4}, the two-dimensionality of the physical polarization space and the helicity spectrum of the photon preclude the elimination of this directional dependence by a choice of the transverse basis.

The three components of the rest-frame spin of the electron are themselves the generators of rotations of its two-component spinor in ordinary space. The expectation values of the three intrinsic polarization operators of the photon specify its state of polarization on or inside the Poincaré sphere.
\begin{table}[p]
\centering
\caption{Comparison of the rest-frame spin of the electron with the intrinsic polarization of the photon.}\label{tab:comparison}\medskip
\fontsize{9}{11.6}\selectfont
\setlength{\tabcolsep}{5pt}
\renewcommand{\arraystretch}{1.24}
\begin{tabular}{@{}>{\raggedright\arraybackslash}p{.289\linewidth}>{\raggedright\arraybackslash}p{.326\linewidth}>{\raggedright\arraybackslash}p{.337\linewidth}@{}}
\toprule
\textbf{Physical property} & \textbf{Rest-frame spin of the electron} & \textbf{Intrinsic polarization of the photon}\\ \midrule
Relativistic wave function & Four-component Dirac spinor & Six-component photon spinor\\
\addlinespace[3pt]
Physical constraint & Positive-energy constraint & Transversality and the positive-frequency Maxwell equations\\
\addlinespace[3pt]
Physical reference for specifying the intrinsic state at different momenta & Rest frame and standard rotationless Lorentz boosts & A given real Stratton vector \(\mathbf I\)\\
\addlinespace[3pt]
Local reference vectors & Two positive-energy Dirac spinors at rest & Two local field vectors invariant under Lorentz boosts along \(\mathbf I\)\\
\addlinespace[3pt]
Local reference components & \(\varphi_1,\ \varphi_2\) & \(-\mathcal E_{\mathbf I},\ \mathcal B_{\mathbf I}\)\\
\addlinespace[3pt]
Squared norm of the projection of either reference vector onto the physical subspace & \(\displaystyle\frac{E_e+mc^2}{2E_e}\) & \(\displaystyle\frac{1-\mu^2}{2}\)\\
\addlinespace[3pt]
Complete algebra of intrinsic operators & \(M_2(\mathbb C)\) & \(M_2(\mathbb C)\)\\
\addlinespace[3pt]
Physical significance of the three Pauli operators & Multiplication by \(\hbar/2\) gives the three spatial components of the rest-frame spin & Their expectation values specify a point on or inside the Poincaré sphere\\
\addlinespace[3pt]
Criterion for intrinsic purity in terms of the local reference components & The nonvanishing upper two-component spinors belong to one and the same ray almost everywhere & The nonvanishing two-component axial field amplitudes belong to one and the same ray almost everywhere\\
\addlinespace[3pt]
Change of the physical reference & A change of the spin quantization axis amounts to a momentum-independent unitary change of basis & A change of the Stratton vector amounts in general to a momentum-dependent unitary change of basis\\
\addlinespace[3pt]
Laboratory spin & \(\displaystyle\mathbf s_\parallel+\frac{mc^2}{E_e}\mathbf s_\perp\) & \(\hbar\hat\lambda\mathbf n\)\\
\addlinespace[3pt]
Angular momentum left upon subtraction of the canonical orbital angular momentum & \(\mathbf s\) & \(\displaystyle\hbar\hat\lambda\frac{\mathbf n-\mu\mathbf I}{1-\mu^2}\)\\
\addlinespace[3pt]
Action of a spatial rotation on the intrinsic spinor for a fixed reference & One and the same rotation matrix for all momentum components & A rotation matrix depending in general on the direction of propagation\\
\addlinespace[3pt]
Effect of a spatial rotation on the purity of the intrinsic state for a fixed reference & The purity is preserved & The purity may be reduced\\
\addlinespace[3pt]
Physical test by means of interactions & Magnetic response and the inverse standard rotationless Lorentz boost & Real electric dipole transition and helicity\\
\bottomrule
\end{tabular}
\end{table}

Here \(\mu=\mathbf I\cdot\mathbf n\). The criteria for intrinsic purity refer to the local reference components over a whole equal-time hypersurface. For a photon in an eigenstate of helicity, the intrinsic polarization remains pure under an arbitrary spatial rotation. When both helicity amplitudes are nonvanishing, the necessary and sufficient condition for the preservation of purity is given by Eq. \eqref{eq:270}. For a three-dimensional square-integrable photon wave packet, this condition reduces to \(\mathcal R\mathbf I=\pm\mathbf I\), as is shown by Eq. \eqref{eq:270g}.

\subsection{Physical significance of the Stratton vector}\label{sec:8.2}

With the same standard rotationless boosts, changing the electron spin quantization axis gives a constant basis transformation and leaves the canonical position unchanged. For the photon, put \(W=W_{\gamma\mathbf I}\) and compare
\begin{equation}
W(\mathbf p)W^\dagger(\mathbf p)
=\Pi_\gamma(\mathbf p)
\label{eq:404}
\end{equation}
and
\begin{equation}
W(\mathbf p)W^\dagger(\mathbf p')
=K_{\mathbf I}(\mathbf p,\mathbf p').
\label{eq:405}
\end{equation}
The projection in Eq. \eqref{eq:404} is independent of \(\mathbf I\). The correspondence in Eq. \eqref{eq:405} pairs physical amplitudes represented by the same spinor at different momenta and generally depends on \(\mathbf I\).

Since \(W^\dagger(\mathbf p)W(\mathbf p)=1_2\), one has
\[
K_{\mathbf I}(\mathbf p,\mathbf p'')
K_{\mathbf I}(\mathbf p'',\mathbf p')
=K_{\mathbf I}(\mathbf p,\mathbf p').
\]
The correspondence so specified is independent of the intermediate momentum. Parallel transport associated with the Berry connection is in general path dependent owing to the nonvanishing Berry curvature, as can be seen from Eq. \eqref{eq:A53a}.

Furthermore, according to Eq. \eqref{eq:82a}, an arbitrary intrinsic polarization operation can be carried out either before or after the change of momentum specified by \(K_{\mathbf I}(\mathbf p,\mathbf p')\), with precisely the same result. The Stratton vector thus enters both the specification of the complete algebra of intrinsic polarization operators and that of the canonical momentum translations preserving the intrinsic polarization.

It is worthwhile to notice that \(W_{\gamma\mathbf I}\) is homogeneous of degree zero in the momentum. Consequently, for \(\alpha>0\),
\[
K_{\mathbf I}(\alpha\mathbf p,\mathbf p)
=\Pi_\gamma(\mathbf p).
\]
The correspondence between the physical polarization amplitudes having one and the same direction of propagation is therefore independent of the frequency and of the Stratton vector. The directional reference is needed in comparing the complete intrinsic polarization states associated with different directions of propagation.

The same reference enters the Berry connection in Eq. \eqref{eq:42}. Within the phase convention of Eq. \eqref{eq:39}, write \(W_{\gamma\mathbf I'}=W_{\gamma\mathbf I}G\). Three operations must be distinguished.

\textbf{A change of representation.} For the same state and observables, the new representatives are \(G^\dagger F_{\mathbf I}\), \(G^\dagger MG\) and \(G^\dagger\mathbf qG\) [Eqs. \eqref{eq:92} and \eqref{eq:278g}]. This Berry gauge transformation leaves all measurement statistics unchanged.

\textbf{A new specification for the same photon state.} Taking \(\mathbf I'\) as the physical reference selects \(-\mathcal E_{\mathbf I'}\) and \(\mathcal B_{\mathbf I'}\) in Eq. \eqref{eq:402}. The new intrinsic operator and canonical position are represented by \(M\) and \(\mathbf q\) in the new basis. The directional dependence of \(G\) generally changes the intrinsic algebra and canonical position, while \(G^\dagger\hat\lambda G=\hat\lambda\). The common phase freedom is discussed in Section~\ref{sec:7.2.3}.

\textbf{A change of reference at fixed coefficients.} In Eq. \eqref{eq:93}, keeping \(f\) and \(\chi_\gamma\) fixed generally gives different physical wave packets. Even for definite helicity the relative phase in Eq. \eqref{eq:96} affects interference. Since the canonical positions can differ, equal scalar functions alone do not establish equality of the canonical spatial states.

\topic{Intrinsic polarization of a photon emitted by a real electric dipole with respect to two different Stratton vectors}
An example will serve to illustrate the difference between a change of representation and a change in the physical specification of intrinsic polarization.

Consider the free-space dipole wave packet of Eq. \eqref{eq:358} for a source at the origin, a real electric dipole along the \(z\) axis, and a complete angular spectrum.

Denote by \(g(p)\) the radial factor in its normalized momentum-space wave function and put
\[
n_j=\mathbf n\cdot\mathbf e_j,
\qquad
F_j=W_{\gamma\mathbf e_j}^\dagger
\widetilde\Psi_\gamma.
\]
For one and the same six-component photon wave function, one obtains
\begin{equation}
\begin{gathered}
\widetilde\Psi_\gamma(\mathbf p)
=\frac{g(p)}{\sqrt2}
\begin{pmatrix}
\mathbf e_z-n_z\mathbf n\\
\mathbf n\times\mathbf e_z
\end{pmatrix},
\\[3mm]
F_z=-g(p)\sqrt{1-n_z^2}
\begin{pmatrix}1\\0\end{pmatrix},
\\[3mm]
F_x=\frac{g(p)}{\sqrt{1-n_x^2}}
\begin{pmatrix}n_xn_z\\n_y\end{pmatrix}.
\end{gathered}
\label{eq:406a}
\end{equation}
Taking the \(x\) axis as the polar axis and putting
\[
n_x=\cos\theta,\qquad
n_y=\sin\theta\cos\phi,\qquad
n_z=\sin\theta\sin\phi,
\]
one can write \(F_x\) in the form
\[
F_x=g(p)
\begin{pmatrix}
\cos\theta\sin\phi\\
\cos\phi
\end{pmatrix}.
\]
The off-diagonal elements of \(F_xF_x^\dagger\) vanish upon integration over the azimuthal angle. The ratio of the angular integrals of the squared moduli of the first and second components is given by
\[
\frac{\displaystyle\int_{-1}^{1}u^2\,du}
{\displaystyle\int_{-1}^{1}du}
=\frac13,
\qquad u=\cos\theta.
\]
Consequently, the intrinsic polarization density matrices
\[
\rho_j=\int F_jF_j^\dagger\,d^3p
\]
specified by the two Stratton vectors \(\mathbf e_z\) and \(\mathbf e_x\), respectively, are given by
\begin{equation}
\boxed{
\begin{aligned}
\rho_z&=
\begin{pmatrix}
1&0\\
0&0
\end{pmatrix},
&
\rho_x&=
\begin{pmatrix}
1/4&0\\
0&3/4
\end{pmatrix},\\[3mm]
\operatorname{tr}\rho_z^2&=1,
&
\operatorname{tr}\rho_x^2&=\frac58.
\end{aligned}}
\label{eq:406b}
\end{equation}
The photon emitted by the electric dipole thus possesses a pure intrinsic polarization with respect to \(\mathbf e_z\) and a mixed intrinsic polarization with respect to \(\mathbf e_x\).

One may ask whether the difference between the two values of the purity in Eq. \eqref{eq:406b} is consistent with Berry gauge invariance.

To answer this question, let
\[
P_1=\frac12(1_2+\tau_1)
=\begin{pmatrix}
1&0\\
0&0
\end{pmatrix}
\]
and denote by \(G\) the unitary matrix relating the two physical bases,
\[
W_{\gamma\mathbf e_x}
=W_{\gamma\mathbf e_z}G.
\]
Since \(F_x=G^\dagger F_z\), the first intrinsic polarization channel originally specified by \(\mathbf e_z\) is represented in the \(\mathbf e_x\) basis by \(G^\dagger P_1G\). On the other hand, the first channel specified by \(\mathbf e_x\) is represented in this basis by \(P_1\).

For one and the same photon state in one and the same representation, one therefore obtains
\begin{equation}
\boxed{
\begin{aligned}
\int F_x^\dagger G^\dagger P_1G F_x\,d^3p
&=\int F_z^\dagger P_1F_z\,d^3p\\
&=1,\\[2mm]
\int F_x^\dagger P_1F_x\,d^3p
&=\frac14.
\end{aligned}}
\label{eq:406c}
\end{equation}
It is seen that the probability associated with the original polarization channel remains unchanged under the change of representation. The two values of the purity in Eq. \eqref{eq:406b} refer to two different specifications of the intrinsic polarization operators. The complete one-photon state remains pure. No loss of coherence of the underlying superposition of plane waves is involved. The integrated coherence of the two reference components, however, generally depends on the choice of the Stratton vector.

For the same wave packet of finite mean energy and \(\mathbf I=\mathbf e_x\), the spatially integrated coherence matrix \(C_x\) contains, according to Eqs. \eqref{eq:189} and \eqref{eq:203}, the momentum-dependent weight
\[
w(\mathbf p)=\frac{cp}{2}(1-u^2).
\]
The fraction of the total reference intensity contributed by the first reference component is therefore given by
\[
\frac{(C_x)_{11}}{\operatorname{tr}C_x}
=
\frac{\displaystyle\int_{-1}^{1}
u^2(1-u^2)\,du}
{\displaystyle\int_{-1}^{1}
(1+u^2)(1-u^2)\,du}
=\frac16.
\]
This fraction differs from the probability \((\rho_x)_{11}=1/4\) of finding the photon in the first intrinsic polarization channel, as discussed in Section~\ref{sec:5.3.4}. Since the weight is independent of \(\phi\), the off-diagonal elements of \(C_x\) also vanish upon azimuthal integration. Thus
\[
\mathcal V_x=\left|\frac16-\frac56\right|=\frac23,
\qquad \mathcal V_z=1.
\]

The direction of a real transition electric dipole provides a physical realization of the directional reference under consideration. As has been shown in Section~\ref{sec:7.2.3}, the polarization channel selected by the dipole and the helicity of the photon together determine, over the emission spectrum, precisely the complete algebra of intrinsic polarization operators specified by the Stratton vector along the dipole.

Finally, let us consider a reversal of the Stratton vector. According to Eq. \eqref{eq:97}, one has
\begin{equation}
\boxed{
W_{\gamma,-\mathbf I}=-W_{\gamma\mathbf I},
\qquad
K_{-\mathbf I}=K_{\mathbf I}.
}
\label{eq:407}
\end{equation}
The local reference subspace, the complete algebra of intrinsic polarization operators, the canonical position, and the Berry connection all remain unchanged.

At fixed coefficients, reversal gives a common phase of \(\pi\). Reversing just one branch of a coherent superposition changes its relative phase by \(\pi\), whereas reversing both its basis and its coefficients preserves interference.

All these bases belong to the same photon Hilbert space. The Stratton vector supplies a directional reference without introducing an additional quantum number. Neither uniqueness of the expansion in a given basis nor uniqueness in Theorem~\ref{thm:2} implies that a photon state in general determines a unique Stratton vector.

\subsection{Conclusions}\label{sec:8.3}

On the basis of the independence of the canonical spatial and intrinsic degrees of freedom, we have established a common relativistic principle for specifying the rest-frame spin of the electron and the intrinsic polarization of the photon.

For the electron, the physical basis is specified by means of the standard rotationless Lorentz boosts from its rest frame. For the photon, it is specified with the help of a given real Stratton vector. In either case, the corresponding Berry connection relates the canonical position to the laboratory position of the particle.

The complete algebras of bounded operators pertaining to the two kinds of degrees of freedom have been shown to be the commutants of each other. In particular, for any given real unit Stratton vector, the three momentum quantum numbers and the eigenvalue of any one of the intrinsic Pauli operators suffice to label a complete orthonormal set of generalized photon plane-wave states. The canonical momentum translations preserve an arbitrary intrinsic polarization spinor while maintaining the transversality constraint.

It has been found that, for each of the above speci\-fi\-ca\-tions, there exists a unique fixed two-dimensional reference subspace of the space of local field values whose or\-thog\-o\-nal projection sat\-is\-fies Eq. \eqref{eq:48}. For the electron, it is spanned by the two positive-energy Dirac spinors at rest. For the photon, it consists of the local electromagnetic field amplitudes that remain unchanged under arbitrary Lorentz boosts along the given Stratton vector.

Under the hypotheses of Theorem~\ref{thm:2}, when plane waves with a common pure intrinsic state are coherently superposed, the canonical spatial wave function enters the two local reference components through one and the same complex factor. On each equal-time hypersurface, their normalized coherence matrix therefore determines the common intrinsic state at almost every point with nonzero reference projection, even when the canonical spatial wave function is unknown.

Furthermore, the projections of the two orthonormal reference vectors onto the physical subspace at a given momentum are mutually orthogonal and have equal norms. Where the projections are nonzero, their normalization reproduces the original physical basis with a consistent choice of the reference basis and its phases.

These results clarify the physical meaning of the polarization index in the plane-wave expansion of the quantized electromagnetic field. Specifying the two transverse polarization basis vectors at each momentum, including their phases, already establishes a correspondence between polarization states at different momenta. With the transverse basis and phase convention specified by a given Stratton vector in Eq. \eqref{eq:39}, Eq. \eqref{eq:150} shows that this correspondence can be recovered from the same fixed reference subspace that singles out the electric and magnetic field components along that vector. The usual quantization rules for the electromagnetic field remain unchanged.

The physical significance of the Berry connection can also be seen from the interference of plane waves of different momenta. As is shown in \ref{sec:A}, the first-order difference between the interference kernel of the normalized local energy density and the correspondence specified by a canonical momentum translation arises from the relative rotation of the physical bases. Upon projection onto the local reference subspace, the overlap matrix becomes proportional to the unit matrix, as given by Eq. \eqref{eq:152}. The relative rotation thus makes no contribution to the interference term in the total intensity of the two reference components.

For a photon of definite helicity, parallel transport requires a phase that compensates for the infinitesimal rotation phase of the physical basis. The accumulation of this compensating phase along a closed path in momentum space gives the Berry phase.

\begin{samepage}
A coherent superposition of single-particle states having different canonical spatial wave functions and different pure intrinsic states may give rise to a mixed intrinsic state, even though the state of the particle as a whole remains pure.\par
\end{samepage}

For a particle in a pure state, with the mean energy taken to be finite in the case of the photon, the spatially integrated coherence matrix of the two local reference components and the reduced density matrix of the intrinsic degree of freedom have been shown to possess one and the same null space. Consequently, the intrinsic state is pure if and only if the coherence of the two reference components over the whole wave packet attains its upper bound, \(\mathcal V=1\).

An essential difference between the two intrinsic degrees of freedom manifests itself under spatial rotations. A spatial rotation of an electron wave packet rotates the rest-frame spin of all its plane-wave components in one and the same way. The purity of the rest-frame spin state is consequently preserved.

For the photon, a spatial rotation with the Stratton vector kept fixed gives rise in general to a direction-dependent change in the relative phase of the two helicity amplitudes. For a three-dimensional square-integrable wave packet possessing a pure intrinsic polarization with both helicity amplitudes nonvanishing, the purity is preserved if and only if the rotation leaves the Stratton axis unchanged. When the Stratton vector is rotated together with the wave packet, the intrinsic polarization remains unchanged.

For the electron, the angular momentum left upon subtraction of the canonical orbital angular momentum from the total angular momentum is just the rest-frame spin. For the photon, the corresponding angular momentum necessarily depends on the direction of the momentum, a consequence of the two-dimensionality of the physical polarization space and the helicity spectrum of the photon.

The electron's magnetic response together with the standard rotationless boost provides a check of the common principle. For the photon, the real electric dipole channel together with helicity provides the corresponding check over the momentum region covered by the emission. In each case the resulting physical operators act on the two local reference components as the Pauli matrices act on the intrinsic spinor.

Finally, direct rotation of the four-component electron wave function and the six-component photon wave function has enabled us to examine the azimuthal phases arising from the positive-energy and transversality constraints, respectively. These phases account for the distribution of the axial angular momentum between the laboratory spin and orbital angular momentum and for the difference exhibited in Eq. \eqref{eq:403}.

It is thus seen that the rest-frame spin of the electron and the intrinsic polarization of the photon admit of a common local characterization in terms of two complex amplitudes and their coherence. Their different transformation properties under spatial rotations account for the different physical significance of their respective Pauli operators.

\clearpage

\appendix
\renewcommand{\thesubsection}{\Alph{section}.\arabic{subsection}}
\renewcommand{\thesubsubsection}{\thesubsection.\arabic{subsubsection}}

\section{Spinor normalization, physical projections, and position}\label{sec:A}

In this appendix, starting from the symmetric energy–momentum tensors of the electron and the photon, we derive Eqs. \eqref{eq:35}, \eqref{eq:37}, and \eqref{eq:42} by comparing the interference of plane waves as manifested in the local energy density with the translations in momentum space generated by the canonical position.

The laboratory reference frame and its spatial origin are kept fixed throughout. The conventions concerning the test wave packets and the domains of the operators are those of Section~\ref{sec:2.2}.

\subsection{Spinor normalization and physical projections}\label{sec:A.1}

With the flat measure \(d^3p\) in momentum space, one has, according to Eqs. \eqref{eq:33} and \eqref{eq:34},
\begin{equation}
\widetilde\Psi(\mathbf p)
=W(\mathbf p)F(\mathbf p),
\label{eq:A1}
\end{equation}
and
\begin{equation}
\int\widetilde\Psi^\dagger\widetilde\Psi\,d^3p
=\int F^\dagger F\,d^3p=1.
\label{eq:A3}
\end{equation}
For the electron, putting
\[
N_e=\sqrt{\frac{E_e+mc^2}{2E_e}},
\qquad
\mathbf t=\frac{c\mathbf p}{E_e+mc^2},
\]
one can write Eq. \eqref{eq:36} in the form
\begin{equation}
W_e(\mathbf p)
=N_e
\begin{pmatrix}
1_2\\
\boldsymbol\sigma\cdot\mathbf t
\end{pmatrix}.
\label{eq:A4}
\end{equation}
Since
\[
(\boldsymbol\sigma\cdot\mathbf t)^2
=\mathbf t^2 1_2,
\qquad
N_e^2(1+\mathbf t^2)=1,
\]
one readily obtains \(W_e^\dagger W_e=1_2\) and
\begin{equation}
\boxed{
\begin{aligned}
W_eW_e^\dagger
&=\frac12\left(
1_4+\frac{c\boldsymbol\alpha\cdot\mathbf p
+\beta mc^2}{E_e}
\right)\\
&=\Pi_e(\mathbf p).
\end{aligned}}
\label{eq:A5}
\end{equation}
For the photon, inserting the basis of Eqs. \eqref{eq:39} and \eqref{eq:40} into the projection relations \eqref{eq:77}–\eqref{eq:79} gives, for \(D=|\mathbf I\times\mathbf n|\ne0\),
\begin{equation}
\begin{aligned}
W_{\gamma\mathbf I}^\dagger
W_{\gamma\mathbf I}&=1_2,\\
W_{\gamma\mathbf I}
W_{\gamma\mathbf I}^\dagger
&=\Pi_\gamma(\mathbf p).
\end{aligned}
\label{eq:A8}
\end{equation}
The physical projection \(\Pi_\gamma\) is independent of the Stratton vector.

The projections in Eqs. \eqref{eq:A5} and \eqref{eq:A8} specify the physical subspaces of the respective spinors at a given momentum. The projection \(JJ^\dagger\) introduced in Section~\ref{sec:4} selects two fixed components in the space of local field values at one and the same spacetime point.

The Dirac spinor of the electron gives directly its probability amplitudes. To see the relation of the normalized photon spinor to the local electromagnetic field amplitudes, let us take the two transverse polarization vectors to be \((\mathbf e_1,\mathbf e_2)=(\mathbf u,\mathbf v)\).

With the normalization convention
\[
[\hat a_r(\mathbf p),\hat a_s^\dagger(\mathbf p')]
=\delta_{rs}\delta^3(\mathbf p-\mathbf p'),
\]
a normalized one-photon state is given by
\begin{equation}
|\gamma\rangle
=\sum_{r=1}^2\int d^3p\,
F_r(\mathbf p)\hat a_r^\dagger(\mathbf p)|0\rangle.
\label{eq:A11}
\end{equation}
Making use of
\[
\hat a_r(\mathbf p)|\gamma\rangle
=F_r(\mathbf p)|0\rangle
\]
in Eq. \eqref{eq:12}, one obtains from the plane-wave expansions of the positive-frequency parts of the electric and magnetic field operators
\begin{equation}
\begin{aligned}
&\begin{pmatrix}
\boldsymbol{\mathcal E}(\mathbf x,t)\\
\boldsymbol{\mathcal B}(\mathbf x,t)
\end{pmatrix}\\
&\quad=i\sum_{r=1}^2
\int\frac{d^3p}{(2\pi\hbar)^{3/2}}
\sqrt{\frac{cp}{2}}
\begin{pmatrix}
\mathbf e_r\\
\mathbf n\times\mathbf e_r
\end{pmatrix}\\
&\qquad\quad\times
F_r(\mathbf p)
\exp\bigl[i(\mathbf p\cdot\mathbf x-cpt)/\hbar\bigr].
\end{aligned}
\label{eq:A12}
\end{equation}
Taking the spatial Fourier transform at \(t=0\) and comparing the result with Eqs. \eqref{eq:40} and \eqref{eq:A1}, one finds
\begin{equation}
\boxed{
\widetilde Z_\gamma(\mathbf p)
=i\sqrt{cp}\,\widetilde\Psi_\gamma(\mathbf p).
}
\label{eq:A13}
\end{equation}
According to the Parseval equality,
\[
\int Z_\gamma^\dagger Z_\gamma\,d^3x
=\int cp\,F^\dagger F\,d^3p.
\]
The integral of the squared norm of the local electromagnetic field amplitude thus gives the mean energy of the photon, whereas the photon spinor is normalized to unity in accordance with Eq. \eqref{eq:A3}.

\subsection{Interference of plane waves in the local energy density}\label{sec:A.2}

For the electron, let us make use of the Belinfante–Rosenfeld symmetric energy–momentum tensor of the free Dirac field and consider the matrix elements of the normally ordered operator in the one-electron subspace.

According to the free Dirac equation and its adjoint, the bilinear matrix elements of the Lagrangian density between free solutions vanish. The corresponding energy–momentum tensor can therefore be written as
\begin{equation}
T_e^{\mu\nu}
=\frac{i\hbar c}{4}
\overline\Psi_e
\left(
\gamma^\mu\overleftrightarrow{\partial^\nu}
+\gamma^\nu\overleftrightarrow{\partial^\mu}
\right)\Psi_e,
\label{eq:A16}
\end{equation}
where \(\overline\Psi_e=\Psi_e^\dagger\beta\) and
\[
\begin{aligned}
\overline\Psi_e\gamma^\mu
\overleftrightarrow{\partial^\nu}\Psi_e
={}&\overline\Psi_e\gamma^\mu\partial^\nu\Psi_e\\
&-(\partial^\nu\overline\Psi_e)\gamma^\mu\Psi_e.
\end{aligned}
\]
Taking \(x^0=ct\), one obtains for the local energy density \cite{SperanzaWeickgenannt2021}
\begin{equation}
\boxed{
T_e^{00}
=\frac{i\hbar}{2}
\left[
\Psi_e^\dagger\partial_t\Psi_e
-(\partial_t\Psi_e^\dagger)\Psi_e
\right].
}
\label{eq:A17}
\end{equation}
Upon substitution of the plane-wave expansion \eqref{eq:9} into Eq. \eqref{eq:A17}, the two time derivatives give rise to the energy factors \(E'=E(\mathbf p')\) and \(E=E(\mathbf p)\), respectively. The interference term of two electron plane waves is consequently weighted by the arithmetic mean of their energies.

For the photon, the matrix elements of the products of two creation operators or two annihilation operators vanish in the one-photon subspace. Upon normal ordering, the two cross terms involving the positive- and negative-frequency parts of each of the electric and magnetic fields give equal contributions. The expectation value of the local energy density is thus given by Eq. \eqref{eq:14}.

According to Eq. \eqref{eq:A13}, each of the two interfering amplitudes contributes the square root of the corresponding energy. The interference term of two photon plane waves is therefore weighted by the geometric mean of their energies \cite{Terno2014}.

Let us introduce the overlap matrix of the physical bases at two different momenta,
\begin{equation}
\boxed{
M_W(\mathbf p,\mathbf p')
=W^\dagger(\mathbf p)W(\mathbf p').
}
\label{eq:A20}
\end{equation}
Making use of Eq. \eqref{eq:A1}, one can express the local energy densities of the electron and the photon in one and the same form,
\begin{equation}
\boxed{
\begin{aligned}
T^{00}(\mathbf x,0)
={}&\int\frac{d^3p\,d^3p'}{(2\pi\hbar)^3}
\exp\bigl[i(\mathbf p'-\mathbf p)\cdot\mathbf x/\hbar\bigr]\\
&\times k(\mathbf p,\mathbf p')
F^\dagger(\mathbf p)
M_W(\mathbf p,\mathbf p')
F(\mathbf p'),
\end{aligned}}
\label{eq:A21}
\end{equation}
where
\begin{equation}
\boxed{
k_e=\frac{E_e+E_e'}2,
\qquad
k_\gamma=\sqrt{E_\gamma E_\gamma'}.
}
\label{eq:A22}
\end{equation}
Here \(k(\mathbf p,\mathbf p')\) stands for the energy factor in the interference of two plane waves. The quantity \(k(\mathbf p)\) in Eq. \eqref{eq:188} denotes the response factor of the local reference projection amplitude at a single momentum.

Equation \eqref{eq:A21} holds for an arbitrary two-component momentum-space wave function \(F\) of the test wave packets under consideration. By the polarization identity, the corresponding matrix elements of the energy density operator between two different states are obtained by employing their respective wave functions on the two sides of \(M_W\).

It is interesting to see that even when all the plane-wave components possess one and the same pure intrinsic state, so that \(F(\mathbf p)=f(\mathbf p)\chi\), the interference term in the local energy density still contains the factor
\[
\chi^\dagger M_W(\mathbf p,\mathbf p')\chi.
\]
The occurrence of such an overlap at a given spatial point is consistent with the orthogonality of the generalized plane-wave states of different momenta. The latter involves integration over the whole space.

\subsection{The normalized first moment of the energy density}\label{sec:A.3}

According to Eqs. \eqref{eq:31} and \eqref{eq:32}, we take the normalized first moment of the energy density as the laboratory position operator \cite{Birula2012},
\[
\mathbf X=H^{-1/2}\mathbf N H^{-1/2}.
\]
Integration of Eq. \eqref{eq:A21} over the whole space selects the diagonal elements
\[
k(\mathbf p,\mathbf p)=E,
\qquad
M_W(\mathbf p,\mathbf p)=1_2.
\]
The energy operator \(H\) in the momentum representation is therefore the operator of multiplication by \(E\).

To retain the interference terms of plane waves of different momenta, let us introduce the spatial Fourier transform of the normalized energy density operator,
\begin{equation}
\boxed{
\begin{aligned}
\mathcal B(\boldsymbol\kappa)
={}&H^{-1/2}
\int d^3x\,
\exp(-i\boldsymbol\kappa\cdot\mathbf x/\hbar)\\
&\times\widehat T^{00}(\mathbf x,0)
H^{-1/2},
\end{aligned}}
\label{eq:A25}
\end{equation}
where \(\boldsymbol\kappa\) has the dimension of momentum.

It follows immediately from the definition that
\begin{equation}
\boxed{
\begin{aligned}
\mathcal B(\mathbf0)&=1_{\mathrm{phys}},\\
\mathbf X
&=i\hbar\left.
\nabla_{\boldsymbol\kappa}
\mathcal B(\boldsymbol\kappa)
\right|_{\boldsymbol\kappa=0}.
\end{aligned}}
\label{eq:A26}
\end{equation}
The differentiation in the second of Eqs. \eqref{eq:A26} arises from taking the first spatial moment of the local energy density.

Putting
\[
b(\mathbf p,\mathbf p')
=\frac{k(\mathbf p,\mathbf p')}{\sqrt{EE'}},
\]
one has, for the electron and the photon, respectively,
\begin{equation}
\boxed{
\begin{aligned}
b_e
&=\frac{E_e+E_e'}{2\sqrt{E_eE_e'}}\\
&=1+
\frac{(\sqrt{E_e'}-\sqrt{E_e})^2}
{2\sqrt{E_eE_e'}},\\[1mm]
b_\gamma&=1.
\end{aligned}}
\label{eq:A27}
\end{equation}
The two normalized energy factors, though in general different for a finite momentum transfer, possess the following common properties,
\begin{equation}
\boxed{
\begin{aligned}
b(\mathbf p,\mathbf p)&=1,\\
\left.\nabla_{\mathbf p'}
b(\mathbf p,\mathbf p')
\right|_{\mathbf p'=\mathbf p}&=0.
\end{aligned}}
\label{eq:A28}
\end{equation}
The vanishing of the first derivative also follows directly from the symmetry of \(b(\mathbf p,\mathbf p')\) in its two arguments and its unit value on the diagonal.

The energy factor for a positive-energy fermion and the vanishing of its first derivative on the diagonal were made use of by Céleri, Kiosses, and Terno \cite{Celeri2016} in their Eqs. (43)–(47). For the normalized energy density and its first moment in the case of the photon, see Terno \cite{Terno2014}.

In what follows we make use of the energy kernels and their first moments. No interpretation of the local energy density as the probability density of the canonical position is required.

According to Eqs. \eqref{eq:A21} and \eqref{eq:A25}, integration over \(\mathbf x\) gives the delta function
\[
\delta^3(\mathbf p'-\mathbf p-\boldsymbol\kappa).
\]
Making use of Eq. \eqref{eq:33} and returning to the physical spinor representation, one obtains
\begin{equation}
\boxed{
\begin{aligned}
&[\mathcal B(\boldsymbol\kappa)
\widetilde\Psi](\mathbf p)\\
&\quad=b(\mathbf p,\mathbf p+\boldsymbol\kappa)
\Pi(\mathbf p)\Pi(\mathbf p+\boldsymbol\kappa)\\
&\qquad\quad\times
\widetilde\Psi(\mathbf p+\boldsymbol\kappa).
\end{aligned}}
\label{eq:A29}
\end{equation}
The two physical projections arise from the constraints on the physical states entering the matrix element of the energy density operator at the two momenta.

It follows from Eqs. \eqref{eq:A26}, \eqref{eq:A28}, and \eqref{eq:A29} that
\begin{equation}
\boxed{
\mathbf X=\Pi\,i\hbar\nabla_{\mathbf p}\,\Pi,
}
\label{eq:A30}
\end{equation}
where the differential operator acts on the whole product to its right.

The corresponding first moment of the energy density is given by
\begin{equation}
\boxed{
\begin{aligned}
\mathbf N
&=\Pi\sqrt E\,i\hbar\nabla_{\mathbf p}
\sqrt E\,\Pi\\
&=\Pi\left(
E i\hbar\nabla_{\mathbf p}
+\frac{i\hbar}{2}\nabla_{\mathbf p}E
\right)\Pi.
\end{aligned}}
\label{eq:A31}
\end{equation}
The momentum differentiation occurring in Eqs. \eqref{eq:A30} and \eqref{eq:A31} is a consequence of the Fourier transformation of the first spatial moment of the local energy density.

In the original four- or six-component spinor representation, the momentum differentiation acting alone does not in general preserve the physical constraint. In fact, differentiating \(\Pi\widetilde\Psi=\widetilde\Psi\) with respect to \(p_j\), one has
\[
(1-\Pi)\partial_{p_j}\widetilde\Psi
=(\partial_{p_j}\Pi)\widetilde\Psi.
\]
The physical projection in Eq. \eqref{eq:A30} is therefore indispensable.

In arriving at Eqs. \eqref{eq:A30} and \eqref{eq:A31}, no use has been made of the correspondence between the physical amplitudes at different momenta that preserves the intrinsic spinor.

\subsection{Difference between local energy interference and canonical momentum translations}\label{sec:A.4}

Denote by \(\mathcal U_W\) the unitary mapping defined in Eq. \eqref{eq:49},
\[
\mathcal U_WF=WF,
\]
and by
\[
\mathbf X_W=\mathcal U_W^\dagger
\mathbf X\mathcal U_W
\]
the laboratory position operator in the corresponding two-component momentum representation.

Let us now compare the spatial Fourier components of the normalized local energy density with the canonical momentum translations to find out the relation between \(\mathbf X_W\) and the canonical position \(\mathbf q\).

For comparison with Eq. \eqref{eq:A29}, take the momentum translation to be \(\Delta\mathbf p=-\boldsymbol\kappa\) and put
\[
\mathbf p'=\mathbf p+\boldsymbol\kappa.
\]
According to Eqs. \eqref{eq:52}, \eqref{eq:57}, and \eqref{eq:60}, one and the same canonical momentum translation in the two-component and physical spinor representations is given, respectively, by
\begin{equation}
[\mathcal T(-\boldsymbol\kappa)F](\mathbf p)
=F(\mathbf p'),
\label{eq:A32}
\end{equation}
and
\begin{equation}
\begin{aligned}
&[\mathcal T_W(-\boldsymbol\kappa)
\widetilde\Psi](\mathbf p)\\
&\qquad=
K_W(\mathbf p,\mathbf p')
\widetilde\Psi(\mathbf p'),
\end{aligned}
\label{eq:A33}
\end{equation}
where \(K_W\) is the isometry in Eq. \eqref{eq:57}. It preserves the intrinsic spinor and the physical constraint at the new momentum [Eq. \eqref{eq:62}]. The product \(\Pi(\mathbf p)\Pi(\mathbf p')\) in Eq. \eqref{eq:A29} instead enters the energy-density matrix element between two plane waves. It describes interference between the modes. No physical momentum translation is involved.

At coincident momenta both mappings reduce to the physical projection \(\Pi(\mathbf p)\).

In the two-component representation, putting
\begin{equation}
\mathcal B_W(\boldsymbol\kappa)
=\mathcal U_W^\dagger
\mathcal B(\boldsymbol\kappa)
\mathcal U_W,
\label{eq:A36}
\end{equation}
one obtains from Eq. \eqref{eq:A29}
\begin{equation}
\boxed{
[\mathcal B_W(\boldsymbol\kappa)F](\mathbf p)
=b(\mathbf p,\mathbf p')
M_W(\mathbf p,\mathbf p')F(\mathbf p').
}
\label{eq:A37}
\end{equation}
It is seen from Eqs. \eqref{eq:A32} and \eqref{eq:A37} that the two operators act on the wave function at one and the same displaced momentum \(\mathbf p'\). The operator \(\mathcal B_W(\boldsymbol\kappa)\) determined by the local energy density is in general nonunitary, whereas the canonical momentum translation is unitary.

\topic{The first-order difference at zero momentum transfer}
It follows from the respective definitions of the normalized energy density and the canonical momentum translation that
\begin{equation}
\begin{aligned}
i\hbar\left.
\nabla_{\boldsymbol\kappa}
\mathcal B_W(\boldsymbol\kappa)
\right|_{\boldsymbol\kappa=0}
&=\mathbf X_W,\\
i\hbar\left.
\nabla_{\boldsymbol\kappa}
\mathcal T(-\boldsymbol\kappa)
\right|_{\boldsymbol\kappa=0}
&=\mathbf q.
\end{aligned}
\label{eq:A38}
\end{equation}
Consequently, the difference between the two position operators in the two-component momentum representation is given by
\begin{equation}
\boxed{
\begin{aligned}
&\mathbf X_W-\mathbf q\\
&\quad=i\hbar\left.
\nabla_{\boldsymbol\kappa}
\left[
\mathcal B_W(\boldsymbol\kappa)
-\mathcal T(-\boldsymbol\kappa)
\right]\right|_{\boldsymbol\kappa=0}.
\end{aligned}}
\label{eq:A39}
\end{equation}
Subtracting Eq. \eqref{eq:A32} directly from Eq. \eqref{eq:A37}, one has
\begin{equation}
\begin{aligned}
&\{[\mathcal B_W(\boldsymbol\kappa)
-\mathcal T(-\boldsymbol\kappa)]F\}(\mathbf p)\\
&\quad=
[b(\mathbf p,\mathbf p')
M_W(\mathbf p,\mathbf p')-1_2]
F(\mathbf p').
\end{aligned}
\label{eq:A40}
\end{equation}
Since both operators reduce to the unit operator at zero momentum transfer, the matrix in the square brackets on the right-hand side of Eq. \eqref{eq:A40} vanishes at \(\mathbf p'=\mathbf p\). Consequently, upon differentiation with respect to the momentum transfer, the term involving the derivative of \(F(\mathbf p')\) vanishes at \(\boldsymbol\kappa=0\).

Furthermore, according to Eq. \eqref{eq:A28}, the first derivative of the scalar factor \(b(\mathbf p,\mathbf p')\) also vanishes there for either particle. One therefore obtains
\begin{equation}
\boxed{
\begin{aligned}
\mathbf X_W-\mathbf q
&=i\hbar\left.
\nabla_{\mathbf p'}M_W(\mathbf p,\mathbf p')
\right|_{\mathbf p'=\mathbf p}\\
&=i\hbar W^\dagger\nabla_{\mathbf p}W.
\end{aligned}}
\label{eq:A41}
\end{equation}
In view of \(W^\dagger W=1_2\), the right-hand side of Eq. \eqref{eq:A41} is a vector of Hermitian matrices. Denoting it by \(\mathbf R_W\), one has
\begin{equation}
\boxed{
\mathbf R_W=i\hbar W^\dagger\nabla_{\mathbf p}W
}
\label{eq:A42}
\end{equation}
and
\begin{equation}
\boxed{
\mathbf X_W=\mathbf q+\mathbf R_W.
}
\label{eq:A43}
\end{equation}
The Berry connection thus measures, to first order in the momentum transfer, the difference between the interference kernel of the normalized local energy density and the kernel of the canonical momentum translation.

In arriving at this result we have made use of the respective physical definitions of the laboratory position and the canonical position, together with the common properties \eqref{eq:A28} of the normalized energy factors. Equation \eqref{eq:35} has thereby been derived independently.

The overlap of the physical bases at a finite momentum transfer contains further information which is lost on taking the first moment of the energy density.

\subsection{Overlap of the physical bases and the Berry connection}\label{sec:A.5}

In the above derivation we have made no use of the particular matrix forms of the physical bases of the electron and the photon. Let us now calculate their respective overlap matrices and examine their first-order variations at zero momentum transfer.

\subsubsection{The electron}\label{sec:A.5.1}

According to Eq. \eqref{eq:A4} and the Pauli multiplication relations, the overlap matrix of the two positive-energy bases at \(\mathbf p\) and \(\mathbf p'\) is given by
\begin{equation}
\begin{aligned}
M_e
&=N_eN_e'
[1_2+(\boldsymbol\sigma\cdot\mathbf t)
(\boldsymbol\sigma\cdot\mathbf t')]\\
&=N_eN_e'
\big[(1+\mathbf t\cdot\mathbf t')1_2\\
&\qquad\qquad
+i\boldsymbol\sigma\cdot
(\mathbf t\times\mathbf t')\big],
\end{aligned}
\label{eq:A44}
\end{equation}
where the primed quantities refer to the momentum \(\mathbf p'\).

It is readily verified that
\begin{equation}
\boxed{
\begin{aligned}
M_e^\dagger M_e&=r_e^2 1_2,\\
r_e^2
&=\frac12\left(
1+\frac{m^2c^4+c^2\mathbf p\cdot\mathbf p'}
{E_eE_e'}
\right).
\end{aligned}}
\label{eq:A45}
\end{equation}
Since the electron has a nonvanishing rest mass, \(r_e>0\) for any two finite momenta.

Let \(\mathbf p'=\mathbf p+d\mathbf p\). It follows from the normalization condition \(N_e^2(1+\mathbf t^2)=1\) that the first-order variation of the real scalar part of Eq. \eqref{eq:A44} vanishes.

Making use of
\[
\mathbf t\times d\mathbf t
=\frac{c^2\mathbf p\times d\mathbf p}
{(E_e+mc^2)^2},
\]
one obtains
\begin{equation}
\begin{aligned}
&M_e(\mathbf p,\mathbf p+d\mathbf p)\\
&\quad=1_2+
\frac{ic^2\boldsymbol\sigma\cdot
(\mathbf p\times d\mathbf p)}
{2E_e(E_e+mc^2)}
+O(|d\mathbf p|^2).
\end{aligned}
\label{eq:A46}
\end{equation}
Substituting Eq. \eqref{eq:A46} into Eq. \eqref{eq:A41}, denoting the rest-frame spin by \(\mathbf s=\hbar\boldsymbol\sigma/2\), and making use of
\[
-\mathbf s\cdot(\mathbf p\times d\mathbf p)
=(\mathbf p\times\mathbf s)\cdot d\mathbf p,
\]
one obtains for the Berry connection of the electron
\begin{equation}
\boxed{
\mathbf R_e
=\frac{c^2\mathbf p\times\mathbf s}
{E_e(E_e+mc^2)},
}
\label{eq:A47}
\end{equation}
which is precisely Eq. \eqref{eq:37}.

\subsubsection{The photon}\label{sec:A.5.2}

According to Eq. \eqref{eq:40}, the overlap matrix of the two physical polarization bases specified by one and the same Stratton vector at \(\mathbf p\) and \(\mathbf p'\) is given by
\begin{equation}
\boxed{
M_{\gamma\mathbf I}
=m_0 1_2-im_3\hat\lambda,
}
\label{eq:A48}
\end{equation}
where
\begin{equation}
\begin{aligned}
m_0&=\frac12
(\mathbf u\cdot\mathbf u'
+\mathbf v\cdot\mathbf v'),\\
m_3&=\frac12
(\mathbf v\cdot\mathbf u'
-\mathbf u\cdot\mathbf v').
\end{aligned}
\label{eq:A49}
\end{equation}
Here \(\hat\lambda=\sigma_y\) in the linear polarization basis and both \(m_0\) and \(m_3\) are real.

Let
\[
U=(\mathbf u,\mathbf v),
\qquad
U'=(\mathbf u',\mathbf v'),
\qquad
B=U^{\mathrm T}U'.
\]
Taking account of the right-handedness of the two orthonormal frames and the relation
\[
UU^{\mathrm T}=1_3-\mathbf n\mathbf n^{\mathrm T},
\]
one has
\[
\begin{aligned}
\det B
&=(\mathbf u\times\mathbf v)
\cdot(\mathbf u'\times\mathbf v')\\
&=\mathbf n\cdot\mathbf n',
\end{aligned}
\]
and
\[
\operatorname{tr}(B^{\mathrm T}B)
=1+(\mathbf n\cdot\mathbf n')^2.
\]
It follows that
\[
\begin{aligned}
4(m_0^2+m_3^2)
&=\operatorname{tr}(B^{\mathrm T}B)+2\det B\\
&=(1+\mathbf n\cdot\mathbf n')^2.
\end{aligned}
\]
Denoting by \(\Theta\) the angle between the two directions of propagation, one thus obtains
\begin{equation}
\boxed{
\begin{aligned}
M_{\gamma\mathbf I}^\dagger
M_{\gamma\mathbf I}
&=r_\gamma^2 1_2,\\
r_\gamma
&=\frac{1+\mathbf n\cdot\mathbf n'}2
=\cos^2\frac{\Theta}{2}.
\end{aligned}}
\label{eq:A50}
\end{equation}
Let \(\mathbf p'=\mathbf p+d\mathbf p\). Making use of
\[
\mathbf u\cdot d\mathbf u
=\mathbf v\cdot d\mathbf v=0
\]
and
\[
\mathbf u\cdot d\mathbf v
=-\mathbf v\cdot d\mathbf u,
\]
one obtains from Eqs. \eqref{eq:A48} and \eqref{eq:A49}
\begin{equation}
\begin{aligned}
&M_{\gamma\mathbf I}(\mathbf p,\mathbf p+d\mathbf p)\\
&\quad=1_2-i\hat\lambda\,\mathbf v\cdot d\mathbf u
+O(|d\mathbf p|^2).
\end{aligned}
\label{eq:A51}
\end{equation}
Differentiating Eq. \eqref{eq:116} at fixed \(\mathbf I\) and using \(\mathbf v\cdot\mathbf n=\mathbf v\cdot\mathbf I=0\), we obtain
\begin{equation}
\begin{aligned}
\mathbf v\cdot d\mathbf u
&=\frac{\mu}{D}\mathbf v\cdot d\mathbf n\\
&=\frac{\mu(\mathbf I\times\mathbf n)
\cdot d\mathbf p}{p(1-\mu^2)}.
\end{aligned}
\label{eq:A52}
\end{equation}
Substituting Eqs. \eqref{eq:A51} and \eqref{eq:A52} into Eq. \eqref{eq:A41}, one obtains
\begin{equation}
\boxed{
\mathbf R_{\gamma\mathbf I}
=\hbar\hat\lambda
\frac{\mu(\mathbf I\times\mathbf n)}
{p(1-\mu^2)}.
}
\label{eq:A53}
\end{equation}
This is just the Berry connection of the photon given by Eq. \eqref{eq:42}.

For two momenta in one and the same direction, Eqs. \eqref{eq:A44} and \eqref{eq:A48} give \(M_e=r_e1_2\) and \(M_{\gamma\mathbf I}=1_2\), respectively. The radial component of the Berry connection therefore vanishes for either particle. It is interesting to see that in the case of the electron the physical subspace itself nevertheless changes with the magnitude of the momentum.

Taking the Stratton vector \(\mathbf I\) as the polar axis and denoting by \(\theta\) and \(\phi\) the polar and azimuthal angles, respectively, one has \(\mu=\cos\theta\).

Since all the components of the connection are proportional to one and the same helicity matrix, the commutator term in the Berry curvature vanishes. On a nonsingular coordinate patch, the connection one-form and the curvature two-form are therefore given by
\begin{equation}
\boxed{
\begin{aligned}
\mathcal A
&=\mathbf R_{\gamma\mathbf I}\cdot d\mathbf p
=\hbar\hat\lambda\cos\theta\,d\phi,\\
\mathcal F
&=d\mathcal A
=-\hbar\hat\lambda\sin\theta\,
d\theta\wedge d\phi.
\end{aligned}}
\label{eq:A53a}
\end{equation}
The curvature so obtained agrees with the Berry curvature in the helicity basis of the photon \cite{Birula2012,Bliokh2010}.

Owing to the nonvanishing curvature, parallel transport associated with the Berry connection along different paths in momentum space gives in general different results. The correspondence between the physical polarization amplitudes specified by Eq. \eqref{eq:58} is independent of the intermediate momentum.

A remark concerning the domains of the position operators is in order. Though the singular directions of the polarization basis constitute a set of measure zero, the singularity of the connection has to be taken into account in applying the differential operators.

For example, for a nonvanishing smooth radial wave function having the same value in all directions, the squared norm of the connection term acting on the wave function contains the divergent angular integral
\[
\int_{-1}^{1}\frac{\mu^2}{1-\mu^2}\,d\mu.
\]
The differential relations involving the two positions and the Berry connection are understood to hold on their common domains. The self-adjoint domains of the components of the canonical position are specified by the weak derivative condition following Eq. \eqref{eq:49}.

\subsubsection{Relative rotation of the physical bases at different momenta}\label{sec:A.5.3}

An interesting property common to the overlap matrices of the electron and the photon is seen from Eqs. \eqref{eq:A45} and \eqref{eq:A50},
\[
M_W^\dagger M_W=r^2 1_2.
\]
That is to say, upon projection of the two orthonormal basis vectors at one momentum onto the physical subspace at another momentum, the two projected vectors are mutually orthogonal and have equal norms.

Whenever \(r>0\), the overlap matrix admits of the unique decomposition
\begin{equation}
\boxed{
M_W=W^\dagger W'=rU_W,
\qquad U_W^\dagger U_W=1_2,
}
\label{eq:A54}
\end{equation}
where \(W=W(\mathbf p)\) and \(W'=W(\mathbf p')\).

In the phase conventions adopted here, it follows from Eqs. \eqref{eq:A44} and \eqref{eq:A48} that \(U_e\) belongs to \(SU(2)\) and \(U_{\gamma\mathbf I}\) to \(SO(2)\) in the linear polarization basis. For two photon momenta in opposite directions, \(r_\gamma=0\) and the normalized projection is undefined.

How is the rotation represented by \(U_W\) to be understood physically, in view of the fact that the two bases in general belong to different physical subspaces?

Let \(\Pi=\Pi(\mathbf p)\) and \(\Pi'=\Pi(\mathbf p')\). For \(r>0\), the following two mappings are both isometries from the range of \(\Pi'\) onto the range of \(\Pi\),
\begin{equation}
\boxed{
K_W=WW'^\dagger,\qquad
V=\frac1r\Pi\Pi'.
}
\label{eq:A55}
\end{equation}
The first is the correspondence specified by the canonical momentum translation. The second is obtained by normalizing the orthogonal projection of one physical subspace onto the other.

According to Eq. \eqref{eq:A54},
\[
V=WU_WW'^\dagger.
\]
Consequently,
\[
W^\dagger VK_W^\dagger W=U_W.
\]
Starting with a physical amplitude \(W\chi\) at \(\mathbf p\), one obtains \(W'\chi\) at \(\mathbf p'\) by application of \(K_W^\dagger\). Bringing the latter amplitude back to the physical subspace at \(\mathbf p\) by means of \(V\), one obtains \(WU_W\chi\).

The relative rotation of the two physical bases is understood in this sense. The initial and final amplitudes now belong to one and the same physical subspace.

Let us examine the case of an infinitesimal change of momentum. Differentiating the relations \(\Pi W=W\) and \(\Pi^2=\Pi\), one obtains
\begin{equation}
\boxed{
\begin{aligned}
dW&=W(W^\dagger dW)+(d\Pi)W,\\
W^\dagger(d\Pi)W&=0.
\end{aligned}}
\label{eq:A58}
\end{equation}
The first term on the right-hand side of the first of Eqs. \eqref{eq:A58} belongs to the original physical subspace. The second is orthogonal to that subspace and represents the part of the change of the basis required by the variation of the physical projection with the momentum.

Putting \(\mathbf p'=\mathbf p+d\mathbf p\), one has, according to Eqs. \eqref{eq:A45} and \eqref{eq:A50},
\[
r=1+O(|d\mathbf p|^2).
\]
Making use of \(K_W^\dagger W=W'\) and \(V^\dagger W=\Pi'W/r\), one therefore obtains
\begin{equation}
\boxed{
\begin{aligned}
K_W^\dagger W
={}&W+(d\Pi)W+W(W^\dagger dW)\\
&+O(|d\mathbf p|^2),\\[1mm]
V^\dagger W
={}&W+(d\Pi)W+O(|d\mathbf p|^2).
\end{aligned}}
\label{eq:A59}
\end{equation}
It is seen that the first-order change of the physical subspace required by the constraint at the new momentum is common to the two correspondences. Being orthogonal to the original physical subspace, \((d\Pi)W\) gives no first-order contribution to the overlap of the two bases.

Combining Eqs. \eqref{eq:A42} and \eqref{eq:A54}, one obtains
\begin{equation}
\boxed{
\begin{aligned}
&U_W(\mathbf p,\mathbf p+d\mathbf p)\\
&\quad=1_2-\frac i\hbar
\mathbf R_W(\mathbf p)\cdot d\mathbf p
+O(|d\mathbf p|^2).
\end{aligned}}
\label{eq:A60}
\end{equation}
Furthermore, according to Eq. \eqref{eq:A28}, the normalized energy factor \(b\) also differs from unity only to second or higher order in \(d\mathbf p\). Consequently, the complete interference kernel occurring in Eq. \eqref{eq:A37} satisfies
\begin{equation}
\boxed{
\begin{aligned}
bM_W
&=brU_W\\
&=U_W+O(|d\mathbf p|^2)\\
&=1_2-\frac i\hbar
\mathbf R_W(\mathbf p)\cdot d\mathbf p
+O(|d\mathbf p|^2).
\end{aligned}}
\label{eq:A60a}
\end{equation}
It is thus seen that the first-order difference between the interference of plane waves as manifested in the normalized local energy density and the canonical momentum translation is accounted for entirely by the relative rotation of the physical bases.

The two plane waves may nevertheless possess one and the same intrinsic spinor \(\chi\). The rotation in Eq. \eqref{eq:A60} refers to the physical bases relative to the correspondence specified by the canonical momentum translation.

For the photon, putting
\[
m_0+im_3=r_\gamma \exp(i\alpha),
\]
one has, according to Eq. \eqref{eq:A48},
\[
U_{\gamma\mathbf I}=\exp(-i\hat\lambda\alpha).
\]
Let \(\chi_\lambda\) be an eigenspinor of the helicity operator,
\[
\hat\lambda\chi_\lambda=\lambda\chi_\lambda,
\qquad \lambda=\pm1,
\]
and put \(w_\lambda=W_{\gamma\mathbf I}\chi_\lambda\). It follows that
\begin{equation}
\boxed{
w_\lambda^\dagger(\mathbf p)
w_\lambda(\mathbf p')
=r_\gamma \exp(-i\lambda\alpha).
}
\label{eq:A61}
\end{equation}
Though the intrinsic polarization ray of a helicity eigenstate remains unchanged, the relative rotation of the physical bases enters the coherent superposition of plane waves of different momenta through the rotation phase \(\exp(-i\lambda\alpha)\).

This phase has to be retained when the scalar canonical spatial wave function is kept unchanged.

It is worth noting that the rotation of the physical bases and the rotation of the intrinsic spinor required by parallel transport are in opposite directions. In fact, it follows from Eqs. \eqref{eq:A54} and \eqref{eq:A55} that
\begin{equation}
V^\dagger W\chi=W'U_W^\dagger\chi.
\label{eq:A62}
\end{equation}
For a photon of definite helicity, the infinitesimal rotation phase \(-\lambda\,d\alpha\) in Eq. \eqref{eq:A61} is therefore compensated by the phase \(\lambda\,d\alpha\) under parallel transport. Making use of Eq. \eqref{eq:A53a}, one obtains for a closed path \(C\) in momentum space
\begin{equation}
\boxed{
\begin{aligned}
\gamma_\lambda(C)
&=\frac{1}{\hbar}\oint_C
\chi_\lambda^\dagger
\mathbf R_{\gamma\mathbf I}
\chi_\lambda\cdot d\mathbf p\\
&=\lambda\oint_C\cos\theta\,d\phi\\
&=-\lambda\Omega(C)\pmod{2\pi},
\end{aligned}}
\label{eq:A63}
\end{equation}
where \(\Omega(C)\) is the oriented solid angle subtended by \(C\) at the origin of momentum space. Here the polarization basis is taken to be single-valued and nonsingular along \(C\). The Berry phase thus obtained is the accumulated phase required to compensate for the relative rotations of the physical bases \cite{Bliokh2009}.


\section{Attainable local field values and proof of uniqueness}\label{sec:B}

In this appendix, we give an explicit proof of the attainability of the local matrices employed in Theorem~\ref{thm:2}. We further examine whether the pure intrinsic state can be uniquely determined from the coherence properties of all the components of the local field at one and the same spacetime point when the canonical spatial wave function is unknown.

The physical bases employed for the electron and the photon are those given in Eqs. \eqref{eq:36} and \eqref{eq:40}, respectively. As in Section~\ref{sec:4.1}, \(\Omega_{\mathrm{reg}}\) denotes the corresponding nonsingular region of momentum space.

\subsection{Exact attainability in the auxiliary matrix space}\label{sec:B.1}

Let us fix an arbitrary spacetime point \(x=(t,\mathbf x)\). For a smooth complex test function \(g\) of compact support in \(\Omega_{\mathrm{reg}}\), Eq. \eqref{eq:99} can be written in the form
\begin{equation}
\begin{aligned}
M_g(x)&=\int_{\Omega_{\mathrm{reg}}} d^3p\,
w_x(\mathbf p)g(\mathbf p)W(\mathbf p),\\
w_x(\mathbf p)&=
\frac{s(\mathbf p)}{(2\pi\hbar)^{3/2}}
\exp\bigl[i(\mathbf p\cdot\mathbf x-Et)/\hbar\bigr],
\end{aligned}
\label{eq:B1}
\end{equation}
where \(s_e=1\) and \(s_\gamma=i\sqrt{cp}\). In either case, \(w_x(\mathbf p)\) is smooth and nowhere vanishing in \(\Omega_{\mathrm{reg}}\).

Putting
\begin{equation}
\mathscr W=
\operatorname{span}_{\mathbb C}
\{W(\mathbf p):\mathbf p\in\Omega_{\mathrm{reg}}\},
\qquad
d=\dim\mathscr W,
\label{eq:B2}
\end{equation}
one has \(M_g(x)\in\mathscr W\) by virtue of the finite dimensionality of \(\mathscr W\).

To show that every matrix in \(\mathscr W\) can be attained exactly with test functions of finite spectral width, let us choose \(d\) momenta \(\mathbf p_j\) such that the matrices \(W(\mathbf p_j)\) constitute a basis of \(\mathscr W\).

Let \(\rho\) be a nonnegative smooth function of compact support in the unit ball satisfying
\[
\int \rho(\mathbf q)d^3q=1.
\]
For sufficiently small \(\varepsilon>0\), put
\begin{equation}
g_{j,\varepsilon}(\mathbf p)
=
\frac{1}{\varepsilon^3w_x(\mathbf p)}
\rho\left(
\frac{\mathbf p-\mathbf p_j}{\varepsilon}
\right),
\qquad j=1,\ldots,d,
\label{eq:B3}
\end{equation}
so that the support of each test function is contained in \(\Omega_{\mathrm{reg}}\).

It follows from the continuity of \(W(\mathbf p)\) that
\begin{equation}
\begin{aligned}
M_{g_{j,\varepsilon}}(x)
&=\int d^3q\,\rho(\mathbf q)
W(\mathbf p_j+\varepsilon\mathbf q)\\
&\xrightarrow{\ \varepsilon\to0\ }
W(\mathbf p_j).
\end{aligned}
\label{eq:B4}
\end{equation}
Since the limiting matrices are linearly independent, so are the \(d\) matrices \(M_{g_{j,\varepsilon}}(x)\) for sufficiently small \(\varepsilon\). They therefore constitute a basis of \(\mathscr W\).

Fixing such a nonzero \(\varepsilon\), one can find, for any \(M\in\mathscr W\), a set of complex numbers \(c_j\) such that
\begin{equation}
\begin{aligned}
M&=\sum_{j=1}^d c_jM_{g_{j,\varepsilon}}(x)
=M_g(x),\\
g&=\sum_{j=1}^d c_jg_{j,\varepsilon}.
\end{aligned}
\label{eq:B5}
\end{equation}
We have thus proved that \(\mathscr M=\mathscr W\), as given by Eq. \eqref{eq:100}.

It is worth noting that the limiting procedure in Eq. \eqref{eq:B4} is employed only to establish the linear independence of the \(d\) matrices. Every prescribed matrix in \(\mathscr W\), including a matrix of rank one, can be attained exactly by coherent superposition of a finite number of test wave packets without taking the plane-wave limit.

Upon probability normalization of any nonvanishing test function \(g\), one has
\begin{equation}
M_{g/\|g\|_2}(x)
=\frac{M_g(x)}{\|g\|_2}.
\label{eq:B6}
\end{equation}
The common nonzero factor leaves unchanged the rank, null space, and range of the matrix as well as the ray of any nonvanishing projection amplitude.

According to Eq. \eqref{eq:106}, \(J^\dagger M_j=0\) for every attainable local matrix \(M_j\) of rank less than two. Consequently, for arbitrary complex numbers \(b_j\) and independently chosen intrinsic spinors \(\chi_j\), one has
\begin{equation}
J^\dagger\left(\sum_j b_jM_j\chi_j\right)
=\sum_j b_jJ^\dagger M_j\chi_j
=0.
\label{eq:B7}
\end{equation}
This accounts for the inclusion \(\mathcal D\subseteq\ker J^\dagger\) in Section~\ref{sec:4.2.1}. No assumption concerning the rank of a linear combination of the matrices \(M_j\) is involved.

\subsection{Spaces of attainable local matrices of the electron and the photon}\label{sec:B.2}

\subsubsection{The positive-energy constraint on the electron}\label{sec:B.2.1}

For a given \(p_0>0\), put
\[
E_0=\sqrt{m^2c^4+c^2p_0^2},
\qquad
N_0=\sqrt{\frac{E_0+mc^2}{2E_0}},
\qquad
t_0=\frac{cp_0}{E_0+mc^2}.
\]
It follows from Eq. \eqref{eq:36} that for \(j=x,y,z\),
\begin{equation}
\begin{aligned}
\frac{W_e(p_0\mathbf e_j)+W_e(-p_0\mathbf e_j)}
{2N_0}
&=
\begin{pmatrix}
1_2\\
0
\end{pmatrix},\\[2mm]
\frac{W_e(p_0\mathbf e_j)-W_e(-p_0\mathbf e_j)}
{2N_0t_0}
&=
\begin{pmatrix}
0\\
\sigma_j
\end{pmatrix}.
\end{aligned}
\label{eq:B8}
\end{equation}
Since the three Pauli matrices span over the complex numbers the space of all traceless \(2\times2\) complex matrices, one obtains, by virtue of Eqs. \eqref{eq:B2} and \eqref{eq:B5},
\begin{equation}
\boxed{
\mathscr M_e=
\left\{
\begin{pmatrix}
a_01_2\\
T
\end{pmatrix}
:
a_0\in\mathbb C,\quad
T\in M_2(\mathbb C),\quad
\operatorname{tr}T=0
\right\}.
}
\label{eq:B9}
\end{equation}
The complex dimension of \(\mathscr M_e\) is four. The four complex coefficients in Eq. \eqref{eq:110} can thus be varied independently in the auxiliary matrix space.

Owing to the relative phases of the constituent plane waves, \(T\) need not be Hermitian. This allows a nonvanishing traceless matrix \(T\) to be of rank one, as required in Eq. \eqref{eq:112}.

The determination of the reference subspace of the electron from Eq. \eqref{eq:B9} is given in Eqs. \eqref{eq:111}–\eqref{eq:114}.

\subsubsection{The transversality constraint on the photon}\label{sec:B.2.2}

Let \(\mathcal L_{\mathbf I}\) be the complex plane defined by Eq. \eqref{eq:115} and write \(W=W_{\gamma\mathbf I}\) for brevity.

According to Eqs. \eqref{eq:40} and \eqref{eq:117}, one has
\begin{equation}
\begin{aligned}
\frac{W(\mathbf p)+W(-\mathbf p)}{\sqrt2}
&=
\begin{pmatrix}
\mathbf u&0\\
0&-\mathbf u
\end{pmatrix},\\[2mm]
\frac{W(\mathbf p)-W(-\mathbf p)}{\sqrt2}
&=
\begin{pmatrix}
0&\mathbf v\\
\mathbf v&0
\end{pmatrix}.
\end{aligned}
\label{eq:B10}
\end{equation}
Taking for \(\mathbf a\) an arbitrary real unit vector perpendicular to \(\mathbf I\) and putting
\[
\mathbf n
=\sin\theta\,\mathbf a+\cos\theta\,\mathbf I,
\qquad 0<\theta<\pi,
\]
one obtains from Eq. \eqref{eq:116}
\begin{equation}
\mathbf u
=\cos\theta\,\mathbf a-\sin\theta\,\mathbf I,
\qquad
\mathbf v=\mathbf I\times\mathbf a.
\label{eq:B11}
\end{equation}
At \(\theta=\pi/2\), \(\mathbf u=-\mathbf I\). For \(\cos\theta\ne0\), two independent choices of \(\mathbf a\) perpendicular to \(\mathbf I\) supply the two remaining directions for \(\mathbf u\), while their cross products with \(\mathbf I\) span \(\mathcal L_{\mathbf I}\). This proves the two span relations in Eq. \eqref{eq:118}.
Since the two kinds of matrices on the right-hand side of Eq. \eqref{eq:B10} can be independently superposed with complex coefficients, we arrive at
\begin{equation}
\boxed{
\mathscr M_\gamma=
\left\{
\begin{pmatrix}
\mathbf U&\mathbf V\\
\mathbf V&-\mathbf U
\end{pmatrix}
:
\mathbf U\in\mathbb C^3,\quad
\mathbf V\in \mathcal L_{\mathbf I}
\right\}.
}
\label{eq:B13}
\end{equation}
The complex dimension of \(\mathscr M_\gamma\) is five. By virtue of Eqs. \eqref{eq:B5} and \eqref{eq:B6}, every nonzero matrix in \(\mathscr M_\gamma\) can be realized, up to a common nonzero scalar factor, by a normalized one-photon wave packet.

Making use of the two unitary transformation matrices \(S\) and \(L\) employed in Eq. \eqref{eq:123} and putting \(\alpha=\mathbf I\cdot\mathbf U\), one has
\begin{equation}
\begin{aligned}
SM_\gamma L
&=
\begin{pmatrix}
\mathbf X_+&0\\
0&\mathbf X_-
\end{pmatrix},\\
\mathbf X_\pm
&=\mathbf U\pm i\mathbf V\\
&=\alpha\mathbf I+\boldsymbol\ell_\pm,
\qquad
\boldsymbol\ell_\pm\in \mathcal L_{\mathbf I}.
\end{aligned}
\label{eq:B14}
\end{equation}
Conversely, for any complex number \(\alpha\) and any two vectors \(\boldsymbol\ell_+,\boldsymbol\ell_-\in \mathcal L_{\mathbf I}\), Eq. \eqref{eq:B14} is obtained by taking
\begin{equation}
\begin{aligned}
\mathbf U
&=\alpha\mathbf I+
\frac{\boldsymbol\ell_++\boldsymbol\ell_-}{2},\\
\mathbf V
&=\frac{\boldsymbol\ell_+-\boldsymbol\ell_-}{2i}.
\end{aligned}
\label{eq:B15}
\end{equation}
Consequently, the components of the two chiral response vectors perpendicular to \(\mathbf I\) can be varied independently, whereas their components along \(\mathbf I\) have one and the same complex amplitude.

For a given intrinsic polarization spinor \(\chi\), let
\[
\begin{pmatrix}c_+\\c_-\end{pmatrix}
=L^\dagger\chi.
\]
The two local chiral field amplitudes are then given by
\begin{equation}
\begin{aligned}
Z_\pm&=c_\pm
(\alpha\mathbf I+\boldsymbol\ell_\pm),\\[1mm]
\boxed{
\begin{pmatrix}
\mathbf I\cdot Z_+\\
\mathbf I\cdot Z_-
\end{pmatrix}
=\alpha
\begin{pmatrix}
c_+\\
c_-
\end{pmatrix}.
}
\end{aligned}
\label{eq:B16}
\end{equation}
It is seen that the two axial components of the chiral fields have a common spatial response for an arbitrary canonical spatial wave function.

The determination of the reference subspace of the photon from the ranges of the attainable matrices of rank less than two is given in Eqs. \eqref{eq:125}–\eqref{eq:127}.

\subsection{Determination of the pure intrinsic state from the complete local field amplitude}\label{sec:B.3}

For a nonvanishing local field amplitude \(Z=M_f(x)\chi\) of a particle possessing a pure intrinsic state, the normalized coherence matrix of all its components is given by
\begin{equation}
C_Z=\frac{ZZ^\dagger}{Z^\dagger Z}.
\label{eq:B17}
\end{equation}
This matrix determines the complex ray of \(Z\).

For known \(f\), a nonzero \(M_f(x)\) distinguishes all intrinsic rays precisely when it has rank two, since a left inverse then recovers \([\chi]\). For unknown \(f\), distinct intrinsic states may be combined with different spatial wave functions. We must determine when such pairs can give the same field ray.

With the choice of the reference vectors given in Eqs. \eqref{eq:128} and \eqref{eq:130}, it follows from Eqs. \eqref{eq:134}–\eqref{eq:136} that wherever \(J^\dagger Z\ne0\),
\begin{equation}
\boxed{
\frac{J^\dagger C_ZJ}
{\operatorname{tr}(J^\dagger C_ZJ)}
=\chi\chi^\dagger.
}
\label{eq:B18}
\end{equation}
Furthermore, since \(J^\dagger M_f=\Phi_f1_2\), one has
\begin{equation}
\boxed{
J^\dagger Z\ne0
\quad\Longrightarrow\quad
\operatorname{rank}M_f=2.
}
\label{eq:B18a}
\end{equation}
The converse does not hold in general.

When \(J^\dagger Z=0\), one has \(Z\in\mathcal D\). As was shown in Section~\ref{sec:4.2}, \(\mathcal D\) is spanned by the ranges of the attainable local matrices of rank less than two. Since a linear combination of such matrices may be of rank two, it remains to ascertain whether the ray of a nonvanishing field amplitude in \(\mathcal D\) can uniquely determine the pure intrinsic state.

\subsubsection{The electron}\label{sec:B.3.1}

For an arbitrary nonvanishing local Dirac spinor
\[
Z=
\begin{pmatrix}
0\\
\mathbf b
\end{pmatrix},
\qquad
\mathbf b\in\mathbb C^2,
\]
let \(\chi\) be an arbitrary normalized rest-frame spinor and \(\eta\) a normalized spinor orthogonal to \(\chi\). Putting
\begin{equation}
T^{(\chi)}
=\mathbf b\chi^\dagger
-(\chi^\dagger\mathbf b)\eta\eta^\dagger,
\label{eq:B19}
\end{equation}
one readily obtains
\[
\operatorname{tr}T^{(\chi)}=0,
\qquad
T^{(\chi)}\chi=\mathbf b.
\]
According to Eq. \eqref{eq:B9}, there exists an attainable local matrix \(M_e^{(\chi)}\) such that
\begin{equation}
M_e^{(\chi)}\chi
=
\begin{pmatrix}
0\\
T^{(\chi)}
\end{pmatrix}\chi
=
\begin{pmatrix}
0\\
\mathbf b
\end{pmatrix}.
\label{eq:B20}
\end{equation}
Probability normalization of the corresponding test wave function leaves the ray of \(Z\) unchanged.

Thus any nonvanishing local field amplitude ray in \(\mathcal D_e\) can be obtained from an arbitrary pure state of the rest-frame spin.

In the orthonormal basis \(\{\chi,\eta\}\), one readily obtains
\begin{equation}
\boxed{
\det T^{(\chi)}
=-(\chi^\dagger\mathbf b)^2.
}
\label{eq:B20a}
\end{equation}
Consequently, infinitely many different rest-frame spin states can give rise to the same local field amplitude ray even when the corresponding local matrices are all of rank two.

\subsubsection{The photon}\label{sec:B.3.2}

In terms of the two chiral field amplitudes, let an arbitrary nonvanishing \(Z\in\mathcal D_\gamma\) be given by
\[
SZ=
\begin{pmatrix}
\mathbf A\\
\mathbf B
\end{pmatrix},
\qquad
\mathbf A,\mathbf B\in \mathcal L_{\mathbf I}.
\]
For any pure intrinsic polarization state for which \(c_+c_-\ne0\), put
\begin{equation}
\mathbf X_+^{(c)}
=\frac{\mathbf A}{c_+},
\qquad
\mathbf X_-^{(c)}
=\frac{\mathbf B}{c_-}.
\label{eq:B21}
\end{equation}
Since both vectors belong to \(\mathcal L_{\mathbf I}\), they satisfy Eq. \eqref{eq:B14} with \(\alpha=0\). One can therefore construct with the help of Eq. \eqref{eq:B15} an attainable local matrix \(M_\gamma^{(c)}\) such that
\begin{equation}
SM_\gamma^{(c)}\chi
=
\begin{pmatrix}
\mathbf A\\
\mathbf B
\end{pmatrix}.
\label{eq:B22}
\end{equation}
In particular, when neither \(\mathbf A\) nor \(\mathbf B\) vanishes, all the local matrices so constructed are of rank two.

To see the physical origin of this indeterminacy, one has only to notice that for \(\alpha=0\), Eq. \eqref{eq:B16} gives
\begin{equation}
\boxed{
Z_+Z_-^\dagger
=c_+c_-^*
\boldsymbol\ell_+\boldsymbol\ell_-^\dagger.
}
\label{eq:B22a}
\end{equation}
The coherence between the two chiral field amplitudes depends both on the coherence between the two helicity amplitudes and on the two response vectors determined by the canonical spatial wave function. Since \(\boldsymbol\ell_+\) and \(\boldsymbol\ell_-\) can be varied independently, the coherence properties of all six field components are insufficient to determine the ratio \(c_+/c_-\), though the presence of both chiral field amplitudes excludes either of the two helicity eigenstates.

We thus arrive at the following conclusion.

\textbf{For either of the physical bases given in Eqs. \eqref{eq:36} and \eqref{eq:40}, let the canonical spatial wave function be unknown and otherwise arbitrary. A nonvanishing attainable local field amplitude produced by a particle possessing a pure intrinsic state determines that state uniquely through the normalized coherence matrix of all its components if and only if its orthogonal projection onto the corresponding reference subspace is nonvanishing.}


\section{Coherence over the whole wave packet and intrinsic projection probabilities}\label{sec:C}

In this appendix, we give an independent proof of the purity criterion established in Theorem~\ref{thm:3} and derive the intrinsic projection probabilities from the subspaces of physical states determined by the extinction of a local reference component. We further examine to what extent the coherence properties of the two reference components over the whole wave packet can be employed to determine the purity of the intrinsic state.

As in Section~\ref{sec:5.3}, \(Y\) stands for the local reference projection amplitude given by either Eq. \eqref{eq:156} or Eq. \eqref{eq:144}. The spatial integration is performed over a complete equal-time hypersurface.

\subsection{The determinant of the spatially integrated coherence matrix and the common intrinsic ray}\label{sec:C.1}

For an arbitrary square-integrable two-component column function \(G(u)\), put
\[
M_G=\int G(u)G^\dagger(u)\,d\mu(u)
\]
and
\[
\Delta_G(u,v)
=G_1(u)G_2(v)-G_2(u)G_1(v).
\]
Since
\[
|\Delta_G(u,v)|^2
\leq\|G(u)\|^2\|G(v)\|^2,
\]
the squared modulus of \(\Delta_G(u,v)\) is integrable with respect to the two variables. Expanding it and performing the integrations separately, one finds that each of the two squared terms gives \((M_G)_{11}(M_G)_{22}\) and the two cross terms together give \(-2|(M_G)_{12}|^2\). Consequently,
\begin{equation}
\boxed{
2\det M_G
=\iint|\Delta_G(u,v)|^2\,d\mu(u)\,d\mu(v).
}
\label{eq:C1}
\end{equation}
Taking \(G(\mathbf x)=Y(\mathbf x,t_0)\), one has \(M_G=C\). According to Eq. \eqref{eq:198},
\[
2\det C
=\frac{Q_{\mathrm{tot}}^2}{2}
(1-\mathcal V^2).
\]
It follows from Eq. \eqref{eq:C1} that the coherence inequality \eqref{eq:185} is saturated if and only if
\[
\Delta_Y(\mathbf x,\mathbf x')=0
\]
for almost all pairs of spatial points \((\mathbf x,\mathbf x')\) on the equal-time hypersurface.

Since \(\operatorname{tr}C>0\) according to Eq. \eqref{eq:192}, the set of points at which \(Y(\mathbf x,t_0)\ne0\) is of positive measure. By Fubini's theorem, one can choose from this set a point \(\mathbf x_0\) such that
\[
\Delta_Y(\mathbf x,\mathbf x_0)=0
\]
for almost all \(\mathbf x\).

Putting
\[
\chi=
\frac{Y(\mathbf x_0,t_0)}
{\|Y(\mathbf x_0,t_0)\|},
\]
one thus obtains
\begin{equation}
\boxed{
\begin{aligned}
Y(\mathbf x,t_0)&=\Phi(\mathbf x,t_0)\chi,\\
\Phi(\mathbf x,t_0)&=\chi^\dagger
Y(\mathbf x,t_0).
\end{aligned}
}
\label{eq:C3}
\end{equation}
This includes the case in which either of the two reference components vanishes identically.

Taking the spatial Fourier transform of Eq. \eqref{eq:C3} and making use of Eqs. \eqref{eq:188}–\eqref{eq:190}, one obtains, by virtue of the common scalar response \(k(\mathbf p)\) being nonvanishing almost everywhere,
\begin{equation}
\boxed{
\begin{aligned}
F(\mathbf p)&=f(\mathbf p)\chi,\\
f(\mathbf p)&=
\frac{\widetilde\Phi(\mathbf p,t_0)}
{k(\mathbf p)}
\exp(iEt_0/\hbar).
\end{aligned}
}
\label{eq:C4}
\end{equation}
Since \(\widetilde\Phi\) is obtained from an admissible physical wave function, the quotient in Eq. \eqref{eq:C4} exists almost everywhere and gives a square-integrable function even when \(1/k\) is unbounded. The normalization of \(F\) gives immediately
\[
\int |f(\mathbf p)|^2d^3p=1.
\]
It is seen that when \(C\) is of rank one, the pure intrinsic state is determined by the eigenvector of \(C\) corresponding to its nonzero eigenvalue, up to an arbitrary constant phase factor. To recover the scalar canonical spatial wave function after fixing the phase convention for \(\chi\), one further needs the spatial phase relations of the common complex amplitude \(\Phi(\mathbf x,t_0)\).

The relation of the determinant of \(C\) to that of the intrinsic density matrix can also be obtained directly from Eq. \eqref{eq:C1}.

In fact, taking successively \(G=F\) and \(G=\sqrt w F\), where \(w=|k|^2\), one obtains from Eqs. \eqref{eq:202} and \eqref{eq:203}
\[
\begin{aligned}
2\det\rho_{\mathrm{int}}
&=\iint
|\Delta_F(\mathbf p,\mathbf p')|^2
d^3p\,d^3p',\\
2\det C
&=\iint w(\mathbf p)w(\mathbf p')
|\Delta_F(\mathbf p,\mathbf p')|^2
d^3p\,d^3p'.
\end{aligned}
\]
The two nonnegative integrands differ only by the factor \(w(\mathbf p)w(\mathbf p')\), which is positive almost everywhere. Taking into account that \(\operatorname{tr}\rho_{\mathrm{int}}=1\), we thus arrive at
\begin{equation}
\boxed{
\begin{aligned}
\det C=0
&\quad\Longleftrightarrow\quad
\det\rho_{\mathrm{int}}=0\\
&\quad\Longleftrightarrow\quad
\operatorname{tr}\rho_{\mathrm{int}}^{\,2}=1.
\end{aligned}
}
\label{eq:C6}
\end{equation}
This gives an independent proof of the purity criterion \eqref{eq:206}.

\subsection{Physical subspaces determined by the local extinction condition and the corresponding projection probabilities}\label{sec:C.2}

\subsubsection{Closed subspaces of physical states}\label{sec:C.2.1}

Let \(\xi\) be an arbitrary normalized constant two-component spinor and \(\xi_\perp\) a normalized spinor orthogonal to it.

Consider the physical states for which the projection amplitude onto the local reference state \(J\xi_\perp\) vanishes almost everywhere on a complete equal-time hypersurface,
\begin{equation}
\boxed{
\xi_\perp^\dagger Y(\mathbf x,t_0)=0.
}
\label{eq:C7}
\end{equation}
Equation \eqref{eq:C7} is a homogeneous linear condition on the physical wave function. Denote by \(\mathscr H_\xi\) the closure of its solution space in the one-particle probability norm.

The requirement that the extinction take place over a complete equal-time hypersurface excludes the possibility that the projection amplitude vanishes merely through destructive interference at particular spatial points.

In fact, according to Eq. \eqref{eq:188} and the uniqueness of the Fourier transform, Eq. \eqref{eq:C7} is equivalent to
\[
k(\mathbf p)\xi_\perp^\dagger F(\mathbf p)=0
\quad\text{a.e.}
\]
Since \(k(\mathbf p)\ne0\) almost everywhere, one has
\[
F(\mathbf p)=f(\mathbf p)\xi,
\qquad
f(\mathbf p)=\xi^\dagger F(\mathbf p).
\]
The point is that the two local reference components have one and the same scalar response \(k(\mathbf p)\). As a consequence, the extinction condition specifies a single intrinsic ray at almost all occupied momenta and leaves the scalar canonical spatial wave function arbitrary.

With the help of the unitary mapping \(\mathcal U_W\) given in Eq. \eqref{eq:49}, let us introduce the isometry
\begin{equation}
\boxed{
\begin{aligned}
V_\xi:\mathscr H_0
&\longrightarrow\mathscr H_{\mathrm{phys}},\\
f&\longmapsto V_\xi f=\mathcal U_W(f\xi),\\
V_\xi^\dagger V_\xi&=1_{\mathscr H_0},
\end{aligned}
}
\label{eq:C8}
\end{equation}
where \(\mathscr H_0=L^2(\mathbb R^3,d^3p)\).

Since \(\mathscr H_0\) is complete, the range of \(V_\xi\) is closed. Consequently, taking the closure of the solution space of Eq. \eqref{eq:C7} cannot introduce any additional intrinsic ray.

For the electron, every \(f\in\mathscr H_0\) is admissible in Eq. \eqref{eq:C7}.

For the photon, the local electromagnetic field amplitudes are initially defined for wave packets satisfying
\[
\int cp|f(\mathbf p)|^2d^3p<\infty.
\]
For an arbitrary \(f\in\mathscr H_0\), put
\[
f_R(\mathbf p)=\mathbf1_{\{p\leq R\}}f(\mathbf p).
\]
The wave function \(V_\xi f_R\) satisfies the finite-energy condition and Eq. \eqref{eq:C7}. Furthermore,
\[
\begin{aligned}
\|V_\xi f_R-V_\xi f\|^2
&=\|f_R-f\|^2\\
&=\int_{p>R}|f(\mathbf p)|^2d^3p
\longrightarrow0
\end{aligned}
\]
as \(R\to\infty\).

We have thus shown that for either particle
\begin{equation}
\boxed{
\mathscr H_\xi
=V_\xi\mathscr H_0
=\mathcal U_W
\bigl(\mathscr H_0\otimes\mathbb C\xi\bigr).
}
\label{eq:C9}
\end{equation}
For the photon, the closure in the probability norm may contain states of infinite mean energy for which the square-integrable local electromagnetic field amplitude employed in Eq. \eqref{eq:C7} is no longer defined. The intrinsic ray remains unchanged upon taking the closure.

\subsubsection{Intrinsic orthogonal projections and their independence of the canonical spatial degrees of freedom}\label{sec:C.2.2}

Since \(\mathscr H_\xi\) is a closed subspace of the physical Hilbert space, it uniquely determines an orthogonal projection. According to Eqs. \eqref{eq:C8} and \eqref{eq:C9}, this projection is given by
\begin{equation}
\boxed{
\begin{aligned}
\mathcal P_\xi
&=V_\xi V_\xi^\dagger\\
&=\mathcal U_W
(1_{\mathscr H_0}\otimes\xi\xi^\dagger)
\mathcal U_W^\dagger.
\end{aligned}
}
\label{eq:C10}
\end{equation}
The two projections \(\mathcal P_\xi\) and \(\mathcal P_{\xi_\perp}\) are mutually orthogonal and their sum is the identity operator on the physical Hilbert space.

For any \(A\in\mathcal B(\mathscr H_0)\), one has
\begin{equation}
\boxed{
[\mathcal P_\xi,
\mathcal U_W(A\otimes1_2)\mathcal U_W^\dagger]=0.
}
\label{eq:C11}
\end{equation}
According to Theorem~\ref{thm:1}, \(\mathcal P_\xi\) thus belongs to the complete operator algebra of the intrinsic degree of freedom.

Furthermore, for an arbitrary scalar wave function \(f\) and a normalized intrinsic spinor \(\chi\), one has
\begin{equation}
\boxed{
\mathcal P_\xi\mathcal U_W(f\chi)
=(\xi^\dagger\chi)\mathcal U_W(f\xi).
}
\label{eq:C12}
\end{equation}
Consequently, for a particle possessing a pure intrinsic state, the nonvanishing projected state, upon normalization, possesses the original canonical spatial state.

In the physical momentum representation, Eq. \eqref{eq:C10} can be written, with the help of Eq. \eqref{eq:148}, in the form
\begin{equation}
\boxed{
\begin{aligned}
\mathcal P_\xi(\mathbf p)
&=W(\mathbf p)\xi\xi^\dagger W^\dagger(\mathbf p)\\[1mm]
&=\frac{\Pi(\mathbf p)J\xi\xi^\dagger
J^\dagger\Pi(\mathbf p)}
{a(\mathbf p)},
\qquad a(\mathbf p)>0.
\end{aligned}
}
\label{eq:C13}
\end{equation}
Here \(a(\mathbf p)\) is the squared norm of the projection of the local reference state \(J\xi\) onto the physical subspace at momentum \(\mathbf p\).

To see the significance of this factor, denote the compression of the local reference projection to the physical subspace by
\[
D_\xi(\mathbf p)
=\Pi(\mathbf p)J\xi\xi^\dagger
J^\dagger\Pi(\mathbf p).
\]
It follows immediately from Eq. \eqref{eq:C13} that
\begin{equation}
\boxed{
\begin{aligned}
D_\xi(\mathbf p)&=a(\mathbf p)\mathcal P_\xi(\mathbf p),\\
D_\xi^2(\mathbf p)&=a(\mathbf p)D_\xi(\mathbf p).
\end{aligned}
}
\label{eq:C13a}
\end{equation}
Thus, wherever \(0<a(\mathbf p)<1\), the compressed reference projection is positive semidefinite and fails to be idempotent. Normalization of the projected reference spinor at each momentum gives the physical plane-wave spinor selected by the intrinsic orthogonal projection.

Let us further examine how the action of \(\mathcal P_\xi\) on an arbitrary physical state manifests itself in the local field components.

Denoting the local reference projection amplitude of the physical state \(\Psi\) by \(Y_\Psi\), one obtains from Eqs. \eqref{eq:188} and \eqref{eq:C10}
\[
\begin{aligned}
\widetilde Y_{\mathcal P_\xi\Psi}(\mathbf p,t)
&=k(\mathbf p)\xi\xi^\dagger
F(\mathbf p)\exp(-iEt/\hbar)\\
&=\xi\xi^\dagger
\widetilde Y_\Psi(\mathbf p,t).
\end{aligned}
\]
Since \(\xi\xi^\dagger\) is independent of momentum, taking the inverse Fourier transform gives
\begin{equation}
\boxed{
Y_{\mathcal P_\xi\Psi}(x)
=\xi\xi^\dagger Y_\Psi(x).
}
\label{eq:C13b}
\end{equation}
It is thus seen that the intrinsic orthogonal projection of the physical state gives rise to the corresponding two-dimensional orthogonal projection of its local reference amplitude. This relation holds for an arbitrary admissible wave packet, irrespective of whether its intrinsic state is pure.

In particular, the projected state satisfies the extinction condition \eqref{eq:C7}. Conversely, any physical state satisfying Eq. \eqref{eq:C7} is left unchanged by \(\mathcal P_\xi\).

\subsubsection{Intrinsic projection probabilities}\label{sec:C.2.3}

Let \(\chi\) and \(\xi\) be normalized representatives of two arbitrary intrinsic rays.

Since
\[
\chi\chi^\dagger\xi\xi^\dagger
\chi\chi^\dagger
=|\xi^\dagger\chi|^2\chi\chi^\dagger,
\]
it follows from Eq. \eqref{eq:C10} and the unitarity of \(\mathcal U_W\) that
\begin{equation}
\boxed{
\mathcal P_\chi\mathcal P_\xi\mathcal P_\chi
=|\xi^\dagger\chi|^2\mathcal P_\chi.
}
\label{eq:C14}
\end{equation}
For any normalized physical state \(\Psi\in\mathscr H_\chi\), one has \(\mathcal P_\chi\Psi=\Psi\). According to the Born probability interpretation given in Eq. \eqref{eq:10}, the probability of projection onto \(\mathscr H_\xi\) is therefore given by
\begin{equation}
\boxed{
\begin{aligned}
\operatorname{Prob}_\Psi(\mathcal P_\xi)
&=\langle\Psi|
\mathcal P_\chi\mathcal P_\xi\mathcal P_\chi
|\Psi\rangle\\
&=|\xi^\dagger\chi|^2\\
&=\operatorname{Prob}_\chi(\xi).
\end{aligned}
}
\label{eq:C15}
\end{equation}
For a wave packet for which the local field amplitudes and the spatially integrated coherence matrix are defined, it follows further from Eq. \eqref{eq:C3} that at almost every point where \(Y(x)\ne0\),
\[
\boxed{
\frac{|\xi^\dagger Y(x)|^2}{Y^\dagger(x)Y(x)}
=\frac{\xi^\dagger C\xi}{\operatorname{tr}C}
=|\xi^\dagger\chi|^2.
}
\]
Equation \eqref{eq:209} is thus recovered directly from the Born probability interpretation in the physical Hilbert space without recourse to the reduced intrinsic density matrix.

The coherence properties of the two local reference components give the value of the intrinsic projection probability. The equality itself does not imply that a measurement of the local reference projection at a single spacetime point realizes the corresponding intrinsic quantum measurement.

\subsection{Local reference projection intensities, inversion, and estimates of the intrinsic purity}\label{sec:C.3}

\subsubsection{Uncorrected projection intensities and intrinsic projection probabilities}\label{sec:C.3.1}

For any normalized pure one-particle state, Eq. \eqref{eq:C10} gives the intrinsic projection probability \(p_\xi\). For wave packets with square-integrable local field amplitudes, Eq. \eqref{eq:188} gives the spatially integrated intensity \(I_\xi\) of the projection onto \(J\xi\). For this intensity we use the finite-mean-energy class of photon wave packets specified in Theorem~\ref{thm:2}. The two expressions are
\begin{equation}
\begin{aligned}
p_\xi
&=\int|\xi^\dagger F(\mathbf p)|^2d^3p,\\
I_\xi
&=\int|\xi^\dagger Y(\mathbf x,t)|^2d^3x\\
&=\int w(\mathbf p)
|\xi^\dagger F(\mathbf p)|^2d^3p.
\end{aligned}
\label{eq:C16}
\end{equation}
In the response weight
\[
w(\mathbf p)=|s(\mathbf p)|^2a(\mathbf p),
\]
the factor \(a(\mathbf p)\) comes from the projection of the local reference state onto the physical subspace, as is shown in Eq. \eqref{eq:C13a}. The factor \(|s(\mathbf p)|^2\) comes from the relation between the local field amplitude and the probability-normalized wave function.

For the electron, \(I_\xi\) is dimensionless. For the photon, it has the dimension of energy. Since \(w(\mathbf p)>0\) almost everywhere, \(I_\xi\) and \(p_\xi\) vanish simultaneously.

According to Eq. \eqref{eq:188}, one has
\[
\widetilde Y(\mathbf p,t)
\widetilde Y^\dagger(\mathbf p,t)
=w(\mathbf p)F(\mathbf p)F^\dagger(\mathbf p).
\]
Consequently, for the exact field amplitudes of an admissible physical state, one obtains by inversion
\begin{equation}
\boxed{
\begin{aligned}
\rho_{\mathrm{int}}
&=\int_{w>0}
\frac{\widetilde Y(\mathbf p,t)
\widetilde Y^\dagger(\mathbf p,t)}
{w(\mathbf p)}\,d^3p,\\[1mm]
p_\xi
&=\int_{w>0}
\frac{|\xi^\dagger\widetilde Y(\mathbf p,t)|^2}
{w(\mathbf p)}\,d^3p.
\end{aligned}
}
\label{eq:C17}
\end{equation}
Even for unbounded \(1/w\), the first integral has trace \(\int F^\dagger F\,d^3p=1\) for exact physical data. This inversion requires momentum-resolved coherence. The integrated matrix alone generally loses information.

To see this, let \(f_1\) and \(f_2\) have disjoint momentum supports and \(\chi_1\) and \(\chi_2\) be two orthonormal intrinsic spinors, as in Eqs. \eqref{eq:211} and \eqref{eq:212}. Choose the two normalized scalar wave functions such that their mean responses \(w_1\) and \(w_2\) are positive and unequal. Putting
\[
p_1=\frac{w_2}{w_1+w_2},
\qquad
p_2=\frac{w_1}{w_1+w_2},
\]
consider the two coherent superpositions
\[
\begin{aligned}
F&=\sqrt{p_1}f_1\chi_1
+\sqrt{p_2}f_2\chi_2,\\
F'&=\sqrt{p_1}f_1\chi_2
+\sqrt{p_2}f_2\chi_1.
\end{aligned}
\]
Since \(p_1w_1=p_2w_2\), one has
\[
C=C'=\frac{w_1w_2}{w_1+w_2}1_2.
\]
On the other hand, in one and the same basis \((\chi_1,\chi_2)\), the corresponding intrinsic density matrices are given by
\[
\rho_{\mathrm{int}}
=\begin{pmatrix}
p_1&0\\
0&p_2
\end{pmatrix},
\qquad
\rho_{\mathrm{int}}'
=\begin{pmatrix}
p_2&0\\
0&p_1
\end{pmatrix}.
\]
The interchange of the two intrinsic states thus leaves the spatially integrated coherence matrix unchanged, though it interchanges the corresponding intrinsic projection probabilities.

\subsubsection{Vanishing reference response near the Stratton axis}\label{sec:C.3.2}

Let \(\theta\) be the angle between the direction of propagation and the Stratton vector. According to Eq. \eqref{eq:189}, one has
\begin{equation}
\boxed{
\begin{aligned}
\frac12<w_e
&=\frac{E_e+mc^2}{2E_e}\leq1,\\
w_{\gamma\mathbf I}
&=\frac{cp}{2}\sin^2\theta.
\end{aligned}
}
\label{eq:C18}
\end{equation}
For the electron, the inverse multiplier \(1/k_e\) is bounded. For the photon, owing to the transversality constraint, the axial reference response at a given frequency approaches zero as the direction of propagation approaches either \(\mathbf I\) or \(-\mathbf I\).

Let \(f_\varepsilon\) be normalized and supported in a fixed band \(0<p_{\min}\leq p\leq p_{\max}<\infty\) and a cone \(0<\theta<\varepsilon<\pi/2\). For any unit polarization spinor \(\chi\), let \(Y_\varepsilon\) be the reference amplitude of \(F_\varepsilon=f_\varepsilon\chi\).

It follows from Eq. \eqref{eq:C18} that
\begin{equation}
\boxed{
\begin{aligned}
\|F_\varepsilon\|_2&=1,\\
0<w_\varepsilon
&\equiv\|Y_\varepsilon\|_2^2\\
&=\int w_{\gamma\mathbf I}(\mathbf p)
|f_\varepsilon(\mathbf p)|^2d^3p\\
&\leq\frac{cp_{\max}}2\varepsilon^2
\longrightarrow0.
\end{aligned}
}
\label{eq:C19}
\end{equation}
Consequently, even within a finite frequency band bounded away from zero frequency, the inverse mapping from the local reference projection amplitude of the photon to its two-component momentum-space wave function is unbounded.

The intrinsic orthogonal projection in Eq. \eqref{eq:C13}, on the other hand, has unit operator norm at every nonsingular momentum.

Let us now take \(f_1=f_\varepsilon\) and \(f_2=g\) in Eq. \eqref{eq:211}, where \(g\) is a fixed normalized scalar wave function having its momentum support in the same frequency band and bounded away from the two axial rays. For sufficiently small \(\varepsilon\), the two momentum supports are disjoint.

Putting
\[
w_g=\int w_{\gamma\mathbf I}(\mathbf p)
|g(\mathbf p)|^2d^3p>0,
\]
one obtains from Eq. \eqref{eq:212} for this coherent superposition of equal weights
\begin{equation}
\boxed{
\begin{aligned}
\operatorname{tr}\rho_{\mathrm{int}}^{\,2}
&=\frac12,\\
\mathcal V_\varepsilon
&=\frac{|\mathbf b_{\mathrm{tot}}|}
{Q_{\mathrm{tot}}}\\
&=\frac{|w_g-w_\varepsilon|}
{w_g+w_\varepsilon}
\longrightarrow1.
\end{aligned}
}
\label{eq:C20}
\end{equation}
Nevertheless, for every such \(\varepsilon>0\), the spatially integrated coherence matrix \(C_\varepsilon^{\mathrm{sup}}\) of the superposed state satisfies
\begin{equation}
\boxed{
\begin{aligned}
\det C_\varepsilon^{\mathrm{sup}}
&=\frac14w_\varepsilon w_g>0,\\
1-\mathcal V_\varepsilon
&=\frac{2\min(w_\varepsilon,w_g)}
{w_\varepsilon+w_g}>0.
\end{aligned}
}
\label{eq:C21}
\end{equation}
The vanishing axial response near the Stratton axis makes the supremum of \(\mathcal V\) for maximally mixed photon polarization equal to unity [Eq. \eqref{eq:C20}]. Equation \eqref{eq:C6} excludes attainment of this value.

\subsubsection{Estimates of the intrinsic purity of the electron and the photon}\label{sec:C.3.3}

If \(w(\mathbf p)\geq w_{\min}>0\) on the momentum support, Eqs. \eqref{eq:202} and \eqref{eq:203} imply
\begin{equation}
\boxed{
\begin{aligned}
C-w_{\min}\rho_{\mathrm{int}}
&=\int(w-w_{\min})
FF^\dagger\,d^3p\\
&\geq0,
\end{aligned}
}
\label{eq:C22}
\end{equation}
where the inequality is understood in the sense of positive semidefinite matrices.

Consequently,
\[
w_{\min}\lambda_{\min}(\rho_{\mathrm{int}})
\leq\lambda_{\min}(C)
=\frac{Q_{\mathrm{tot}}}{2}(1-\mathcal V).
\]
The two eigenvalues of the intrinsic density matrix being \(\lambda=\lambda_{\min}(\rho_{\mathrm{int}})\) and \(1-\lambda\), one has
\[
\begin{aligned}
1-\operatorname{tr}\rho_{\mathrm{int}}^{\,2}
&=2\lambda(1-\lambda)\\
&\leq2\lambda.
\end{aligned}
\]
We thus arrive at
\begin{equation}
\boxed{
1-\operatorname{tr}\rho_{\mathrm{int}}^{\,2}
\leq
\frac{Q_{\mathrm{tot}}}{w_{\min}}
(1-\mathcal V).
}
\label{eq:C23}
\end{equation}
For the electron, since \(w_e\geq1/2\) and \(Q_{\mathrm{tot}}\leq1\), one obtains an estimate independent of the choice of the wave packet,
\begin{equation}
\boxed{
1-\operatorname{tr}\rho_{\mathrm{int}}^{\,2}
\leq2(1-\mathcal V).
}
\label{eq:C24}
\end{equation}
For the photon, if the momentum support of the wave packet satisfies
\[
0<p_{\min}\leq p\leq p_{\max}<\infty,
\qquad
|\mathbf I\times\mathbf n|\geq d>0,
\]
we have \(w_{\min}=cp_{\min}d^2/2\) as a lower bound and \(Q_{\mathrm{tot}}\leq cp_{\max}/2\). Thus
\begin{equation}
\boxed{
1-\operatorname{tr}\rho_{\mathrm{int}}^{\,2}
\leq
\frac{p_{\max}}{p_{\min}d^2}
(1-\mathcal V).
}
\label{eq:C25}
\end{equation}
For the electron, \(\mathcal V\to1\) guarantees that the intrinsic purity approaches unity for any sequence of normalized wave packets. The same conclusion holds for the photon provided that the spectral bounds \(p_{\min}\), \(p_{\max}\), and \(d\) can be chosen uniformly for the whole sequence. A restriction on the frequency band alone still allows the situation described by Eq. \eqref{eq:C20}.

The above estimates do not determine uniquely the purity of a mixed intrinsic state. In fact, both the equally weighted superposition in Eq. \eqref{eq:212} with \(w_1=w_2\) and the unequally weighted superpositions considered after Eq. \eqref{eq:C17} give \(\mathcal V=0\). The corresponding intrinsic purities are, respectively,
\[
\frac12
\qquad\text{and}\qquad
p_1^2+p_2^2>\frac12.
\]


\section{Two decompositions of angular momentum and examples of wave packets}\label{sec:D}

In this appendix, starting from the normalized first moment of energy and the generator of spatial rotations, we examine the two decompositions of the angular momentum of the electron and the photon. We then calculate the joint probability distribution of the axial components of the laboratory spin and orbital angular momentum of a photon wave packet and examine its relation to the component weights in a fixed circular basis.

The probability inner product is that given in Eq. \eqref{eq:8}. The test wave functions employed below are those specified in Section~\ref{sec:2.2}.

\subsection{Physical projections of the rotation generator and angular derivatives of the momentum-dependent bases}\label{sec:D.1}

\subsubsection{Laboratory orbital angular momentum and laboratory spin}\label{sec:D.1.1}

Let us denote the differential and matrix parts of the generator of spatial rotations in Eqs. \eqref{eq:279}–\eqref{eq:281} by
\[
\mathbf L_{\partial}^{(d)}
=-i\hbar\,\mathbf p\times\nabla_{\mathbf p}
\]
and \(\mathbf S^{(d)}\), respectively, where \(d=4\) for the electron and \(d=6\) for the photon. Let \(\Pi\) be the corresponding physical projection.

Since a spatial rotation preserves the positive-energy constraint on the electron and the transversality constraint on the photon, one has for any physical test wave function satisfying \(\Pi\widetilde\Psi=\widetilde\Psi\),
\[
(1_d-\Pi)
\left(L_{\partial,i}^{(d)}+S_i^{(d)}\right)
\widetilde\Psi=0.
\]
Consequently,
\begin{equation}
\boxed{
(1_d-\Pi)L_{\partial,i}^{(d)}\widetilde\Psi
=-(1_d-\Pi)S_i^{(d)}\widetilde\Psi.
}
\label{eq:D1}
\end{equation}
It is seen that the components outside the physical subspace arising from the separate actions of the two parts of the rotation generator cancel each other exactly. Their separate projections onto the physical subspace thus retain the full action of the total angular momentum on the physical state.

To ascertain the physical significance of the two projections, let us denote the momentum differential operator acting on the \(d\)-component wave function by
\[
\mathbf r^{(d)}=i\hbar\nabla_{\mathbf p}.
\]
According to the results obtained in \ref{sec:A} from the symmetric energy-momentum tensors of the electron and the photon, the laboratory position in the physical subspace is given by
\[
\mathbf X=\Pi\mathbf r^{(d)}\Pi.
\]
Making use of the relations
\[
[\Pi,p_k]=0,\qquad
\mathbf r^{(d)}\times\mathbf p
=\mathbf L_{\partial}^{(d)},
\]
one obtains, in view of Eq. \eqref{eq:D1},
\begin{equation}
\boxed{
\begin{aligned}
L_i=(\mathbf X\times\mathbf p)_i
&=\epsilon_{ijk}\Pi r_j^{(d)}\Pi p_k\\
&=\Pi L_{\partial,i}^{(d)}\Pi,\\[1mm]
S_{\mathrm{lab},i}=J_i-L_i
&=\Pi S_i^{(d)}\Pi.
\end{aligned}
}
\label{eq:D2}
\end{equation}
Thus the projection of the differential part of the rotation generator is precisely the orbital angular momentum about the origin of the laboratory reference frame as determined by the laboratory position. The projection of its matrix part gives the angular momentum left upon subtraction of this orbital angular momentum from the total angular momentum.

The physical projection preserves the matrix elements of an operator between physical states. It does not in general preserve the multiplication relations of the operators or the finite transformations generated by them. Consequently, Eq. \eqref{eq:D2} alone does not imply that the two projected parts separately generate independent spatial rotations.

Since \(S_{\mathrm{lab},i}\) is a bounded self-adjoint operator, \(L_i=J_i-S_{\mathrm{lab},i}\) gives a self-adjoint realization of the corresponding component of the laboratory orbital angular momentum on the domain of \(J_i\).

To examine the effect of the physical projection on the second moment of an operator, let \(O\) be a self-adjoint operator and \(\Psi\) a normalized state belonging to its domain and satisfying \(\Pi\Psi=\Psi\). Resolving \(O\Psi\) into its two mutually orthogonal components, one obtains the norm identity
\[
\|O\Psi\|^2
=\|\Pi O\Psi\|^2+\|(1-\Pi)O\Psi\|^2,
\]
or, in terms of the corresponding quadratic forms,
\begin{equation}
\boxed{
\langle O^2\rangle_\Psi
-\langle(\Pi O\Pi)^2\rangle_\Psi
=\|(1-\Pi)O\Psi\|^2.
}
\label{eq:401g}
\end{equation}
When the compressed operator has the corresponding self-adjoint realization, the two terms on the left-hand side give the second spectral moments of the two operators, respectively. The significance of this relation for the angular momentum of the photon will be seen in Appendix~\ref{sec:D.2}.

Writing \(\widetilde\Psi=WF\) and putting
\[
D_i=(\mathbf p\times\nabla_{\mathbf p})_i,
\qquad
\mathbf L_0=\mathbf q\times\mathbf p,
\]
one obtains from Eq. \eqref{eq:D2}, by making use of the rule for differentiation of a product,
\begin{equation}
\boxed{
\begin{aligned}
S_{\mathrm{lab},i}
&=W^\dagger S_i^{(d)}W,\\
L_i-L_{0i}
&=-i\hbar W^\dagger(D_iW).
\end{aligned}
}
\label{eq:D3}
\end{equation}
The sum of the two expressions on the right-hand side gives the residual angular momentum \(K_i=J_i-L_{0i}\) in Eq. \eqref{eq:287}.

\subsubsection{Angular derivatives of the physical bases of the electron and the photon}\label{sec:D.1.2}

For the electron, putting
\[
\kappa=\frac{mc^2}{E_e},
\qquad
a_\pm=\sqrt{\frac{1\pm\kappa}{2}},
\qquad
\mathbf n=\frac{\mathbf p}{p},
\]
one can write the positive-energy basis \eqref{eq:36} in the form
\[
W_e=
\begin{pmatrix}
a_+1_2\\
a_-\boldsymbol\sigma\cdot\mathbf n
\end{pmatrix}.
\]
Since
\[
D_i a_\pm=0,\qquad
D_i\mathbf n=\mathbf e_i\times\mathbf n,
\]
it follows from the multiplication rule of the Pauli matrices that
\begin{equation}
\begin{aligned}
W_e^\dagger(D_iW_e)
&=a_-^2(\boldsymbol\sigma\cdot\mathbf n)
\boldsymbol\sigma\cdot(\mathbf e_i\times\mathbf n)\\
&=ia_-^2\boldsymbol\sigma\cdot
[\mathbf n\times(\mathbf e_i\times\mathbf n)]\\
&=\frac{i(1-\kappa)}2
(\sigma_i-n_i\boldsymbol\sigma\cdot\mathbf n).
\end{aligned}
\label{eq:D4}
\end{equation}
Substituting Eq. \eqref{eq:D4} into Eq. \eqref{eq:D3} and making use of the expression \eqref{eq:291} for the laboratory spin, one obtains
\begin{equation}
\boxed{
\begin{aligned}
\mathbf L_e-\mathbf L_0
&=(1-\kappa)\mathbf s_\perp,\\
\mathbf K_e
&=\mathbf S_e+\mathbf L_e-\mathbf L_0\\
&=\mathbf s.
\end{aligned}
}
\label{eq:D5}
\end{equation}
It is thus seen that the angular dependence of the lower two components of the positive-energy basis gives rise to an additional term in the laboratory orbital angular momentum, which compensates exactly for the diminution of the transverse component of the laboratory spin relative to the rest-frame spin.

For the photon, put
\[
U=(\mathbf u,\mathbf v),
\qquad
\hat\lambda=\sigma_y.
\]
According to Eq. \eqref{eq:40} and the orthonormality of \(\mathbf u\) and \(\mathbf v\), one has
\begin{equation}
\begin{aligned}
W_{\gamma\mathbf I}
&=\frac1{\sqrt2}
\begin{pmatrix}
U\\
-iU\hat\lambda
\end{pmatrix},\\[1mm]
W_{\gamma\mathbf I}^\dagger(D_iW_{\gamma\mathbf I})
&=U^\dagger(D_iU)\\
&=-i\hat\lambda\,\mathbf v\cdot D_i\mathbf u.
\end{aligned}
\label{eq:D6}
\end{equation}
Here use has been made of the fact that the real antisymmetric matrix \(U^\dagger(D_iU)\) commutes with \(\hat\lambda\).

Putting
\[
\mu=\mathbf I\cdot\mathbf n,\qquad
D=\sqrt{1-\mu^2},
\]
one obtains from Eq. \eqref{eq:116}
\begin{equation}
\begin{aligned}
\mathbf v\cdot D_i\mathbf u
&=\frac{\mu}{D}
\mathbf v\cdot(\mathbf e_i\times\mathbf n)\\
&=-\frac{\mu}{D}u_i\\
&=\frac{\mu(I_i-\mu n_i)}{1-\mu^2}.
\end{aligned}
\label{eq:D7}
\end{equation}
Substitution of Eqs. \eqref{eq:D6} and \eqref{eq:D7} into Eq. \eqref{eq:D3}, together with the expression \(\mathbf S_\gamma=\hbar\hat\lambda\mathbf n\) in Eq. \eqref{eq:299}, gives
\begin{equation}
\boxed{
\begin{aligned}
\mathbf L_\gamma-\mathbf L_0
&=\hbar\hat\lambda
\frac{\mu(\mu\mathbf n-\mathbf I)}
{1-\mu^2},\\[1mm]
\mathbf K_{\gamma\mathbf I}
&=\mathbf S_\gamma+
\mathbf L_\gamma-\mathbf L_0\\
&=\hbar\hat\lambda
\frac{\mathbf n-\mu\mathbf I}
{1-\mu^2}.
\end{aligned}
}
\label{eq:D8}
\end{equation}
A comparison of Eqs. \eqref{eq:D5} and \eqref{eq:D8} shows that upon subtraction of the canonical orbital angular momentum from the total angular momentum, the residual angular momentum of the photon still depends on the direction of propagation. Its component along the momentum is \(\hbar\hat\lambda\), whereas its component along the Stratton vector vanishes identically, in agreement with Eq. \eqref{eq:307}.

\subsubsection{Rotational covariance of the canonical position with respect to the directional reference}\label{sec:D.1.3}

Let us verify directly the transformation property \eqref{eq:278n} of the canonical position of the photon.

Writing \(\mathcal U=\mathcal U_\gamma(\mathcal R)\), one obtains from Eqs. \eqref{eq:31} and \eqref{eq:32} and the transformation property of the energy density under spatial rotations
\begin{equation}
\begin{aligned}
\mathcal U^\dagger H\mathcal U&=H,\\
\mathcal U^\dagger\mathbf N\mathcal U
&=\mathcal R\mathbf N,\\
\mathcal U^\dagger\mathbf X_\gamma\mathcal U
&=\mathcal R\mathbf X_\gamma.
\end{aligned}
\label{eq:278l}
\end{equation}
Let \(\Lambda\) denote the dimensionless helicity operator in the physical Hilbert space and put
\[
P=|\mathbf P|,\qquad
\mathbf n=\frac{\mathbf P}{P}.
\]
According to Eqs. \eqref{eq:42} and \eqref{eq:43}, the difference between the laboratory position and the canonical position specified by the Stratton vector \(\mathbf I\) is given by
\begin{equation}
\boxed{
\begin{aligned}
\Delta\mathbf X_{\mathbf I}
&=\mathbf X_\gamma-\mathbf q_{\mathbf I}\\
&=\hbar\Lambda
\frac{(\mathbf I\cdot\mathbf n)
(\mathbf I\times\mathbf n)}
{P[1-(\mathbf I\cdot\mathbf n)^2]}.
\end{aligned}
}
\label{eq:278m}
\end{equation}
Since the helicity is invariant under spatial rotations and
\[
\mathcal U^\dagger\mathbf n\mathcal U
=\mathcal R\mathbf n,
\]
it follows from the transformation properties of the scalar and vector products that
\[
\mathcal U^\dagger
\Delta\mathbf X_{\mathcal R\mathbf I}
\mathcal U
=\mathcal R\Delta\mathbf X_{\mathbf I}.
\]
Subtracting this relation from the last of Eqs. \eqref{eq:278l}, one obtains
\[
\mathcal U^\dagger
\mathbf q_{\mathcal R\mathbf I}\mathcal U
=\mathcal R\mathbf q_{\mathbf I}.
\]
Together with Eq. \eqref{eq:278e}, this verifies Eq. \eqref{eq:278n}.

The above calculation is first performed on smooth test functions of compact support in the common nonsingular region of momentum space.

To see how the domains of the self-adjoint operators transform, denote the unitary mapping \eqref{eq:49} corresponding to \(W_{\gamma\mathbf I}\) by \(\mathcal U_{W_{\gamma\mathbf I}}\). By virtue of the rotational covariance of the transverse basis, one has
\[
\boxed{
\mathcal U_\gamma(\mathcal R)
\mathcal U_{W_{\gamma\mathbf I}}
=
\mathcal U_{W_{\gamma,\mathcal R\mathbf I}}
T_{\mathcal R},
}
\]
where
\[
(T_{\mathcal R}F)(\mathbf p)
=F(\mathcal R^{-1}\mathbf p).
\]
Since
\[
T_{\mathcal R}^\dagger
(i\hbar\nabla_{\mathbf p})T_{\mathcal R}
=\mathcal R(i\hbar\nabla_{\mathbf p}),
\]
with the corresponding transformation of the domains of the directional derivatives, the transformation law of the canonical position holds also for its self-adjoint realization specified in Section~\ref{sec:3.1}.

\subsection{Joint spectrum of the axial angular momenta of a photon wave packet with an annular angular spectrum}\label{sec:D.2}

\subsubsection{Component weights in the fixed circular basis and spectral probabilities}\label{sec:D.2.1}

Let \(\mathbf I=\mathbf e_z\) and \(\mu=\cos\theta\). Denote by \(Q_r\) the direct sum of the orthogonal projections of the electric and magnetic parts of the six-component wave function onto the fixed circular basis vector \(\mathbf e_r\) given in Eq. \eqref{eq:386},
\[
Q_r=
\begin{pmatrix}
\mathbf e_r\mathbf e_r^\dagger&0\\
0&\mathbf e_r\mathbf e_r^\dagger
\end{pmatrix},
\qquad r=+1,0,-1.
\]
According to Eqs. \eqref{eq:401a} and \eqref{eq:401b}, the compression of \(Q_r\) to the physical subspace is represented in the two-component momentum representation by
\begin{equation}
E_r=W_{\gamma\mathbf I}^\dagger
Q_rW_{\gamma\mathbf I}
=B_r^\dagger B_r.
\label{eq:D14}
\end{equation}
The azimuthal phase factor \(\exp(-ir\phi)\) cancels out in calculating the weight of each component. In calculating the orbital angular momentum, however, the azimuthal differentiation acts also on this phase factor, as is shown in Eq. \eqref{eq:401d}.

Making use of the relations
\[
S_{\gamma,z}=\hbar\mu\hat\lambda,
\qquad
\hat\lambda^2=1_2,
\]
one obtains by direct multiplication
\begin{equation}
\boxed{
\begin{aligned}
E_\pm
&=\frac14\left(
1_2\pm\frac{S_{\gamma,z}}{\hbar}
\right)^2,\\[1mm]
E_0
&=\frac12\left(
1_2-\frac{S_{\gamma,z}^2}{\hbar^2}
\right).
\end{aligned}
}
\label{eq:D15}
\end{equation}
The three positive operators \(E_r\) sum to the identity operator and thus constitute a positive operator-valued measure (POVM) on the physical polarization space. Since they are in general nonidempotent, they do not constitute the spectral projections of \(S_{\gamma,z}\).

It is of particular interest to notice that all three operators are functions of one and the same operator \(S_{\gamma,z}\). This property enables us to establish a direct relation between the component weights in the fixed circular basis and the joint spectral distribution of the two axial angular momenta.

For a normalized intrinsic polarization spinor \(\chi\), the component weights in Eq. \eqref{eq:395} are given by
\[
w_r=\chi^\dagger E_r\chi.
\]
It follows from Eq. \eqref{eq:D15} that
\begin{equation}
\boxed{
\begin{aligned}
\hbar\sum_{r=-1}^{1}rE_r
&=S_{\gamma,z},\\
\hbar^2\sum_{r=-1}^{1}r^2E_r
&=\frac12\left(\hbar^2 1_2+
S_{\gamma,z}^2\right).
\end{aligned}
}
\label{eq:D16}
\end{equation}
Since \(S_{\gamma,z}^2=\hbar^2\mu^2 1_2\), the second of Eqs. \eqref{eq:D16} gives
\[
\hbar^2\sum_{r=-1}^{1}r^2E_r
-S_{\gamma,z}^2
=\frac{\hbar^2}{2}(1-\mu^2)1_2.
\]
Taking the expectation value in the photon wave packet \eqref{eq:384}, one obtains
\begin{equation}
\boxed{
\begin{aligned}
&\hbar^2\int |A|^2
\sum_{r=-1}^{1}r^2w_r\,d^3p
-\langle S_{\gamma,z}^2\rangle\\
&\qquad=\frac{\hbar^2}{2}
\int |A|^2(1-\mu^2)\,d^3p>0.
\end{aligned}
}
\label{eq:401h}
\end{equation}
This is a particular example of Eq. \eqref{eq:401g}. The additional contribution to the second moment at each momentum depends only on the direction of propagation and is independent of the intrinsic polarization state.

\subsubsection{Joint spectral distribution of the axial laboratory spin and orbital angular momentum}\label{sec:D.2.2}

The axial components of the spin and orbital angular momentum of the transverse radiation field can be simultaneously diagonalized, as was shown by van Enk and Nienhuis \cite{vanEnkNienhuis1994} in their Eqs. (49)–(51). Let us calculate the corresponding joint spectral distribution for the photon wave packet \eqref{eq:384}, for which
\begin{equation}
\int |A(p,\mu)|^2d^3p=1,
\qquad
\chi^\dagger\chi=1.
\label{eq:D17}
\end{equation}
We first extend the operator relations \eqref{eq:401e} to the whole closed subspace of a given azimuthal quantum number \(\ell\).

An arbitrary wave function in this subspace can be written in the form
\[
F(\mathbf p)
=\exp(i\ell\phi)B_\ell(p,\mu),
\]
where \(B_\ell\) is a square-integrable two-component function.

According to Eq. \eqref{eq:309g}, a spatial rotation through an angle \(\alpha\) about the \(z\) axis gives rise to the common phase factor \(\exp(-i\ell\alpha)\). The total angular momentum \(J_{\gamma,z}\) is therefore equal to \(\ell\hbar\) times the identity operator in this subspace.

Furthermore, according to Eq. \eqref{eq:299}, \(S_{\gamma,z}=\hbar\mu\hat\lambda\) is a bounded multiplication operator leaving the subspace invariant. By virtue of Eq. \eqref{eq:D2}, \(L_{\gamma,z}=J_{\gamma,z}-S_{\gamma,z}\) is also bounded in this subspace.

By cutting off the radial and angular spectra of \(B_\ell\) and subsequently making a smooth approximation, one sees that the test wave functions employed in deriving Eq. \eqref{eq:401e} are dense in the subspace. The axial operator relations and the corresponding first and second moments can therefore be extended by continuity in the probability norm.

The boundedness referred to here concerns the axial components for a fixed \(\ell\). The singular factors in Eq. \eqref{eq:D8} may still affect the domains of the transverse components of the angular momentum operators.

We thus have in the closed subspace of a given \(\ell\),
\begin{equation}
\boxed{
\begin{aligned}
J_{\gamma,z}&=\ell\hbar\,1,\\
S_{\gamma,z}&=\hbar\mu\hat\lambda,\\
L_{\gamma,z}&=\ell\hbar\,1-S_{\gamma,z}.
\end{aligned}
}
\label{eq:D18}
\end{equation}
Since the two axial components \(S_{\gamma,z}\) and \(L_{\gamma,z}\) are real functions of one and the same self-adjoint operator, they possess a common spectral representation.

Let
\[
P_\sigma=\frac12(1_2+\sigma\hat\lambda),
\qquad \sigma=\pm1,
\]
be the projection onto the helicity eigenstate belonging to the eigenvalue \(\sigma\). In the range of \(P_\sigma\), the two operators \(S_{\gamma,z}\) and \(L_{\gamma,z}\) are multiplication operators with the respective multipliers
\[
\hbar\sigma\mu,\qquad
\hbar(\ell-\sigma\mu).
\]
Consequently, for any Borel set \(B\subset\mathbb R^2\), the joint spectral projection is given by
\begin{equation}
\boxed{
\begin{aligned}
\mathcal P_\ell(B)
=\sum_{\sigma=\pm1}
\mathbf1_B\bigl(
\hbar\sigma\mu,\,
\hbar(\ell-\sigma\mu)
\bigr)P_\sigma.
\end{aligned}
}
\label{eq:D19}
\end{equation}
The mutual orthogonality and completeness of the two helicity projections, together with the countable additivity of the indicator functions for disjoint Borel sets, ensure that Eq. \eqref{eq:D19} defines a projection-valued measure (PVM).

Equation \eqref{eq:D19} holds throughout the closed subspace of a given \(\ell\), irrespective of the purity of the intrinsic polarization.

For the wave packet \eqref{eq:384} possessing a pure intrinsic polarization, one has \(B_\ell=A\chi\). Putting
\[
h=\chi^\dagger\hat\lambda\chi,
\]
one obtains the helicity probabilities
\[
\chi^\dagger P_\sigma\chi
=\frac{1+\sigma h}{2},
\]
which are independent of the momentum.

According to the projection measurement postulate, the expectation value of an arbitrary bounded Borel function \(G\) of the two axial angular momenta is therefore given by
\begin{equation}
\boxed{
\begin{aligned}
&\langle G(S_{\gamma,z},L_{\gamma,z})\rangle\\
&\quad=
\sum_{\sigma=\pm1}\frac{1+\sigma h}{2}
\int |A(p,\mu)|^2\\
&\qquad\qquad\times
G\bigl(\hbar\sigma\mu,\,
\hbar(\ell-\sigma\mu)\bigr)d^3p.
\end{aligned}
}
\label{eq:D20}
\end{equation}
Taking \(G=\mathbf1_B\), one obtains the joint probability of finding the two axial angular momenta in the set \(B\).

The joint distribution is concentrated on the straight line
\[
s+l=\ell\hbar,
\]
where \(s\) and \(l\) denote the spectral values of \(S_{\gamma,z}\) and \(L_{\gamma,z}\), respectively.

Its dependence on the intrinsic polarization spinor \(\chi\) enters only through the expectation value \(h\) of the helicity. Consequently, the relative phase between the two helicity amplitudes cannot be recovered from this distribution.

Whether a particular experimental arrangement can realize such a joint spectral measurement requires a further examination of the corresponding physical interaction.

\topic{Relation to the component weights in the fixed circular basis}
To examine the relation of the joint spectral distribution \eqref{eq:D20} to the component weights \eqref{eq:395}, put
\begin{equation}
\boxed{
\begin{aligned}
\kappa_\pm(s)
&=\frac14\left(1\pm\frac{s}{\hbar}\right)^2,\\
\kappa_0(s)
&=\frac12\left(1-\frac{s^2}{\hbar^2}\right).
\end{aligned}
}
\label{eq:D20a}
\end{equation}
Since \(-\hbar\leq s\leq\hbar\), one has
\[
\kappa_r(s)\geq0,\qquad
\sum_r\kappa_r(s)=1.
\]
According to Eq. \eqref{eq:D15},
\[
E_r=\kappa_r(S_{\gamma,z}).
\]
Denoting by \(d\nu_\ell(s,l)\) the joint spectral probability measure of \(S_{\gamma,z}\) and \(L_{\gamma,z}\) in the wave packet under consideration, one obtains for the integrated component weights
\begin{equation}
\boxed{
\begin{aligned}
q_r
&=\int |A(p,\mu)|^2w_r(\mu)\,d^3p\\
&=\iint\kappa_r(s)\,d\nu_\ell(s,l).
\end{aligned}
}
\label{eq:D20b}
\end{equation}
The component weights in the fixed circular basis are thus obtained by a stochastic post-processing of the joint spectral distribution. This relation between the two probability distributions does not presuppose a particular sequence of measurements.

It is readily verified that
\begin{equation}
\boxed{
\begin{aligned}
\sum_r r\hbar\,\kappa_r(s)&=s,\\
\sum_r(r\hbar-s)^2\kappa_r(s)
&=\frac12(\hbar^2-s^2).
\end{aligned}
}
\label{eq:D20c}
\end{equation}
The first of Eqs. \eqref{eq:D20c} accounts for the agreement of the expectation values obtained from the component weights with those obtained from the spectral probabilities. The second accounts for the additional contribution to the second moment in Eq. \eqref{eq:401h}.

Since \(s+l=\ell\hbar\), the deviations of \(r\hbar\) and \((\ell-r)\hbar\) from \(s\) and \(l\), respectively, are equal in magnitude and opposite in sign.

It is also seen from Eqs. \eqref{eq:D20a} and \eqref{eq:D20b} that
\[
\begin{aligned}
\langle S_{\gamma,z}\rangle
&=\hbar(q_+-q_-),\\
\langle S_{\gamma,z}^2\rangle
&=\hbar^2(1-2q_0).
\end{aligned}
\]
Consequently, for a given \(\ell\), the three integrated component weights determine all the first and second moments of the joint spectral distribution of the axial laboratory spin and orbital angular momentum. They are in general insufficient to determine the whole distribution.

Putting
\[
\begin{aligned}
\overline\mu
&=\int |A(p,\mu)|^2\mu\,d^3p,\\
\overline{\mu^2}
&=\int |A(p,\mu)|^2\mu^2\,d^3p
\end{aligned}
\]
and taking into account the boundedness of the joint spectrum for a given \(\ell\), one obtains directly from Eq. \eqref{eq:D20}
\begin{equation}
\boxed{
\begin{aligned}
\langle S_{\gamma,z}\rangle
&=\hbar h\overline\mu,\\
\langle L_{\gamma,z}\rangle
&=\hbar(\ell-h\overline\mu),\\
\langle S_{\gamma,z}^2\rangle
&=\hbar^2\overline{\mu^2}.
\end{aligned}
}
\label{eq:D21}
\end{equation}
The first moments agree with Eq. \eqref{eq:399}, obtained from the azimuthal phases and the fixed circular components.

\subsubsection{A wave packet of positive helicity with an annular angular spectrum}\label{sec:D.2.3}

To see explicitly the difference between the component weights in the fixed circular basis and the joint spectral probabilities given by Eq. \eqref{eq:D20}, let us consider a photon wave packet of positive helicity with \(\ell=0\).

Choose a smooth annular spectrum having its support in the region
\[
\frac14<\mu<\frac34
\]
such that \(|A(p,\mu)|^2\) is symmetric about \(\mu=1/2\).

Taking for the intrinsic polarization spinor the positive-helicity eigenspinor
\[
\chi_+
=\frac1{\sqrt2}
\begin{pmatrix}
1\\i
\end{pmatrix},
\]
one has \(h=1\) and \(\overline\mu=1/2\). According to Eq. \eqref{eq:D21},
\[
\langle S_{\gamma,z}\rangle
=\frac{\hbar}{2},
\qquad
\langle L_{\gamma,z}\rangle
=-\frac{\hbar}{2}.
\]
Furthermore, according to Eq. \eqref{eq:D19}, the joint spectral values in this state satisfy
\[
s=\hbar\mu,\qquad
l=-\hbar\mu.
\]
Since \(\mu>0\) throughout the momentum support of the wave packet, it follows that
\begin{equation}
\boxed{
\operatorname{Prob}(S_{\gamma,z}<0)
=\operatorname{Prob}(L_{\gamma,z}>0)
=0.
}
\label{eq:D22}
\end{equation}
On the other hand, the component of the six-component wave function along the fixed circular basis vector \(\mathbf e_-\) has, according to Eq. \eqref{eq:395}, the nonvanishing weight
\[
w_-=\frac14(1-\mu)^2
=\kappa_-(\hbar\mu)>0.
\]
According to Eq. \eqref{eq:390}, the azimuthal phase factor of this component is \(\exp(i\phi)\), corresponding to an azimuthal winding number of \(+1\).

Thus a component having a negative circular basis index and a positive azimuthal winding number occurs with a nonvanishing weight in the wave function, consistently with the vanishing of both spectral probabilities in Eq. \eqref{eq:D22}.

\subsubsection{Axial angular momenta of the wave packet emitted by a real electric dipole}\label{sec:D.2.4}

Consider the real electric dipole of Section~\ref{sec:7.2} situated at the origin of the laboratory reference frame. Take \(\mathbf I=\mathbf e_z\) along the electric dipole and let \(g(\mathbf p)=g(p)\).

According to Eqs. \eqref{eq:358} and \eqref{eq:359}, the two-component momentum-space wave function of the normalized emitted wave packet \(\widetilde\Psi_E\) is given by
\begin{equation}
\boxed{
F_{\mathbf I}(\mathbf p)
=-g(p)\sqrt{1-\mu^2}
\begin{pmatrix}
1\\0
\end{pmatrix}.
}
\label{eq:401i}
\end{equation}
In this case one has
\[
\ell=0,\qquad h=0.
\]
It follows from Eq. \eqref{eq:375f} and the spherical symmetry of \(g(p)\) that the whole wave packet is invariant under spatial rotations about the \(z\) axis.

Though its angular spectrum extends to the singular axis of the polarization basis, the axial operator relations \eqref{eq:D18} have been extended to the whole closed subspace of a given \(\ell\). Consequently,
\begin{equation}
\boxed{
\begin{aligned}
J_{\gamma,z}\widetilde\Psi_E&=0,\\
\langle S_{\gamma,z}\rangle
&=\langle L_{\gamma,z}\rangle=0.
\end{aligned}
}
\label{eq:401j}
\end{equation}
Since the angular probability density with respect to the solid angle is proportional to \(1-\mu^2\), one has
\[
\begin{aligned}
\overline{\mu^2}
&=\frac{\displaystyle\int_{-1}^{1}
\mu^2(1-\mu^2)\,d\mu}
{\displaystyle\int_{-1}^{1}(1-\mu^2)\,d\mu}\\
&=\frac15.
\end{aligned}
\]
Making use of Eq. \eqref{eq:D21} and the relation
\[
L_{\gamma,z}\widetilde\Psi_E
=-S_{\gamma,z}\widetilde\Psi_E,
\]
one obtains
\begin{equation}
\boxed{
\begin{aligned}
\langle S_{\gamma,z}^2\rangle
&=\langle L_{\gamma,z}^2\rangle
=\frac{\hbar^2}{5},\\
\langle S_{\gamma,z}L_{\gamma,z}\rangle
&=-\frac{\hbar^2}{5},\\
\langle J_{\gamma,z}^2\rangle&=0.
\end{aligned}
}
\label{eq:401k}
\end{equation}
Thus, though the expectation values of the axial laboratory spin and orbital angular momentum both vanish, their fluctuations are nonvanishing and compensate each other exactly.

On the other hand, the integrated component weights in the fixed circular basis are given by
\[
q_+=q_-=\frac3{10},
\qquad q_0=\frac25.
\]
Assigning the values \(r\hbar\) to the individual components, one would obtain the second moment
\[
\hbar^2\sum_r r^2q_r
=\frac{3\hbar^2}{5}.
\]
Taking account of the relation \eqref{eq:D20b} between the two distributions, one obtains instead
\[
\langle S_{\gamma,z}^2\rangle
=\hbar^2(1-2q_0)
=\frac{\hbar^2}{5},
\]
in agreement with Eq. \eqref{eq:401k}.


\section{Tests based on the magnetic response of the electron and photon emission by a real electric dipole}\label{sec:E}

In this appendix, we examine the uniqueness of the transformation by which the rest-frame spin of the electron is recovered from its magnetic response. We then establish the relation of the electric dipole emission channel to the physical subspace characterized by the vanishing of the axial magnetic field and examine the complete operator algebra generated by the channel projection and the helicity of the photon.

\subsection{Spectral normalization of the magnetic response and recovery of the rest-frame spin}\label{sec:E.1}

Let us consider the three dimensionless magnetic response operators \(C_i\) defined by Eqs. \eqref{eq:335} and \eqref{eq:336}.

According to Eqs. \eqref{eq:342a} and \eqref{eq:343a}, the three operators are represented by traceless Hermitian matrices in the two-dimensional positive-energy subspace at a given momentum.

Since any two traceless \(2\times2\) matrices \(A\) and \(B\) satisfy the identity
\[
AB+BA=\operatorname{tr}(AB)1_2,
\]
one obtains
\begin{equation}
\boxed{
\begin{aligned}
\frac12\{C_i,C_j\}&=G_{ij}\Pi_e,\\
G&=P_\parallel+\kappa^2P_\perp,
\qquad
\kappa=\frac{mc^2}{E_e},
\end{aligned}
}
\label{eq:E1}
\end{equation}
where \(P_\parallel=\mathbf n\mathbf n^{\mathrm T}\) and \(P_\perp=1_3-P_\parallel\).

\subsubsection{Spectral normalization along individual directions}\label{sec:E.1.1}

For an arbitrary real unit vector \(\mathbf a\), put
\[
C_{\mathbf a}=\mathbf a\cdot\mathbf C.
\]
It follows from Eq. \eqref{eq:E1} that
\[
C_{\mathbf a}^2
=(\mathbf a^{\mathrm T}G\mathbf a)\Pi_e.
\]
The spectral half-width of \(C_{\mathbf a}\) in the positive-energy subspace is therefore given by
\begin{equation}
\boxed{
\begin{aligned}
r_{\mathbf a}
&=\sqrt{\mathbf a^{\mathrm T}G\mathbf a}\\
&=\sqrt{\kappa^2+
(1-\kappa^2)(\mathbf a\cdot\mathbf n)^2}.
\end{aligned}
}
\label{eq:E2}
\end{equation}
Let us normalize the magnetic response along each direction by its own spectral half-width,
\[
\widehat C_{\mathbf a}
=\frac{C_{\mathbf a}}{r_{\mathbf a}}.
\]
Though \(\widehat C_{\mathbf a}^{\,2}=\Pi_e\), one obtains for two mutually perpendicular unit vectors \(\mathbf a\) and \(\mathbf b\),
\begin{equation}
\boxed{
\frac12\{\widehat C_{\mathbf a},
\widehat C_{\mathbf b}\}
=
\frac{(1-\kappa^2)
(\mathbf a\cdot\mathbf n)(\mathbf b\cdot\mathbf n)}
{r_{\mathbf a}r_{\mathbf b}}\Pi_e.
}
\label{eq:E3}
\end{equation}
For a nonvanishing momentum, let \(\mathbf e_i\), \(i=1,2,3\), constitute an orthonormal basis in physical space and put \(n_i=\mathbf n\cdot\mathbf e_i\).

Since \(\kappa<1\), it follows from Eq. \eqref{eq:E3} that
\begin{equation}
\boxed{
\begin{aligned}
&\{\widehat C_{\mathbf e_i},
\widehat C_{\mathbf e_j}\}=0
\quad\text{for all }i\ne j\\
&\qquad\Longleftrightarrow\quad
n_in_j=0
\quad\text{for all }i\ne j.
\end{aligned}
}
\label{eq:E4}
\end{equation}
Consequently, spectral normalization along three mutually perpendicular axes restores all three Pauli anticommutation relations only when one of the three axes is collinear with the momentum.

It is thus insufficient in general to recover the rest-frame spin by separately normalizing the spectra of the three Cartesian components of the magnetic response.

\subsubsection{Real linear transformations of the magnetic response}\label{sec:E.1.2}

Consider now a real linear transformation \(A\mathbf C\) of the three magnetic response operators.

According to Eq. \eqref{eq:E1}, the requirement that the transformed operators satisfy the Pauli anticommutation relations leads to
\[
AGA^{\mathrm T}=1_3.
\]
Since \(G\) is positive definite at every finite momentum, \(AG^{1/2}\) is an orthogonal matrix. All the solutions are therefore given by
\begin{equation}
\boxed{
\begin{aligned}
A&=OG^{-1/2},
\qquad O\in O(3),\\
G^{-1/2}
&=P_\parallel+\kappa^{-1}P_\perp.
\end{aligned}
}
\label{eq:E5}
\end{equation}
Among these solutions there is a unique positive-definite symmetric matrix. In fact, if \(A=A^{\mathrm T}>0\), one has \(G=A^{-2}\) and hence \(A=G^{-1/2}\).

Let
\[
\boldsymbol\Gamma_e=G^{-1/2}\mathbf C.
\]
Taking a right-handed orthonormal frame \((\mathbf t_1,\mathbf t_2,\mathbf n)\), one obtains from Eqs. \eqref{eq:338}, \eqref{eq:340}, and \eqref{eq:341}
\begin{equation}
\begin{aligned}
\Gamma_{e,n}&=\Sigma_n\Pi_e,\\
\Gamma_{e,t_a}&=\beta\Sigma_{t_a}\Pi_e,
\qquad a=1,2,\\
\Gamma_{e,t_1}\Gamma_{e,t_2}
&=\beta\Sigma_{t_1}\beta\Sigma_{t_2}\Pi_e\\
&=i\Gamma_{e,n}.
\end{aligned}
\label{eq:E6}
\end{equation}
Together with the other two cyclic relations, this gives the complete Pauli multiplication relations,
\[
\Gamma_{e,i}\Gamma_{e,j}
=\delta_{ij}\Pi_e
+i\epsilon_{ijk}\Gamma_{e,k}.
\]
For another set of transformed operators
\[
\boldsymbol\Gamma'_e
=O\boldsymbol\Gamma_e,
\]
one has
\begin{equation}
\boxed{
\Gamma'_{e,i}\Gamma'_{e,j}
=\delta_{ij}\Pi_e
+i\det(O)\epsilon_{ijk}\Gamma'_{e,k}.
}
\label{eq:E7}
\end{equation}
The complete Pauli multiplication relations thus restrict \(O\) to \(SO(3)\). They still allow an additional rotation which may vary with the momentum.

\subsubsection{The standard rotationless Lorentz boost and the uniqueness of the transformation}\label{sec:E.1.3}

The physical origin of the particular transformation \(G^{-1/2}\) can be seen from the transformation property of the polarization four-vector of the electron discussed in Section~\ref{sec:7.1.3}.

For an arbitrary normalized two-component rest-frame spinor \(\chi\), let
\[
\boldsymbol\zeta
=\chi^\dagger\boldsymbol\sigma\chi
\]
be its polarization vector. Denote by \(z\) the corresponding normalized positive-energy Dirac spinor at momentum \(\mathbf p\), obtained with the standard rotationless Lorentz boost.

According to Eq. \eqref{eq:343d}, one has
\[
\begin{aligned}
\boldsymbol\zeta_\parallel
&=\langle\mathbf C_\parallel\rangle_z,\\
\boldsymbol\zeta_\perp
&=\kappa^{-1}
\langle\mathbf C_\perp\rangle_z.
\end{aligned}
\]
Consequently,
\begin{equation}
\boxed{
\begin{aligned}
\langle\mathbf C\rangle_z
&=(P_\parallel+\kappa P_\perp)
\boldsymbol\zeta\\
&=G^{1/2}\boldsymbol\zeta.
\end{aligned}
}
\label{eq:E8}
\end{equation}
If a real linear transformation \(A\) of the three magnetic response operators is to recover all the components of the polarization vector with respect to one and the same set of rest-frame axes, it must satisfy
\[
AG^{1/2}\boldsymbol\zeta=\boldsymbol\zeta
\qquad
\text{for every }|\boldsymbol\zeta|=1.
\]
Since the polarization vectors of the pure rest-frame spin states cover the whole unit sphere, one necessarily has
\begin{equation}
\boxed{A=G^{-1/2}.}
\label{eq:E9}
\end{equation}
It follows that for the standard rotationless Lorentz boost and the rest-frame axes specified in Section~\ref{sec:2}, the unique real linear transformation which recovers the rest-frame spin leaves the longitudinal response unchanged and multiplies the transverse response by \(E_e/(mc^2)\).

The positive definiteness and symmetry of this transformation follow from Eq. \eqref{eq:E9}. The inverse Lorentz boost employed here acts on the polarization four-vector of the electron.

In the limit of vanishing momentum, \(G^{-1/2}\) tends continuously to \(1_3\). Though \(\kappa^{-1}\) is unbounded as the momentum increases, the transformed operators satisfy
\[
\Gamma_{e,i}^2=\Pi_e,
\qquad i=1,2,3,
\]
and hence define bounded operators on the whole positive-energy Hilbert space.

According to Eqs. \eqref{eq:347}, \eqref{eq:349}, and \eqref{eq:350}, the operator \(\hbar\boldsymbol\Gamma_e/2\) so obtained represents the rest-frame spin.

It is worthwhile to examine the additional rotation allowed by Eq. \eqref{eq:E7} from the point of view of the independence of the two kinds of degrees of freedom. In the two-component representation specified by \(W_e\), one has
\[
W_e^\dagger\Gamma'_{e,i}W_e
=\sum_j O_{ij}(\mathbf p)\sigma_j.
\]
According to Theorem~\ref{thm:1}, each of these operators must be independent of the momentum if it is to belong to the intrinsic operator algebra for the given canonical position. Since the three Pauli matrices are linearly independent, all the elements \(O_{ij}\) must be constant almost everywhere.

Thus the independence of the rest-frame spin and the canonical spatial degrees of freedom allows only a common momentum-independent rotation of the three spin axes.

\subsection{The electric dipole emission channel and the subspace characterized by the vanishing of the axial magnetic field}\label{sec:E.2}

\subsubsection{Spatial translations of the emitted wave packet}\label{sec:E.2.1}

Use the transition and notation of Eqs. \eqref{eq:356}, \eqref{eq:365} and \eqref{eq:365a}. A source displacement preserves the momentum distribution. Superposing the original and displaced packets with equal amplitudes, displacement \(\mathbf a\) and relative phase \(\delta\) gives, for a nonzero superposition, a momentum density proportional to
\begin{equation}
\boxed{
|h_E(\mathbf p)|^2
\cos^2\left(
\frac{\mathbf p\cdot\mathbf a/\hbar-\delta}{2}
\right).
}
\label{eq:E10}
\end{equation}
Interference can reshape both the angular and frequency spectra while preserving \(L_{\mathbf I}\) at each occupied momentum. For any scalar amplitude \(b\in L^2(\Omega_E,d^3p)\) in the closed span \eqref{eq:366},
\begin{equation}
\boxed{
\int_{\Omega_E}
\left|\frac{b(\mathbf p)}{h_E(\mathbf p)}\right|^2
|h_E(\mathbf p)|^2d^3p
=\int_{\Omega_E}|b(\mathbf p)|^2d^3p<\infty.
}
\label{eq:E11}
\end{equation}
Thus \(b/h_E\) can be approximated in \(L^2(\Omega_E,|h_E|^2d^3p)\) by finite sums of translation phases, by the Fourier uniqueness argument of Eq. \eqref{eq:367}. No uniform positive lower bound on \(|h_E|\) is needed.

\subsubsection{Projection onto the emission channel and overlap with a particular emission mode}\label{sec:E.2.2}

Compare the channel probability in Eq. \eqref{eq:367b} with the overlap of a normalized state \(\Phi\) with the particular packet emitted at \(\mathbf x_0\),
\[
\begin{aligned}
\langle\Psi_{\mathbf x_0}|\Phi\rangle
=\int_{\Omega_E} d^3p\,
&h_E^*(\mathbf p)
L_{\mathbf I}^\dagger(\mathbf p)
\widetilde\Phi(\mathbf p)\\
&\times \exp(i\mathbf p\cdot\mathbf x_0/\hbar).
\end{aligned}
\]
Provided that \(h_E^*L_{\mathbf I}^\dagger\widetilde\Phi\) is square integrable, the Plancherel theorem gives
\begin{equation}
\boxed{
\begin{aligned}
&\int\frac{d^3x_0}{(2\pi\hbar)^3}
|\langle\Psi_{\mathbf x_0}|\Phi\rangle|^2\\
&\quad=\int_{\Omega_E} |h_E(\mathbf p)|^2
|L_{\mathbf I}^\dagger(\mathbf p)
\widetilde\Phi(\mathbf p)|^2d^3p.
\end{aligned}
}
\label{eq:367c}
\end{equation}
It is seen that even upon integration over all positions of the source, the spectral response factor \(|h_E(\mathbf p)|^2\) of the particular transition remains in the integrand.

The channel projection probability in Eq. \eqref{eq:367b} thus has to be distinguished from the overlap probability with a particular emission mode and cannot be identified directly with the transition probability of a particular electric dipole.

\subsubsection{Vanishing of the axial magnetic field and the intrinsic polarization projection}\label{sec:E.2.3}

Let
\[
M_{\mathbf I}=-i\Lambda L_{\mathbf I},
\]
where \(\Lambda\) is the dimensionless helicity operator given in Eq. \eqref{eq:367d}.

According to Eq. \eqref{eq:367e}, \(L_{\mathbf I}\) and \(M_{\mathbf I}\) constitute an orthonormal and complete basis of the physical polarization space at each momentum in \(\Omega_E\).

An arbitrary physical photon wave function having its momentum spectrum in \(\Omega_E\) can therefore be written uniquely in the form
\begin{equation}
\boxed{
\begin{aligned}
\widetilde\Phi
&=b_1L_{\mathbf I}+b_2M_{\mathbf I},\\
b_1,b_2&\in L^2(\Omega_E,d^3p).
\end{aligned}
}
\label{eq:E12}
\end{equation}
Let us first consider a wave packet of finite mean energy. Making use of Eqs. \eqref{eq:13} and \eqref{eq:360} and the explicit expressions for \(L_{\mathbf I}\) and \(M_{\mathbf I}\), one obtains for the spatial Fourier transforms of the two axial positive-frequency field amplitudes
\begin{equation}
\boxed{
\begin{pmatrix}
\widetilde{\mathcal E}_{\mathbf I}(\mathbf p,t)\\
\widetilde{\mathcal B}_{\mathbf I}(\mathbf p,t)
\end{pmatrix}
=i\sqrt{\frac{cp}{2}}D
\exp(-icpt/\hbar)
\begin{pmatrix}
b_1(\mathbf p)\\
-b_2(\mathbf p)
\end{pmatrix}.
}
\label{eq:E13}
\end{equation}
According to the Plancherel theorem, one has on any complete equal-time hypersurface
\begin{equation}
\boxed{
\begin{pmatrix}
\displaystyle\int
|\mathcal E_{\mathbf I}|^2d^3x\\[2mm]
\displaystyle\int
|\mathcal B_{\mathbf I}|^2d^3x
\end{pmatrix}
=
\int_{\Omega_E}\frac{cpD^2}{2}
\begin{pmatrix}
|b_1|^2\\
|b_2|^2
\end{pmatrix}d^3p.
}
\label{eq:E14}
\end{equation}
Since \(cpD^2/2>0\) almost everywhere in \(\Omega_E\), it follows that at any given instant of time \(t_0\),
\begin{equation}
\boxed{
\begin{aligned}
\mathcal B_{\mathbf I}(\cdot,t_0)=0
&\Longleftrightarrow b_2=0\\
&\Longleftrightarrow P_E\Phi=\Phi,\\[1mm]
\mathcal E_{\mathbf I}(\cdot,t_0)=0
&\Longleftrightarrow b_1=0\\
&\Longleftrightarrow P_E\Phi=0.
\end{aligned}
}
\label{eq:E15}
\end{equation}
The extinction conditions in Eq. \eqref{eq:E15} are understood in the almost-everywhere sense.

Equation \eqref{eq:367b}, Eq. \eqref{eq:367c}, and the first line of Eq. \eqref{eq:E14} involve integrals of \(|b_1|^2\) with the respective weights \(1\), \(|h_E|^2\) and \(cpD^2/2\). Each weight is positive almost everywhere on \(\Omega_E\). Whenever defined, all three quantities therefore vanish precisely when \(b_1=0\) almost everywhere there.

Let \(\mathcal K_{\mathbf I}(\Omega_E)\) be the linear space of the wave functions having their momentum spectra in \(\Omega_E\), belonging to the domain of \(H_\gamma^{1/2}\), and satisfying the condition of vanishing axial magnetic field in Eq. \eqref{eq:E15}.

One then has
\begin{equation}
\boxed{
\begin{aligned}
\mathcal K_{\mathbf I}(\Omega_E)
&=\mathcal H_E\cap
\operatorname{Dom}(H_\gamma^{1/2}),\\
\overline{\mathcal K_{\mathbf I}(\Omega_E)}
&=\mathcal H_E,
\end{aligned}
}
\label{eq:E16}
\end{equation}
where the closure is taken in the one-photon probability norm.

In fact, for any \(bL_{\mathbf I}\in\mathcal H_E\), the energy cutoff
\[
\mathbf1_{\{cp\leq N\}}bL_{\mathbf I}
\]
preserves the condition of vanishing axial magnetic field, and the squared norm of the difference between the two wave functions is given by
\[
\int_{\Omega_E\cap\{cp>N\}}
|b(\mathbf p)|^2d^3p
\longrightarrow0
\]
as \(N\to\infty\).

Thus the closed subspace determined by the spatial translations of the wave packet emitted by a real electric dipole coincides with the closure of the subspace determined by the vanishing of the magnetic field component along the electric dipole, within the momentum region covered by the emission.

Let \(\varepsilon_1=(1,0)^{\mathrm T}\) and denote by
\[
P_{\gamma\mathbf I,1,+}
=\mathcal P_{\varepsilon_1}
\]
the intrinsic projection given by Eq. \eqref{eq:C10} on the whole one-photon Hilbert space, corresponding to the eigenvalue \(+1\) of \(\tau_1\).

According to Appendix~\ref{sec:C.2}, its range is the closure of the subspace characterized by the vanishing of the axial magnetic field on a complete equal-time hypersurface.

Denoting the momentum spectral projection onto \(\Omega_E\) by
\[
P_{\Omega_E}=\mathbf1_{\Omega_E}(\mathbf P)
\]
and extending \(P_E\) by zero outside \(\Omega_E\), one obtains from Eq. \eqref{eq:E16}
\begin{equation}
\boxed{
P_E=P_{\Omega_E} P_{\gamma\mathbf I,1,+}
=P_{\gamma\mathbf I,1,+}P_{\Omega_E}.
}
\label{eq:E17}
\end{equation}
Equation \eqref{eq:E17} restricts the test to the emission spectrum. Transitions with the same real dipole direction yield the same intrinsic projection on their common spectral region.

\subsection{The algebra of intrinsic polarization operators generated by the electric dipole channel projection and the helicity}\label{sec:E.3}

\subsubsection{Construction of the matrix units}\label{sec:E.3.1}

Unless otherwise stated, the channel projection, the helicity operator, and the identity operator in this section are restricted to the physical Hilbert space \(\mathcal H_\gamma(\Omega_E)\) of photon states having their momentum spectra in \(\Omega_E\).

According to Eq. \eqref{eq:367e}, one has in this space
\[
P_E+\Lambda P_E\Lambda
=1_{\mathrm{phys}}.
\]
On the whole one-photon Hilbert space, with \(P_E\) extended by zero outside \(\Omega_E\), the sum on the left-hand side is equal to \(P_{\Omega_E}\).

With \(Z_1=L_{\mathbf I}\) and \(Z_2=M_{\mathbf I}\), we have
\[
\Lambda Z_1=iZ_2,\qquad
\Lambda Z_2=-iZ_1.
\]
With the help of the electric dipole channel projection and the helicity operator, let us construct the following four operators,
\begin{equation}
\boxed{
\begin{aligned}
E_{11}&=P_E,
&
E_{22}&=\Lambda P_E\Lambda,\\
E_{21}&=-i\Lambda P_E,
&
E_{12}&=iP_E\Lambda.
\end{aligned}
}
\label{eq:E18}
\end{equation}
Since \(Z_r^\dagger Z_s=\delta_{rs}\), one readily obtains
\begin{equation}
\boxed{
\begin{aligned}
E_{rs}&=Z_rZ_s^\dagger,\\
E_{rs}E_{tu}&=\delta_{st}E_{ru},\\
E_{rs}^\dagger&=E_{sr},
\end{aligned}
}
\label{eq:E19}
\end{equation}
where \(r,s,t,u=1,2\).

The two off-diagonal matrix units are mutually adjoint partial isometries between the two orthogonal polarization channels. Together with the two channel projections, they span a four-dimensional complex algebra isomorphic to \(M_2(\mathbb C)\).

Conversely, \(P_E=E_{11}\), \(\Lambda=i(E_{21}-E_{12})\) and \(1_{\mathrm{phys}}=E_{11}+E_{22}\), so
\begin{equation}
\boxed{
\begin{aligned}
&\operatorname{alg}_{\mathbb C}
\{1_{\mathrm{phys}},P_E,\Lambda\}\\
&\quad=\operatorname{span}_{\mathbb C}
\{E_{11},E_{12},E_{21},E_{22}\}.
\end{aligned}
}
\label{eq:E20}
\end{equation}
By Eq. \eqref{eq:E19}, every polynomial in \(P_E\) and \(\Lambda\) reduces to four matrix units with constant coefficients. Momentum-dependent coefficients would introduce additional spatial operators.

For an arbitrary constant \(2\times2\) complex matrix \(A=(a_{rs})\), the corresponding operator acts on the physical wave function \eqref{eq:E12} according to
\begin{equation}
\boxed{
\left(\sum_{r,s}a_{rs}E_{rs}\right)
\sum_t b_tZ_t
=\sum_r(Ab)_rZ_r,
}
\label{eq:E21}
\end{equation}
where \(b=(b_1,b_2)^{\mathrm T}\).

Thus one and the same matrix acts on the two expansion coefficients throughout the emission spectrum. In particular, when \(b=f\chi\), a unitary matrix \(A\) transforms \(f\chi\) into \(f(A\chi)\), leaving the common scalar wave function unchanged.

\subsubsection{Relation to the canonical spatial degrees of freedom}\label{sec:E.3.2}

To compare the matrix units constructed from the dipole channel and helicity with the canonical translations for the same \(\mathbf I\), use Eq. \eqref{eq:370b},
\[
(Z_1,Z_2)=-W_{\gamma\mathbf I}.
\]
It follows that for any two nonsingular momenta \(\mathbf p\) and \(\mathbf p'\) in \(\Omega_E\), the isometric mapping given in Eq. \eqref{eq:57} satisfies
\begin{equation}
\boxed{
\begin{aligned}
K_{\mathbf I}(\mathbf p,\mathbf p')
Z_r(\mathbf p')&=Z_r(\mathbf p),\\
K_{\mathbf I}(\mathbf p,\mathbf p')
&=W_{\gamma\mathbf I}(\mathbf p)
W_{\gamma\mathbf I}^\dagger(\mathbf p').
\end{aligned}
}
\label{eq:E22}
\end{equation}
Making use of Eq. \eqref{eq:E19}, one obtains
\begin{equation}
\boxed{
\begin{aligned}
E_{rs}(\mathbf p)
K_{\mathbf I}(\mathbf p,\mathbf p')
&=Z_r(\mathbf p)Z_s^\dagger(\mathbf p')\\
&=K_{\mathbf I}(\mathbf p,\mathbf p')
E_{rs}(\mathbf p').
\end{aligned}
}
\label{eq:E23}
\end{equation}
For both momenta in \(\Omega_E\), Eq. \eqref{eq:E23} permits either order of the channel transformation and momentum translation while preserving transversality. A common momentum-dependent phase of \(Z_1,Z_2\) cancels in each matrix unit [Eq. \eqref{eq:E19}] and leaves this relation intact.

Let \(V_{\mathbf I}\) be the unitary mapping employed in Section~\ref{sec:7.2.3} and \(\varepsilon_r\), \(r=1,2\), the two standard basis spinors of \(\mathbb C^2\).

Since the common minus sign of the two physical amplitudes in Eq. \eqref{eq:370b} cancels out in forming their outer products, one has
\begin{equation}
\boxed{
V_{\mathbf I}^\dagger E_{rs}V_{\mathbf I}
=1_{\Omega_E}\otimes
\varepsilon_r\varepsilon_s^\dagger.
}
\label{eq:E24}
\end{equation}
In particular, the representation of Eq. \eqref{eq:E17} on the whole one-photon Hilbert space is given by
\begin{equation}
\boxed{
\mathcal U_{W_{\gamma\mathbf I}}^\dagger
P_E\mathcal U_{W_{\gamma\mathbf I}}
=\mathbf1_{\Omega_E}(\mathbf p)
\otimes\frac{1_2+\tau_1}{2}.
}
\label{eq:E25}
\end{equation}
Here \(\mathbf1_{\Omega_E}(\mathbf p)\) is the characteristic function of \(\Omega_E\) in the whole momentum space, whereas \(1_{\Omega_E}\) in Eq. \eqref{eq:E24} denotes the identity operator on \(L^2(\Omega_E,d^3p)\).

The distinction between the two operators is of physical importance. Putting \(P_+=(1_2+\tau_1)/2\), one has for any \(A\in\mathcal B(\mathscr H_0)\),
\begin{equation}
\boxed{
\begin{aligned}
&[\mathbf1_{\Omega_E}(\mathbf p)\otimes P_+,
A\otimes1_2]\\
&\qquad=[\mathbf1_{\Omega_E}(\mathbf p),A]
\otimes P_+.
\end{aligned}
}
\label{eq:E25a}
\end{equation}
If the complement of \(\Omega_E\) is of positive measure, the right-hand side does not vanish in general. In fact, a translation in momentum space need not leave the emission spectrum invariant.

Thus the extension of \(P_E\) by zero outside \(\Omega_E\) selects both the emission spectrum and the polarization channel. Within \(\Omega_E\), the channel projection acts exclusively on the intrinsic polarization.

The compression of the bounded canonical spatial algebra to \(\mathscr K=L^2(\Omega_E,d^3p)\) is \(\mathcal B(\mathscr K)\otimes1_2\), since every bounded operator on \(\mathscr K\) extends by zero to \(\mathscr H_0\).

Let \(B=(B_{rs})\) be an arbitrary bounded operator on \(\mathscr K\otimes\mathbb C^2\) commuting with every \(A\otimes1_2\), where \(A\in\mathcal B(\mathscr K)\). Each of its four operator entries \(B_{rs}\) then commutes with every bounded operator on \(\mathscr K\) and hence is a scalar multiple of \(1_{\Omega_E}\).

It follows from Eqs. \eqref{eq:E20} and \eqref{eq:E24} that
\begin{equation}
\boxed{
\begin{aligned}
&V_{\mathbf I}^\dagger
\operatorname{alg}_{\mathbb C}
\{1_{\mathrm{phys}},P_E,\Lambda\}
V_{\mathbf I}\\
&\qquad=1_{\Omega_E}\otimes M_2(\mathbb C)\\
&\qquad=
[\mathcal B(\mathscr K)\otimes1_2]'.
\end{aligned}
}
\label{eq:E26}
\end{equation}
The algebra generated by the electric dipole channel projection and the helicity is thus precisely the complete algebra of intrinsic polarization operators independent of the canonical spatial degrees of freedom throughout the momentum region covered by the emission.

The spatial translations of the source have been employed only in determining the channel projection. A single real electric dipole transition selects one linear polarization ray. Equation \eqref{eq:E26} does not imply that such a transition alone enables one to prepare or measure an arbitrary intrinsic polarization state.

\subsubsection{Action on the two local reference components}\label{sec:E.3.3}

Let us finally examine directly the action of the three physical operators \(\Gamma_{\gamma,i}\) in Eq. \eqref{eq:370} on the two local reference components.

For this purpose, consider an arbitrary physical spinor at a given momentum in \(\Omega_E\),
\[
z=
\begin{pmatrix}
\mathbf a\\
\mathbf b
\end{pmatrix},
\qquad
\mathbf b=\mathbf n\times\mathbf a,
\qquad
\mathbf n\cdot\mathbf a=0.
\]
According to Eq. \eqref{eq:130}, its projection amplitude onto the local reference subspace is given by
\[
J_{\gamma\mathbf I}^\dagger z
=
\begin{pmatrix}
-\mathbf I\cdot\mathbf a\\
\mathbf I\cdot\mathbf b
\end{pmatrix}.
\]
Making use of the action of the helicity operator in Eq. \eqref{eq:367d}, one obtains
\[
\begin{aligned}
J_{\gamma\mathbf I}^\dagger\Lambda z
&=
\begin{pmatrix}
-i\mathbf I\cdot\mathbf b\\
-i\mathbf I\cdot\mathbf a
\end{pmatrix}\\
&=\tau_3J_{\gamma\mathbf I}^\dagger z.
\end{aligned}
\]
On the other hand, according to Eq. \eqref{eq:360}, the axial magnetic field component vanishes in the electric dipole channel. By virtue of Eq. \eqref{eq:367d}, the axial electric field component vanishes in its orthogonal complement.

Resolving \(z\) into its two mutually orthogonal components,
\[
z=P_Ez+(1_{\mathrm{phys}}-P_E)z,
\]
one therefore has
\[
J_{\gamma\mathbf I}^\dagger P_Ez
=
\begin{pmatrix}
1&0\\0&0
\end{pmatrix}
J_{\gamma\mathbf I}^\dagger z.
\]
Consequently,
\[
\begin{aligned}
&J_{\gamma\mathbf I}^\dagger
(2P_E-1_{\mathrm{phys}})z\\
&\qquad=\tau_1J_{\gamma\mathbf I}^\dagger z.
\end{aligned}
\]
According to Eq. \eqref{eq:370}, \(\Gamma_{\gamma,3}=\Lambda\) and \(\Gamma_{\gamma,1}=2P_E-1_{\mathrm{phys}}\). Making use of their commutator, one further obtains
\[
\begin{aligned}
J_{\gamma\mathbf I}^\dagger
\Gamma_{\gamma,2}z
&=\frac1{2i}[\tau_3,\tau_1]
J_{\gamma\mathbf I}^\dagger z\\
&=\tau_2J_{\gamma\mathbf I}^\dagger z.
\end{aligned}
\]
We have thus arrived at
\begin{equation}
\boxed{
J_{\gamma\mathbf I}^\dagger
\Gamma_{\gamma,i}z
=\tau_iJ_{\gamma\mathbf I}^\dagger z,
\qquad i=1,2,3.
}
\label{eq:E27}
\end{equation}
Equation \eqref{eq:E27} has been obtained directly from the extinction properties of the electric dipole channel and its orthogonal complement and the action of the helicity operator, without making use of Eq. \eqref{eq:370b}.

Since the Pauli matrices on the right-hand side of Eq. \eqref{eq:E27} are independent of the momentum, the same relation holds for the two local reference components upon coherent superposition of the plane waves.

This is the counterpart of Eq. \eqref{eq:347} for the electron and completes the proof of Eq. \eqref{eq:401l} for the photon.

\section*{Funding}
This research did not receive any specific grant from funding agencies in the public, commercial, or not-for-profit sectors.

\section*{Declaration of generative AI and AI-assisted technologies in the manuscript preparation process}
During the preparation of this work, the author used OpenAI's Codex to assist with examining derivations, drafting and revising the manuscript. The author reviewed and edited the material and takes full responsibility for the content of the article.

\clearpage
\pdfbookmark[1]{References}{reflist}
\end{document}